\documentclass[11pt,letterpaper,oneside]{article}
\usepackage[letterpaper,margin=1in]{geometry}
\usepackage[T1]{fontenc}
\usepackage{lmodern}
\usepackage{graphicx}
\usepackage{amsmath}
\usepackage{amssymb}
\usepackage{amsthm}
\usepackage[scr=pxtx]{mathalpha}
\usepackage{mathtools}
\usepackage{stmaryrd}
\usepackage[nointegrals]{wasysym}
\usepackage[colorlinks=true, citecolor=blue, urlcolor=blue, pagebackref=true, linktocpage, plainpages=false, pdfpagelabels]{hyperref}

\usepackage{xcolor}
\usepackage{subcaption}
\usepackage{paralist}
\usepackage{booktabs}
\usepackage{placeins}
\usepackage{float}
\usepackage{enumitem}
\usepackage{cleveref}
\usepackage{tikz}
\usepackage{pgfplots}
\pgfplotsset{compat=1.17}
\usepackage{array,longtable,calc}
\usepackage{xurl}
\usepackage{listings}
\newtheorem{theorem}{Theorem}[section]
\numberwithin{equation}{section}
\newtheorem{lemma}[theorem]{Lemma}
\newtheorem{fact}[theorem]{Fact}
\newtheorem{corollary}[theorem]{Corollary}
\newtheorem{proposition}[theorem]{Proposition}

\theoremstyle{definition}
\newtheorem{definition}[theorem]{Definition}
\newtheorem{construction}[theorem]{Construction}

\newtheorem{remark}[theorem]{Remark}

\renewcommand{\setminus}{\smallsetminus}

\newcommand{\bbC}{\mathbb{C}}
\newcommand{\bbF}{\mathbb{F}}
\newcommand{\bbK}{\mathbb{K}}

\newcommand{\bbQ}{\mathbb{Q}}

\newcommand{\bbZ}{\mathbb{Z}}

\newcommand{\bfa}{\mathbf{a}}
\newcommand{\bfb}{\mathbf{b}}

\newcommand{\bfs}{\mathbf{s}}
\newcommand{\bft}{\mathbf{t}}

\newcommand{\bfw}{\mathbf{w}}
\newcommand{\bfx}{\mathbf{x}}
\newcommand{\bfy}{\mathbf{y}}

\newcommand{\bfL}{\mathbf{L}}
\newcommand{\bfR}{\mathbf{R}}

\newcommand{\bfone}{\mathbf{1}}

\newcommand{\sfm}{\mathsf{m}}

\newcommand{\sfE}{\mathsf{E}}

\newcommand{\sfL}{\mathsf{L}}
\newcommand{\sfR}{\mathsf{R}}

\newcommand{\calA}{\mathcal{A}}
\newcommand{\calB}{\mathcal{B}}
\newcommand{\calC}{\mathcal{C}}
\newcommand{\calD}{\mathcal{D}}
\newcommand{\calE}{\mathcal{E}}

\newcommand{\calG}{\mathcal{G}}
\newcommand{\calH}{\mathcal{H}}
\newcommand{\calI}{\mathcal{I}}

\newcommand{\calK}{\mathcal{K}}
\newcommand{\calL}{\mathcal{L}}
\newcommand{\calM}{\mathcal{M}}
\newcommand{\calN}{\mathcal{N}}

\newcommand{\calP}{\mathcal{P}}

\newcommand{\calS}{\mathcal{S}}
\newcommand{\calT}{\mathcal{T}}
\newcommand{\calU}{\mathcal{U}}
\newcommand{\calV}{\mathcal{V}}
\newcommand{\calW}{\mathcal{W}}
\newcommand{\calX}{\mathcal{X}}
\newcommand{\calY}{\mathcal{Y}}

\newcommand{\frC}{\mathfrak{C}}

\DeclareMathOperator*{\bbE}{\mathbb{E}}

\DeclareMathOperator{\nnz}{nnz}

\DeclareMathOperator{\Mid}{Mid}
\DeclareMathOperator{\diag}{diag}

\newcommand{\tp}{\mathsf{T}}                    % transpose

\newcommand{\abs}[1]{\lvert #1 \rvert}
\newcommand{\ang}[1]{\langle #1 \rangle}

\DeclareMathOperator{\h}{h}                      % entropy of a simplex vector
\newcommand{\degL}{\deg_{\sfL}}
\newcommand{\degR}{\deg_{\sfR}}

\newcommand{\Sz}{\operatorname{S}}
\newcommand{\Dg}{\operatorname{D}}

\newcommand{\EXACTZ}{\mathsf{EXACT}_{\mathbb{Z}}}

\newcommand{\Gs}{\Gamma_{\sigma}}
\newcommand{\Gd}{\Gamma_{\delta}}

\newcommand{\email}[1]{\href{mailto:#1}{\texttt{#1}}}

\newcommand{\Sd}[1]{\operatorname{S}_{#1}}       % S_d(M): least size of a depth-d circuit for M
\newcommand{\Ed}[1]{E_{#1}}                      % E_d = (1+sqrt(1+(d-1)^2))/d
\DeclareMathOperator{\rk}{rank}
\DeclareMathOperator{\wt}{wt}                    % Hamming weight
\DeclareMathOperator{\hgt}{ht}                   % height of a vertex of a path-sum graph
\newcommand{\Zm}{Z}                              % the matrix (1 0; 1 1)
\newcommand{\Qm}{Q}                              % the involution Z diag(-1,1)
\newcommand{\Phid}[1]{\Phi_{#1}}                 % spectral price at depth d
\newcommand{\RR}{R}                              % a commutative ring with unit (do not confuse with \bfR)
\newcommand{\Rk}{\operatorname{R}}               % tensor rank
\newcommand{\aRk}{\widetilde{\operatorname{R}}}  % asymptotic tensor rank
\newcommand{\frA}{\mathfrak{A}}                % a ring with unit, possibly noncommutative
\newcommand{\Pos}{\mathrm{Pos}}                  % positions of a bit graph
\newcommand{\pin}{\pi_{\mathrm{in}}}
\newcommand{\pout}{\pi_{\mathrm{out}}}
\newcommand{\Gam}{\varGamma}                     % the recursive control graph
\newcommand{\Gfull}{\mathbb{G}}                  % the a-bit graphs G_a and G_a^{\oplus}
\newcommand{\Nop}{\mathsf{N}}                    % one pass:  (-I 0; -V I)
\newcommand{\Mop}{\mathsf{M}}                    % one pass followed by the flip
\newcommand{\Flip}{\mathsf{F}}                   % the flip (0 I; I 0)
\newcommand{\ctl}{\calK}                         % a set of control bits
\newcommand{\bfh}{\mathbf{h}}                   % a sequence of heights
\newcommand{\frX}{\mathfrak{X}}                % a complete CAT(0) spectral space
\newcommand{\Sw}{\mathsf{Sw}}                    % a block swap
\newcommand{\bbJ}{\mathbb{J}}                    % a controlled involution layer

\providecommand{\dtInc}{\mathrm{Inc}}            % inclusion matrix of a finite set
\providecommand{\dtA}{\mathbf{A}}                % left factor of a factorization of Inc
\providecommand{\dtB}{\mathbf{B}}                % right factor of a factorization of Inc
\providecommand{\dtD}{\mathbf{D}}                % the diagonal matrix diag(2^{mu_m})
\providecommand{\dtC}{\mathsf{C}}                % path cost C_tau(S)
\providecommand{\dtgI}{\gamma_{\mathrm{I}}}      % Iizumi's exponent 1/(2 log(1+sqrt 2))
\providecommand{\dtSym}{\mathfrak{S}}            % symmetric group
\title{Depth--Size Tradeoffs for the Walsh--Hadamard Transform}
\author{Lixi Ye\thanks{Institute for Interdisciplinary Information Sciences, Tsinghua University. \email{ylx25@mails.tsinghua.edu.cn}.}}
\date{}

\hypersetup{pdftitle={Depth--Size Tradeoffs for the Walsh--Hadamard Transform},
  pdfauthor={Lixi Ye}}

\begin{document}
\maketitle

% ---- begin sec/00-abstract ----
\begin{abstract}
Let $N=2^n$. We determine the number $S_d(H_n)$ of wires needed to compute the Walsh--Hadamard transform in $d$ layers over any field of characteristic zero. Each wire joins consecutive layers. Uniformly for $n,d\ge1$,
\[
 S_d(H_n)=
 \begin{cases}
 dN^{1+\Theta(1/d^2)}, & 1\le d\le \sqrt n,\\
 dN+\Theta(N\sqrt n), & d>\sqrt n .
 \end{cases}
\]
The construction uses rational coefficients. In particular, a single circuit achieves depth $O(\sqrt n)$ and size $O(N\sqrt n)$. The same two formulas hold for the complex Fourier transform of every finite abelian group of order $N$, with $n=\log_2 N$.

We use the triangular batches of Alman, eliminate control labels in order of height, and change basis on the small set of labels that remain after a single correction. Independent starting times for the factors then give all depths.

For products of matrices of bounded order over fields of characteristic zero we obtain the upper bound $O(dN^{1+O(1/d^2)})$, with constants depending on the order bound. Over any commutative ring we obtain $(dq)^{O(1)}N^{1+O(1/d^2)}$ for factors of order at most $q$. We give lower bounds for explicit zero-one matrices and for generic matrices in every characteristic. In depth two the Walsh--Hadamard transform has integer circuits of size $O(N^{1.3779})$, by applying nested covers to Iizumi's representation of the inner product. We also treat a fixed number of factors of growing order.
\end{abstract}
% ---- end sec/00-abstract ----

\clearpage
\tableofcontents
\clearpage

% ---- begin sec/01-model ----
\setcounter{section}{13}
\section{Model and Main Results}\label{sec:intro}

The Walsh--Hadamard transform $H_n=H_1^{\otimes n}$, of order $N=2^n$, is the Fourier transform of the group $\bbZ_2^n$ and the simplest of all Kronecker powers. The fast transform applies one factor at a time: $n$ layers of $2N$ wires each. To compute a Kronecker product of $n$ matrices of the same order with only $d$ layers, the most direct way is to divide the coordinates into $d$ groups and to transform one group in each layer; for $d\mid n$ this takes at most $dN^{1+1/d}$ wires, where $N$ is the order of the product~\cite[Section~8]{Goo58}. This paper asks how the number of wires has to depend on the number of layers.

For $H_n$ the answer changes at depth $\sqrt n$. Below this depth, each layer costs $N^{1+\Theta(1/d^2)}$ wires on average. Above it, every layer still needs $N$ wires by rank, but the number of additional wires in the entire circuit stays of order $N\sqrt n$, independently of $d$. The transition follows from a single construction which controls depth and size at once. The sharp upper bound uses rational coefficients. We state the bounds over the integers and other rings separately.

Depth two admits a different method. One first embeds the wanted Walsh--Hadamard matrix into a block of constant weight of a larger one, and then decomposes the inclusion relation between subsets inside this block. The first step makes the sets on both sides small, and the second step lets many subsets share one middle gate. The two steps continue, respectively, the representations of the inner product of Iizumi~\cite{Iiz26} and the circuits for partial match of~\cite{LY26,Ye26np}.

\subsection{The model}\label{sec:intro-model}

Throughout the paper, all logarithms are to base~$2$, and $\RR$ denotes a commutative ring with unit. For a positive integer $n$ we write $[n]\coloneqq\{1,\ldots,n\}$. For a matrix $M$, $\nnz(M)$ is its number of nonzero entries and $M^{\tp}$ its transpose. Rows and columns are indexed by arbitrary finite sets; for a matrix $M$ with rows indexed by $\calX$ and columns indexed by $\calY$ we write $M\in\RR^{\calX\times\calY}$ and $M[x,y]$ or $M_{x,y}$ for its entries. Matrices act on column vectors, so in a product the rightmost factor acts first.

A \emph{linear circuit of depth $d$} for a matrix $M$ over $\RR$ is a factorization $M=L_d\cdots L_1$ into matrices over $\RR$. The matrices $L_i$ are its \emph{layers}, their nonzero entries are its \emph{wires}, and its \emph{size} is the number of wires. We put
\begin{equation}\label{eq:intro-Sd}
\Sd{d}(M)\coloneqq\min_{M=L_d\cdots L_1}\ \sum_{i=1}^{d}\nnz(L_i);
\end{equation}
the ring is understood from the context, and we write $\Sd{d}(M;\RR)$ when it has to be named. The circuit is strictly layered: every wire joins two consecutive layers. The intermediate layers may be arbitrarily wide, and the coefficients are not restricted in size. All depths are positive integers, and a construction with fewer than $d$ layers is completed by identity layers. A circuit with integer coefficients for an integer matrix is mapped to a circuit over every ring $\RR$ by $\bbZ\to\RR$, and its size does not increase.

Circuits of this form are called \emph{synchronous} in~\cite{Alm21,AGP23} and \emph{layered} in~\cite{Obu26,Tom26}. If wires are allowed to skip layers, a circuit with $s$ wires in which every path has at most $d$ wires can be made layered with at most $ds$ wires~\cite[Lemma~2.3]{Tom26}, so our upper bounds hold for such circuits as well, and our lower bounds up to a factor of $d$. For $d=2$, a circuit $M=L_2L_1$ is a pair $C=(\bfL_C,\bfR_C)=(L_2,L_1)$ in the notation of~\cite{Ye26np}, and $\Sd{2}(M)$ is the least value of $\Sz(C)=\nnz(\bfL_C)+\nnz(\bfR_C)$ over all circuits that compute $M$ exactly.

The \emph{Walsh--Hadamard matrices} are
\[
H_1\coloneqq\begin{pmatrix}1&1\\1&-1\end{pmatrix},\qquad H_n\coloneqq H_1^{\otimes n},
\]
of order $N=2^n$. We index the rows and columns of $H_n$ by $\{0,1\}^n$, or equivalently by the subsets of $[n]$, so that $H_n[X,Y]=(-1)^{\abs{X\cap Y}}$. In general $N$ always denotes the order of the matrix under consideration; for a Kronecker product $A_1\otimes\cdots\otimes A_n$ of square matrices of orders $q_1,\ldots,q_n$ this is $N=\prod_iq_i$. The exponent of the lower bounds is
\begin{equation}\label{eq:prelim-Ed}
\Ed{d}\coloneqq\frac{1+\sqrt{1+(d-1)^2}}{d},\qquad\text{so that}\qquad
\Ed{d}-1=\frac{1}{d\bigl(\sqrt{1+(d-1)^2}+d-1\bigr)}\ge\frac1{2d^2};
\end{equation}
for instance $\Ed{1}=2$, $\Ed{2}=(1+\sqrt2)/2=1.2071\ldots$, and $\Ed{3}=(1+\sqrt5)/3=1.0786\ldots$.

\subsection{Main results}\label{sec:intro-results}

\begin{theorem}[Walsh--Hadamard transform]\label{thm:v2-walsh}
Let $n,d\ge1$ be integers and let $N=2^n$. Over every field of characteristic zero,
\begin{equation}\label{eq:v2-sharp}
 \Sd{d}(H_n)=
 \begin{cases}
   dN^{1+\Theta(1/d^2)}, & 1\le d\le\sqrt n,\\
   dN+\Theta(N\sqrt n), & d>\sqrt n.
 \end{cases}
\end{equation}
The constants are absolute and the upper bounds use only rational coefficients.
\end{theorem}

In the first range, the upper and lower bounds determine the order of the excess exponent. Its best constant at each fixed depth remains open in general. In the second range, the quantity being estimated is the excess number of wires above the rank bound $dN$. For example, $\Sd{d}(H_n)/(dN)\to1$ whenever $d/\sqrt n\to\infty$.

\begin{theorem}[finite abelian groups]\label{thm:v2-fourier}
Let $F_\Gamma$ be the character table of a finite abelian group $\Gamma$ of order $N\ge2$. Over $\bbC$, for every integer $d\ge1$,
\[
 \Sd{d}(F_\Gamma)=
 \begin{cases}
   dN^{1+\Theta(1/d^2)}, & 1\le d\le\sqrt{\log N},\\
   dN+\Theta(N\sqrt{\log N}), & d>\sqrt{\log N}.
 \end{cases}
\]
The constants are independent of $\Gamma$.
\end{theorem}

\begin{theorem}[bounded-order products in characteristic zero]\label{thm:v2-products}
Let $A_i$ be square matrices of orders $2\le q_i\le q$ over a common field of characteristic zero. Put $N=\prod_i q_i$. For an absolute constant $C$ and every $d\ge1$,
\[
 \Sd{d}\left(\bigotimes_i A_i\right)
 \le C dN\,2^{Cq^2\log N/(d^2\log(2q))}.
\]
\end{theorem}

The next two theorems record the integer and commutative-ring bounds of the first version. Their dependence on $q$ is useful for large factors.
\begin{theorem}[integer coefficients]\label{thm:main-wh}
Let $N=2^n$. Over the integers and over every field of characteristic other than~$2$, for all $n,d\ge1$,
\[
d\,N^{\Ed{d}}\ \le\ \Sd{d}(H_n)\ \le\ d^{O(1)}N^{1+O(1/d^2)},\qquad\text{where}\quad\Ed{d}\coloneqq\frac{1+\sqrt{1+(d-1)^2}}{d}.
\]
The upper bound is attained by circuits with integer coefficients. The lower bound is due to Obuchi~\cite[Section~4]{Obu26}.
\end{theorem}

Since $\Ed{d}-1\ge1/(2d^2)$, the theorem says that the cost per coordinate and per layer over the integers and fields of characteristic other than two satisfies
\[
2^{\,n/(2d^2)}\ \le\ \frac{\Sd{d}(H_n)}{dN}\ \le\ d^{O(1)}\,2^{\,O(n/d^2)}
\]
for all $n$ and $d$: the tradeoff between depth and size is governed by the single quantity $n/d^2$. In characteristic $2$ the matrix $H_n$ is the all-one matrix, and two layers with $2N$ wires in total compute it.

\begin{theorem}[general Kronecker products]\label{thm:main-general}
There is an absolute constant $C$ with the following property. Let $A_1,\ldots,A_n$ be square matrices of orders $q_1,\ldots,q_n\ge2$ over a commutative ring with unit, and put $q\coloneqq\max_iq_i$ and $N\coloneqq\prod_iq_i$. Then, for every $d\ge1$,
\begin{equation}\label{eq:main-upper}
\Sd{d}(A_1\otimes\cdots\otimes A_n)\le(dq)^{C}N^{1+C/d^2}.
\end{equation}
Conversely, let $q\ge2$ and $N=q^n$.
\begin{enumerate}
 \item There is an explicit invertible $01$ matrix $B_q$ of order $q$ such that $\Sd{d}(B_q^{\otimes n})\ge d\,N^{1+1/(32d^2)}$ over every field, for all $n,d\ge1$.
 \item If the $q^2$ entries of $A$ are algebraically independent over a field $K_0$, then $\Sd{d}(A^{\otimes n})\ge d\,N^{\Ed{d}}$ for all $n,d\ge1$, even if the coefficients of the circuit are taken from the algebraic closure of $K_0(A)$.
\end{enumerate}
In particular, for every field $\bbF$, every $q\ge2$, and every $d\ge1$,
\begin{equation}\label{eq:main-limit}
\sup_{0\ne A\in\bbF^{q\times q}}\ \lim_{n\to\infty}\frac{\log\Sd{d}(A^{\otimes n})}{n\log q}=1+\Theta\bigl(d^{-2}\bigr),
\end{equation}
where the constants implied by $\Theta$ are absolute.
\end{theorem}

For the lower bounds it suffices to consider powers of one matrix of order $q$, and both lower bounds hold for all $n,d\ge1$. The limit in~\eqref{eq:main-limit} exists because the size is submultiplicative under Kronecker products (Lemma~\ref{lem:prelim-ops}), and the constants implied by $\Theta$ depend on none of $q$, $d$, and $\bbF$. The quantifier over $A$ matters: a matrix with exactly one nonzero entry in every row and in every column needs only $dN$ wires.

The bound~\eqref{eq:main-upper} is also a uniform estimate at finite size. For $n$ factors of the same order $q$, taking logarithms to base $N=q^n$ shows that the prefactor contributes $O\bigl(1/n+(\log d)/\log N\bigr)$ to the exponent; for a fixed depth, $q$ may therefore grow with $n$ in an arbitrary way. If instead $n$ and $d$ are fixed and $q\to\infty$, Appendix~\ref{sec:large} improves the term $1/n$ to $1/n^2$ and shows that this is the right order for matrices in general position in characteristic zero (Theorem~\ref{thm:large-main}).

\begin{theorem}[depth two]\label{thm:main-depth2}
Let $N=2^n$. There is a factorization $H_n=\bfL\bfR$ into integer matrices in which every row of $\bfL$ and every column of $\bfR$ has $O(N^{0.3779})$ nonzero entries. Consequently $\Sd{2}(H_n)=O(N^{1.3779})$ over the integers and over every field.
\end{theorem}

The asymptotic exponent of the size that Section~\ref{sec:depth2} obtains is $1.377857665035446\ldots$ (Theorem~\ref{thm:d2-main}). The theorem bounds the degrees of the endpoints on the two sides; it puts no restriction on the fan-in and fan-out of the middle gates.

Appendix~\ref{sec:sqrt} gives a simultaneous bound with integer coefficients. For each fixed $\varepsilon>0$ there are circuits of depth $O_\varepsilon(n^{1/2+\varepsilon})$ and size $O_\varepsilon(N n^{1/2+\varepsilon})$. Thus $\Sd{d}(H_n;\bbZ)=(1+o(1))\,dN$ for $d\ge n^{1/2+\varepsilon}$ by Theorem~\ref{thm:sqrt-main} and Corollary~\ref{cor:sqrt-linear}.

\subsection{Related work}\label{sec:intro-related}

\paragraph{From total size to a prescribed depth.}
For unrestricted binary linear gates, the savings of Alman and Rao~\cite{AR23} and the subsequent power savings~\cite{OpenAI26tensor,OpenAI26dft} preceded the bounds $\Omega(N\sqrt{\log N})$ and $O_\varepsilon(N(\log N)^{1/2+\varepsilon})$ of OpenAI~\cite[Theorem~1.1]{OpenAI26fourier}. See also the quantitative refinement of Silva Ortiz~\cite{Sil26} discussed in~\cite[Section~5]{Tom26v8}. Alman~\cite[Theorems~1.1 and~1.2]{Alman26optimal} obtained the matching upper bound for all finite abelian groups over $\bbC$ and for $H_n$ over $\bbQ$. His exact DFT implementation~\cite{Alm26ram} counts total work in a RAM model.

The intermediate algorithms for exact DFTs are recorded in~\cite{Mam26}. We use in particular Bebel's three passes~\cite{Beb26} and the sharing of changes of basis developed by Kartal~\cite{Kar26walk}, in the forms proved in~\cite{Alman26optimal}. For related steps and improvements see~\cite{OK26,Kar26nine,Spi26,Kar26logthree,Kar26log}. The credits in~\cite{Alman26optimal,Mam26} also include Vladislav Kuznetsov, Gigabyte0x1337, Luka Spinoti and Max Petersen.

The dependence between the two papers is as follows. Alman uses the control graph and nesting identity of the first version of this paper~\cite[Sections~15 and~16]{Ye26v1}, retained in Construction~\ref{con:walsh-graph} and~\eqref{eq:register-nest}. Here we use his sparse and triangular constructions. To put them in consecutive layers we shorten two grids, eliminate the graph at successively larger heights, and solve a system at the boundaries of weight intervals with only one large inverse power. In the final step we stop a series early enough to save depth and late enough that a change of basis on its remaining support is affordable. The bounds for total gate count alone would leave the time spent waiting uncontrolled.

\begin{table}[ht]
\centering
\renewcommand{\arraystretch}{1.25}
\begin{tabular}{@{}>{\raggedright\arraybackslash}p{0.19\linewidth}>{\raggedright\arraybackslash}p{0.41\linewidth}>{\raggedright\arraybackslash}p{0.32\linewidth}@{}}
\toprule
Question & Earlier results & The steps of this paper \\
\midrule
fixed depth & \cite[Theorem~1.1]{Alm21} improves the constant for seeds of order two; \cite[Lemma~1.1]{AGP23} turns the exponent $1+\beta$ of depth two into $1+2\beta/d$ at even depth $d$ & Appendices~\ref{sec:walsh}--\ref{sec:register} start from the work that each path actually does, and obtain $1+O(d^{-2})$ \\
spectral lower bounds & \cite[Section~2]{OpenAI26fourier} and \cite[Theorem~1.2]{OpenAI26euclid} supply the spectral tool; \cite[Sections~3--4]{Obu26} and \cite[Section~4]{Tom26} apply it to the number of wires & Section~\ref{sec:lower} uses the lower bound for $H_n$ directly, and treats every order and every characteristic \\
$H_n$ in depth two & \cite[Theorem~5.5]{AGP23} gives $1.4422341\ldots$; \cite[Theorem~2]{Iiz26} gives $1.393219850678\ldots$ & Section~\ref{sec:depth2} reuses the colored circuits and the nested covers of~\cite[Sections~5 and~12]{Ye26np} \\
growing depth & \cite{OpenAI26fourier,Alman26optimal} bound the number of binary gates & Sections~\ref{sec:v2-batch}--\ref{sec:v2-one} control depth and wires simultaneously \\
a fixed number of factors of large order & \cite[Corollary~2]{VW26} gives the exact exponents of rectangular matrix multiplication; \cite{AMV26,Liu26} give estimates by spectral geometry & Appendix~\ref{sec:large} obtains the lower bound by differentiation and the upper bound by batching \\
\bottomrule
\end{tabular}
\caption{Earlier results and the steps of this paper.}\label{tab:intro-related}
\end{table}

For powers of a fixed seed of order $q$, \cite[Theorem~1.4]{AGP23} obtains the bound $O_q(N^{3/2-a_q})$ in depth two, with $a_q=\Omega(1/(q^2\log q))$, and the grouping of~\cite[Lemma~1.1]{AGP23} then gives the exponent $1+(1-2a_q)/d$ at even depth. For the Walsh--Hadamard matrices, even if one starts from the smaller depth-two circuit of~\cite{Iiz26}, the same grouping gives only $1+0.7864397\ldots/d$; starting from the circuit of Theorem~\ref{thm:main-depth2} it gives $1+0.7557\ldots/d$, and by the lower bound for $d=2$ it can never give less than $1+(\sqrt2-1)/d$.

The gap between $1/d$ and $1/d^2$ was pointed out in~\cite[end of Section~10.8]{Ye26np} and in~\cite[Section~9]{Tom26}. Theorems~\ref{thm:main-wh} and~\ref{thm:main-general} determine the order, as a function of $d$, of the term by which the exponent exceeds~$1$. The optimal constant for each fixed depth remains to be found, in particular for $d=2$~\cite[Question~10.13]{Ye26np}. There the lower bound $2N^{\Ed{2}}$ on the size, with $\Ed{2}=(1+\sqrt2)/2$, already appears in~\cite{Xin26}.

The early spectral bounds of~\cite{Tom26,Ye26np} were stated under Hypothesis~F. The existence theorem for spectral flats~\cite[Theorem~1.2]{OpenAI26euclid} proves that hypothesis. Tomar's revised account~\cite{Tom26v8} uses the theorem directly and includes lower bounds for products of invertible nonmonomial matrices. See Remark~\ref{rem:lower-provenance}. Gladden~\cite[Theorem~B]{Gla26} extends the layered Fourier bound to dense error measured in Frobenius norm.

This paper allows the coefficients to grow. For circuits over the real or complex numbers with bounded coefficients, the determinant bound of Pudl{\'a}k~\cite[Theorem~1 and Corollary~1]{Pud00} gives another dependence on the depth: if all coefficients have absolute value at most $c$, the Walsh--Hadamard transform needs at least $dN^{1+1/d}/c^2$ wires~\cite[Theorem~1.2]{Alm21}. The coefficients of the circuits for $H_n$ in Appendix~\ref{sec:walsh} and Section~\ref{sec:depth2} are integers of absolute value $N^{O(1)}$. No such coefficient bound is asserted for the rational construction.

\subsection{Conventions and basic operations}\label{sec:intro-conventions}

The following operations on circuits will be used without further comment.

\begin{lemma}[basic operations]\label{lem:prelim-ops}
Let $A$ and $B$ be matrices over $\RR$ and let $d,d_1,d_2\ge1$.
\begin{enumerate}[label=\textup{(\alph*)}]
 \item \textup{(Padding.)} If $A$ is square of order $N$ and $d'\ge d$, then $\Sd{d'}(A)\le\Sd{d}(A)+(d'-d)N$.
 \item \textup{(Transposition.)} $\Sd{d}(A^{\tp})=\Sd{d}(A)$.
 \item \textup{(Products.)} If $AB$ is defined, then $\Sd{d_1+d_2}(AB)\le\Sd{d_1}(A)+\Sd{d_2}(B)$. If $P$ is a diagonal matrix or a permutation matrix, then $\nnz(PL)\le\nnz(L)$ and $\nnz(LP)\le\nnz(L)$ for every matrix $L$ of matching format; hence $\Sd{d}(PA)\le\Sd{d}(A)$ and $\Sd{d}(AP)\le\Sd{d}(A)$.
 \item \textup{(Kronecker products.)} $\Sd{d}(A\otimes B)\le\Sd{d}(A)\,\Sd{d}(B)$.
 \item \textup{(Direct sums.)} $\Sd{d}(A\oplus B)\le\Sd{d}(A)+\Sd{d}(B)$.
 \item \textup{(Change of ring.)} If $\varphi\colon\RR\to\RR'$ is a homomorphism of rings with unit and $\varphi(A)$ is the matrix obtained by applying $\varphi$ to every entry, then $\Sd{d}(\varphi(A);\RR')\le\Sd{d}(A;\RR)$. In particular, a circuit with integer coefficients for an integer matrix is a circuit of at most the same size over every ring.
 \item \textup{(Rank.)} If $\RR$ is a field, then every layer of a circuit for $A$ has at least $\rk A$ nonzero entries, and hence $\Sd{d}(A)\ge d\,\rk A$.
 \item \textup{(Sums.)} If $A$ and $B$ have the same format, then $\Sd{d}(A+B)\le\Sd{d}(A)+\Sd{d}(B)$.
\end{enumerate}
\end{lemma}

\begin{proof}[Proof of Lemma~\ref{lem:prelim-ops}]
For~(a), insert $d'-d$ identity layers of order $N$. For~(b), transpose the factorization. The first claim of~(c) is concatenation; for the second, multiplying by a diagonal matrix scales rows or columns, and multiplying by a permutation matrix permutes them, so $P$ can be multiplied into the adjacent layer. For~(d), if $A=L_d\cdots L_1$ and $B=L'_d\cdots L'_1$, then $A\otimes B=(L_d\otimes L'_d)\cdots(L_1\otimes L'_1)$ by the mixed-product property, and
\[
\sum_{i=1}^{d}\nnz(L_i\otimes L'_i)\le\sum_{i=1}^{d}\nnz(L_i)\nnz(L'_i)\le\Bigl(\sum_{i=1}^{d}\nnz(L_i)\Bigr)\Bigl(\sum_{i=1}^{d}\nnz(L'_i)\Bigr).
\]
For~(e), take direct sums layer by layer. For~(f), apply $\varphi$ to every layer; a zero entry stays zero. For~(g), $\rk A\le\rk L_i$, and the rank of a matrix is at most its number of nonzero rows. For~(h), let $A=L_d\cdots L_1$ and $B=L'_d\cdots L'_1$. If $d=1$, add the two layers. If $d\ge2$, run the two circuits in parallel on a common input: the first layer is $L_1$ stacked on $L'_1$, the layers $2,\ldots,d-1$ are $L_i\oplus L'_i$, and the last layer is $L_d$ next to $L'_d$, which adds the two results.
\end{proof}

By~(d), the sequence $n\mapsto\log\Sd{d}(A^{\otimes n})$ is subadditive for every nonzero square matrix $A$ over a field, so the limit $\lim_{n\to\infty}\frac1n\log\Sd{d}(A^{\otimes n})$ exists by Fekete's lemma and equals the infimum. By~(a) and~(g), over a field the trivial range of the size of a depth-$d$ circuit for an invertible matrix of order $N$ is from $dN$ to $N^2+(d-1)N$.

Two matrices of order two appear throughout:
\begin{equation}\label{eq:prelim-ZQ}
\Zm\coloneqq\begin{pmatrix}1&0\\1&1\end{pmatrix},\qquad
\Qm\coloneqq\Zm\diag(-1,1)=\begin{pmatrix}-1&0\\-1&1\end{pmatrix}.
\end{equation}
The matrix $\Qm$ has the zero pattern of $\Zm$ and satisfies $\Qm^2=I$, and
\begin{equation}\label{eq:prelim-HQ}
H_1=\Qm\diag(1,-2)\,\Qm^{\tp}=\Zm\diag(1,-2)\,\Zm^{\tp}.
\end{equation}
Table~\ref{tab:prelim-dictionary} relates our notation to that of the works we build on. The notation for depth two, which is used only in Section~\ref{sec:depth2}, is that of~\cite{Ye26np} and is recalled there.

\begin{table}[ht]
\centering
\renewcommand{\arraystretch}{1.25}
\begin{tabular}{@{}>{\raggedright\arraybackslash}p{0.27\linewidth}>{\raggedright\arraybackslash}p{0.68\linewidth}@{}}
\toprule
This paper & Elsewhere \\
\midrule
depth-$d$ linear circuit, $M=L_d\cdots L_1$ & synchronous linear circuit of depth $d$~\cite{Alm21,AGP23}; layered circuit~\cite{Obu26,Tom26}; a factorization into $d$ sparse matrices~\cite{KV19} \\
size, $\sum_i\nnz(L_i)$ & size~\cite{Alm21,AGP23}; number of wires, $S=\sum_sS_s$ in~\cite{Obu26}; total sparsity~\cite{KV19}; $\Sz(C)$ for $d=2$~\cite{Ye26np} \\
$\Ed{d}$ & $e(1/d)$ in~\cite{Obu26}; $E_d$ in~\cite{Tom26}; $G(\frac1d,\frac1d)$ in~\cite[Section~10]{Ye26np} \\
$\Phid{d}(M)$ (Section~\ref{sec:lower}) & $2^{P_M(1/d,\,1-1/d)}$ for the rectangle price $P_M(L,W)$ of~\cite{OpenAI26fourier,Tom26} \\
$\Zm^{\otimes n}$ & the subset-sum, or zeta, transform; up to a permutation of the rows, the disjointness matrix $R_1^{\otimes n}$ of~\cite{AL25,Ye26np} \\
\bottomrule
\end{tabular}
\caption{A dictionary between the notation of this paper and the notation of the literature.}\label{tab:prelim-dictionary}
\end{table}

\paragraph{Reading order.}
Section~\ref{sec:v2-batch} builds a triangular batch. Section~\ref{sec:v2-one} gives the one-input construction and the extensions to products and finite abelian Fourier transforms. Section~\ref{sec:lower} proves the lower bounds. Section~\ref{sec:depth2} is independent of the new upper bounds. Appendices~\ref{sec:sqrt} and~\ref{sec:large} treat integer circuits near the square root and a fixed number of growing factors, respectively. Appendix~\ref{app:numerics} gives the numerical verification for depth two. Appendices~\ref{sec:walsh} and~\ref{sec:register} contain the constructions over rings used in the first version. They can be read immediately after this section.
% ---- end sec/01-model ----

% ---- begin sec/15-batches ----
\section{A Triangular Batch of Walsh--Hadamard Transforms}\label{sec:v2-batch}

The two upper bounds for $H_n$ use different coefficient rings. For the Walsh--Hadamard transform in this section and the next we work over $\bbQ$. The construction over $\bbZ$, which also gives the result for commutative rings, is in Appendices~\ref{sec:walsh} and~\ref{sec:register}.

We first reduce the problem to one depth. Then we allow many independent inputs, and permit a triangular dependence among them. Section~\ref{sec:v2-one} removes both allowances. We use the triangular batches, the reduction to sparse maps and the sharing of transforms of Alman~\cite{Alman26optimal}. We will need the cost of carrying a value through the layers in which it is not used.

\subsection{One depth suffices}\label{sec:v2-cost}

Write $T$ for the depth of a circuit and $W$ for the number of wires divided by the input dimension. A bound on the \emph{cost} is a bound on both $T$ and $W$. The dimension includes all copies. On a fraction $\rho$ of the coordinates, a computation of cost $B$ takes up to $B$ layers and contributes at most $\rho B$ to $W$. Keeping the same coordinates for $t$ layers contributes $\rho t$. When computations of different lengths run in parallel we finish each one first and pad at its output dimension.

\begin{lemma}[independent starting times]\label{lem:v2-stagger}
Suppose that each of the square matrices $A_1,\ldots,A_m$ has a circuit of cost at most the integer $B$. There is a circuit for $\bigotimes_{i=1}^m A_i$ with
\[
 T=2B,\qquad W\le 2B\cdot 2^m .
\]
\end{lemma}

\begin{proof}
Start each circuit independently at a uniform time in $\{0,\ldots,B-1\}$ and put identity layers before and after it. At a fixed layer the expected number of wires in the $i$th circuit, divided by the order of $A_i$, is at most $1+W_i/B\le2$. Take the Kronecker product within each layer. The numbers of nonzero entries multiply, even for rectangular matrices. By independence their expectations multiply as well. Sum over the layers and fix the starting times.
\end{proof}

In particular, suppose that $H_j$ has cost at most $C\sqrt j$ for every $j\ge1$. For sufficiently large $d$, split the $n$ bits into groups of size at most $\lfloor c d^2\rfloor$, where $c>0$ is small enough that $2\lceil C\sqrt{c d^2}\rceil\le d$. We need only $O(1+n/d^2)$ groups. By Lemma~\ref{lem:v2-stagger} and padding,
\begin{equation}\label{eq:v2-all-depth}
 \Sd{d}(H_n;\bbQ)\le O(dN)\,2^{O(n/d^2)} .
\end{equation}
For bounded $d$ use a single dense layer and pad. Thus it suffices to prove the square-root bound.

Let
\[
 G(n)\coloneqq\max_{1\le j\le n}\ 
 \frac{1}{\sqrt j}\min_{\text{circuits for }H_j\text{ over }\bbQ}\max\{T,W\}.
\]
We have $1\le G(n)\le2\sqrt n$ by applying one factor at a time. Suppose, for a contradiction, that $G(n)\to\infty$. We shall construct a circuit for $H_n$ of cost $o(G(n)\sqrt n)$. This is impossible at any sufficiently large $n$ for which $G(n)>G(n-1)$. Throughout the construction we write $G=G(n)$.

\paragraph{Copies.}
We recall the convention of~\cite[Section~3.1]{Alman26optimal}. An exact batch on $J$ copies of $A$ computes $I_J\otimes A$. A \emph{triangular batch} computes a matrix which, after a change of basis on the copies alone, is block lower triangular with diagonal blocks $I_{J_i}\otimes A$, where $\sum_i J_i=J$. Its length is the number of blocks. The change of basis need never be performed.

Repeated use of the same triangular batch in the same basis preserves the length. With independent copy indices we can order the blocks by the sum of their indices, giving length at most the sum of the lengths. If we substitute a triangular batch into a step of another triangular construction, order the new index first. Taking its diagonal blocks recovers the original construction. In every restriction, permutation or padding of the visible coordinates we keep the entire triangular copy index. A batch size is called \emph{elementary} in its parameters if it is at most a tower of twos of bounded height with a polynomial in the parameters at the top.

The next two lemmas are complementary. One saves time on a small fraction of the coordinates at a cost exponential in the speedup. The other presents the coordinates in groups small enough to pay for that speedup.

\subsection{Speeding up a sparse map}\label{sec:v2-sparse}

Call a matrix \emph{$t$-sparse} if each row and each column has at most $t$ nonzero entries. We can pad a rectangular matrix with zeros, charging for the larger of its two dimensions.

\begin{lemma}\label{lem:v2-sparse}
Let $t$ be a positive integer, $A$ a $t$-sparse matrix of order $D$ over $\bbQ$, and $s\coloneqq\log_2(2t)$. There is an absolute constant $C$ with the following properties.
\begin{enumerate}[label=\textup{(\alph*)}]
\item We can compute $A$ exactly on a batch with $T,W\le Cs^C$, using $t^{O(1)}+O(t\log(2D))$ bits to index the copies.
\item Let $m\ge1$ be an integer and $B\ge1$. Suppose that for $1\le j\le\lceil Cs^2/m^2\rceil$ there are exact circuits for $H_j$ with $T,W\le B\sqrt j$. Then we can compute $A$ on a triangular batch of size elementary in $t,D$, with
\[
 T\le CB(1+s/m),\qquad W\le CB(1+s/m)2^{Cm}.
\]
\end{enumerate}
Both assertions hold also over $\bbC$.
\end{lemma}

\begin{proof}
For (a) we count the layers in the construction of~\cite[Lemma~5.3 and Appendix~C]{Alman26optimal}. The reduction to adjacency on the $t^2$-dimensional cube uses a bounded number of calls, permutations, diagonal matrices and additions. In Appendix~C.2 each of the two subset sums takes $O(s^2)$ one-bit layers. Evaluation and interpolation use $s^{O(1)}$ variables with $s^{O(1)}$ values each, changing basis in one variable per layer. Enlarging the box for the product costs a constant factor in volume. Keeping the most frequent weight among the isolated sources requires $O(s^2)$ repetitions. These bounds give $s^{O(1)}$ for both $T$ and $W$, with the batch size of that lemma. For several exact calls we may use the largest batch throughout, padding the last group of each call at a loss of at most a factor of two.

For (b) we modify the proof of~\cite[Lemma~4.1 and Section~6]{Alman26optimal}. Two grids determine the widths of the Walsh transforms. In each grid we reduce the number of positions available for each choice by a factor of about $m$. This saves a factor of $\sqrt m$ in depth. We gain the other factor of $\sqrt m$ by \cref{lem:v2-stagger}.

A choice selects one position per row of a grid with $a$ rows and alphabet of size $b$. Its move changes the selected letters from $0$ to $1$. Suppose two independent choices $U,V$ from the same distribution satisfy $\bbE b^{\abs{U\cap V}}\le K$. By~\cite[Lemma~6.3]{Alman26optimal} we can take at most $b^a$ choices giving moves unique at both ends on a fraction at least $1/(16K)$ of the words. The proof works for any row length. Draw $\lceil b^a/(8K)\rceil$ choices. For a uniform move of $U$ the probability of a conflict with $V$ at a specified end is $b^{-\abs{V\setminus U}}$, at most $K/b^a$ on average. Thus at least half the moves survive in expectation, and each draw has a move on a fraction $b^{-a}$ of the words.

\paragraph{The two grids.}
Apply the cube reduction of~\cite[Lemma~6.1]{Alman26optimal} and put $a\coloneqq2\lceil\log_2(t^2+1)\rceil$. Fix a large integer $\kappa$. If $a<\kappa m$ or $a$ is below the absolute threshold of~\cite[Lemma~6.2]{Alman26optimal}, use $A$ itself in one layer. Otherwise use $w\coloneqq\lceil a/m\rceil$ positions per row in~\cite[Section~6.2]{Alman26optimal}. For each of $R\coloneqq\lceil e^{4a/\kappa}\rceil$ clusters and each row, independently allow a uniform $\kappa$-subset of the positions. Draw a uniform cluster and then a uniform allowed position in each row. For two such choices the overlap moment, averaged also over the clusters, is at most
\[
 (1+3/w)^a+R^{-1}(1+3/\kappa)^a\le e^{3m}+1,
\]
by separating the cases of distinct and equal clusters. Fix clusters attaining this bound.

Use the isolated moves above with $b=4$. In~\cite[(6.1)--(6.2)]{Alman26optimal} the two conjugated subset sums cancel outside the chosen positions. The weight increases by at most $2a$, with equality only on a full move. Thus a partial move between retained labels ends at the target of a source of strictly smaller weight. Keeping the isolated sources as a batch and ordering them by decreasing weight gives the same triangular computation at a volume factor of at most $16(e^{3m}+1)$. Each subset sum now acts on $2aw$ bits and uses three Walsh transforms of that width by~\cite[(6.3)]{Alman26optimal}.

The address graph on the $a$ rows is unchanged. Each of its $O(a)$ edges uses $\kappa^2$ bits per cluster and the loops use $\kappa a$ more, so the word of each cluster still has even length $p=O(\kappa^2a)$ after padding. The double commutator in~\cite[Section~6.4]{Alman26optimal} requires a bounded number of calls to a sum of $R$ chirps, one per cluster. Each chirp multiplies the Walsh frequency $(\xi,\eta)$ of its word by $(-1)^{\xi\cdot\eta}$. Put
\[
 q\coloneqq\lceil\log_2 R\rceil=\Theta(a/\kappa),\qquad
 \beta\coloneqq\lceil p/(2q)\rceil,\qquad \ell\coloneqq2q.
\]
In~\cite[Appendix~E.3]{Alman26optimal} give each of the $\ell$ groups $\lceil\ell/m\rceil$ rows. The binary marker choices have overlap moment at most $(1+1/\lceil\ell/m\rceil)^\ell\le e^m$. Restore the markers in $O(e^m)$ parallel copies, injecting disjoint parts of the input into the isolated sources and reading the matched targets. Keep every triangular copy index intact.

Each product still uses distinct rows for distinct slots. With $P\coloneqq\ell\lceil\ell/m\rceil$ rows, a term with $r$ erasures uses $(3^{32})^P(2/3)^{32r}$ digit labels. The packing in~\cite[Appendix~E.4]{Alman26optimal} still works. There are at most $2^{9q}$ error terms, each has $r>q/2$, and $2^{9q}(2/3)^{32q/2}\le1$. There are at least $\ell$ rows for the phases in the middle of the calculation. As $q\ge m$, the common Walsh transforms have width
\[
 P\beta=O(\kappa a^2/m).
\]
The digit alphabet is fixed and only the selected rows contribute to the expansion. Hence the number of directions is bounded by an absolute constant and each sparse sum still has at most $2^{O(q)}$ terms, each a weighted partial permutation. In particular the number of successive recursive calls and the constant in $O(q)$ are independent of $\kappa$.

\paragraph{Correcting the addresses.}
The missed moves in~\cite[Appendix~D.2]{Alman26optimal} require a total of $O(1)$ wires per entry and can all be added in one layer. For Appendix~D.3 we need a constant-depth way to apply a fixed dense matrix of order $b$ to many vectors. Pad to $b'=2^r$, where $r=\lceil\log_2 b\rceil$, and put $b'$ vectors in the columns of a matrix. By Strassen's seven products~\cite{Str69}, with the left matrix fixed the map is, up to permutations,
\[
 F^{\otimes r}\Delta E^{\otimes r},
\]
where $E,F$ have sizes $7\times4,4\times7$ and $\Delta$ is diagonal. Apply each power in $32$ groups of at most $\lceil r/32\rceil$ factors. A group of $u$ factors costs at most $7^{r-u}28^u$ wires. Since $\log_2 7+2/32<2.9$, dividing by $b'$ gives $O(b^{2-1/10})$ wires per vector in constant depth.

In the notation of~\cite[Appendix~D.3]{Alman26optimal}, $n=t^2$, $d=a$ and $M$ counts the moving coordinates. Take $L$ to be the least even integer at least $(2+n+M+d)^{100}$, $k=L^2$ and $b=4dL$. For each pair $(j,i)\in[n]\times[M]$ and each prefix the correction replaces $S^c$ by $U^c$, $0\le c\le4d$, where the cyclic shift $S$ and the unipotent matrix $U$ differ in at most $L$ columns and $L$ rows. Following the shift up to the first disagreement, and doing the same for the transposes, bounds the support of $U^c-S^c$ by $b$ columns and $b$ rows. The prefixes are permuted bijectively. For fixed $(j,i)$ we therefore use at most a $b/k$ fraction of the entries. All corrections read the original input. Use one common extra batch of $b'$ copies, compute the corrections in parallel and add them before waiting for the main call. Their total cost in wires per entry is
\[
 O(nM b^{2-1/10}/k)=O(1).
\]
These corrections are exact. Order the triangular indices of the recursive sparse calls first, then the isolated sources by weight, then the moving coordinates from $M$ down to $1$. As in Appendix~D.3, each corrected difference acts by the identity after $i$ and by the strictly triangular $U^c-I$ at $i$ in a common basis. Each cancellation above is needed only on the diagonal blocks of the preceding indices.

\paragraph{The recursion.}
Split each Walsh transform on $O(\kappa s^2/m)$ bits into at most $m$ nearly equal parts. By \cref{lem:v2-stagger} it takes $O_\kappa(Bs/m)$ layers and at most $2^m$ times this many wires per entry. At a child put $m'=\max(1,\lfloor m/2\rfloor)$. Its log sparsity $s'$ satisfies $s'\le C_0s/\kappa$, so $s'/m'\le(3C_0/\kappa)s/m$. Thus the largest individual Walsh transform throughout has at most $\lceil Cs^2/m^2\rceil$ bits.

At a nonterminal node the serial call count is at most an absolute $J$. Parallel repetitions can be combined in a direct sum with unchanged sparsity. The relative volume of the calls and of all arrays held while they run is at most $2^{c m}$ for an absolute $c$. Shorter branches wait at their output dimensions. Thus depth sums geometrically for $\kappa$ large enough. For wires, the contribution of local operations, waits and terminal children is at most $O_\kappa(Bs/m)2^{O_\kappa(m)}$. The remaining contribution is at most $J2^{cm}$ times the largest cost per entry of a nonterminal child. Choose $\kappa$ so that $3C_0J2^c/\kappa<1/2$. This gives the induction for $m=1$. For $m\ge2$ absorb $2^{cm}$ in $2^{C(m-m')}$, choosing $C$ large enough also for the local costs.

As in~\cite[Section~6.5]{Alman26optimal}, the next cube dimension depends only on the sparsity. The sparse sums act on indices introduced at the present cube, with earlier copy indices carried along independently. The tree of calls has bounded branching and depth $O(\log(2s))$. All local batch sizes have elementary bounds of uniformly bounded height, so their product is elementary. Finally the coefficients of $A$ enter only in a diagonal map in~\cite[Appendix~C.1]{Alman26optimal}, which also gives the assertion over $\bbC$.
\end{proof}

\subsection{Elimination by height}\label{sec:v2-height}

A \emph{weighted partial permutation} has at most one nonzero entry in each row and each column. It may be rectangular. We use the control graph of Construction~\ref{con:walsh-graph} in the form given in~\cite[Appendix~A]{Alman26optimal}. We eliminate sets of vertices in order of height.

\begin{lemma}\label{lem:v2-height}
Let $V_1,\ldots,V_k$ be commuting involutions on the same space. With $O(k)$ additional bits indexing independent copies, we can apply $\prod_i V_i$ to every copy as follows. For each $u=1,2,4,\ldots,O(k)$ there are a bounded number of maps of the form
\begin{equation}\label{eq:v2-short}
 \sum_{\nu=1}^{2^{O(\sqrt{ku})}} M_\nu\otimes\prod_{i\in J_\nu}V_i,
 \qquad \abs{J_\nu}=O(\sqrt{ku}),
\end{equation}
where the $M_\nu$ are weighted partial permutations of the controls. The input and output dimensions of these maps, relative to all copies together, are $O(e^{-cu})$ for an absolute $c>0$. Outside the calls we need to retain only a constant number of full arrays in all.
\end{lemma}

\begin{proof}
Stop the construction in~\cite[Appendix~A]{Alman26optimal} at (A.2), before the conversion to shears. The sum of the paths in the acyclic graph from the initial to the final position is $I_J\otimes\prod_i V_i$, where $J=2^{O(k)}$ is the number of labels at a position. Each edge applies a weighted partial permutation of the labels and at most one $V_i$. We use two properties of the heights.
\begin{enumerate}[label=\textup{(\alph*)}]
\item Summed over all internal positions, there are $O(Je^{-cu})$ labels of height greater than $u$, by (A.1).
\item A path with all internal heights at most $u$ has length $O(\sqrt{ku})$, by (A.2). Its endpoints need not satisfy the height bound.
\end{enumerate}
A sum over such paths has the form~\eqref{eq:v2-short}. Specify the starting position, the successive branches and the length. There are $k^{O(1)}$ positions and boundedly many branches per step. For fixed choices, all admissible starting labels together give one weighted partial permutation. The data word reduces to a subset by commutation and $V_i^2=I$.

Mark the internal labels of height greater than one. Paths with no internal mark give the direct contribution to the output and the initial contributions $b$ at all marks. If $D$ sums the positive-length paths between marks with no internal mark, their values satisfy $z=b+Dz$. Once these values are known, one more map adds their contributions to the output.

In general the marks have height greater than $u/2$. Partition them into $L$, of height at most $u$, and the rest $R$. With $Q=(I-D_{LL})^{-1}$, use
\begin{align*}
 v&=Qb_L, & b'_R&=b_R+D_{RL}Qb_L,\\
 z_R&=b'_R+(D_{RR}+D_{RL}QD_{LR})z_R, &
 z_L&=v+QD_{LR}z_R .
\end{align*}
Only the equation for $z_R$ requires recursion. Acyclicity makes $Q$ a finite sum of powers. Cutting a path at its visits to $L$ shows that the first two right-hand sides and the formula for $z_L$ only use paths of internal height at most $u$. The coefficient of $z_R$ in its own equation is precisely the new sum between marks. Use the resulting matrices directly in~\eqref{eq:v2-short}. The volumes at successive heights are summable, so the saved values of $v$ and the direct contribution require only constant total volume.
\end{proof}

\subsection{Inside a weight interval}\label{sec:v2-inside}

Let $Z_n[S,T]=[T\subseteq S]$ for $S,T\subseteq[n]$. We shall construct a triangular batch for $Z_n$ of cost $o(G\sqrt n)$. This suffices for $H_n$ since
\[
 H_n=Z_n\diag\bigl((-2)^{\abs S}\bigr) Z_n^\tp,
 \qquad Z_n^\tp=F Z_n F,
\]
where $F$ complements the set. In particular both subset sums use the same direction on the copy index. We adapt the division into intervals of~\cite[Section~4]{Alman26optimal}.

Put $h=\lfloor\sqrt{n/G}\rfloor$ and $b=\lceil n/h^2\rceil=\Theta(G)$. Take $h$ copies indexed by $0\le c<h$. In copy $c$, group the weights by the value of $\lfloor(\abs S+c)/h\rfloor$. First keep only pairs of sets in the same interval.

Write $E_i$ for the operation of adding $i$ to a set, giving zero when $i$ is already present. Also give zero on crossing a boundary, and denote the resulting map by $\bar E_i$. Whether a boundary is crossed is independent of the order of insertion. Thus these maps commute and the required part is $\prod_i(I+\bar E_i)$.

Partition the bits into $h^2$ sets $A$ of size at most $b$. Put
\[
 P_A[S,S]=(-1)^{\abs{S\cap A}},\qquad V_A=P_A\prod_{i\in A}(I+\bar E_i).
\]
Conjugation by $P_A$ changes the sign of $\bar E_i$ just for $i\in A$. Since $\bar E_i^2=0$, the $V_A$ are commuting involutions. Apply Lemma~\ref{lem:v2-height} and multiply by $\prod_A P_A$ at the end.

At height $u$, each word in~\eqref{eq:v2-short} touches $O(bh\sqrt u)$ bits and adds fewer than $h$ elements. In the reverse direction it removes fewer than $h$. The sparsity of the entire sum is therefore at most
\[
 2^{O(h\sqrt u)}\sum_{i<h}\binom{\lceil Cbh\sqrt u\rceil}{i}
 \le 2^{O(h\sqrt u)}(C' b\sqrt u)^h .
\]
Its logarithm is $O(h\sqrt u\log(2b))$. Apply Lemma~\ref{lem:v2-sparse}(b) with $m=1+\lfloor\delta u\rfloor$, for a sufficiently small absolute $\delta>0$. All requested exact Walsh transforms have width at most
\[
 O_\delta\bigl(h^2\log^2(2b)\bigr)=o(n)
\]
since $\log^2(2b)/G\to0$. We may take $B=G$. The fraction $O(e^{-cu})$ pays for $2^{Cm}$ in the wire bound. The depth uses $\sum_{u=1,2,4,\ldots}u^{-1/2}=O(1)$. Paying also for the retained arrays, we obtain
\[
 T,W=O_\delta\bigl(G(\log(2n)+h\log(2b))\bigr)=o(G\sqrt n).
\]
Independent copy indices for these calls still give an elementary batch.

\subsection{Across the boundaries}\label{sec:v2-across}

Put $B_j=Z_n\diag([\abs S\ge j])Z_n^{-1}$ for $1\le j\le n$. Exactly one copy, $c(j)\equiv-j\bmod h$, has a cut just before $j$. Let $P_j$ keep the weights in $[j-h,j-1]$ of that copy. If $x_c$ is the result within the intervals, the answer on copy $c$ is
\begin{equation}\label{eq:v2-continue}
 x_c-\sum_{j:\,c(j)=c} B_j P_jx_c .
\end{equation}
Indeed a column $Z_ne_T$ in the interval ending at $j-1$ has been truncated at $j$. The missing part is spanned by the columns of weights at least $j$ and is fixed by $B_j$, whereas $B_j Z_ne_T=0$. Columns in the last interval need no correction.

\paragraph{A sparse system.}
We recall the simultaneous computation of the $B_j$ from~\cite[Appendix~B.3]{Alman26optimal}. Take $n$ time copies. There is a consistent system $Av=b$ of $O(n^2N)$ equations, unknowns and nonzeros. It takes the $n$ projected inputs at each time and reads out a lower triangular map in time with diagonal $\bigoplus_{j=1}^n B_j$. Its $O(n^2)$ slots have length $N$, and its blocks are linear combinations of the identity and
\[
 T_i=Z_n\diag([i\in S])Z_n^{-1},
\]
which acts on bit $i$ by $\left(\begin{smallmatrix}0&0\\-1&1\end{smallmatrix}\right)$.

For clarity, write the input constraint as $x_{i,t}=y_{i,t}+z_{i,t}$ for $1\le i,t\le n$, and read out $y$. For $1-n\le s<n$ put
\[
 Y_s=(y_{i,s+i})_{i=1}^n,\qquad Z'_s=(z_{i,s+n+1-i})_{i=1}^n .
\]
Set nonpositive times to zero and impose no input constraints beyond time $n$. Let $M$ be the rational matrix with all minors nonzero and a linear-size system for multiplication from~\cite[Lemma~B.3]{Alman26optimal}. With $\mathcal T=\bigoplus_i T_i$ impose
\[
 (I-\mathcal T) M Y_s=0,\qquad \mathcal T M Z'_s=0 .
\]
Here $M$ acts on the slots. At a coordinate in the column basis of $Z_n$ with $r$ ones among the $T_i$, the first $r$ entries of $Y_s$ and the last $n-r$ entries of $Z'_s$ determine the other entries of their respective vectors. Each determined entry uses only earlier times. At time $t$, we therefore know $z_{i,t}$ if $i\le r$ and $y_{i,t}$ if $i>r$. The input constraint determines the other entry. This proves the asserted diagonal and uniqueness of the readout. The still free entries past time $n$ can be filled arbitrarily before determining their dependents.

\paragraph{Inverting on the image.}
We need the same change of basis on the data throughout. Let $A^\sharp$ transpose the array of slots, leaving the blocks unchanged, and put
\[
 R=\begin{pmatrix}0&A^\sharp\\ A&0\end{pmatrix},\qquad X=\binom{0}{b}.
\]
In the column basis of $Z_n$, at each coordinate $R$ is a rational symmetric matrix. Hence it is invertible on its image, which contains $X$ by consistency. All inverse powers below act there and are extended by zero on the kernel. Solving $Ru=X$ gives a solution of $Av=b$ in the first slots. In the original basis $R$ still has $O(n^2N)$ nonzeros, since each block is unchanged.

\paragraph{One inverse power.}
Take $\ell=\lceil\sqrt n\,G^{3/4}\rceil$, $P=I-R$ and $c_j=(-1)^{j+1}\binom{\ell}{j}$. On $\ell$ independent right hand sides make two passes, with one application of $R^{-\ell}$ between them, as in~\cite[Appendix~B.2]{Alman26optimal}.
\begin{equation}\label{eq:v2-passes}
\begin{aligned}
 v_0&=0, & v_i&=X_i+Pv_{i-1},\\
 && q&=R^{-\ell}v_\ell,\\
 u_0&=0, & u_i&=X_i+Pu_{i-1}+c_{\ell+1-i}Pq .
\end{aligned}
\end{equation}
Since $\sum_{j=1}^\ell c_jP^j=I-R^\ell$, we have $u_\ell=q$. Thus the second pass solves $(I-U\otimes P)u=X$ on the image, where $U$ has ones on its subdiagonal, last column $(c_\ell,\ldots,c_1)^\tp$ and zeros elsewhere. Its characteristic polynomial is $(x-1)^\ell$. A rational lower triangular form therefore gives the system $Ru_i=X_i$ on each diagonal block. Order this new copy index before the time index. On the diagonal of both, recombining the intervals by~\eqref{eq:v2-continue} gives $I_h\otimes Z_n$. No part of this step changes the copy index of the computation inside the intervals.

\paragraph{Storage and time.}
One set of original inputs has $nhN$ entries. The expanded state has $O(n^2N)$ entries. Inject $X_i$ from the original inputs only when it is used. In the second pass, as soon as $u_i$ is available, combine its readout by~\eqref{eq:v2-continue} in one layer, returning to $nhN$ entries. Apart from the original inputs and the combined outputs, only a constant number of expanded states are live. Each step costs $O(n^2N)$ wires for these states. Writing $T_*,W_*$ for the cost of the inverse power on one expanded state, and dividing by $\ell nhN$, gives
\begin{equation}\label{eq:v2-boundary}
 T=O(\ell+T_*),\qquad
 W=O\left(\ell+\frac nh+T_*+\frac n{h\ell}W_*\right).
\end{equation}

Apply $Z_n^{-1}$ on every slot, an $O(n^2)$-dimensional matrix at each coordinate, and $Z_n$ on every slot. The middle step has cost $\log^{O(1)}(2n)$ by Lemma~\ref{lem:v2-sparse}(a). The two subset transforms each require a bounded number of $H_n$'s by~\cite[(6.3)]{Alman26optimal} and diagonal scalings. Split the bits into $p=\max(1,\lfloor(\log G)/4\rfloor)$ nearly equal groups and use Lemma~\ref{lem:v2-stagger}. This gives
\[
 T_*=O\bigl(G\sqrt{n/p}+\log^{O(1)}(2n)\bigr),\quad
 W_*=O\bigl(2^p G\sqrt{n/p}+\log^{O(1)}(2n)\bigr).
\]
Now $p\to\infty$, $n/(h\ell)=O(G^{-1/4})$ and $2^p\le G^{1/4}$ for large $n$. Both bounds in~\eqref{eq:v2-boundary} are $o(G\sqrt n)$. We have proved the following intermediate result.

\begin{proposition}\label{prop:v2-bottom}
If $G(n)\to\infty$, there are triangular batches for $H_n$ of size elementary in $n$ and of cost $o(G(n)\sqrt n)$.
\end{proposition}
% ---- end sec/15-batches ----

% ---- begin sec/16-one ----
\section{One Input and All Depths}\label{sec:v2-one}

We pass from Proposition~\ref{prop:v2-bottom} to a single input. In the reduction of~\cite[Section~5]{Alman26optimal}, the successive terms of an exponential have rapidly decreasing support. Their total volume is small, but computing them in succession can take too many layers. We interrupt the computation once. Up to the interruption we use the same triangular map everywhere. At the interruption we correct two vectors. After it we change basis only on the remaining support.

\subsection{Rows and three passes}\label{sec:v2-rows}

Pair the data bits. In the Walsh basis, let $K(Q)$ multiply by $(-1)^{\sum_{i\in Q}\xi_i\eta_i}$, where $(\xi_i,\eta_i)$ are the frequencies of pair $i$. By~\cite[(5.4)]{Alman26optimal}, on the indicated pairs this map is $H_{2\abs Q}$ up to diagonal scalings and a permutation. The $K(Q)$ are commuting involutions. It suffices to apply the product on all pairs and handle a possible last bit separately.

Take $g$ rows, each with $r^2$ blocks of at most $\beta$ pairs. Empty blocks are allowed. Put
\[
 r=\lceil\log(2g)\rceil,\quad q=C_0r,\quad
 \beta=\left\lceil\frac{n}{2gr^2}\right\rceil,\quad v=4q^2\beta=\Theta(n/g),
\]
where $C_0$ is a sufficiently large absolute integer and $gr^2=o(n)$. Use~\cite[Lemma~4.2]{Alman26optimal} on the $r^2$ block involutions of each row, with separate controls and the same schedule. There are $J=r^{O(1)}$ shears $y\gets y+Mx$, interspersed with signed permutations. If $\rho_j$ is the fraction of the control labels of a row touched by shear $j$, then
\begin{equation}\label{eq:v2-shears}
 \sum_{j=1}^J\sqrt{\rho_j}=O(1).
\end{equation}
Partition the array by the set of active rows in this shear. The shear preserves the partition. Under the uniform measure on controls the number $a$ of active rows has distribution $\operatorname{Bin}(g,\rho_j)$. On a part with $a>0$ we need a product of $a$ commuting involutions $R_i$. Indeed, negating the source labels after a shear gives an involution, and we can undo the signs at the end.

Allocate $g$ more bits, using just the $a$ active ones to index subsets of $[a]$. The rest index copies. Let $E_i^+,E_i^-$ insert and delete $i$, respectively, giving zero when the move is impossible. Put
\[
 U=\sum_i E_i^+\otimes R_i,\qquad D=\sum_i E_i^-\otimes R_i,
 \qquad V=I\otimes\prod_i R_i .
\]
Write $F$ for complementation, $Z_0$ for the sign $(-1)^{\abs S}$, and $P$ for projection onto $\bigl|\abs S-a/2\bigr|\le\sqrt a$. Bebel's three passes~\cite{Beb26}, in the form of~\cite[(5.1)]{Alman26optimal}, give
\begin{equation}\label{eq:v2-three}
 VP=FP e^U Z_0e^D P e^{-U}P .
\end{equation}
Multiplying the two-by-two identities gives $e^U Z_0e^D=FV e^U$. Now $FPF=P$ and $Pe^UPe^{-U}P=P$, since an increasing path leaving the interval cannot return. By the variance bound $P$ keeps at least three quarters of the labels. Two parallel applications with relabeling and padding suffice for all copies.

It remains to compute $e^T P$ for $T=D$ or $T=\pm U^\tp$. Here $T$ denotes an operator, and we write out the word depth. For the latter two cases transpose the exact circuit to obtain $Pe^{\pm U}$. When only a triangular result is needed, first transpose the exact circuit with the Walsh transforms left as named operations, then substitute the same lower triangular computation for each $H_v^\tp=H_v$. This keeps the order on the copies.

\paragraph{One step.}
By the row expansion of~\cite[Lemma~5.2]{Alman26optimal},
\begin{equation}\label{eq:v2-step}
 T=\sum_{\nu=1}^{R}P_\nu\otimes K(Q_\nu),
 \qquad R\le2^q,\qquad \abs{Q_\nu}\le q\beta .
\end{equation}
The $P_\nu$ are commuting weighted partial permutations. Two terms in the same row both delete the same subset bit, so both products vanish. Different rows use disjoint controls.

Use~\cite[Lemma~5.1 and Appendix~E]{Alman26optimal}. One step uses a bounded number of layers of Walsh transforms of width $v$ on auxiliary bits, a bounded number of $2^{O(q)}$-sparse maps and a bounded number of other layers, at bounded relative volume. Indeed the number of directions in the decomposition of Appendix~E is absolute. For one direction there is a common change of basis, a sparse operation and the inverse change. The anticommutators and recovery of the markers use only a bounded number of arrays.

Put $B=G\sqrt v$. Suppose there is a triangular batch for $H_v$ of length $H$ and cost $o(B)$. The sparse maps are implemented exactly at cost $S=o(\sqrt v)$ as specified below. Substitution gives a triangular step $E$ of cost at most $\eta B$ with $\eta=o(1)$. Using exact transforms instead gives the exact step $T$ on the same copies at cost $O(B)$.

The crucial property of~\cite[(5.5)]{Alman26optimal} is that $E=\sum_\nu P_\nu\otimes F_\nu$, where $F_\nu$ preserves each frequency of the original data and acts independently of the controls of $P_\nu$. At a fixed frequency the true $K(Q_\nu)$ are scalars. Thus $T$ commutes with $E$. Since their difference is strictly block lower triangular,
\begin{equation}\label{eq:v2-error}
 \Delta=T-E,\qquad \Delta E=E\Delta,\qquad \Delta^H=0.
\end{equation}

\subsection{One correction and one change of basis}\label{sec:v2-tail}

Let $u$ be the highest weight retained by $P$, let $I_i$ consist of the labels of weight at most $u-i$, and put $y=Px$. Each step lowers weight by one. For any $1\le K\le u+1$ write
\begin{equation}\label{eq:v2-cut}
 e^T y=\sum_{i<K}\frac{T^iy}{i!}
       +\left(\sum_{j=0}^{u-K}\frac{T^j}{(K+j)!}\right)T^Ky .
\end{equation}
An empty sum is zero. First form $z_i=E^iy$ and $s_i=\sum_{p<i}z_p/p!$ successively. For a triangular answer we can use $s_K$ and the restriction of $z_K$ to $I_K$, since their diagonal blocks are correct.

For the exact answer, which we need only in the outermost reduction, the binomial theorem and~\eqref{eq:v2-error} give, with $h=\min(H-1,K)$,
\begin{equation}\label{eq:v2-horner}
 \sum_{i<K}\frac{T^iy}{i!}
   =\sum_{j=0}^{h}\frac{\Delta^j}{j!}s_{K-j},\qquad
 T^Ky=\sum_{j=0}^{h}\binom Kj\Delta^j z_{K-j}.
\end{equation}
The coefficients arrive in the order required for Horner's rule. Start $A=C=0$. For $i=K-h,\ldots,K$, put $j=K-i$ and update
\[
 A\gets\Delta A+s_i/j!,\qquad C\gets\Delta C+\binom Kj z_i .
\]
This costs $O(HB)$ extra and keeps only a bounded number of arrays. All corrections are on the full array before the restriction to $I_K$.

\paragraph{The choice of $K$.}
Choose an integer $L\to\infty$ sufficiently slowly that $L\le r$ and $\eta\sqrt L=o(1)$. In shear $j$ put
\[
 \mu=g\rho_j,\qquad M=\mu+L,\qquad K=\min\{u+1,\lceil4\sqrt{ML}\rceil\},
 \qquad p=\left\lceil\frac{La}{4M}\right\rceil .
\]
Skip $a=0$. The first sum and the starting vector of the second cost $O(\eta B\sqrt{ML})$ apart from the correction.

The whole second computation takes place in $I_K$. On these labels alone, transform the original data of the $a$ active rows to their Walsh basis, and transform back at the end. Divide the rows as evenly as possible into $p$ groups, where $1\le p\le a$. Each group has width $O(av/p)=O(vM/L)=o(n)$. Lemma~\ref{lem:v2-stagger} gives depth $O(B\sqrt{M/L})$ for the two changes of basis. The normalized wire count relative to this part of the partition is at most the same bound times $2^p f_K$, where $f_i=2^{-a}\abs{I_i}$.

For $i\ge2\sqrt a$ the binomial tail bound~\cite{Hoe63} gives $f_i\le e^{-i^2/(2a)}$, since $u\le a/2+\sqrt a$. Thus $f_i\le e^2e^{-i^2/(2a)}$ for every $i$. Either $f_K=0$ or $f_K\le e^2e^{-8ML/a}$. Using $8M/a+a/(4M)\ge2$ and the binomial law of $a$, we get
\begin{equation}\label{eq:v2-mgf}
 \bbE(2^p f_K)
 \le 2e^2 e^{-2L}\bbE e^{La/(2M)}
 \le 2e^2\exp\bigl(-2L+\mu(e^{L/(2M)}-1)\bigr)
 \le 2e^2 e^{-L}.
\end{equation}
We use zero for the skipped part. The last inequality follows from $e^x-1\le2x$ for $0\le x\le1/2$. Thus both costs for the changes of basis in the whole shear are $O(B\sqrt{M/L})$.

\paragraph{At one frequency.}
In this basis~\eqref{eq:v2-step} is $2^q$-sparse. Let $S\ge1$ bound the cost of an exact sparse step. Starting at $i=K$, with $x_i=T^i y$, put
\[
 b=\sqrt{Car},\qquad \ell=1+\lfloor i^2/b^2\rfloor
\]
for a sufficiently large absolute $C$. Form $T^\ell x_i$ and $\sum_{j<\ell}T^jx_i/(i+j)!$, add the latter to a running sum, and advance $i$ by $\ell$. Stop when $i>u$. Extra terms vanish.

For $\ell=1$ use an exact sparse step. For $\ell\ge2$ use the two matrices directly in one layer. Only columns in $I_i$ are needed. The wire count divided by the full dimension of this part is at most
\[
 f_i\,2^{O(r\ell)}
 \le e^2e^{-i^2/(2a)}2^{O(ri^2/b^2)}=O(1).
\]
Since $\ell\ge(b+i)^2/(4b^2)$ and $\ell\le b+i$ for $i\le a$, the quantity $1/(b+i)$ decreases by at least $1/(8b^2)$ per step. There are at most $8b$ steps. Including all waits, the cost between changes of basis is $O(S\sqrt{ar})$.

\subsection{The number of copies}\label{sec:v2-lift}

Run the parts of each shear in parallel and pad after returning to the original width. With $M_j=g\rho_j+L$, equation~\eqref{eq:v2-shears} gives
\[
 \sum_{j=1}^J\sqrt{M_j}\le\sqrt g\sum_j\sqrt{\rho_j}+J\sqrt L=O(\sqrt g).
\]
Summing the initial steps, changes of basis, sparse steps and corrections in all three passes bounds both costs by
\begin{equation}\label{eq:v2-master}
 O\left(B\sqrt g\left(\eta\sqrt L+\frac1{\sqrt L}\right)
             +JS\sqrt{gr}+JBH_*\right).
\end{equation}
Here $H_*=0$ for a triangular answer, and $H_*=H$ for an exact answer.

We use the two choices of~\cite[Section~5.4]{Alman26optimal}. The width of the current problem is $n$ in the table. The final column counts extra bits beyond the child's batch.
\[
\begin{array}{c c c c}
 g & v & S & \text{extra bits}\\ \hline
 \lceil n^\epsilon\rceil & \Theta(n^{1-\epsilon}) & g^{O(1)} & O(n^{1-\epsilon})\\
 \lceil n/(\log n)^A\rceil & \Theta((\log n)^A) & r^{O(1)} & n^{O(1)}
\end{array}
\]
Use direct sparse layers in the first row and Lemma~\ref{lem:v2-sparse}(a) in the second. Apart from the exact sparse batches we use $O(gr^2+v)+2^{O(q)}$ bits by~\cite[(5.8)]{Alman26optimal}. The change of basis acts on existing data, and writing down powers uses no copies. The logarithm of each sparse order in the second row is polynomial in $n$, since the child's copy index is a spectator. The largest exact sparse batch can be reused. Choose $\epsilon>0$ sufficiently small and $A$ sufficiently large. Both rows then satisfy $J\sqrt r\, S=o(\sqrt v)$. Since $gv=\Theta(n)$, the first two terms of~\eqref{eq:v2-master} are $o(G\sqrt n)$.

Let $h$ bound the tower height in Proposition~\ref{prop:v2-bottom}. Use $h+2$ reductions of the second kind immediately above that proposition. The smallest width is at most a fixed power of $\log^{\circ(h+2)} n$, where the superscript denotes iteration. Hence the bottom batch has at most $\log n$ copies for large $n$. Its length never increases, since every call uses the same triangular computation. Starting at width $x$, these reductions together use at most $x^P$ extra bits for a fixed $P$.

Precede them by a fixed number $t\ge1$ of reductions of the first kind, chosen so that $P(1-\epsilon)^t<1$. All extra bits together are $o(n)$. Only the outermost reduction asks for an exact answer. There $g$ is a fixed positive power of $n$ up to rounding, so $JH=o(\sqrt g)$. This accounts for the last term of~\eqref{eq:v2-master}. All widths tend to infinity and we pass a little-$o$ estimate through only a fixed number of reductions. In particular $G(v)\le G(n)$ suffices, regardless of how slowly $G$ diverges.

We have an exact computation on $2^{o(n)}$ copies. Now split the original $n$ bits into two nearly equal halves. Transform them in turn. For each half the other supplies enough independent inputs, and padding the last batch with zeros costs a factor of at most two. The resulting single computation has cost $o(G(n)\sqrt n)$, contradicting the definition of $G$ at its strict increases. This proves~\eqref{eq:v2-all-depth} and the upper bound of Theorem~\ref{thm:v2-walsh}, with the padding argument given in Section~\ref{sec:lower-wh}.

\begin{corollary}[a bound on every layer]\label{cor:v2-peak}
For all $n,d\ge1$ there is a depth-$d$ circuit for $H_n$ over $\bbQ$ in which every layer has at most
\[
 \begin{cases}
 N^{1+O(1/d^2)} &\text{if }d\le\sqrt n,\\
 O(N) &\text{if }d>\sqrt n
 \end{cases}
\]
wires. In the second case the total is at most $dN+O(N\sqrt n)$.
\end{corollary}

\begin{proof}
We first balance the layers at depth $O(\sqrt n)$. Split the bits in two nearly equal halves. To transform a half of $j$ bits, we have $D=2^{n-j}$ independent copies. Write $B=\lceil C\sqrt n\rceil$ with $C$ large enough that the circuit for this half has at most $B$ layers and at most $B2^j$ wires. Distribute the $D$ copies as evenly as possible among the starting times $0,\ldots,B-1$ and pad to $2B$ layers. At any one time, each layer of the original circuit occurs at most $\lceil D/B\rceil$ times. Including all copies waiting to start or already finished, this gives at most
\[
 \lceil D/B\rceil B2^j +D2^j\le 3N
\]
wires when $D\ge B$, as holds for all sufficiently large $n$. Run the two halves successively. Increasing the absolute constant handles the finitely many remaining widths.

Now partition the $n$ bits into $m=O(1+n/d^2)$ groups as in Section~\ref{sec:v2-cost}, taking the constant in the group size small enough for the balanced circuits to fit. Taking the tensor product within each layer costs at most $C_1^m N$ wires there, for an absolute $C_1$. If $d\le\sqrt n$ this is $N^{1+O(1/d^2)}$. If $d>\sqrt n$, apply the first case at depth $\lfloor\sqrt n\rfloor$ and pad with identities. A dense layer handles bounded $d$.
\end{proof}

\subsection{Products of bounded order}\label{sec:v2-order}

We prove the characteristic-zero bound in Theorem~\ref{thm:v2-products}. For a matrix of order $k$, complete pivoting gives $PLDUQ$ with permutations $P,Q$, unit triangular $L,U$ and a possibly singular diagonal $D$. Indeed, move a nonzero pivot to the first position and proceed on its Schur complement, stopping at a zero matrix. Permutations of the remaining coordinates can be moved to the two ends by conjugation.

A unit upper triangular matrix is a product of $I+x_{ij}e_i e_j^\tp$, one per pair $i<j$, in any prescribed order. The $(i,j)$ entry is $x_{ij}$ plus products along longer increasing chains from $i$ to $j$. These involve only smaller gaps. Solve for the $x_{ij}$ in increasing order of $j-i$. Group the pairs by $i+j\bmod k$. Pairs in one group are disjoint, so $k$ stages suffice. Transpose for the lower triangle.

By~\cite[(6.3)]{Alman26optimal},
\[
 H_1\diag(3,1)H_1\diag(1,2)H_1
 =\begin{pmatrix}8&0\\10&-6\end{pmatrix}.
\]
Row and column scalings give any nontrivial shear in characteristic zero. Skip zero parameters. Align the stages of all factors, padding shorter lists by identities. Each stage of the tensor product is, up to indexing, a direct sum of Walsh matrices, by distributing tensor products over direct sums. Absorb diagonal matrices and permutations into adjacent layers.

Let $v_j$ count the factors using stage $j$, omitting empty stages, and put $U_*=\sum_j\sqrt{v_j}$. There are at most $6q$ stages, each summand in stage $j$ has at most $v_j$ bits, and
\[
 U_*^2\le 36q\sum_i q_i=O\left(\frac{q^2\log N}{\log(2q)}\right)
\]
by $q_i/\log q_i=O(q/\log(2q))$ for $2\le q_i\le q$. If $d\ge12q$, give stage $j$ exactly $1+\lfloor d\sqrt{v_j}/(2U_*)\rfloor$ layers. Their sum is at most $d$. By~\eqref{eq:v2-all-depth} the total cost in wires is $O(dN)2^{O(U_*^2/d^2)}$. An empty product of stages only needs a weighted partial permutation.

For $d<12q$ put each whole factor in a uniform random layer independently, using identities elsewhere. The expected total is at most
\[
 dN\prod_i\left(1+\frac{q_i-1}{d}\right)
 \le dN\exp\left(\frac{\sum_i q_i}{d}\right)
 \le dN\,2^{O(q^2\log N/(d^2\log(2q)))}.
\]
This completes the proof.

\subsection{Finite abelian Fourier transforms}\label{sec:v2-fourier}

We prove the upper bound in \cref{thm:v2-fourier}. Write $F_\Gamma$ for the Fourier matrix of a finite abelian group $\Gamma$, and call $\log|\Gamma|$ its width. We first prove that one input of width $n$ has a circuit over $\bbC$ with $T,W=O(\sqrt n)$, uniformly in the group. We adapt the reduction of~\cite[Section~7]{Alman26optimal}, accounting for the wires used while one part of the circuit waits for another.

\emph{An initial triangular computation.}
First consider a tensor product of at most $b^2$ involutions on $b$ bits each. We claim that it has a triangular computation on an elementary batch with $T,W=O(b^{3/2})$. At height $u$ in \cref{lem:v2-height}, each of a bounded number of maps is a sum of at most $2^k$ products of length at most $k$, with weighted partial permutations on the controls, where $k=\lceil Cb\sqrt u\rceil$ and $C\ge1$ is an absolute constant. Cancel repeated involutions.

Use the nesting in~\cite[Appendix~F]{Alman26optimal} with this $k$. Give the axes separate auxiliary bits and one common $b$-bit work register, fixed for the whole sum. By Lemma~F.1 there, each factor has an expansion $\sum_{h=1}^{C_1b}U_hV_h$. Call all indices outside the work register external. The intermediate external indices occupy a fraction at most $C_1 2^{-h}$ of their original volume. In either direction, a fixed external endpoint of either map allows at most $2^{C_1\sqrt{bh}}$ other external endpoints, even allowing all values of the work register. The remaining factors act trivially on this axis and its auxiliary bits and restore the work register. Thus we may put their product between $U_h$ and $V_h$ before expanding it in turn.

Stop a term after $j$ factors when $H=h_1+\cdots+h_j>Ak$ or the product is exhausted, with $A$ a sufficiently large absolute constant. Then $H\le Ak+C_1 b$, so each side of the expansion has logarithmic sparsity
\[
 O_A\left(k+b+\sum_{i\le j}\sqrt{bh_i}\right)
 = O_A(k\sqrt b).
\]
Indeed there are $2^{O_A(k)}$ choices of the term and the height prefix by recording its partial sums. Only the final work index costs $b$ bits in either direction. For $H\le Ak$ combine both sides and the control coefficient into one sparse map. For $H>Ak$ stack all right sides, apply the remaining products with their control coefficients on separate arrays, then apply and sum the left sides. The same sparsity bound holds for the stacked maps. Padding the height prefixes by zeros shows that the intervening arrays occupy at most
\[
 2^k 2^{-Ak/2}\left(1+C_1\sum_{h\ge1}2^{-h/2}\right)^k\le 2^{-3k}
\]
times the volume of this call. Group up to $\lfloor k/b\rfloor$ remaining factors in a layer. There are $O(b)$ layers, each with at most $2^k$ wires per intermediate coordinate, so this part costs $O(b2^{-2k})$ wires per coordinate of the call.

For the sparse maps use \cref{lem:v2-sparse} over $\bbC$ with $m=1+\lfloor\delta u\rfloor$ and the square-root bound for $H_j$ from \cref{thm:v2-walsh}. The depth is $O_\delta(1+b^{3/2}/\sqrt u)$ and the normalized wire count is at most this times $2^{O(m)}$. Choose $\delta>0$ small enough for the volume bound in \cref{lem:v2-height} to absorb the latter factor. Including the waits and the middle products, both costs are
\[
 O_\delta\left(\sum_{u=1,2,4,\ldots,O(b^2)}
           (1+b+b^{3/2}/\sqrt u)\right)=O(b^{3/2}).
\]
The dimensions and the product of the batch sizes remain elementary in $b$.

Now take cyclic factors of orders powers of two, with total width $x$ and largest order $M\le\log x$. Pair factors of equal order. For a pair of order $m$, the multiplier $\omega_m^{\xi\eta}$ in the data Fourier basis gives $F_m\otimes F_m$ up to diagonal scalings and a permutation, where $\omega_m=\exp(2\pi i/m)$. A product $K$ of such multipliers on a block gives the involution
\[
 \begin{pmatrix}0&K^{-1}\\ K&0\end{pmatrix}
\]
on one extra bit. Input and output permutations turn this into two copies of $K$ by~\cite[(7.1)]{Alman26optimal}. Set $b=2\lceil x^{1/3}\rceil$ and fill blocks of width at most $b-1$ greedily with pairs. All but the last have width at least $b/2$ for large $x$, so there are at most $b^2$ blocks. Pad the axes to $b$ bits by copy indices. Unpaired factors cost $O(M^2)$ by direct multiplication. We obtain an elementary triangular batch with both costs $O(\sqrt x)$.

\emph{Passing to one input.}
Put
\[
 G_*(N)=\max_{2\le|\Gamma|\le N}
  \frac{\min_{C\ \mathrm{computes}\ F_\Gamma}\max\{T(C),W(C)\}}{\sqrt{\log|\Gamma|}} .
\]
Suppose $G=G_*(N)$ tends to infinity. Let $n=\log N$. We treat products of cyclic factors as above with $n^{1/3}\le x\le n+1$ and $M\le\log^{\circ j}x$ for a fixed $j$ specified below. Here $\log^{\circ j}$ means $j$ iterations. Divide the factors into two groups of widths differing by at most $2\log M$ and work on one group at a time. Each group has width less than $n$ for large $n$. We use $G$ throughout, so every exact transform on a subset of its data has the required bound.

At a node of width $y$ use the rows of \cref{sec:v2-lift} with $r=\lceil\log(2g)\rceil$, $q=C_0r$, and $g$ chosen as there. Handle unpaired factors separately as above. As in~\cite[Section~7.4]{Alman26optimal}, put $\lambda=M^{20}$ and distribute the $a_m$ pairs of order $m$ evenly among $gr^2$ blocks, separately for each $m$. The common list for a block has $\lambda\lceil a_m/(gr^2\lambda)\rceil$ places of order $m$, with zeros for unused frequencies. Its width $\beta$ satisfies
\[
 \frac{y-M\log M}{2gr^2}\le\beta\le\frac{y}{2gr^2}+\lambda M\log M,
 \qquad v=4q^2\beta=\Theta(y/g).
\]
We ensure $M\le\sqrt q$ and $\lceil y/(2gr^2)\rceil\ge q^{12}$. The block involutions each expand into two weighted partial permutations on the extra bit times a phase or its inverse. The reflections in (7.1) lie outside the computation. Hence the row sums still have at most $2^q$ terms for $C_0$ large enough. The control maps commute since two terms from the same row delete the same bit, and distinct rows use disjoint controls.

Use~\cite[Lemma~7.4 and Appendix~G]{Alman26optimal} for each such sum. The cell transforms use at most $\log M$ different groups of widths $v/\lambda\le w\le v$. In particular $w\le v=o(y)$, so exact calls are covered by $G$. At recursion level $i$ of Appendix~G there are $O(D^i)$ layers of width at most $v/2^{20i}$, with $D=6\lceil16e\rceil$. Execute the recursive calls and the repetitions for marker recovery successively. They act on the same volume of coordinates, with all unused indices passed through. Each suspended call retains only a bounded number of arrays, its inputs and partial results in the two anticommutators. Charging $O(i+1)$ times the duration for waits therefore costs at most a constant factor in the sum of square roots, since
\[
 \sum_{i\ge0}(i+1)D^i\sqrt{v/2^{20i}}=O(\sqrt v).
\]
The remaining operations, including their waits, cost $q^{O(1)}(1+S)$, where $S$ bounds an exact $2^{O(q)}$-sparse call. This is $o(\sqrt v)$ by decreasing the power exponent $\epsilon$ and increasing the logarithmic exponent in \cref{sec:v2-lift}. Thus the two costs for one exact sum are $O(B)$ with $B=G\sqrt v$, and for a triangular sum they are $o(B)$ if the child costs are $o(G\sqrt w)$ uniformly.

Use one triangular batch per distinct cell group, also for the inverse, which differs by scaling and permutation. The lengths add as an upper bound by ordering the copies by the sum of their triangular indices. By~\cite[(5.5) and Lemma~7.4]{Alman26optimal} even the errors preserve every data frequency, and the coefficients of the control maps act only on the other indices. Thus the exact and triangular sums commute, and their difference is nilpotent of order at most the total length. This also applies to $\pm U^{\tp}$, since simultaneous negation of the two frequency lists preserves a bilinear phase. For a triangular raising pass transpose the exact circuit before substituting the triangular calls.

Use the cutoff of \cref{sec:v2-tail}. In shear $j'$ with $a>0$ active rows put $M_{j'}=g\rho_{j'}+L$ and $p=\lceil La/(4M_{j'})\rceil$. For the two changes of basis on the tail, divide the active \emph{rows} as evenly as possible into $p$ groups. Each row has width at most $2r^2\beta=O(v)$, so each group has width $O(av/p)=O(vM_{j'}/L)$. These transforms act on the original data. Thus \cref{lem:v2-stagger} gives depth $O(B\sqrt{M_{j'}/L})$ and at most this times $2^p f_K$ normalized wires, to which \cref{eq:v2-mgf} applies. At a fixed data frequency the row sum is still $2^q$-sparse and lowers the weight by one. The grouped powers and the correction at the cutoff consequently give \cref{eq:v2-master} unchanged.

Let $h$ be the tower height of the initial batch and take $j=h+6$. Use $h+2$ logarithmic reductions immediately above it, preceded by a fixed number of power reductions as in \cref{sec:v2-lift}. The power reductions keep the widths above a fixed power of $x$. The logarithmic reductions give child widths at least $(\log y)^2$ and at most $(\log y)^{O(1)}$ by the bounds on $v,\lambda$. Thus $M\le\sqrt q$ throughout and $M$ is at most the logarithm of each bottom width. The bottom widths tend to infinity and are at most $(\log^{\circ(h+2)}x)^{O(1)}$, so each initial batch has size at most $\log x$. There are only $(\log x)^{O(1)}$ nodes since each has at most $\log M$ different children. As in~\cite[Section~7.4]{Alman26optimal}, the extra bits per node obey the same bounds as in the Walsh case, including the $gr^2$ private bits. Taking enough power reductions makes their sum $o(x)$ even with this multiplicity. The total triangular length is polylogarithmic in $x$.

The initial costs are $o(G\sqrt y)$ at the bottom. Applying \cref{eq:v2-master} a fixed number of times, with the exact correction only at the outermost step, gives both costs $o(G\sqrt x)$ on an exact batch of size $2^{o(x)}$. The other half supplies $2^{x/2-O(\log M)}$ independent inputs, so padding the last batch costs at most a constant factor.

For an arbitrary group of order $N$ apply~\cite[Lemma~7.1]{Alman26optimal} with $j+3$ iterations to its cyclic decomposition. There are a bounded number of rounds on $2N$ entries. In each round the disjoint products of width $x\ge n^{1/3}$ satisfy the preceding hypotheses. For smaller products direct multiplication one factor at a time costs at most $O(n^{1/3}\log^{\circ(j+3)}N)=o(\sqrt n)$. Pad each round to its longest duration. Both costs are $o(G\sqrt n)$, contradicting the definition of $G_*$ at orders where it attains a new maximum.

\emph{All depths.}
Let $C_2\sqrt n$ bound both costs on one input. For $d\ge C_2\sqrt n$, padding with identities gives at most $dN+C_2N\sqrt n$ wires. For $d<C_2\sqrt n$ it suffices to give $O(dN)2^{O(n/d^2)}$ wires. Bounded $d$ follows by dense multiplication. Otherwise put $s=\lfloor c d^2\rfloor$ for a sufficiently small absolute $c>0$.

Keep cyclic factors of order at most $2^s$. For each larger order $r$, split $\lceil\log r\rceil$ bits into $t=\lceil(\log r)/s\rceil$ digits of at most $s$ bits, with radices $B_i$ and place values $A_i=\prod_{j<i}B_j$. Write $u=\sum_i A_i u_i$ for $0\le u<r$. Up to diagonal scalings the Fourier kernel is $\omega_{2r}^{-(u-v)^2}$ by $2uv=u^2+v^2-(u-v)^2$. Embed it into a convolution on $\prod_i\bbZ/(2B_i)\bbZ$. Each difference $u_i-v_i$ is determined by its residue because its absolute value is less than $B_i$. Set the kernel there to
\[
 \omega_{2r}^{-(\sum_i A_i(u_i-v_i))^2}
\]
and to zero on unused differences. Pad inputs by zeros and restrict outputs to the original indices. The new order is at most $2^{t+1}r$. Summed over the split factors, the number of digits is $O(n/s)$, so the total order is at most $N2^{O(n/s)}$.

Use a forward Fourier transform, a diagonal multiplication and an inverse transform for the convolutions, including the unsplit factors in the forward round alone. In either round group the factors greedily into $O(1+n/s)$ groups of width at most $2(s+1)$. By \cref{lem:v2-stagger} each round takes $O(C_2\sqrt{s+1})$ layers and $O(d)2^{O(1+n/s)}$ wires per padded coordinate. Choosing $c$ small leaves room for the diagonal maps and the two interfaces within $d$ layers. Padding finishes the asserted upper bound.

% ---- begin sec/05-lower ----
\section{Lower Bounds and the Order \texorpdfstring{$q$}{q}}\label{sec:lower}

The circuits of Appendices~\ref{sec:walsh}--\ref{sec:register} have size $N^{1+O(1/d^2)}$. This section shows that the order $1/d^2$ cannot be improved, neither for the Walsh--Hadamard matrices nor for Kronecker powers of matrices of any order $q\ge2$ over any field. It proves the lower bounds of Theorems~\ref{thm:main-wh} and~\ref{thm:main-general}.

Most of the section is borrowed, and we say at once what is. All bounds come from one inequality: there is a function $\Phid{d}$ on matrices, a \emph{spectral price} introduced in~\cite{OpenAI26fourier}, such that every depth-$d$ circuit for a matrix $M$ over a field has at least $d\,\Phid{d}(M)$ wires. For character tables of finite abelian groups this inequality is due to Obuchi~\cite{Obu26}, and the price of such a table of order $N$ is $N^{\Ed{d}}$~\cite{OpenAI26fourier}. In characteristic other than~$2$ the matrix $H_n$ is the character table of $(\bbZ/2\bbZ)^n$, so the lower bound of Theorem~\ref{thm:main-wh} is a direct consequence of Obuchi's note. We record it as Theorem~\ref{thm:lower-wh}.

What we add concerns the other orders and the other characteristics. The inequality helps only for a matrix whose price is known to be large. This is known for the character tables of abelian groups whose order is invertible in the field~\cite{OpenAI26fourier}, for the invertible $2\times2$ matrices without zero entries~\cite{Tom26}, and for Kronecker products of these. Their entries depend on the field, and none of them has order $q$ when the characteristic is an odd prime that divides $q$. We prove two things. First, for every $q\ge2$ there is a single $01$ matrix $B_q$ of order $q$ with $\Sd{d}(B_q^{\otimes n})\ge d\,N^{1+1/(32d^2)}$ over every field (Theorem~\ref{thm:lower-explicit}). Second, a matrix of order $q$ has price at most $q^{\Ed{d}}$, so $d\,N^{\Ed{d}}$ is the largest bound that the inequality can give for a Kronecker power of order $N$, and we show that the matrices in general position attain it in every characteristic (Theorem~\ref{thm:lower-generic}). The new point is the supremum of the price over all matrices of order $q$ when the characteristic divides $q$ (Proposition~\ref{prop:lower-sup}): there are no characters to work with, and a degeneration in a truncated polynomial ring replaces them. With the upper bound~\eqref{eq:main-upper}, the first result gives~\eqref{eq:main-limit} (Corollary~\ref{cor:lower-limit}).

\subsection{The spectral price}\label{sec:lower-price}

Neither the rank nor the number of nonzero entries of a matrix can prove that it needs more than linearly many wires: a permutation matrix has full rank, and a matrix of rank one may have no zero entry. The price tests the two together.

Fix an algebraically closed field $K$. For a matrix $M\in K^{\calX\times\calY}$ consider the tensor
\[
C_M\coloneqq\sum_{x\in\calX,\,y\in\calY}M_{x,y}\;e_x\otimes e_y\otimes e_x\otimes e_y\ \in\ K^{\calX}\otimes K^{\calY}\otimes K^{\calX}\otimes K^{\calY},
\]
which carries two copies of the row index and two copies of the column index. Place its four legs, in the order written, at the corners $A,B,A',B'$ of a rectangle of height $L$ and width $W$ in the Euclidean plane: $A$ and $B$ are the upper corners, at distance $W$, and $A'$ and $B'$ lie below them at distance $L$. The two copies of the row index thus sit on the left side, and the two copies of the column index on the right side. The \emph{rectangle price} $P_M(L,W)$, defined for $M\ne0$ and $L,W\ge0$, is the price of this placed tensor in the planar system of prices of~\cite[Theorem~2.1]{OpenAI26fourier}; see~\cite[Section~2.2]{OpenAI26fourier} and~\cite[Section~2.2]{Tom26}. We fix one such system for every algebraically closed field.

Two degenerate rectangles show what the price measures. At height zero the two copies of each index coincide, the tensor is the matrix $M$ itself, stretched between two sites at distance $W$, and $P_M(0,W)=W\log\rk M$. At width zero a row copy meets a column copy at each of the two remaining sites, the tensor is the diagonal matrix of the entries of $M$, and $P_M(L,0)=L\log\nnz(M)$~\cite[(2.3)]{OpenAI26fourier}. A rectangle in between tests rank and support at the same time, and its shape decides their relative weight. For circuits of depth $d$ the right rectangle has height $1/d$ and width $1-1/d$; the reason is given before Lemma~\ref{lem:lower-group}. For an integer $d\ge2$ we put
\[
\Phid{d}(M)\coloneqq2^{P_M(1/d,\,1-1/d)}\quad\text{for }M\ne0,\qquad\Phid{d}(0)\coloneqq0.
\]
The half-perimeter of this rectangle is $1$. Therefore $\Phid{d}(M)$ is the value at $C_M$ of a spectral point, in the sense of Strassen~\cite{Str88}, on the tensors with legs at the four corners~\cite[Theorem~2.1(1)]{OpenAI26fourier}. For $d=1$ the rectangle degenerates to a vertical segment, and we put $\Phid{1}(M)\coloneqq\nnz(M)$. If $M$ is a matrix over a field $\bbF$ that is not algebraically closed, then $\Phid{d}(M)$ refers to $M$ as a matrix over a fixed algebraic closure $\overline{\bbF}$ of $\bbF$.

\begin{fact}[properties of the price]\label{fact:lower-price}
Let $K$ be an algebraically closed field and let $d\ge1$.
\begin{enumerate}[label=\textup{(\alph*)}]
 \item \textup{(Products and sums.)} For all matrices $M,M'$ over $K$ we have $\Phid{d}(M\otimes M')=\Phid{d}(M)\,\Phid{d}(M')$ and $\Phid{d}(M\oplus M')=\Phid{d}(M)+\Phid{d}(M')$. If $M$ and $M'$ have the same format, then $\Phid{d}(M+M')\le\Phid{d}(M)+\Phid{d}(M')$.
 \item \textup{(Closedness.)} For all finite sets $\calX,\calY$ and every real number $c$, the set of all $M\in K^{\calX\times\calY}$ with $\Phid{d}(M)\le c$ is Zariski closed.
 \item \textup{(The ceiling.)} Every square matrix $M$ of order $m$ over $K$ satisfies $\Phid{d}(M)\le m^{\Ed{d}}$. Equality holds if $M$ is the character table of a finite abelian group of order $m$ and $m$ is invertible in $K$, and it holds if $M$ is an invertible $2\times2$ matrix without zero entries.
 \item \textup{(Support and rank.)} Every matrix $M$ over $K$ satisfies $\Phid{d}(M)^d\le\nnz(M)\,\rk(M)^{d-1}$.
 \item \textup{(Circuits.)} If $M=L_d\cdots L_1$ is a depth-$d$ circuit over $K$, then
 \begin{equation}\label{eq:lower-circuit}
 \Phid{d}(M)\le\Bigl(\prod_{i=1}^{d}\nnz(L_i)\Bigr)^{1/d}\le\frac1d\sum_{i=1}^{d}\nnz(L_i).
 \end{equation}
\end{enumerate}
\end{fact}

For $d=1$ all five items are evident: the number of nonzero entries is multiplicative under Kronecker products and additive under direct sums, the matrices with at most $c$ nonzero entries form a union of coordinate subspaces, and $\Ed{1}=2$. For $d\ge2$, items~(a)--(d) are quoted, as follows.

\paragraph{Sources.}
For~(a), the map $M\mapsto C_M$ is linear, $C_{M\otimes M'}=C_M\otimes C_{M'}$ after the legs at each corner are grouped, and $C_{M\oplus M'}$ is the direct sum of $C_M$ and $C_{M'}$, with separate blocks at every corner. A spectral point is multiplicative under tensor products, additive under direct sums, and monotone under local linear maps, and a sum of tensors is the image of their direct sum under local linear maps~\cite[Section~2.1 and~(2.2)]{OpenAI26fourier}, \cite[(2) and Remark~4.7]{Tom26}. Item~(b) is~\cite[Theorem~2.1(3)]{OpenAI26fourier}; see also~\cite[Corollary~2.4]{CHNVZ24} and~\cite[Lemma~2.1]{OpenAI26euclid}. In~(c), the bound and the case of character tables are~\cite[Theorem~2.2]{OpenAI26fourier}, because $\frac1d+\bigl(\frac1{d^2}+(1-\frac1d)^2\bigr)^{1/2}=\Ed{d}$; the case of $2\times2$ matrices is~\cite[Theorem~4.2]{Tom26}. The two theorems of~\cite{OpenAI26fourier} are restated as~\cite[Theorems~2.4 and~2.5]{Tom26}. For~(d), prices are subadditive in the positions of the legs~\cite[Theorem~2.1(3)]{OpenAI26fourier}, and the rectangle of height $L$ and width $W$ is the sum of the two degenerate rectangles. Hence
\[
P_M(L,W)\le P_M(L,0)+P_M(0,W)=L\log\nnz(M)+W\log\rk M,
\]
which is~(d) at $L=1/d$ and $W=1-1/d$; this is the first step of~\cite[Section~1]{Obu26}. By~(a) and~(c), the $1\times1$ matrix $(1)$ has price $1$, and the identity matrix of order $m$ has price $m$. Item~(e) is the inequality from which all lower bounds of this section are derived. It is due to Obuchi~\cite[Sections~3 and~4]{Obu26}, who states it for character tables; we prove it for all matrices at the end of this subsection.

\begin{remark}[Hypothesis~F is a theorem]\label{rem:lower-provenance}
The prices of~\cite[Theorem~2.1]{OpenAI26fourier} are constructed from a \emph{spectral flat} of dimension two: a Euclidean plane with compatible spectral prices in which every wire costs its length. That spectral flats of every dimension exist over every field is~\cite[Theorem~1.2]{OpenAI26euclid}. Its planar case is what Tomar calls Hypothesis~F~\cite[Section~1.2]{Tom26}, and the lower bounds of~\cite{Tom26} for linear circuits, as well as those of~\cite[Section~10]{Ye26np}, were stated under it. Hypothesis~F has been proved. The proof is in~\cite[Theorem~1.2 and Section~16.3]{OpenAI26euclid}, and the existence of the spectral plane over every field, together with the price properties used in Obuchi's lower bound, has moreover been formalized in Lean~\cite[Section~0]{Obu26}. Consequently, the statements of~\cite[Section~10]{Ye26np} that assume Hypothesis~F hold unconditionally: these are Fact~10.4, Theorems~10.5 and~10.6, Corollary~10.7 and Proposition~10.8 of that paper, and the entries marked with a star in its Table~2. The lower bounds in~\cite[Theorems~A--C and~E(b)]{Tom26} are therefore unconditional as well.
\end{remark}

\begin{remark}[the notation of~\cite{Ye26np}]\label{rem:lower-dictionary}
Section~10 of~\cite{Ye26np} uses the same prices in another notation. There $C_M$ is the \emph{copied tensor} $\operatorname{cp}(M)$, with its legs in the order row, row, column, column at sites $\mathsf{r},\mathsf{r}',\mathsf{c},\mathsf{c}'$, and the spectral point of a set $S$ of sites is $\Phi_S$~\cite[Fact~10.4]{Ye26np}. Our $\Phid{d}(M)$ is $\Phi_S(\operatorname{cp}(M))$ for the four corners $S$ of the rectangle of height $1/d$ and width $1-1/d$. That paper places the sites, more generally, at the corners of an isosceles trapezoid of perimeter $2$ whose parallel sides, of lengths $\alpha$ and $\beta$, carry the copies of the row index and of the column index. The matrices of order $N$ that are called spectrally hard there, among them the character tables, then have value at least $N^{G(\alpha,\beta)}$, where $G(\alpha,\beta)=\frac12\bigl(\alpha+\beta+\sqrt{(2-\alpha-\beta)^2+4\alpha\beta}\bigr)$~\cite[Theorem~10.6 and its proof]{Ye26np}. The rectangle is the case $\alpha=\beta=1/d$, and $\Ed{d}=G(\frac1d,\frac1d)$. That paper stated these results under Hypothesis~F, which is a theorem by Remark~\ref{rem:lower-provenance}, and it cites version~1 of~\cite{Tom26}; we retain the numbering of version~5 for historical references and cite the revised version separately as~\cite{Tom26v8}.
\end{remark}

\paragraph{From support and rank to circuits.}
Item~(d) charges a matrix a product of $d$ numbers: its support once and its rank $d-1$ times. A depth-$d$ circuit has $d$ layers of wires, and the two match. Suppose for a moment that within each of the $d-1$ intermediate layers all nodes have the same number of incoming wires and the same number of outgoing wires. The support of the computed matrix is at most the number of paths through the circuit, which is a number of nodes times a product of degrees, and its rank is at most the number of nodes of any one layer. Distributed suitably, the product of the support and of $d-1$ ranks is at most a product of $d$ terms of the form ``number of nodes times degree'', and each of these counts the wires of one layer. So the price is at most the geometric mean of the sizes of the layers; this is what singles out the height $1/d$. A general circuit is cut into pieces of this regular kind according to the degrees of its nodes, up to factors of two, and a tensor power removes the cost of the cutting.

The argument is Obuchi's~\cite[Sections~1, 3, and~4]{Obu26}. The cutting is his Lemma~G, and the tensor-power step, which removes a factor polylogarithmic in the size, was contributed to his note by meteosimaji~\cite{Met26}. Obuchi remarks that the character table enters only through the value of its price~\cite[Section~5]{Obu26}; we repeat the argument in our notation to make plain that it uses nothing about $M$. A bound of the same kind, with the logarithmic factor and another way of grouping the paths, is~\cite[Theorem~4.10]{Tom26}.

\begin{lemma}[grouping by degrees; {\cite[Lemma~G]{Obu26}}]\label{lem:lower-group}
Let $d\ge2$, and let $M=L_d\cdots L_1$ be a depth-$d$ circuit over a field with $s_i\coloneqq\nnz(L_i)\ge1$ for all $i$. Put $s\coloneqq\max_is_i$. Then $M$ is a sum of at most $(1+\lfloor\log s\rfloor)^{2(d-1)}$ matrices $T$, each of which satisfies
\[
\nnz(T)\,\rk(T)^{d-1}\le2^d\,s_1s_2\cdots s_d.
\]
\end{lemma}

\begin{proof}[Proof of Lemma~\ref{lem:lower-group}]
For $1\le t\le d-1$ let $\calV_t$ be the common index set of the rows of $L_t$ and the columns of $L_{t+1}$; its elements are the \emph{nodes} of layer $t$. For a node $v\in\calV_t$ let $\mathrm{in}(v)$ be the number of nonzero entries in the row $v$ of $L_t$, and let $\mathrm{out}(v)$ be the number of nonzero entries in the column $v$ of $L_{t+1}$. The node is \emph{live} if both numbers are positive, and its \emph{class} is then the pair $(\lfloor\log\mathrm{in}(v)\rfloor,\lfloor\log\mathrm{out}(v)\rfloor)$. Both degrees are at most $s$, so there are at most $(1+\lfloor\log s\rfloor)^2$ classes. A \emph{profile} is a sequence $g=\bigl((a_1,b_1),\ldots,(a_{d-1},b_{d-1})\bigr)$ of classes, one for each layer of nodes; there are at most $(1+\lfloor\log s\rfloor)^{2(d-1)}$ profiles. For a profile $g$ let $E_t(g)$ be the diagonal $01$ matrix, indexed by $\calV_t$, that selects the live nodes of class $(a_t,b_t)$, and put
\[
M_g\coloneqq L_d\,E_{d-1}(g)\,L_{d-1}\cdots E_1(g)\,L_1.
\]

\emph{The pieces add up to $M$.} Summing over all profiles replaces every $E_t(g)$ by the diagonal matrix $P_t$ that selects all live nodes of layer $t$. A node that is not live has a zero row in $L_t$ or a zero column in $L_{t+1}$, so $L_{t+1}(I-P_t)L_t=0$. Hence $P_1,\ldots,P_{d-1}$ can be removed, one after the other, from the product $L_dP_{d-1}L_{d-1}\cdots P_1L_1$, and $\sum_gM_g=M$.

\emph{Each piece is small.} Fix a profile $g$, and let $c_t$ be the number of nodes that $E_t(g)$ selects. If some $c_t$ is zero, then $M_g=0$. Otherwise, $M_g$ factors through each of the matrices $E_t(g)$, so $\rk M_g\le c_t$ for every $t$ and
\[
\rk(M_g)^{d-1}\le c_1c_2\cdots c_{d-1}.
\]
An entry of $M_g$ at $(y,x)$ is a sum, over the sequences $(x,v_1,\ldots,v_{d-1},y)$ with $v_t$ selected by $E_t(g)$, of products of entries of $L_1,\ldots,L_d$. It can be nonzero only if all $d$ entries are nonzero for at least one sequence. We count such sequences from the end. There are $c_{d-1}$ choices for $v_{d-1}$, then fewer than $2^{b_{d-1}+1}$ choices for $y$, then fewer than $2^{a_{d-1}+1}$ choices for $v_{d-2}$, and so on, down to fewer than $2^{a_1+1}$ choices for $x$. Therefore
\[
\nnz(M_g)\le c_{d-1}\,2^{b_{d-1}+1}\prod_{t=1}^{d-1}2^{a_t+1}.
\]
On the other hand, the rows of $L_t$ that belong to the $c_t$ selected nodes contain at least $2^{a_t}$ nonzero entries each, so $c_t2^{a_t}\le s_t$ for $1\le t\le d-1$; likewise $c_{d-1}2^{b_{d-1}}\le s_d$, by counting in the columns of $L_d$. Multiplying the two displays gives
\[
\nnz(M_g)\,\rk(M_g)^{d-1}\le2^d\,\bigl(c_{d-1}2^{b_{d-1}}\bigr)\prod_{t=1}^{d-1}\bigl(c_t2^{a_t}\bigr)\le2^d\,s_d\prod_{t=1}^{d-1}s_t.\qedhere
\]
\end{proof}

The number $c_{d-1}$ is used twice, once for a rank and once for the support. This is why the support comes with the exponent $1$ and the rank with the exponent $d-1$.

\begin{proof}[Proof of Fact~\ref{fact:lower-price}\textup{(e)} from items~\textup{(a)} and~\textup{(d)}]
For $d=1$ there is nothing to prove, so let $d\ge2$. The second inequality in~\eqref{eq:lower-circuit} is the inequality between the geometric and the arithmetic mean. For the first, put $s_i\coloneqq\nnz(L_i)$ and $s\coloneqq\max_is_i$. If some $s_i$ is zero, then $M=0$ and $\Phid{d}(M)=0$. Otherwise let $r\ge1$ be an integer. By the mixed-product property,
\[
M^{\otimes r}=L_d^{\otimes r}\cdots L_1^{\otimes r}
\]
is a depth-$d$ circuit whose $i$-th layer has $s_i^r$ nonzero entries. By Lemma~\ref{lem:lower-group}, $M^{\otimes r}$ is a sum of at most $(1+r\log s)^{2(d-1)}$ matrices $T$ with $\nnz(T)\rk(T)^{d-1}\le2^d(s_1\cdots s_d)^r$. By multiplicativity, by subadditivity, and by item~(d),
\[
\Phid{d}(M)^r=\Phid{d}\bigl(M^{\otimes r}\bigr)\le\sum_T\Phid{d}(T)\le\sum_T\bigl(\nnz(T)\rk(T)^{d-1}\bigr)^{1/d}\le2\,(1+r\log s)^{2(d-1)}\,(s_1\cdots s_d)^{r/d}.
\]
Taking $r$-th roots and letting $r\to\infty$ gives $\Phid{d}(M)\le(s_1\cdots s_d)^{1/d}$.
\end{proof}

\subsection{The Walsh--Hadamard transform}\label{sec:lower-wh}

\begin{theorem}[{Obuchi~\cite[Section~4]{Obu26}}]\label{thm:lower-wh}
Let $n,d\ge1$ and $N=2^n$. Every depth-$d$ circuit $H_n=L_d\cdots L_1$ over a field of characteristic other than~$2$, or over the integers, satisfies
\[
\frac1d\sum_{i=1}^{d}\nnz(L_i)\ \ge\ \Bigl(\prod_{i=1}^{d}\nnz(L_i)\Bigr)^{1/d}\ \ge\ N^{\Ed{d}}.
\]
In particular, $\Sd{d}(H_n)\ge d\,N^{\Ed{d}}$ over the integers and over every field of characteristic other than~$2$.
\end{theorem}

\begin{proof}[Proof of Theorem~\ref{thm:lower-wh}]
A circuit over the integers is a circuit over $\bbQ$, and a circuit over a field $\bbF$ is a circuit over $\overline{\bbF}$. So let $K$ be an algebraically closed field of characteristic other than~$2$. The maps $Y\mapsto(-1)^{\abs{X\cap Y}}$, for $X\subseteq[n]$, are the $2^n$ characters of the group of subsets of $[n]$ under symmetric difference with values in $K$, and they are distinct because $-1\ne1$. Hence $H_n$ is the character table of a group of order $N$, and $N$ is invertible in $K$. By Fact~\ref{fact:lower-price}(c), $\Phid{d}(H_n)=N^{\Ed{d}}$, and the claim is~\eqref{eq:lower-circuit}.
\end{proof}

\begin{remark}\label{rem:lower-wh}
For $d\ge2$ the assumption on the characteristic is necessary. In characteristic~$2$ the matrix $H_n$ is the all-ones matrix $\bfone\bfone^{\tp}$, which has a depth-$2$ circuit with $2N$ wires.

For $d=1$ the theorem says that $H_n$ has $N^2$ nonzero entries. For $d\ge2$ it exceeds the trivial bound $dN$ of Lemma~\ref{lem:prelim-ops}(g) by the factor $N^{\Ed{d}-1}$. Since $d-1\le\sqrt{1+(d-1)^2}\le d$, we have for all $d\ge1$
\begin{equation}\label{eq:lower-Ed}
\Ed{d}-1=\frac{1}{d\bigl(\sqrt{1+(d-1)^2}+d-1\bigr)}\ \ge\ \frac1{d(2d-1)}\ >\ \frac1{2d^2},
\end{equation}
and $\Ed{d}-1\le1/(2d(d-1))\le1/d^2$ for $d\ge2$. The factor thus lies between $2^{n/(2d^2)}$ and $2^{n/d^2}$: it is unbounded as long as $d=o(\sqrt n)$ and bounded for $d\ge\sqrt n$, which is where the regime of Appendix~\ref{sec:sqrt} begins. Two consequences for the depth of circuits of nearly linear size and for the size of circuits of arbitrary depth, drawn in~\cite[Section~4]{Obu26}, are derived at the beginning of that appendix.

As for the history, the case $d=2$, that is, $\Sd{2}(H_n)\ge2N^{(1+\sqrt2)/2}$, appeared in~\cite{Xin26} and in~\cite[Theorem~4.5]{Tom26}. For general $d$, bounds that are weaker by a factor polylogarithmic in the size are~\cite[Proposition~D]{Obu26} and~\cite[Theorem~4.10]{Tom26}; the form without this factor is the corollary to Proposition~D in~\cite[Section~4]{Obu26}.
\end{remark}

\paragraph{The two ranges of depth.}
We complete the proofs of Theorems~\ref{thm:v2-walsh} and~\ref{thm:v2-fourier}. Write $M$ for a complex character table of order $N\ge2$ and $n=\log N$. These lower bounds also apply to $H_n$ over any characteristic-zero field. Indeed the coefficients of a given circuit generate a finitely generated extension of $\bbQ$. Embed it in $\bbC$ by sending a transcendence basis to algebraically independent complex numbers and extending over the remaining finite algebraic extension. This preserves all nonzero entries.

\emph{Case 1, $1\le d\le\sqrt n$.}
Fact~\ref{fact:lower-price}(c) and~\eqref{eq:lower-circuit} give the lower bound of Obuchi~\cite{Obu26,Met26}. Together with~\eqref{eq:lower-Ed}, it gives
\[
  \Sd{d}(M)\ge dN^{\Ed{d}}\ge dN^{1+1/(2d^2)}.
\]
For the upper bound, equation~\eqref{eq:v2-all-depth} and Section~\ref{sec:v2-fourier} give $C dN^{1+C/d^2}$ for an absolute $C\ge1$. Since $n/d^2\ge1$, the factor $C$ is at most $N^{(\log C)/d^2}$. This proves the first line of each theorem.

\emph{Case 2, $d>\sqrt n$.}
Every layer has at least $N$ nonzero rows by rank. A row with $k\ge1$ nonzero entries can be computed using $k-1$ binary linear gates, with single-input scalings absorbed into later gates or output scalings. If layer $i$ has $s_i$ wires and $r_i$ nonzero rows, the entire circuit therefore takes at most
\[
 \sum_{i=1}^d(s_i-r_i)\le\sum_{i=1}^d s_i-dN
\]
binary gates. The lower bound of~\cite[Theorem~1.1]{OpenAI26fourier} implies $\Sd{d}(M)-dN=\Omega(N\sqrt n)$.

For the converse let $d_0=\lfloor\sqrt n\rfloor$. The first case gives $\Sd{d_0}(M)=O(N\sqrt n)$, since $1\le n/d_0^2<4$. Pad by $d-d_0$ identity layers. The number of extra wires above the rank bound satisfies
\[
 \Sd{d}(M)-dN\le \Sd{d_0}(M)-d_0N=O(N\sqrt n).
\]
Thus increasing the depth beyond this point cannot reduce the order of the excess.

\subsection{One \texorpdfstring{$01$}{01} matrix for all fields}\label{sec:lower-explicit}

The matrix $\Zm$ has a zero entry. For such a matrix the criterion that determines the price of a character table is not available~\cite[Proposition~4.3]{Tom26}, and according to~\cite{Xin26} the price of $\Zm$ is in fact strictly below the ceiling $2^{\Ed{d}}$ for every $d\ge2$. A lower bound for $\Zm^{\otimes n}$ therefore needs a detour. The detour is the identity
\begin{equation}\label{eq:lower-sandwich}
\Zm\,\diag(1,t)\,\Zm^{\tp}=\begin{pmatrix}1&1\\1&1+t\end{pmatrix},
\end{equation}
which makes an invertible matrix without zero entries out of two copies of $\Zm$ and a diagonal matrix, as soon as $t\notin\{0,-1\}$. A diagonal matrix is free in a circuit. A circuit for $\Zm^{\otimes n}$, followed by its transpose, is therefore a circuit of twice the depth for a matrix of the largest possible price.

This idea is not new. Tomar factors the matrices $\left(\begin{smallmatrix}1&1\\1&\varphi\end{smallmatrix}\right)^{\otimes k}$ through two copies of the disjointness matrix and a diagonal matrix, and obtains the bound $N^{\Ed{2d}-o(1)}$ for depth-$d$ circuits for the disjointness matrix and for $\Zm^{\otimes k}$ over every field~\cite[Lemma~4.11 and Theorem~4.12]{Tom26}. Read in the other direction, the same sandwich gives upper bounds in~\cite[proof of Corollary~5.3]{AL25}. We add two things. The inequality~\eqref{eq:lower-circuit} has no logarithmic factor, so the bound holds as stated for all $n$ and $d$. And the order need not be a power of two: we fill the largest power-of-two block up to order $q$ with an identity block. This block may occupy almost half of the order. It is not wasted, because the price is additive over direct sums, so that the block contributes its full dimension; the inequality between the weighted arithmetic and geometric means does the rest.

\begin{theorem}[one $01$ matrix for all fields]\label{thm:lower-explicit}
Let $q\ge2$, put $k\coloneqq\lfloor\log q\rfloor$ and $m\coloneqq2^k$, and let
\[
B_q\coloneqq\Zm^{\otimes k}\oplus I_{q-m}.
\]
This is a $01$ matrix of order $q$. It is lower triangular with ones on the diagonal when $\{0,1\}^k$ is ordered lexicographically, and hence it is invertible over every field. Let $\bbF$ be a field, let $n,d\ge1$, and put $N=q^n$. Every depth-$d$ circuit $B_q^{\otimes n}=L_d\cdots L_1$ over $\bbF$ satisfies
\[
\frac1d\sum_{i=1}^{d}\nnz(L_i)\ \ge\ \Bigl(\prod_{i=1}^{d}\nnz(L_i)\Bigr)^{1/d}\ \ge\ \bigl(m^{\Ed{2d}}+q-m\bigr)^n\ \ge\ N^{1+1/(32d^2)}.
\]
In particular, $\Sd{d}(B_q^{\otimes n})\ge d\,N^{1+1/(32d^2)}$ over every field, and $\Sd{d}(\Zm^{\otimes n})\ge d\,N^{\Ed{2d}}$ for $N=2^n$.
\end{theorem}

\begin{proof}[Proof of Theorem~\ref{thm:lower-explicit}]
Let $K\coloneqq\overline{\bbF}$, and choose $t\in K\setminus\{0,-1\}$. In characteristic other than~$2$ one may take $t=-2$; in characteristic~$2$ the element $t$ lies outside the prime field. Put
\[
D\coloneqq\diag(1,t)^{\otimes k}\oplus I_{q-m},\qquad T\coloneqq B_q\,D\,B_q^{\tp}=\begin{pmatrix}1&1\\1&1+t\end{pmatrix}^{\otimes k}\oplus I_{q-m},
\]
where the last equality is~\eqref{eq:lower-sandwich}. The $2\times2$ matrix on the right has determinant $t\ne0$ and no zero entry, so its price at depth $2d$ is $2^{\Ed{2d}}$ by Fact~\ref{fact:lower-price}(c), and the price of $I_{q-m}$ is $q-m$. By Fact~\ref{fact:lower-price}(a),
\begin{equation}\label{eq:lower-price-T}
\Phid{2d}(T)=m^{\Ed{2d}}+q-m.
\end{equation}

Now let $B_q^{\otimes n}=L_d\cdots L_1$ be a circuit over $\bbF$, and put $s_i\coloneqq\nnz(L_i)$. By the mixed-product property,
\[
T^{\otimes n}=B_q^{\otimes n}\,D^{\otimes n}\,\bigl(B_q^{\otimes n}\bigr)^{\tp}=L_d\cdots L_2L_1\cdot\bigl(D^{\otimes n}L_1^{\tp}\bigr)\cdot L_2^{\tp}\cdots L_d^{\tp}.
\]
This is a circuit of depth $2d$ over $K$. Multiplying $L_1^{\tp}$ by the diagonal matrix $D^{\otimes n}$ creates no nonzero entries, so the product of the sizes of its $2d$ layers is at most $(s_1\cdots s_d)^2$. By~\eqref{eq:lower-circuit} at depth $2d$, Fact~\ref{fact:lower-price}(a), and~\eqref{eq:lower-price-T},
\[
\bigl(m^{\Ed{2d}}+q-m\bigr)^n=\Phid{2d}\bigl(T^{\otimes n}\bigr)\le\bigl((s_1\cdots s_d)^2\bigr)^{1/(2d)}=(s_1\cdots s_d)^{1/d}.
\]
The doubling of the depth and the doubling of the wires cancel in the geometric mean. This proves the second inequality of the theorem; the first is the inequality between the arithmetic and the geometric mean.

The third inequality is elementary. By the inequality between the weighted arithmetic and geometric means, with weights $m/q$ and $1-m/q$,
\[
m^{\Ed{2d}}+q-m=q\Bigl(\frac mq\cdot m^{\Ed{2d}-1}+\Bigl(1-\frac mq\Bigr)\cdot1\Bigr)\ \ge\ q\cdot m^{(m/q)(\Ed{2d}-1)}.
\]
We have $m\le q<2m$, hence $m/q>\frac12$. We have $\log m=\lfloor\log q\rfloor\ge\frac12\log q$, because $\log q\ge1$. And $\Ed{2d}-1\ge1/(8d^2)$ by~\eqref{eq:lower-Ed}. Therefore
\[
(m/q)\,(\Ed{2d}-1)\,\log m\ \ge\ \frac12\cdot\frac1{8d^2}\cdot\frac{\log q}{2}=\frac{\log q}{32d^2},
\]
and $m^{\Ed{2d}}+q-m\ge q^{1+1/(32d^2)}$. Finally, $B_2=\Zm$, and for $q=m=2$ the middle term of the theorem is $2^{\Ed{2d}n}$.
\end{proof}

\begin{remark}\label{rem:lower-explicit}
In characteristic other than~$2$ the choice $t=-2$ gives $T=H_k\oplus I_{q-m}$, and the proof uses only the price of a character table. In characteristic~$2$ it uses the second case of Fact~\ref{fact:lower-price}(c), which is due to Tomar. The constant $1/32$ is not optimized: it is the product of the three losses $m/q>\frac12$, $\log m\ge\frac12\log q$, and $\Ed{2d}-1\ge\frac14\cdot\frac1{2d^2}$. Since $B_q$ is a $01$ matrix and every nonzero commutative ring with unit has a homomorphism onto a field, Lemma~\ref{lem:prelim-ops}(f) extends the bound $\Sd{d}(B_q^{\otimes n})\ge d\,N^{1+1/(32d^2)}$ to all such rings.
\end{remark}

\subsection{General position in every characteristic}\label{sec:lower-generic}

The exponent $1+1/(32d^2)$ is far from the ceiling $\Ed{d}$ of Fact~\ref{fact:lower-price}(c). The ceiling is reached in every order and over every algebraically closed field, in the following sense.

\begin{proposition}[the supremum of the price]\label{prop:lower-sup}
Let $K$ be an algebraically closed field, and let $q,d\ge1$. Then
\[
\sup_{M\in K^{q\times q}}\Phid{d}(M)=q^{\Ed{d}}.
\]
The supremum is attained if the characteristic of $K$ is zero, or does not divide $q$, or equals~$2$.
\end{proposition}

If the characteristic does not divide $q$, the character table of a cyclic group attains the ceiling. The case of interest is a characteristic $p$ that divides $q$. Since the price is multiplicative, it reduces to $q=p$, and there we need a new source of matrices of large price. The proof of~\cite[Theorem~2.2]{OpenAI26fourier} for character tables shows where to look. It rests on the following criterion, which we restate in our notation.

Let $N\ge2$. For $M\in K^{N\times N}$, read the tensor $C_M$ as an operator on $K^N\otimes K^N$, from its first two legs to its last two. This is the diagonal operator
\[
C_M(e_x\otimes e_y)=M_{x,y}\;e_x\otimes e_y,
\]
which we call the \emph{phase} of $M$. A \emph{two-phase construction} with first matrix $M$ and second matrix $D$ is an operator of the form
\[
(U_3\otimes V_3)\;C_D\;(U_2\otimes V_2)\;C_M\;(U_1\otimes V_1),\qquad U_1,U_2,U_3,V_1,V_2,V_3\in K^{N\times N}.
\]
The phase of $M$ acts first, and the six local matrices are arbitrary. A \emph{weighted swap} is an operator $e_x\otimes e_y\mapsto w_{x,y}\,e_y\otimes e_x$ with $w_{x,y}\ne0$ for all $x,y$.

\begin{fact}[price forced by a swap; {\cite[Proposition~2.4]{OpenAI26fourier}, \cite[Theorem~2.6]{Tom26}}]\label{fact:lower-swap}
Let $K$ be an algebraically closed field, let $N\ge2$, and let $\calA$ be a set of nonzero $N\times N$ matrices over $K$. Let $\calT(\calA)$ be the set of all two-phase constructions whose first matrix lies in $\calA$ and whose second matrix is an arbitrary $N\times N$ matrix. Suppose that some weighted swap lies in the Zariski closure of $\calT(\calA)$ in the $N^4$-dimensional space of all operators on $K^N\otimes K^N$. Then
\[
\sup_{M\in\calA}P_M(L,W)=\bigl(L+\sqrt{L^2+W^2}\bigr)\log N\qquad\text{for all }L,W\ge0,
\]
and in particular $\sup_{M\in\calA}\Phid{d}(M)=N^{\Ed{d}}$ for every $d\ge2$.
\end{fact}

The sources state the lower bound $\sup_{M\in\calA}P_M\ge\frac12\bigl(\abs{A-A'}+\abs{B-B'}+\abs{A-B'}+\abs{B-A'}\bigr)\log N$ for arbitrary positions of the four legs. On a rectangle the right-hand side is $(L+\sqrt{L^2+W^2})\log N$, and the matching upper bound, for all $L$ and $W$, is part of~\cite[Theorem~2.2]{OpenAI26fourier}; Fact~\ref{fact:lower-price}(c) is its case $L=1/d$, $W=1-1/d$. The idea of the criterion is that a swap is as expensive as an operator on two registers can be: with its legs at the ends of two diameters of a circle, it uses the whole price that is available for carrying four legs away from the center. If two phases and free local maps compose to a swap, even only in the limit, there is no slack, and the first phase is forced to have the largest possible price at every rectangle.

For the character table $F$ of a group $G$, the hypothesis is verified in~\cite[Lemma~2.3]{OpenAI26fourier} with $\calA=\{F\}$. After a change of basis in one register, the phase of $F$ is the controlled addition $(x,y)\mapsto(x,x+y)$ on $G\times G$, and an addition followed by a subtraction in the opposite direction, $(x,y)\mapsto(x,x+y)\mapsto(-y,x+y)$, exchanges the two registers up to a sign and a controlled translation. The change of basis is the one that diagonalizes the translations of $G$. In characteristic $p$ a translation $\tau$ of $\bbZ/p\bbZ$ satisfies $(\tau-1)^p=0$ and cannot be diagonalized, so this argument has nothing to start from. We keep the two additions and give up the characters. The additions become shears of a truncated polynomial ring. A shear is the exponential of a nilpotent operator, and a nilpotent operator is a limit of diagonalizable ones. The closure in Fact~\ref{fact:lower-swap} makes this limit legitimate.

\begin{lemma}[a weighted swap in characteristic $p$]\label{lem:lower-swap}
Let $K$ be an algebraically closed field of characteristic $p>0$. For $\varepsilon\in K$ let
\[
M_\varepsilon\coloneqq\bigl(\exp_p(\varepsilon^2ab)\bigr)_{a,b=0}^{p-1}\in K^{p\times p},\qquad\text{where}\quad\exp_p(z)\coloneqq\sum_{j=0}^{p-1}\frac{z^j}{j!}.
\]
Then the weighted swap $e_a\otimes e_b\mapsto(-1)^a\,e_b\otimes e_a$ on $K^p\otimes K^p$ lies in the Zariski closure of the set of two-phase constructions whose first and second matrix both belong to $\{M_\varepsilon:\varepsilon\in K\setminus\{0\}\}$.
\end{lemma}

\begin{proof}[Proof of Lemma~\ref{lem:lower-swap}]
Let $\calP\coloneqq K[z]/(z^p)$, with the basis $1,z,\ldots,z^{p-1}$. We identify $K^p$ with $\calP$ by $e_i\mapsto z^i$, and $K^p\otimes K^p$ with $\calP\otimes\calP=K[X,Y]/(X^p,Y^p)$ by $e_i\otimes e_j\mapsto X^iY^j$. On $\calP$ we use three operators: the multiplication $\mu$ by $z$, the derivative $\partial$, and the operator $\nu$ with $\nu(z^i)=iz^i$. The derivative is well defined on $\calP$ because $\partial(z^p)=pz^{p-1}=0$. In the monomial basis, $\mu$ is strictly lower triangular, $\partial$ is strictly upper triangular, and $\nu=\diag(0,1,\ldots,p-1)$. For an operator $\Theta$ on $\calP\otimes\calP$ put $\sfE(\Theta)\coloneqq\sum_{j=0}^{p-1}\Theta^j/j!$; the denominators are invertible in $K$.

\paragraph{Two shears.}
Since $(X\pm Y)^p=X^p\pm Y^p$ in characteristic $p$, the substitutions
\[
\sigma_1\colon f(X,Y)\mapsto f(X,\,X+Y),\qquad\sigma_2\colon f(X,Y)\mapsto f(X-Y,\,Y)
\]
map the ideal $(X^p,Y^p)$ into itself and define endomorphisms of the $K$-algebra $\calP\otimes\calP$. Both are truncated exponentials. Indeed, $(\mu\otimes\partial)^j=\mu^j\otimes\partial^j$ maps $X^aY^b$ to $j!\binom bjX^{a+j}Y^{b-j}$, and $(\partial\otimes(-\mu))^j$ maps it to $j!\binom aj(-1)^jX^{a-j}Y^{b+j}$. By the binomial theorem,
\[
\sfE(\mu\otimes\partial)\bigl(X^aY^b\bigr)=X^a(X+Y)^b,\qquad\sfE\bigl(\partial\otimes(-\mu)\bigr)\bigl(X^aY^b\bigr)=(X-Y)^aY^b,
\]
that is, $\sfE(\mu\otimes\partial)=\sigma_1$ and $\sfE(\partial\otimes(-\mu))=\sigma_2$.

\paragraph{A shear is a limit of phases.}
For $\varepsilon\in K$ put
\[
\Sigma_1(\varepsilon)\coloneqq\sfE\bigl((\mu+\varepsilon\nu)\otimes(\partial+\varepsilon\nu)\bigr),\qquad\Sigma_2(\varepsilon)\coloneqq\sfE\bigl((\partial+\varepsilon\nu)\otimes(-\mu+\varepsilon\nu)\bigr).
\]
The entries of these operators are polynomials in $\varepsilon$, and $\Sigma_1(0)=\sigma_1$, $\Sigma_2(0)=\sigma_2$. Let $\varepsilon\ne0$. Each of the operators $\mu+\varepsilon\nu$, $\partial+\varepsilon\nu$, and $-\mu+\varepsilon\nu$ is triangular with the diagonal entries $0,\varepsilon,2\varepsilon,\ldots,(p-1)\varepsilon$, which are $p$ distinct elements of $K$. Hence there are invertible matrices $S,S',T$, depending on $\varepsilon$, with
\[
\mu+\varepsilon\nu=S\Lambda S^{-1},\qquad-\mu+\varepsilon\nu=S'\Lambda S'^{-1},\qquad\partial+\varepsilon\nu=T\Lambda T^{-1},\qquad\Lambda\coloneqq\varepsilon\,\nu.
\]
Then $(\mu+\varepsilon\nu)\otimes(\partial+\varepsilon\nu)=(S\otimes T)(\Lambda\otimes\Lambda)(S\otimes T)^{-1}$, and $\Lambda\otimes\Lambda$ is diagonal with the entry $\varepsilon^2ab$ at $e_a\otimes e_b$. Applying $\sfE$ gives
\[
\Sigma_1(\varepsilon)=(S\otimes T)\;C_{M_\varepsilon}\;(S\otimes T)^{-1},\qquad\text{and likewise}\qquad\Sigma_2(\varepsilon)=(T\otimes S')\;C_{M_\varepsilon}\;(T\otimes S')^{-1}.
\]
So each perturbed shear is one phase of $M_\varepsilon$ between two local changes of basis. The matrix $M_\varepsilon$ is not zero, since its row $a=0$ consists of ones.

\paragraph{The composite, and a scaling.}
For $t\in K\setminus\{0\}$ let $\rho_t$ and $\tau_t$ be the substitutions $Y\mapsto t^{-1}Y$ and $X\mapsto tX$. They are local: $\rho_t=I\otimes\diag(1,t^{-1},\ldots,t^{-(p-1)})$ and $\tau_t=\diag(1,t,\ldots,t^{p-1})\otimes I$. Put
\[
\Psi_{t,\varepsilon}\coloneqq\tau_t\;\Sigma_2(\varepsilon)\;\Sigma_1(\varepsilon)\;\rho_t.
\]
For $\varepsilon\ne0$, the previous paragraph shows that
\[
\Psi_{t,\varepsilon}=\bigl(\tau_t(T\otimes S')\bigr)\;C_{M_\varepsilon}\;\bigl(T^{-1}S\otimes S'^{-1}T\bigr)\;C_{M_\varepsilon}\;\bigl((S\otimes T)^{-1}\rho_t\bigr)
\]
is a two-phase construction with first and second matrix $M_\varepsilon$. For $\varepsilon=0$, the operator $\Psi_{t,0}=\tau_t\sigma_2\sigma_1\rho_t$ is a composite of substitutions, hence itself the substitution given by the images of $X$ and $Y$. Applying $\rho_t$, $\sigma_1$, $\sigma_2$, $\tau_t$ in this order,
\[
X\mapsto X\mapsto X\mapsto X-Y\mapsto tX-Y,\qquad Y\mapsto t^{-1}Y\mapsto t^{-1}(X+Y)\mapsto t^{-1}X\mapsto X.
\]
Thus $\Psi_{t,0}(X^aY^b)=(tX-Y)^aX^b$. The entries of $\Psi_{t,0}$ are therefore polynomials in $t$, and at $t=0$ they define the operator
\[
\Psi_0\colon X^aY^b\mapsto(-Y)^aX^b=(-1)^aX^bY^a,
\]
which is the weighted swap of the statement. Without the scaling, the composite $\sigma_2\sigma_1$ sends $X^aY^b$ to $(X-Y)^aX^b$, a swap with a correction; the scaling gives the correction a positive power of $t$.

\paragraph{The closure.}
Let $f$ be a polynomial function on the space of operators on $K^p\otimes K^p$ that vanishes on all two-phase constructions whose matrices belong to $\{M_\varepsilon:\varepsilon\ne0\}$. For fixed $t\ne0$, the polynomial $\varepsilon\mapsto f(\Psi_{t,\varepsilon})$ vanishes for all $\varepsilon\ne0$. Since $K$ is infinite, it vanishes at $\varepsilon=0$ as well, so $f(\Psi_{t,0})=0$ for every $t\ne0$. Now $t\mapsto f(\Psi_{t,0})$ is a polynomial that vanishes for all $t\ne0$, and hence $f(\Psi_0)=0$.
\end{proof}

For $p=2$ the matrices of the lemma are $M_\varepsilon=\left(\begin{smallmatrix}1&1\\1&1+\varepsilon^2\end{smallmatrix}\right)$, and the lemma is a variant of~\cite[Proposition~4.1]{Tom26}, where a weighted swap is obtained from two phases of one fixed matrix of this form. As a check, we also verified the identities of the proof by exact computation over $\bbF_p[\varepsilon]$ for $p\in\{2,3,5,7\}$.

\begin{proof}[Proof of Proposition~\ref{prop:lower-sup}]
For $d=1$ the all-ones matrix has $q^2=q^{\Ed{1}}$ nonzero entries. Let $d\ge2$. The upper bound is Fact~\ref{fact:lower-price}(c).

Suppose first that the characteristic of $K$ is zero or does not divide $q$. Then $K$ contains a primitive $q$-th root of unity $\omega$, and $F_q\coloneqq(\omega^{xy})_{x,y\in\bbZ/q\bbZ}$ is the character table of the cyclic group of order $q$. By Fact~\ref{fact:lower-price}(c), $\Phid{d}(F_q)=q^{\Ed{d}}$.

Now let the characteristic be a prime $p$ that divides $q$, and write $q=p^ar$ with $p\nmid r$. By Lemma~\ref{lem:lower-swap}, the hypothesis of Fact~\ref{fact:lower-swap} holds for $N=p$ and $\calA=\{M_\varepsilon:\varepsilon\in K\setminus\{0\}\}$. Hence for every $\delta>0$ there is a matrix $M=M_\varepsilon$ with $\Phid{d}(M)\ge p^{\Ed{d}}-\delta$. By Fact~\ref{fact:lower-price}(a) and the previous case,
\[
\Phid{d}\bigl(M^{\otimes a}\otimes F_r\bigr)=\Phid{d}(M)^a\,r^{\Ed{d}}\ge\bigl(p^{\Ed{d}}-\delta\bigr)^a\,r^{\Ed{d}},
\]
and the right-hand side tends to $q^{\Ed{d}}$ as $\delta\to0$. If $p=2$, the matrix $M=\left(\begin{smallmatrix}1&1\\1&\varphi\end{smallmatrix}\right)$ with $\varphi\in K\setminus\{0,1\}$ has price $2^{\Ed{d}}$ by Fact~\ref{fact:lower-price}(c), and the supremum is attained.
\end{proof}

We do not know whether the supremum is attained when the characteristic is an odd prime that divides $q$ and the field is countable; for uncountable fields see the end of Remark~\ref{rem:lower-open}.

\paragraph{From the supremum to general position.}
Proposition~\ref{prop:lower-sup} produces matrices whose price is close to the ceiling, but it does not say which matrices these are. For a lower bound on circuits this is not needed. If the entries of $A$ are algebraically independent, every translate $A+\Gamma$ by a matrix $\Gamma$ of constants has the same circuits as $A$, up to an automorphism of the field. The translates are dense. The matrices of large price form a nonempty open set, because the sublevel sets are closed, and so one of the translates has large price.

\begin{theorem}[general position]\label{thm:lower-generic}
Let $K_0$ be a field, let $q\ge1$, and let $A$ be a $q\times q$ matrix over an extension field of $K_0$ whose $q^2$ entries are algebraically independent over $K_0$. Let $n,d\ge1$ and $N=q^n$. Every depth-$d$ circuit $A^{\otimes n}=L_d\cdots L_1$ with coefficients in a field that contains $K_0$ and the entries of $A$ satisfies
\[
\frac1d\sum_{i=1}^{d}\nnz(L_i)\ \ge\ \Bigl(\prod_{i=1}^{d}\nnz(L_i)\Bigr)^{1/d}\ \ge\ N^{\Ed{d}}.
\]
In particular, $\Sd{d}(A^{\otimes n})\ge d\,N^{\Ed{d}}$, even if the coefficients of the circuit are taken from the algebraic closure of $K_0(A)$.
\end{theorem}

\begin{proof}[Proof of Theorem~\ref{thm:lower-generic}]
Let the circuit have coefficients in a field $\bbK\supseteq K_0(A)$, let $K$ be an algebraic closure of $\bbK$, and let $K_0'\subseteq K$ be the set of elements of $K$ that are algebraic over $K_0$. Then $K_0'$ is an algebraically closed field, in particular it is infinite, and the entries $a_{i,j}$ of $A$ are algebraically independent over $K_0'$, because $K_0'$ is algebraic over $K_0$. Extend the set of these entries to a transcendence basis $\calB$ of $K$ over $K_0'$. Then $K$ is an algebraic closure of the purely transcendental extension $K_1\coloneqq K_0'(\calB)$.

\emph{Translations preserve the number of wires.} Let $\Gamma=(\gamma_{i,j})\in K_0'^{\,q\times q}$. The substitution that maps $a_{i,j}$ to $a_{i,j}+\gamma_{i,j}$ and fixes the other elements of $\calB$ is an automorphism of the polynomial ring $K_0'[\calB]$; its inverse subtracts the $\gamma_{i,j}$. It extends to an automorphism of the field of fractions $K_1$, and then to an automorphism $\theta_\Gamma$ of the algebraic closure $K$ of $K_1$. We have $\theta_\Gamma(A)=A+\Gamma$. Applying $\theta_\Gamma$ to every entry of every layer turns the circuit $A^{\otimes n}=L_d\cdots L_1$ into a circuit $(A+\Gamma)^{\otimes n}=\theta_\Gamma(L_d)\cdots\theta_\Gamma(L_1)$ over $K$ with $\nnz(\theta_\Gamma(L_i))=\nnz(L_i)$. By~\eqref{eq:lower-circuit} and Fact~\ref{fact:lower-price}(a),
\begin{equation}\label{eq:lower-translate}
\Bigl(\prod_{i=1}^{d}\nnz(L_i)\Bigr)^{1/d}\ \ge\ \Phid{d}\bigl((A+\Gamma)^{\otimes n}\bigr)=\Phid{d}(A+\Gamma)^n\qquad\text{for every }\Gamma\in K_0'^{\,q\times q}.
\end{equation}

\emph{The translates are dense.} Let $f$ be a polynomial in $q^2$ variables over $K$ that vanishes at all matrices $A+\Gamma$ with $\Gamma\in K_0'^{\,q\times q}$. Then the polynomial $f(A+\Gamma)$ in the entries of $\Gamma$ vanishes on $K_0'^{\,q^2}$. Since $K_0'$ is infinite, it is the zero polynomial, and so is $f$. Hence the translates $A+\Gamma$ form a Zariski dense subset of $K^{q\times q}$.

\emph{Conclusion.} Let $\varsigma$ be the supremum of $\Phid{d}(A+\Gamma)$ over all $\Gamma\in K_0'^{\,q\times q}$. By Fact~\ref{fact:lower-price}(b), the set of all $M\in K^{q\times q}$ with $\Phid{d}(M)\le\varsigma$ is Zariski closed. It contains a dense set, so it is all of $K^{q\times q}$, and $\varsigma=q^{\Ed{d}}$ by Proposition~\ref{prop:lower-sup}. Taking the supremum over $\Gamma$ in~\eqref{eq:lower-translate} gives the claim.
\end{proof}

The proof obtains the lower bound by taking the supremum over the translates in~\eqref{eq:lower-translate}. The next remark gives the corresponding statements for matrices over an algebraically closed field; its distinction between the two orders of quantifiers is used in Appendix~\ref{sec:large}.

\begin{remark}[open sets]\label{rem:lower-open}
Let $K$ be an algebraically closed field, and let $q,d\ge2$. For a real number $e<\Ed{d}$ let $\calU_e$ be the set of all $M\in K^{q\times q}$ with $\Phid{d}(M)>q^e$. This set is Zariski open by Fact~\ref{fact:lower-price}(b) and nonempty by Proposition~\ref{prop:lower-sup}. By~\eqref{eq:lower-circuit}, every $M\in\calU_e$ satisfies
\[
\Sd{d}(M^{\otimes n})\ge d\,\Phid{d}(M)^n>d\,N^{e}\qquad\text{for all }n\ge1\text{ simultaneously},\quad N=q^n.
\]
So for every $e<\Ed{d}$, a nonempty open set of matrices, depending on $e$, has the exponent $e$ for all $n$ at once. For fixed $n$ and $d$, a nonempty open set has the exponent $\Ed{d}$ itself. Indeed, $\Sd{d}(M^{\otimes n})$ is an integer and $\lceil dN^{\Ed{d}}\rceil-1<dN^{\Ed{d}}$, so we may choose $e<\Ed{d}$ with $dN^{e}\ge\lceil dN^{\Ed{d}}\rceil-1$, and then every $M\in\calU_e$ satisfies $\Sd{d}(M^{\otimes n})\ge\lceil dN^{\Ed{d}}\rceil$. This open set depends on $n$ and $d$. We do not know whether one nonempty open set gives the exponent $\Ed{d}$ for all $n$. Finally, over an uncountable algebraically closed field the supremum of Proposition~\ref{prop:lower-sup} is attained in every characteristic. It suffices to consider the matrices $M_\varepsilon$ of Lemma~\ref{lem:lower-swap}, of order $p$ in characteristic $p$. For a real number $c<p^{\Ed{d}}$, the set of all $\varepsilon\in K$ with $\Phid{d}(M_\varepsilon)\le c$ is Zariski closed in the line $K$ by Fact~\ref{fact:lower-price}(b), and it is not the whole line by Lemma~\ref{lem:lower-swap} and Fact~\ref{fact:lower-swap}; hence it is finite. Taking $c=p^{\Ed{d}}-1/j$ for $j\ge1$ and all $d\ge2$, we see that all but countably many $\varepsilon$ satisfy $\Phid{d}(M_\varepsilon)=p^{\Ed{d}}$ for every $d$, and for such an $\varepsilon$ the matrix $M_\varepsilon^{\otimes a}\otimes F_r$ of the proof of Proposition~\ref{prop:lower-sup} attains the supremum.
\end{remark}

\subsection{The worst-case exponent}\label{sec:lower-limit}

We can now prove~\eqref{eq:main-limit}. Recall from Section~\ref{sec:intro} that the limit in the following statement exists for every nonzero square matrix $A$, by Lemma~\ref{lem:prelim-ops}(d) and Fekete's lemma.

\begin{corollary}\label{cor:lower-limit}
Let $\bbF$ be a field, let $q\ge2$ and $d\ge1$, and let $C$ be the constant of~\eqref{eq:main-upper}. Then
\[
1+\frac1{32d^2}\ \le\ \sup_{0\ne A\in\bbF^{q\times q}}\ \lim_{n\to\infty}\frac{\log\Sd{d}(A^{\otimes n})}{n\log q}\ \le\ 1+\frac C{d^2}.
\]
If $\bbF$ is infinite, the supremum is at least $\Ed{d}$. In particular,~\eqref{eq:main-limit} holds.
\end{corollary}

\begin{proof}[Proof of Corollary~\ref{cor:lower-limit}]
For the upper bound, let $A\in\bbF^{q\times q}$ be nonzero. By~\eqref{eq:main-upper} with $A_1=\cdots=A_n=A$,
\[
\log\Sd{d}(A^{\otimes n})\le C\log(dq)+\Bigl(1+\frac C{d^2}\Bigr)n\log q,
\]
and it remains to divide by $n\log q$ and to let $n\to\infty$. For the lower bound, take $A=B_q$, which is a matrix over every field. By Theorem~\ref{thm:lower-explicit}, $\log\Sd{d}(B_q^{\otimes n})\ge(1+1/(32d^2))\,n\log q$ for every $n$.

Let $\bbF$ be infinite, let $d\ge2$, and let $e<\Ed{d}$. Then $\bbF^{q\times q}$ is Zariski dense in $K^{q\times q}$ for $K=\overline{\bbF}$, so it meets the nonempty open set $\calU_e$ of Remark~\ref{rem:lower-open} in some matrix $A$. A circuit over $\bbF$ is a circuit over $K$, hence $\Sd{d}(A^{\otimes n};\bbF)\ge d\,q^{en}$ for all $n$, and the limit for $A$ is at least $e$. Now let $e\to\Ed{d}$. For $d=1$ the all-ones matrix has limit $2=\Ed{1}$.
\end{proof}

Thus the worst-case exponent of a Kronecker power in depth $d$ lies between $\Ed{d}$ and $1+C/d^2$ over every infinite field, and between $1+1/(32d^2)$ and $1+C/d^2$ over every field. By Fact~\ref{fact:lower-price}(c), the price cannot give more than $\Ed{d}$.
% ---- end sec/05-lower ----
% ---- begin sec/06-depth2 ----
\section{The Walsh--Hadamard Transform in Depth Two}\label{sec:depth2}

In depth two the question is how to write the matrix with entries
\[
H_n[X,Y]=(-1)^{\abs{X\cap Y}},\qquad X,Y\subseteq[n],
\]
as a product of two sparse matrices. This section proves Theorem~\ref{thm:main-depth2} in a sharper form: the asymptotic degree exponent of the Walsh--Hadamard seed over the integers is at most an explicit number $\gamma=0.37785766\ldots$, and its size exponent is at most $1+\gamma$ (Theorem~\ref{thm:d2-main}). The section does not depend on Sections~\ref{sec:walsh}--\ref{sec:lower}. It uses the depth-two theory of~\cite{Ye26np}, of which we recall what is needed.

\paragraph{Earlier bounds.}
Over every field, Alman~\cite[Theorem~1.1]{Alm21} gave depth-two circuits for $H_n$ of size $O(N^{1+(1-\varepsilon)/2})$ with $\varepsilon>0.04816$, that is, of size $O(N^{1.47592})$. Alman, Guan, and Padaki~\cite[Theorem~5.5]{AGP23} improved the exponent to $\frac16\log\bigl(64(1+\sqrt{28})\bigr)=1.4422341\ldots$, the case $k=6$ of their theorem, which they state as $O(N^{1.443})$. For a matrix that is fixed by a group of row and column permutations with nonzero scalings, acting transitively on each side, such as $H_n$, the degree uniformization of Alman and Li~\cite[Theorem~6.3]{AL25} shows that the size exponent is one plus the exponent of the maximum degree, and~\cite[Corollary~6.2]{AL25} records the resulting degree exponent $0.443$. Very recently, Iizumi~\cite[Theorem~2]{Iiz26} constructed integer circuits with size exponent $1+\dtgI$ and degree exponent $\dtgI$, where
\[
\dtgI\coloneqq\frac{1}{2\log(1+\sqrt2)},\qquad1+\dtgI=1.39321985\ldots.
\]
In the other direction, $\Sd{2}(H_n)\ge2N^{(1+\sqrt2)/2}$ by Theorem~\ref{thm:lower-wh}, and $(1+\sqrt2)/2=1.2071\ldots$. Whether this lower bound is attained is~\cite[Question~10.13]{Ye26np}, which was asked when the best upper bound was $1.443$. Theorem~\ref{thm:d2-main} narrows the interval for the exponent to $[1.2071,1.3779]$, and the question remains open.

\paragraph{Two ideas.}
One expansion into subsets explains both of the last two exponents. Since $(-1)^{xy}=1-2xy$ for $x,y\in\{0,1\}$, the entry $(-1)^{\abs{X\cap Y}}$ is the sum of the numbers $(-2)^{\abs U}$ over the common subsets $U$ of $X$ and $Y$. A circuit with one middle gate for every $U$ lets the row $X$ enumerate the subsets of $X$ and the column $Y$ the subsets of $Y$.

\emph{Shrink both sides.} On the whole of $H_n$ this is useless, because a typical set has $2^{n/2}$ subsets. But the rows of weight $pn$ and the columns of weight $qn$ enumerate only $2^{pn}$ and $2^{qn}$ subsets, and the block that they form still contains a complete Walsh--Hadamard matrix $H_m$ with $m\approx(\h(p)+\h(q)-1)\,n$ (Section~\ref{sec:d2-extract}). One therefore embeds the wanted $H_m$ into a constant-weight block of a larger $H_n$, where both sides are small at the same time. With the best weights, $p=q=1-1/\sqrt2$, this gives exactly Iizumi's exponent (Section~\ref{sec:d2-dictionary}).

\emph{Share the gates.} In this circuit every subset $U$ has a middle gate of its own, although the row side only has to make sure that $U\subseteq X$. The nested covers of~\cite[Section~12.4]{Ye26np} let many subsets $U$ meet in one middle gate. They were built for exactly this inclusion test, inside the partial match problem, where $U$ carries the coefficient $(-1)^{\abs U}$ in the place of $(-2)^{\abs U}$. They can be reused without any change, because every middle gate collects subsets of one and the same size: passing from $(-1)^{\abs U}$ to $(-2)^{\abs U}$ multiplies each row of the right factor by a single power of two, and changes no support, no color, and no degree (Section~\ref{sec:d2-transfer}). The cost formula of~\cite[Proposition~12.18]{Ye26np} therefore applies to Walsh--Hadamard blocks. We evaluate it for one explicit choice of covers at two tilts (Section~\ref{sec:d2-staircase} and Appendix~\ref{app:numerics}); convexity, transposition, the two trivial circuits, and the rebalancing lemma turn the two numbers into a bound on the maximum degree (Section~\ref{sec:d2-degree}).

\subsection{Endpoints, colors, and volumes}\label{sec:d2-notation}

We use the notation of~\cite[Sections~3 and~5]{Ye26np}. A \emph{circuit} for an integer matrix $\calM\in\bbZ^{\calX\times\calY}$ is a pair $C=(\bfL_C,\bfR_C)$ of integer matrices with $\bfL_C\bfR_C=\calM$. The columns of $\bfL_C$ and the rows of $\bfR_C$ are indexed by the same finite set $\Mid(C)$ of \emph{middle gates}. We write $\degL(C)$ for the largest number of nonzero entries in a row of $\bfL_C$, and $\degR(C)$ for the largest number of nonzero entries in a column of $\bfR_C$, and we put
\[
\Dg(C)\coloneqq\max\{\degL(C),\degR(C)\},\qquad\Sz(C)\coloneqq\nnz(\bfL_C)+\nnz(\bfR_C).
\]
In the language of Section~\ref{sec:intro-model}, $C$ is the depth-$2$ circuit with $L_2=\bfL_C$ and $L_1=\bfR_C$, and $\Sz(C)$ is its size. In~\cite{Ye26np} a circuit acts on row vectors, so the row side is called the input and the column side the output; with the column vectors of Section~\ref{sec:intro-model} the two names are exchanged. We avoid both and speak of the \emph{row side} and the \emph{column side}.

Both factors are integer matrices, and their product equals the target entry by entry. This is the model $\EXACTZ$ of~\cite[Definition~3.3 and Section~10.1]{Ye26np}, the only model of this section. We write $\Dg_{\EXACTZ}(H_n)$ and $\Sz_{\EXACTZ}(H_n)$ for the minimum of $\Dg(C)$ and of $\Sz(C)$ over all circuits $C$ for $H_n$, and
\[
\Gd(H_1;\EXACTZ)\coloneqq\lim_{n\to\infty}\frac1n\log\Dg_{\EXACTZ}(H_n),\qquad\Gs(H_1;\EXACTZ)\coloneqq\lim_{n\to\infty}\frac1n\log\Sz_{\EXACTZ}(H_n).
\]
Both quantities are submultiplicative under Kronecker products, so the limits exist and are infima~\cite[Lemma~3.4]{Ye26np}; since $n=\log N$, they are exponents of $N$. A circuit for $H_n$ has $N$ rows and $N$ columns, whence
\begin{equation}\label{eq:d2-size-degree}
\Sz(C)\le N\degL(C)+N\degR(C)\le2N\,\Dg(C).
\end{equation}
A degree exponent $\gamma$ thus gives the size exponent $1+\gamma$, and $\Gs(H_1;\EXACTZ)\le1+\Gd(H_1;\EXACTZ)$.

\paragraph{Blocks.}
We identify a vector $\bfx\in\{0,1\}^n$ with the set $X$ of the positions where it is $1$, and $\{0,1\}^n$ with $\bbF_2^n$; then $\abs{X\cap Y}\equiv\ang{\bfx,\bfy}$ modulo $2$ for the standard bilinear form $\ang{\bfx,\bfy}=\sum_ix_iy_i$ on $\bbF_2^n$. For $p,q\in[0,1]$ such that $pn$ and $qn$ are integers,
\[
H_{n,p,q}\coloneqq H_n\Bigl[\tbinom{[n]}{pn},\tbinom{[n]}{qn}\Bigr]
\]
is the block of the rows of weight $pn$ and the columns of weight $qn$; it is the $(p,q)$-block of~\cite{Ye26np} for the seed $H_1$, and $H_{n,p,q}^{\tp}=H_{n,q,p}$. In this section the order of the seed is two, and the letter $q$ always denotes the weight fraction of the columns. We write $\h(p)\coloneqq-p\log p-(1-p)\log(1-p)$ for the binary entropy, with $0\log0=0$, and
\[
R(p,q)\coloneqq\h(p)+\h(q)-1.
\]
The number $R(p,q)$ will be the rate at which the block yields Walsh--Hadamard matrices.

\paragraph{Colors.}
A \emph{coloring} of a circuit $C$ is a map $\chi$ from $\Mid(C)$ into a finite set of colors, and $C_{\chi,\zeta}$ denotes the circuit that keeps all rows and columns but only the middle gates of color $\zeta$. A color is \emph{in use} if both degrees of $C_{\chi,\zeta}$ are at least $1$. Following~\cite[Definition~5.2]{Ye26np}, the \emph{colored volume} of $(C,\chi)$ at the \emph{tilt} $\tau\in[0,1]$ is
\begin{equation}\label{eq:d2-volume}
\Upsilon_{C,\chi}(\tau)\coloneqq\sum_{\zeta\text{ in use}}\degL(C_{\chi,\zeta})^{\tau}\,\degR(C_{\chi,\zeta})^{1-\tau}.
\end{equation}
The heavy burdens of the two sides may fall on different colors. Taking the geometric mean inside each color first, and the sum over the colors afterward, takes advantage of this; Section~\ref{sec:d2-degree} explains why the geometric mean is the right combination. The colored volume was introduced in~\cite[Section~3.3]{LY26}, where it is denoted $\rho_C$. It is a statistic of the endpoints and should not be confused with the rank-one volume of~\cite[Section~10.1]{Ye26np}, which is computed middle gate by middle gate. We drop $\chi$ from the notation when the coloring is fixed.

\begin{lemma}\label{lem:d2-volume}
Let $(C,\chi)$ be a colored circuit for $\calM\in\bbZ^{\calX\times\calY}$.
\begin{enumerate}
 \item \textup{(Restriction.)} For $\calX'\subseteq\calX$ and $\calY'\subseteq\calY$, keeping only the rows $\calX'$ of $\bfL_C$ and the columns $\calY'$ of $\bfR_C$ gives a colored circuit $(C',\chi)$ for $\calM[\calX',\calY']$ in which no color has a larger degree on either side. In particular, $\Upsilon_{C',\chi}(\tau)\le\Upsilon_{C,\chi}(\tau)$ for every $\tau\in[0,1]$.
 \item \textup{(Transposition.)} The pair $C^{\tp}\coloneqq(\bfR_C^{\tp},\bfL_C^{\tp})$ with the coloring $\chi$ is a colored circuit for $\calM^{\tp}$, and $\Upsilon_{C^{\tp},\chi}(\tau)=\Upsilon_{C,\chi}(1-\tau)$.
 \item \textup{(Convexity.)} If some color is in use, the function $\tau\mapsto\log\Upsilon_{C,\chi}(\tau)$ is convex on $[0,1]$.
\end{enumerate}
\end{lemma}

\begin{proof}[Proof of Lemma~\ref{lem:d2-volume}]
Restriction deletes rows of $\bfL_C$ and columns of $\bfR_C$, for each color separately, and transposition exchanges the two degrees of every color. For item~3, let $a_\zeta$ and $b_\zeta$ be the two degrees of the color $\zeta$. Then $\Upsilon_{C,\chi}(\tau)=\sum_\zeta2^{\tau\log a_\zeta+(1-\tau)\log b_\zeta}$ is a sum of exponentials of affine functions of $\tau$, and the logarithm of such a sum is convex by H\"older's inequality.
\end{proof}

\subsection{Extracting a complete Walsh--Hadamard matrix from a rectangle}\label{sec:d2-extract}

A constant-weight block is not a Walsh--Hadamard matrix, but it contains large ones. In~\cite[Proposition~10.8]{Ye26np} such a submatrix is found by an explicit encoding: triples of coordinates carry one of two rows and one of two columns of weight one, which yields $H_k$, up to a global sign and the order of the rows and columns, with $k=\lfloor\lambda n\rfloor$ and $\lambda=\min\{\frac13,p,q,\frac{1-p}{2},\frac{1-q}{2}\}$. This rate is at most $\frac13$, and at the weights that we shall use it is $\frac15$. We need the rate $R(p,q)$, which is $0.69\ldots$ there. The following lemma provides it, and it does so for arbitrary sets of rows and columns.

\begin{lemma}[extraction]\label{lem:d2-extract}
There is an absolute constant $c_0$ with the following property. Let $n\ge1$, let $\calX,\calY\subseteq\bbF_2^n$ be nonempty, and let $m$ be an integer with
\begin{equation}\label{eq:d2-extract}
1\le m\le\log\abs\calX+\log\abs\calY-n-2\log n-c_0.
\end{equation}
Then there are maps $\phi\colon\bbF_2^m\to\calX$ and $\psi\colon\bbF_2^m\to\calY$ such that $\ang{\phi(\bfs),\psi(\bft)}=\ang{\bfs,\bft}$ for all $\bfs,\bft\in\bbF_2^m$. Both maps are injective, and $H_n[\phi(\bfs),\psi(\bft)]=H_m[\bfs,\bft]$. In other words, after rows and columns are selected and reordered, $H_n[\calX,\calY]$ contains a copy of $H_m$ with $m\ge\log\abs\calX+\log\abs\calY-n-O(\log(n+1))$, whenever this bound is positive.
\end{lemma}

The idea is to find orthogonal subspaces $A\perp B$ of $\bbF_2^n$ whose cosets are all met by $\calX$ and by $\calY$, respectively. The standard bilinear form pairs $B^\perp/A$ perfectly with $A^\perp/B$, and representatives of the classes, taken inside $\calX$ and $\calY$, form the wanted submatrix. That random subspaces have the covering property is a theorem on linear hash functions.

\begin{proof}[Proof of Lemma~\ref{lem:d2-extract}]
Put $V\coloneqq\bbF_2^n$. For a subspace $A\subseteq V$ let $A^\perp\coloneqq\{\bfy\in V:\ang{\bfx,\bfy}=0\text{ for all }\bfx\in A\}$. The form is nondegenerate, so $\dim A^\perp=n-\dim A$ and $(A^\perp)^\perp=A$.

\emph{Random subspaces cover.} By the theorem of Alon, Dietzfelbinger, Miltersen, Petrank, and Tardos~\cite[Theorem~2]{ADMPT99}, in the precise form of~\cite[Theorem~7(a)]{ADMPT99}, there is an absolute constant $c\ge1$ such that for every subset $S$ of $V$ and every integer $a\ge1$ with $\abs S\ge c\,a\,2^a$, a uniformly random linear map $T\colon V\to\bbF_2^a$ satisfies $T(S)=\bbF_2^a$ with probability at least $\frac78$. (The proof in~\cite{ADMPT99} gives the constant $4\cdot(2/\epsilon)^{8/\epsilon}$ for the failure probability $\epsilon$, which is $2^{258}$ for $\epsilon=\frac18$.) The event $T(S)=\bbF_2^a$ forces $T$ to be onto, so its probability does not decrease when $T$ is conditioned to be onto. For an onto map $T$ we have $T(S)=\bbF_2^a$ if and only if $S+\ker T=V$, and the kernel of a uniformly random onto map is a uniformly random subspace of dimension $n-a$, because every such subspace is the kernel of the same number of onto maps. Hence
\begin{equation}\label{eq:d2-cover}
\Pr\bigl[S+A=V\bigr]\ge\tfrac78\qquad\text{whenever }\abs S\ge c\,a\,2^a,
\end{equation}
for a uniformly random subspace $A\subseteq V$ of dimension $n-a$.

\emph{The dimensions.} Put $c_0\coloneqq2\log c+2$ and $b\coloneqq\lfloor\log\abs\calY-\log(cn)\rfloor$, and let $a\coloneqq m+n-b$. By~\eqref{eq:d2-extract},
\[
a\le\log\abs\calX+\log\abs\calY-2\log(cn)-2-b\le\log\abs\calX-\log(cn)-1 .
\]
Moreover $b\le\log\abs\calY\le n$ and $a\le n$, so that $a\ge m\ge1$ and $b=m+n-a\ge1$. Since $a,b\le n$, we get $c\,a\,2^a\le cn\,2^a\le\abs\calX$ and $c\,b\,2^b\le\abs\calY$.

\emph{A random orthogonal pair.} Consider the pairs $(A,B)$ of subspaces of $V$ with $\dim A=n-a$, $\dim B=n-b$, and $B\subseteq A^\perp$. Such pairs exist because $\dim A^\perp=a\ge n-b$. Choose one of them uniformly at random. For a given $A$, the number of admissible $B$ is the number of subspaces of dimension $n-b$ of a space of dimension $a$; it does not depend on $A$, so $A$ is uniformly distributed among the subspaces of dimension $n-a$. The condition $B\subseteq A^\perp$ is equivalent to $A\subseteq B^\perp$, so the same holds for $B$. By~\eqref{eq:d2-cover} and the union bound, with probability at least $\frac34$,
\[
\calX+A=V\qquad\text{and}\qquad\calY+B=V.
\]
Fix a pair $(A,B)$ with these two properties.

\emph{The pairing.} We have $A\subseteq B^\perp$ and $B\subseteq A^\perp$, and both quotients $B^\perp/A$ and $A^\perp/B$ have dimension $a+b-n=m$. For $\bfx\in B^\perp$, $\bfy\in A^\perp$, $\bfa\in A$, and $\bfb\in B$,
\[
\ang{\bfx+\bfa,\bfy+\bfb}=\ang{\bfx,\bfy}+\ang{\bfa,\bfy}+\ang{\bfx,\bfb}+\ang{\bfa,\bfb}=\ang{\bfx,\bfy},
\]
so the form induces a bilinear map $(B^\perp/A)\times(A^\perp/B)\to\bbF_2$. If $\bfx\in B^\perp$ is orthogonal to all of $A^\perp$, then $\bfx\in(A^\perp)^\perp=A$; hence no nonzero class of $B^\perp/A$ pairs to zero with all of $A^\perp/B$. As the two quotients have the same dimension, the pairing is perfect. Choose a basis $e_1,\ldots,e_m$ of $B^\perp/A$ and the dual basis $f_1,\ldots,f_m$ of $A^\perp/B$.

\emph{Representatives.} Let $\bfs\in\bbF_2^m$. The class $\sum_is_ie_i$ is a coset $\bfx+A$ with $\bfx\in B^\perp$, and it is contained in $B^\perp$. Since $\calX+A=V$, this coset contains an element of $\calX$; let $\phi(\bfs)$ be such an element. In the same way, let $\psi(\bft)\in\calY$ be an element of the class $\sum_jt_jf_j$ of $A^\perp/B$. Then
\[
\ang{\phi(\bfs),\psi(\bft)}=\sum_{i,j}s_it_j\ang{e_i,f_j}=\ang{\bfs,\bft}.
\]
If $\phi(\bfs)=\phi(\bfs')$, then $\ang{\bfs-\bfs',\bft}=0$ for all $\bft$, so $\bfs=\bfs'$; likewise $\psi$ is injective. Finally, $H_n[\bfx,\bfy]=(-1)^{\ang{\bfx,\bfy}}$ gives the last claim.
\end{proof}

The realization of $H_m$ through an orthogonal pair $A\perp B$ and the dual quotients $B^\perp/A$ and $A^\perp/B$ is due to Iizumi, who shows that every pair of encodings that preserves inner products arises in this way~\cite[Proposition~3]{Iiz26}, and who also chooses the pair at random~\cite[Lemma~9]{Iiz26}. He takes Hamming balls for $\calX$ and $\calY$ and uses a covering lemma for random subspaces and balls~\cite[Lemma~8]{Iiz26}. As Iizumi observes in~\cite[Section~2]{Iiz26}, the covering theorem of~\cite[Theorem~2]{ADMPT99} applies to arbitrary sets. We use it on exact weight layers to match the nested covers in Section~\ref{sec:d2-transfer}.

\begin{corollary}[constant-weight blocks]\label{cor:d2-blocks}
Let $c_0$ be the constant of Lemma~\ref{lem:d2-extract}, let $p,q\in(0,1)$, and let $n\ge1$ be such that $pn$ and $qn$ are integers. For every integer $m$ with
\[
1\le m\le R(p,q)\,n-4\log(n+1)-c_0,
\]
the block $H_{n,p,q}$ contains $H_m$ as a submatrix, after rows and columns are selected and reordered. Consequently, every colored circuit $(C,\chi)$ for $H_{n,p,q}$ restricts to a colored circuit $(C_*,\chi)$ for $H_m$ with $\degL(C_*)\le\degL(C)$, $\degR(C_*)\le\degR(C)$, and $\Upsilon_{C_*,\chi}(\tau)\le\Upsilon_{C,\chi}(\tau)$ for every $\tau\in[0,1]$.
\end{corollary}

\begin{proof}[Proof of Corollary~\ref{cor:d2-blocks}]
The numbers of rows and of columns of the block are at least $2^{\h(p)n}/(n+1)$ and $2^{\h(q)n}/(n+1)$, so~\eqref{eq:d2-extract} holds for the given $m$, and Lemma~\ref{lem:d2-extract} applies. The statement on circuits is item~1 of Lemma~\ref{lem:d2-volume}.
\end{proof}

Thus one may take $m=R(p,q)\,n-O(\log n)$ whenever $R(p,q)>0$.

\subsection{The monomial dictionary gives Iizumi's exponent}\label{sec:d2-dictionary}

Multiplying the identities $(-1)^{x_iy_i}=1-2x_iy_i$ over the coordinates gives
\begin{equation}\label{eq:d2-monomials}
(-1)^{\abs{X\cap Y}}=\sum_{U\subseteq[n]}\bfone[U\subseteq X]\,(-2)^{\abs U}\,\bfone[U\subseteq Y].
\end{equation}
We call the sets $U$ \emph{monomials}. For a finite set $W$, let $\dtInc_W$ be the \emph{inclusion matrix} of $W$, the $0$--$1$ matrix with rows and columns indexed by the subsets of $W$ and with entries $(\dtInc_W)_{Z,U}\coloneqq\bfone[U\subseteq Z]$. Then~\eqref{eq:d2-monomials} reads
\begin{equation}\label{eq:d2-lambda}
H_n=\dtInc_{[n]}\,\Lambda\,\dtInc_{[n]}^{\tp},\qquad\Lambda\coloneqq\diag\bigl((-2)^{\abs U}\bigr)_{U\subseteq[n]}.
\end{equation}
This is M\"obius inversion on the Boolean lattice. For low-depth circuits it was used in~\cite[proof of Corollary~5.3]{AL25}, and~\eqref{eq:d2-monomials} is~\cite[equation~(2)]{Iiz26}.

In the terminology of~\cite[Section~12.4]{Ye26np}, the \emph{monomial dictionary} is the circuit with the left factor $\dtInc_{[n]}$ and the right factor $\Lambda\dtInc_{[n]}^{\tp}$. It has one middle gate for every monomial; a row $X$ is joined to the subsets of $X$, and a column $Y$ to the subsets of $Y$. Restricted to the block $H_{n,p,q}$, its two degrees are $2^{pn}$ and $2^{qn}$. Corollary~\ref{cor:d2-blocks} converts this into a statement about Walsh--Hadamard matrices.

\begin{proposition}[the exponent of~{\cite[Theorem~2]{Iiz26}}]\label{prop:d2-iizumi}
Let $p,q\in(0,1)$ with $R\coloneqq R(p,q)>0$. For every $m\ge1$ there is a circuit $C$ for $H_m$ with integer coefficients such that
\[
\degL(C)\le2^{(p/R)\,m+O(\log(m+1))},\qquad\degR(C)\le2^{(q/R)\,m+O(\log(m+1))},
\]
where the implied constants depend only on $p$ and $q$. For $p=q=1-1/\sqrt2$ both exponents are $\dtgI$; hence $\Gd(H_1;\EXACTZ)\le\dtgI$ and $\Gs(H_1;\EXACTZ)\le1+\dtgI$.
\end{proposition}

\begin{proof}[Proof of Proposition~\ref{prop:d2-iizumi}]
For an integer $n\ge1$ put $p_n\coloneqq\lceil pn\rceil/n$ and $q_n\coloneqq\lceil qn\rceil/n$. For large $n$ both stay in a compact subinterval of $(0,1)$, on which $\h$ is Lipschitz; hence $R(p_n,q_n)\,n\ge Rn-O(1)$. Hence, given $m$, there is an integer $n=m/R+O(\log(m+1))$ such that Corollary~\ref{cor:d2-blocks} applies to the block $H_{n,p_n,q_n}$ and to $m$. The restriction of the monomial dictionary to this block, restricted further to the copy of $H_m$, has degrees at most $2^{p_nn}\le2^{pn+1}$ and $2^{q_nn}\le2^{qn+1}$.

It remains to compute the exponents for $p=q=\beta\coloneqq1-1/\sqrt2$. We have $1-\beta=2^{-1/2}$ and $(1-\beta)/\beta=1+\sqrt2$, and $\h(\beta)-\beta\h'(\beta)=-\log(1-\beta)=\frac12$ because $\h'(\beta)=\log\frac{1-\beta}{\beta}$. Therefore $2\h(\beta)-1=2\beta\h'(\beta)$, and
\[
\frac{\beta}{R(\beta,\beta)}=\frac{\beta}{2\h(\beta)-1}=\frac{1}{2\h'(\beta)}=\frac{1}{2\log(1+\sqrt2)}=\dtgI .
\]
The statement on $\Gs$ follows from~\eqref{eq:d2-size-degree}.
\end{proof}

The weights $p=q=1-1/\sqrt2$ are the best choice for the maximum of the two exponents $p/R$ and $q/R$. Indeed, replacing a weight fraction above $\frac12$ by its complement leaves $R$ unchanged and lowers the degree; and for a given value $\beta\le\frac12$ of $\max\{p,q\}$ the rate $R(p,q)$ is largest when $p=q=\beta$. The derivative of $\beta\mapsto\beta/(2\h(\beta)-1)$ has the sign of $2\h(\beta)-1-2\beta\h'(\beta)=-2\log(1-\beta)-1$, which is negative before $\beta=1-1/\sqrt2$ and positive after it.

\paragraph{What Iizumi proves.}
Proposition~\ref{prop:d2-iizumi} is a short derivation of an exponent, and~\cite{Iiz26} contains considerably more. Iizumi determines the complete region of pairs of weights for which two encodings of $\bbF_2^n$ by subsets of a finite set can preserve all inner products, with a converse proved by the MacWilliams identity~\cite[Theorem~1]{Iiz26}. The region is an intersection of half-planes, and its supporting points are, in our notation, the pairs $\bigl(p/R(p,q),\,q/R(p,q)\bigr)$ with $p=z/(1+z)$ and $q=(1-z)/2$ for $0<z<1$~\cite[Section~4.2]{Iiz26}; the value $z=\sqrt2-1$ gives $p=q=1-1/\sqrt2$. His circuits have the form~\eqref{eq:d2-lambda} with a binary left factor and powers of $-2$ in the right factor, and one and the same integer circuit satisfies
\[
\Sz(C)=O\bigl(N^{1+\dtgI}(\log N)^{\dtgI}\bigr),\qquad\Dg(C)=O\bigl(N^{\dtgI}(\log N)^{3\dtgI}\bigr)
\]
\cite[Theorem~2]{Iiz26}, where our derivation only gives $N^{\dtgI}(\log N)^{O(1)}$ for the degree. In particular, $1.3932$ is a truncation of the exponent; as a bound by a power of $N$ one may write $O(N^{1.39322})$. His converse concerns the dictionary in which every monomial keeps its own gate, and he states that the exponent of unrestricted circuits remains open. He also asks which exponent is reached if one only deletes from the dictionary the gates that are not used on one of the two sides~\cite[Section~6.3]{Iiz26}. The circuits below do something else: they change the factorization of the inclusion matrix in~\eqref{eq:d2-lambda}, and they do not answer that question.

\subsection{From partial match to Walsh--Hadamard: one number per gate}\label{sec:d2-transfer}

Le~\cite{Le26pm} obtains a maximum endpoint degree exponent of at most $47/160$ for the full partial-match matrix. Here the families on the two sides consist of prescribed weight layers and their sizes enter the Walsh extraction separately.
The dictionary is wasteful on the row side. The row $X$ sends one record to every subset of $X$, although all that it has to certify is an inclusion $U\subseteq X$. The remedy is to factor the inclusion matrix further. Every factorization $\dtInc_{[n]}=\dtA\dtB$ into integer matrices gives, by~\eqref{eq:d2-lambda}, the circuit
\begin{equation}\label{eq:d2-attach}
H_n=\dtA\cdot\bigl(\dtB\,\Lambda\,\dtInc_{[n]}^{\tp}\bigr).
\end{equation}
A middle gate $\sfm$ of this circuit \emph{collects} the monomials $U$ with $\dtB_{\sfm,U}\ne0$, and the column $Y$ reaches it through the single entry $\sum_{U\subseteq Y}\dtB_{\sfm,U}(-2)^{\abs U}$. Degrees count entries and not monomials, so a gate that collects many monomials is paid for once.

\paragraph{The same problem in partial match.}
This is the situation of~\cite[Section~12.4]{Ye26np}. There the rows are binary strings $\bfx\in\{0,1\}^n$, the columns are queries $\bfy\in\{0,1,*\}^n$, and the entry is $1$ if $\bfx$ agrees with $\bfy$ at all positions where $\bfy$ is not the wildcard $*$, and $0$ otherwise. Let $Z(\bfx)$ be the set of positions where $\bfx$ is $0$. We only need the following rows and columns:
\begin{equation}\label{eq:d2-dictionary}
Z(\bfx)=X,\qquad y_i=\begin{cases}1&\text{if }i\in Y,\\ *&\text{if }i\notin Y.\end{cases}
\end{equation}
For them, $\bfx$ matches $\bfy$ if and only if $X\cap Y=\varnothing$, and the signed decoder of~\cite[Lemma~12.7]{Ye26np}, whose coefficients are $r_U(\bfy)=(-1)^{\abs U}\bfone[U\subseteq Y]$ for the queries~\eqref{eq:d2-dictionary}, is the inclusion--exclusion formula
\begin{equation}\label{eq:d2-disjoint}
\bfone[X\cap Y=\varnothing]=\sum_{U\subseteq[n]}\bfone[U\subseteq X]\,(-1)^{\abs U}\,\bfone[U\subseteq Y].
\end{equation}
This is~\eqref{eq:d2-monomials} with the coefficient $(-1)^{\abs U}$ in the place of $(-2)^{\abs U}$. The circuit that~\cite[equation~(12.2)]{Ye26np} attaches to a factorization $\dtInc_{[n]}=\dtA\dtB$ is, for the rows and columns~\eqref{eq:d2-dictionary},
\begin{equation}\label{eq:d2-pm-circuit}
\bfL_{X,\sfm}=\dtA_{X,\sfm},\qquad\bfR_{\sfm,Y}=\sum_{U\subseteq Y}\dtB_{\sfm,U}\,(-1)^{\abs U}.
\end{equation}
For partial match, colored circuits, rebalancing, and a covering of the monomials were introduced in~\cite[Corollary~3.5 and proof of Lemma~3.7]{LY26}. The nested covers of~\cite[Section~12.4]{Ye26np} make the covering iterable. We recall them.

\begin{definition}[nested covers; {\cite[Definition~12.8]{Ye26np}}]\label{def:d2-nested}
A \emph{staircase} with $s$ rounds is a sequence $\calS=(\pi_0,\alpha_0,\ldots,\pi_{s-1},\alpha_{s-1})$ of numbers in $(0,1)$. For a finite set $W$ and $0\le i\le s$, the \emph{nested-cover factorization} $(\dtA,\dtB)$ of $\dtInc_W$ from round $i$ is defined recursively. If $i=s$, it is the monomial dictionary $(\dtInc_W,I)$, whose middle gates are the subsets of $W$. If $i<s$, it is built in two steps.
\begin{enumerate}
 \item \emph{Upper step.} For each $\mu\ge0$, fix a family of subsets of $W$ of size $\mu+\lceil\pi_i(\abs W-\mu)\rceil$, called \emph{roots}, such that every $\mu$-subset of $W$ is contained in a root, and let every $\mu$-subset $U$ of $W$ choose one root $T(U)\supseteq U$.
 \item \emph{Lower step.} For each root $T$ and each $h\ge0$, fix a family of subsets of $T$ of size $\lceil\alpha_ih\rceil$, called \emph{cores}, such that every $h$-subset of $T$ contains a core, and let every $h$-subset $Z'$ of $T$ choose one core $H(Z')\subseteq Z'$.
\end{enumerate}
The middle gates are the tuples $\sfm=(\mu,T,h,H,\sfm')$, where $T$ is a root for the size $\mu$, $H$ is a core for $T$ and $h$, and $\sfm'$ is a middle gate of the nested-cover factorization $(\dtA',\dtB')$ of $\dtInc_{T\setminus H}$ from round $i+1$. The entries are
\begin{align*}
\dtA_{Z,\sfm}&\coloneqq\bfone\bigl[\abs{Z\cap T}=h,\ H=H(Z\cap T)\bigr]\;\dtA'_{(Z\cap T)\setminus H,\,\sfm'},\\
\dtB_{\sfm,U}&\coloneqq\bfone\bigl[\abs U=\mu,\ T=T(U)\bigr]\;\dtB'_{\sfm',\,U\setminus H}.
\end{align*}
\end{definition}

One round does two things. The upper step moves the monomial $U$ into a larger root $T$, after which only the part $Z\cap T$ of the row matters. The lower step puts a core $H$ inside $Z\cap T$, after which the part of $U$ in $H$ needs no further checking, and the inclusion has to be tested only on $T\setminus H$. The root is chosen by the side that knows the monomial and the core by the side that knows $Z$, so every inclusion $U\subseteq Z$ has exactly one history. In~\cite{Ye26np} the number of rounds is called $d$ and the parameters of the upper steps are called $p_i$; here these letters are taken.

\begin{lemma}[{\cite[Lemma~12.9]{Ye26np}}]\label{lem:d2-nested}
For every staircase and every choice of the families and of the roots $T(\cdot)$ and cores $H(\cdot)$, the nested-cover factorization $(\dtA,\dtB)$ of $\dtInc_W$ has the following properties.
\begin{enumerate}
 \item $\dtA\dtB=\dtInc_W$, both factors have entries in $\{0,1\}$, and for all $U\subseteq Z\subseteq W$ exactly one middle gate $\sfm$ satisfies $\dtA_{Z,\sfm}\dtB_{\sfm,U}\ne0$.
 \item Every middle gate $\sfm$ has a number $\mu_{\sfm}$ such that $\dtB_{\sfm,U}\ne0$ implies $\abs U=\mu_{\sfm}$. It is the first component of the name of $\sfm$ if the factorization has at least one round, and the size of $\sfm$ if $\sfm$ is a gate of the monomial dictionary.
\end{enumerate}
\end{lemma}

\begin{proof}[Proof of Lemma~\ref{lem:d2-nested}]
Item~1 is~\cite[Lemma~12.9]{Ye26np}, and we repeat its proof, by induction on $s-i$. For $i=s$ it is clear. Let $i<s$, and fix $Z$ and $U$ with $\abs U=\mu$. A gate $(\mu',T,h,H,\sfm')$ contributes to the entry $(Z,U)$ of $\dtA\dtB$ only if $\mu'=\mu$, $T=T(U)$, $h=\abs{Z\cap T}$, and $H=H(Z\cap T)$, so these four components are determined. By the induction hypothesis, the sum of the contributions over $\sfm'$ is $\bfone[U\setminus H\subseteq(Z\cap T)\setminus H]$, with exactly one nonzero term if this is $1$. Since $U\subseteq T$ and $H\subseteq Z\cap T$, this indicator equals $\bfone[U\subseteq Z]$.

Item~2 is read off from the definition. In the monomial dictionary the gate $U$ collects only the monomial $U$. If there is at least one round, $\dtB_{\sfm,U}$ contains the factor $\bfone[\abs U=\mu]$, where $\mu$ is the first component of $\sfm$; the later rounds see only $U\setminus H$ and only extend the name of the gate.
\end{proof}

Item~2 is observed in~\cite{Ye26np}, in the paragraph after Lemma~12.9, where it is used to see that all monomials merged into one coefficient have the same sign. For us it has the following consequence, which is the heart of this section.

\begin{lemma}[one number per gate]\label{lem:d2-scaling}
Let $(\dtA,\dtB)$ be a nested-cover factorization of $\dtInc_{[n]}$, let $\bfR$ be the matrix of~\eqref{eq:d2-pm-circuit}, with rows indexed by the middle gates and columns by the subsets $Y\subseteq[n]$, and let $\dtD\coloneqq\diag(2^{\mu_{\sfm}})_{\sfm}$. Then:
\begin{enumerate}
 \item[\textup{(a)}] $\dtA\,\bfR$ is the disjointness matrix $\bigl(\bfone[X\cap Y=\varnothing]\bigr)_{X,Y\subseteq[n]}$, and $\dtA\,\dtD\,\bfR=H_n$.
 \item[\textup{(b)}] $\bfR_{\sfm,Y}=(-1)^{\mu_{\sfm}}\cdot\#\{U\subseteq Y:\dtB_{\sfm,U}=1\}$. Hence $\bfR$ and $\dtD\bfR$ have the same support, and their entry at $(\sfm,Y)$ is nonzero if and only if $\sfm$ collects at least one monomial $U\subseteq Y$.
\end{enumerate}
\end{lemma}

\begin{proof}[Proof of Lemma~\ref{lem:d2-scaling}]
Item~(b) follows from item~2 of Lemma~\ref{lem:d2-nested}, because the entries of $\dtB$ are $0$ or $1$ and all terms of~\eqref{eq:d2-pm-circuit} have the sign $(-1)^{\mu_{\sfm}}$. For item~(a), the first identity is~\eqref{eq:d2-disjoint} together with $\dtA\dtB=\dtInc_{[n]}$. For the second, note that $2^{\mu_{\sfm}}(-1)^{\abs U}=(-2)^{\abs U}$ whenever $\dtB_{\sfm,U}\ne0$. Therefore
\[
\sum_{\sfm}\dtA_{X,\sfm}\,2^{\mu_{\sfm}}\,\bfR_{\sfm,Y}=\sum_{U\subseteq Y}(-2)^{\abs U}\sum_{\sfm}\dtA_{X,\sfm}\dtB_{\sfm,U}=\sum_{U\subseteq Y}(-2)^{\abs U}\,\bfone[U\subseteq X],
\]
which is $(-1)^{\abs{X\cap Y}}$ by~\eqref{eq:d2-monomials}.
\end{proof}

In other words, the matrix $\dtD\bfR$ equals $\dtB\Lambda\dtInc_{[n]}^{\tp}$, the right factor of~\eqref{eq:d2-attach}, and it is obtained from the right factor of the partial match circuit by the row scaling
\begin{equation}\label{eq:d2-row-scaling}
\bfR_{\sfm,Y}\ \longleftarrow\ 2^{\mu_{\sfm}}\,\bfR_{\sfm,Y}.
\end{equation}
The circuit for disjointness and the circuit for the Walsh--Hadamard matrix have the same middle gates and the same left factor, and their right factors have the same support. Every coloring gives both of them the same degrees in every color.

\paragraph{The cost of nested covers.}
The colored volume of the nested-cover circuits for partial match is bounded in~\cite[Proposition~12.18]{Ye26np}. To state the bound for Walsh--Hadamard blocks, let $\calS=(\pi_0,\alpha_0,\ldots,\pi_{s-1},\alpha_{s-1})$ be a staircase, and define the cumulative survival fractions
\begin{equation}\label{eq:d2-uv}
u_i\coloneqq\prod_{j<i}\pi_j,\qquad v_i\coloneqq\prod_{j<i}(1-\alpha_j)\qquad(0\le i\le s),\qquad u_{s+1}\coloneqq0,\quad v_{s+1}\coloneqq0.
\end{equation}
Thus $u_i$ is the fraction of the coordinates outside a monomial that are still in the root after $i$ upper steps, and $v_i$ is the fraction of the coordinates of $X$ that have not been absorbed by a core after $i$ lower steps. The last segment, from the index $s$ to $s+1$, belongs to the monomial dictionary at the end of the recursion. For $\tau\in(0,1)$ and positive numbers $\varrho,\eta$, put
\begin{equation}\label{eq:d2-path-cost}
\begin{aligned}
\dtC_\tau(\calS)&\coloneqq\sum_{i=0}^{s}(u_i-u_{i+1})\,(1+\eta)^{1-\tau}\bigl(\varrho+v_i^{1/\tau}\bigr)^{\tau}+\sum_{i=0}^{s}(v_i-v_{i+1})\bigl(\eta+u_{i+1}^{1/(1-\tau)}\bigr)^{1-\tau},\\
F_\tau&\coloneqq\log\dtC_\tau(\calS)-\tau\bigl((1-p)\log\varrho+\h(p)\bigr)-(1-\tau)\bigl(q\log\eta+\h(q)\bigr).
\end{aligned}
\end{equation}
The numbers $\dtC_\tau(\calS)$ and $F_\tau$ depend on $\calS,p,q,\varrho,\eta$, which we do not show in the notation.

\begin{proposition}[path cost for Walsh--Hadamard blocks]\label{prop:d2-path-cost}
Let $\calS$ be a staircase with $s$ rounds, and let $p,q\in(0,1)$. For every sufficiently large $n$ such that $pn$ and $qn$ are integers, there is a colored circuit $(C_n,\chi_n)$ for $H_{n,p,q}$ with integer coefficients and with $n^{O(s)}$ colors such that, for every $\tau\in(0,1)$ and all $\varrho,\eta>0$,
\[
\frac1n\log\Upsilon_{C_n,\chi_n}(\tau)\le F_\tau+O\Bigl(\frac{s\log n}{n}\Bigr).
\]
The circuit depends neither on $\tau$ nor on $\varrho$ and $\eta$, and the constant of the error term and the threshold for $n$ depend only on $\calS$.
\end{proposition}

Table~\ref{tab:d2-substitution} lists how the statement is obtained from~\cite[Proposition~12.18]{Ye26np}.

\begin{table}[!ht]
\centering
\renewcommand{\arraystretch}{1.2}
\begin{tabular}{@{}ll@{}}
\toprule
Quantity in~\cite[Proposition~12.18]{Ye26np} & Value in this section \\
\midrule
length $m$ of the strings, number $d$ of rounds & $n$ and $s$ \\
parameters $p_i$ of the upper steps & $\pi_i$ \\
fraction $z$ of zeros of a string & $p$, because $Z(\bfx)=X$ \\
column type $(q_0,q_1,q_*)$ & $(0,q,1-q)$, by~\eqref{eq:d2-dictionary} \\
price $\varrho$ of a string symbol $1$, relative to $0$ & kept \\
prices $\eta_0,\eta_1$ of a specified $0$ and $1$, relative to $*$ & $\eta_0\downarrow0$ and $\eta_1=\eta$ \\
\bottomrule
\end{tabular}
\caption{The substitutions that turn the path cost of~\cite[Proposition~12.18 and equation~(12.3)]{Ye26np} into~\eqref{eq:d2-path-cost}.}\label{tab:d2-substitution}
\end{table}

\begin{proof}[Proof of Proposition~\ref{prop:d2-path-cost}]
The proof of~\cite[Proposition~12.18]{Ye26np} consists of a construction with a count~\cite[Lemma~A.33]{Ye26np} and of a choice of weights. We go through it and examine the three places where the target matrix enters. Everything else is used as it stands.

\emph{The circuit.} Fix $n$. As in~\cite[proof of Lemma~A.33]{Ye26np}, the families of roots and cores of all rounds are chosen independently at random, of the sizes specified there; a realization is fixed that has the covering properties of Definition~\ref{def:d2-nested} and for which the averages considered below are small; and the roots $T(\cdot)$ and cores $H(\cdot)$ are chosen arbitrarily. Let $(\dtA,\dtB)$ be the resulting nested-cover factorization of $\dtInc_{[n]}$ from round $0$. A middle gate is described by its \emph{history}: sets $T_0,H_0,\ldots,T_{s-1},H_{s-1}$ and $U_s$, where $W_0=[n]$, $T_i$ is a root in $W_i$, $H_i\subseteq T_i$ is a core, $W_{i+1}=T_i\setminus H_i$, and $U_s\subseteq W_s$ is a gate of the final monomial dictionary, together with the numbers $\mu_i$ and $h_i$ that its name contains at round $i$. The color of a gate is the list of the sizes $(\mu_i,h_i)_{i<s}$ and $\abs{U_s}$; there are at most $(n+1)^{2s+1}$ colors. Note that the number $\mu_{\sfm}=\mu_0$ of Lemma~\ref{lem:d2-nested} is part of the color. Let $C^\circ$ be the circuit $(\dtA,\dtD\bfR)$ of Lemma~\ref{lem:d2-scaling}, restricted to the rows $X$ of size $pn$ and the columns $Y$ of size $qn$, with this coloring.

\emph{First place: exactness.} In~\cite{Ye26np} the circuit $(\dtA,\bfR)$ computes a block of the partial match matrix, by Lemmas~12.7 and~12.9 there. By item~(a) of Lemma~\ref{lem:d2-scaling}, the circuit $C^\circ$ computes $H_{n,p,q}$.

\emph{Second place: the two counts.} In~\cite{Ye26np} the degrees are bounded by counting histories. If a gate is adjacent to the row $X$, then its history is consistent with $X$: the cores $H_i$ and the final monomial $U_s$ lie in $X$, and $\abs{X\cap T_i}=h_i$ for all $i<s$. If a gate has a nonzero entry in the column of a query, then its history is consistent with the query, which for the queries~\eqref{eq:d2-dictionary} means that there is a \emph{witness}: a monomial $U\subseteq Y$ with $U\cap W_i\subseteq T_i$ and $\abs{U\cap W_i}=\mu_i$ for all $i<s$, and with $U\cap W_s=U_s$. Let $\calN^{\sfL}_\zeta$ and $\calN^{\sfR}_\zeta$ be the numbers of sequences of sets, with the sizes prescribed by the color $\zeta$, that are consistent with a fixed row and with a fixed column of the block, and let $\Pi_\zeta$ be the factor defined in~\cite[proof of Lemma~A.33]{Ye26np}, which accounts for the probability that a sequence of sets occurs in the random families. The bounds proved there are bounds on the numbers of gates of color $\zeta$ with a consistent history: their averages over the rows and over the columns of the block are at most $n^{O(s)}\calN^{\sfL}_\zeta\Pi_\zeta$ and $n^{O(s)}\calN^{\sfR}_\zeta\Pi_\zeta$. They concern the families of sets only. Now the left factor of $C^\circ$ is the same matrix $\dtA$ as for partial match, and by item~(b) of Lemma~\ref{lem:d2-scaling} the right factor $\dtD\bfR$ has a nonzero entry at $(\sfm,Y)$ only if such a witness exists. Hence the same bounds hold for the average degrees of the colors of $C^\circ$, with $z=p$ and with the column type $(0,q,1-q)$.

\emph{Third place: orbit repair.} Averages are turned into maxima by~\cite[Lemma~12.10]{Ye26np}. That lemma is stated for an arbitrary integer matrix that is invariant under a finite group acting transitively on its rows and on its columns, and for an arbitrary colored circuit computing it. The Walsh--Hadamard block is such a matrix: the symmetric group $\dtSym_n$ permutes the coordinates of $X$ and $Y$ simultaneously, we have $\abs{gX\cap gY}=\abs{X\cap Y}$ for $g\in\dtSym_n$, and the action is transitive on the sets of size $pn$ and on the sets of size $qn$. Applied to $C^\circ$, the lemma gives a colored circuit $(C_n,\chi_n)$ for $H_{n,p,q}$ with the same colors and with coefficients among those of $C^\circ$, in which the two degrees of every color are at most $n^{O(s)}$ times the averages in $C^\circ$. This is~\cite[equation~(A.26)]{Ye26np}:
\[
\Upsilon_{C_n,\chi_n}(\tau)\le n^{O(s)}\max_{\zeta}\,\bigl(\calN^{\sfL}_\zeta\bigr)^{\tau}\bigl(\calN^{\sfR}_\zeta\bigr)^{1-\tau}\,\Pi_\zeta\qquad\text{for all }\tau\in[0,1].
\]

\emph{The remaining computation.} The rest of the proof of~\cite[Lemma~A.33]{Ye26np} bounds the right-hand side, and the proof of~\cite[Proposition~12.18]{Ye26np} chooses the weights. Neither refers to the matrix again. The conclusion is that, for all $\tau\in(0,1)$ and all positive $\varrho,\eta_0,\eta_1$,
\[
\frac1n\log\Upsilon_{C_n,\chi_n}(\tau)\le\log\dtC^{(\eta_0)}_\tau-\tau\bigl((1-p)\log\varrho+\h(p)\bigr)-(1-\tau)\bigl(q\log\eta_1+\h(q)\bigr)+O\Bigl(\frac{s\log n}{n}\Bigr),
\]
where $\dtC^{(\eta_0)}_\tau$ is the expression $\dtC_\tau(\calS)$ of~\eqref{eq:d2-path-cost} with $\eta$ replaced by $\eta_1$ in the first sum and by $\eta_0+\eta_1$ in the second sum, and where the constant of the error term depends only on $\calS$. A column type with $q_0=0$ is admitted in~\cite[Proposition~12.18]{Ye26np}. For such a type the term $q_0\log\eta_0$ of the general formula is absent, and the entropy of the type is $\h(q)$. Neither the circuit nor the error term depends on $\eta_0$, and the right-hand side is continuous in $\eta_0\ge0$. Letting $\eta_0\downarrow0$ and writing $\eta$ for $\eta_1$ gives the claim.
\end{proof}

\begin{remark}[what the transfer uses]\label{rem:d2-transfer}
The equal sizes of the monomials of a gate make the transfer literal: the Walsh--Hadamard circuit is the partial match circuit with one diagonal matrix inserted, $H_n=\dtA\,\dtD\,\bfR$, and nothing has to be recounted. The bound alone needs less. The second step of the proof counts the gates that collect \emph{some} monomial of $Y$, and the support of $\dtB\Lambda'\dtInc_{[n]}^{\tp}$ is contained in this set of gates for every diagonal matrix $\Lambda'$, whether or not cancellations occur. If $\Lambda'_U$ depends only on $\abs U$, the matrix $\dtInc_{[n]}\Lambda'\dtInc_{[n]}^{\tp}$ is invariant under $\dtSym_n$, and by M\"obius inversion every matrix $\bigl(f(\abs{X\cap Y})\bigr)_{X,Y}$ with $f\colon\bbZ_{\ge0}\to\bbZ$ is of this form. Hence Proposition~\ref{prop:d2-path-cost} holds, with the same proof, for the constant-weight blocks of all these matrices; disjointness is $f(k)=\bfone[k=0]$, and the Walsh--Hadamard matrix is $f(k)=(-1)^k$.
\end{remark}

The formula~\eqref{eq:d2-path-cost} is read as in~\cite{Ye26np}. With respect to a history every coordinate \emph{exits} at some step, and each exit contributes one term: a mass, times a load of the row side to the power $\tau$, times a load of the column side to the power $1-\tau$. A coordinate that exits at the upper step $i$, by not being in the root, is not in the monomial. On the column side it lies in $Y$ or outside $Y$, whence $1+\eta$; on the row side it lies outside $X$, or it is a coordinate of $X$ that no core has absorbed so far, whence $\varrho+v_i^{1/\tau}$. A coordinate that exits at the lower step $i$ lies in a core, hence in $X$; on the column side it lies in $Y$, or it is a coordinate outside $Y$ that has survived the roots so far, whence $\eta+u_{i+1}^{1/(1-\tau)}$. The numbers $\varrho$ and $\eta$ are the prices of a coordinate outside $X$ and of a coordinate of $Y$, relative to a coordinate of $X$ and to a coordinate outside $Y$. They are variables of the estimate and do not change the circuit.

\subsection{One staircase, two tilts}\label{sec:d2-staircase}

We now choose the parameters. Throughout the rest of this section,
\begin{equation}\label{eq:d2-params}
p=\frac25,\qquad q=\frac15,\qquad\varrho=2,\qquad\eta=\frac1{11}.
\end{equation}
The dictionary does the same thing on both sides, and balancing them leads to $p=q$. In the nested covers the two sides have different roles: the column side chooses a root for its monomial, and the row side then chooses a core inside the root. There is no reason to keep the block symmetric. We use an asymmetric block, and transposition will exchange the burdens of the two sides afterward.

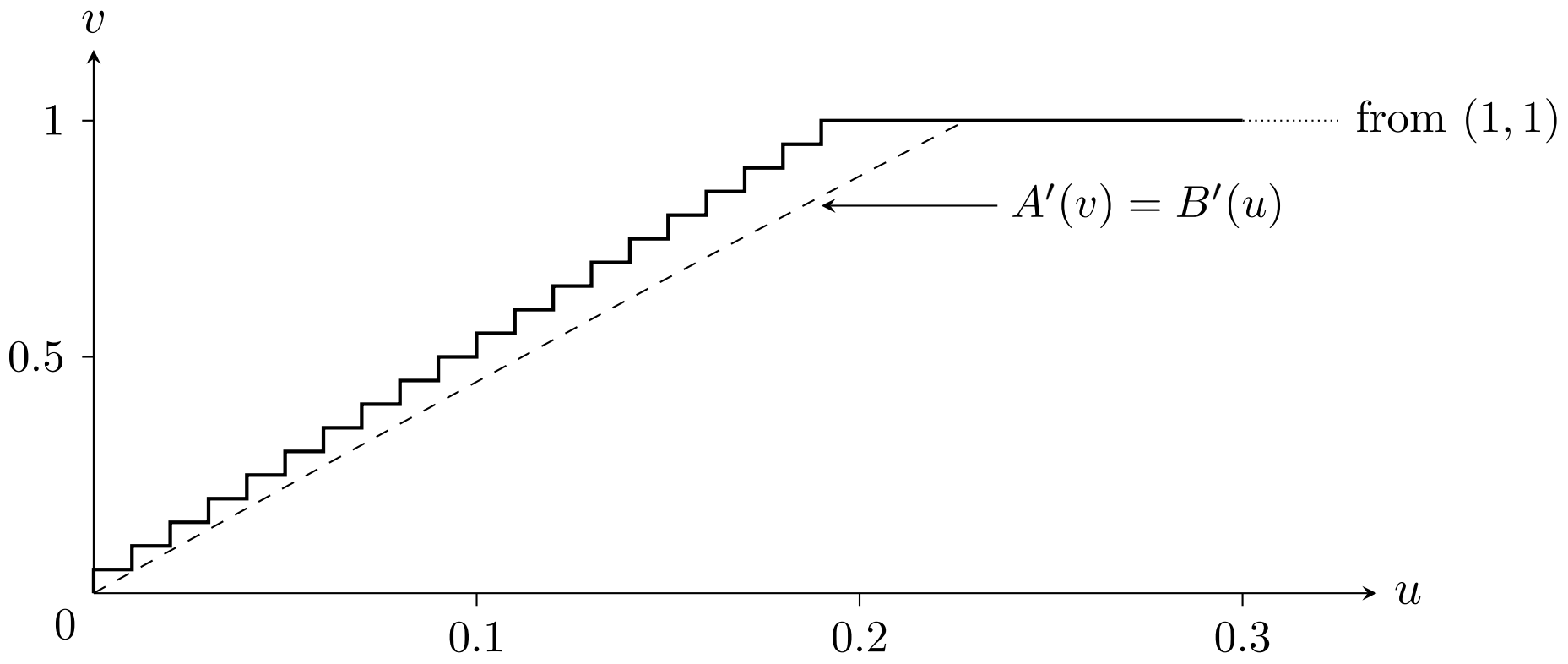
\begin{figure}[!ht]
\centering
\begin{tikzpicture}[x=30cm,y=3.7cm,>=stealth]
 \draw[->] (0,0) -- (0.335,0) node[right] {$u$};
 \draw[->] (0,0) -- (0,1.15) node[above] {$v$};
 \foreach \x in {0.1,0.2,0.3} \draw (\x,0) -- (\x,-0.027) node[below] {\small$\x$};
 \draw (0,0) node[below left] {\small$0$};
 \foreach \y in {0.5,1} \draw (0,\y) -- (-0.003,\y) node[left] {\small$\y$};
 \draw[dashed,domain=0:1,samples=30,variable=\t] plot ({\t*sqrt((12/121)/(2-\t*\t/11))},{\t});
 \draw[densely dotted] (0.3,1) -- (0.325,1) node[right] {\small from $(1,1)$};
 \draw[thick] (0.3,1)
   \foreach \i in {19,18,...,1} { -- ({\i/100},{(\i+1)/20}) -- ({\i/100},{\i/20}) }
   -- (0,0.05) -- (0,0);
 \node[right] at (0.235,0.82) {\small$A'(v)=B'(u)$};
 \draw[->,thin] (0.236,0.82) -- (0.19,0.82);
\end{tikzpicture}
\caption{The staircase~\eqref{eq:d2-staircase} in the $(u,v)$ plane. The $u$-axis is stretched and only $u\le0.3$ is shown; the path starts at $(1,1)$ with a move to the left at the height $1$. On the dashed curve, the order of a move to the left and a move downward makes no difference at $\tau=\frac12$, to first order.}\label{fig:d2-staircase}
\end{figure}

\paragraph{Why the staircase is nearly a straight line.}
Look at the tilt $\tau=\frac12$. There
\[
\dtC_{1/2}(\calS)=\sum_{i=0}^{s}(u_i-u_{i+1})\,A(v_i)+\sum_{i=0}^{s}(v_i-v_{i+1})\,B(u_{i+1})
\]
with the two functions
\[
A(v)\coloneqq\sqrt{(1+\eta)(\varrho+v^2)},\qquad B(u)\coloneqq\sqrt{\eta+u^2}.
\]
Draw the points $(u_i,v_i)$ in the unit square. The staircase is a path from $(1,1)$ to $(0,0)$ that alternates moves to the left and moves downward. A move to the left at the height $v$ costs $A(v)$ per unit of length, and a move downward at the abscissa $u$ costs $B(u)$ per unit of length. Both prices increase, so each kind of move prefers to be made late, when the other coordinate is already small, and the only question is the order of the moves. Compare the two ways around a small rectangle with upper right corner $(u,v)$ and with sides $\delta_u$ and $\delta_v$. Going left and then down costs $\delta_uA(v)+\delta_vB(u-\delta_u)$, and going down and then left costs $\delta_vB(u)+\delta_uA(v-\delta_v)$. The difference of the two costs, divided by the area $\delta_u\delta_v$, tends to $A'(v)-B'(u)$. So one should go left first where $B'(u)>A'(v)$, and down first where $B'(u)<A'(v)$. Since $A'(v)=\sqrt{1+\eta}\,v/\sqrt{\varrho+v^2}$ and $B'(u)=u/\sqrt{\eta+u^2}$, the two regions are separated by the curve
\[
\frac uv=\sqrt{\frac{\eta(1+\eta)}{\varrho-\eta v^2}}.
\]
For the prices~\eqref{eq:d2-params} the right-hand side increases from $\sqrt6/11=0.2226\ldots$ at $v=0$ to $2/\sqrt{77}=0.2279\ldots$ at $v=1$. The curve is almost a straight line through the origin. This suggests a path that first goes a long way to the left, at the height $1$, and then follows a line $u\approx v/5$ in small steps (Figure~\ref{fig:d2-staircase}). We take such a path with equal steps and substitute it into the formula. No optimality is claimed or needed.

\paragraph{The staircase.}
Take $s=19$ rounds and
\begin{equation}\label{eq:d2-staircase}
u_0=v_0=1,\qquad v_i=1-\frac{i}{20},\qquad u_i=\frac{v_i}{5}\qquad(1\le i\le20).
\end{equation}
The parameters of the $19$ rounds are read off from $\pi_i=u_{i+1}/u_i$ and $\alpha_i=1-v_{i+1}/v_i$ for $0\le i<19$:
\[
\pi_0=\frac{19}{100},\qquad\pi_i=\frac{19-i}{20-i}\quad(1\le i\le18),\qquad\alpha_i=\frac{1}{20-i}\quad(0\le i\le18).
\]
All of them lie in $(0,1)$, and~\eqref{eq:d2-uv} returns the values~\eqref{eq:d2-staircase}, including $u_{20}=v_{20}=0$. The twentieth segment is the final dictionary. In words: every lower step moves one twentieth of the original coordinates of $X$ into a core; the first upper step keeps $19\%$ of the coordinates outside the monomial, and every later upper step removes one hundredth of the original ones.

\begin{lemma}[two evaluations]\label{lem:d2-numbers}
For the parameters~\eqref{eq:d2-params} and the staircase~\eqref{eq:d2-staircase}, we have $R\coloneqq R(\frac25,\frac15)=0.69287868934203098686\ldots$ and
\begin{center}
\renewcommand{\arraystretch}{1.15}
\begin{tabular}{@{}lll@{}}
\toprule
$\tau$ & $\dtC_\tau(\calS)$ & $F_\tau/R$ \\
\midrule
$3/8$ & $1.8256585231223677\ldots$ & $0.3760172862535555\ldots$ \\
$1/2$ & $2.0882663107781370\ldots$ & $0.3778576650354463\ldots$ \\
\bottomrule
\end{tabular}
\end{center}
In particular,
\begin{equation}\label{eq:d2-chain}
\frac38<\frac{F_{3/8}}{R}<\frac{F_{1/2}}{R}<0.378.
\end{equation}
\end{lemma}

\begin{proof}[Proof of Lemma~\ref{lem:d2-numbers}]
Each of $\dtC_{3/8}(\calS)$ and $\dtC_{1/2}(\calS)$ is a sum of forty explicit terms. They are evaluated with interval arithmetic in Appendix~\ref{app:numerics}. All digits shown are truncations of certified enclosures, and the three inequalities~\eqref{eq:d2-chain} are certified. Their margins exceed $10^{-3}$, $1.8\cdot10^{-3}$, and $1.4\cdot10^{-4}$.
\end{proof}

We write
\begin{equation}\label{eq:d2-gamma}
\gamma\coloneqq\frac{F_{1/2}}{R}=-\frac12+\frac{\log\dtC_{1/2}(\calS)-\frac45+\frac1{10}\log11}{\h(\frac25)+\h(\frac15)-1}=0.37785766503544635443\ldots,
\end{equation}
where the second expression is obtained from~\eqref{eq:d2-path-cost} with $\tau=\frac12$ by collecting terms, and where
\[
\dtC_{1/2}(\calS)=\frac{243}{50\sqrt{11}}+\frac{1}{100}\sum_{j=1}^{19}\sqrt{\frac{12}{11}\Bigl(2+\frac{j^2}{400}\Bigr)}+\frac{1}{20}\sum_{j=0}^{19}\sqrt{\frac1{11}+\frac{j^2}{10^4}}.
\]

\begin{remark}[how much the staircase gives]\label{rem:d2-diagnostics}
For comparison, this remark evaluates~\eqref{eq:d2-path-cost} for several numbers of steps; the proof uses $20$ steps. With the parameters~\eqref{eq:d2-params} and with $k$ equal steps, $v_i=1-i/k$ and $u_i=v_i/5$ for $1\le i\le k$, the value of $F_{1/2}/R$ is $0.3999\ldots$ for $k=1$, which is the monomial dictionary colored by the size of the monomial, and $0.3839\ldots$, $0.3790\ldots$, $0.3781\ldots$, $0.3778\ldots$ for $k=2,5,10,20$; it tends to $0.3776\ldots$ as $k\to\infty$. A single round already goes below $\dtgI=0.3932\ldots$, and four rounds give more than nine tenths of the gain; compare~\cite[Remark~12.21]{Ye26np}. We have not searched for better blocks, prices, or paths. A menu of several staircases for different tilts, as in~\cite[Theorem~12.20]{Ye26np}, would need a separate certificate.
\end{remark}

\subsection{From two volumes to the maximum degree}\label{sec:d2-degree}

Lemma~\ref{lem:d2-numbers} bounds the colored volume of one circuit at two tilts. A bound on the maximum degree needs information at every tilt, and it needs a way of trading the two sides against each other. Both are provided by computation trees.

\paragraph{Computation trees.}
Let $\calN$ be an integer matrix, and let $\calI$ be a finite collection of colored circuits for $\calN$. Suppose that the first Kronecker factor of $\calN^{\otimes t}$ is computed by $(C,\chi)\in\calI$. Then every color $\zeta$ of $C$ may continue with a circuit $E_\zeta$ of its own for the remaining factors:
\begin{equation}\label{eq:d2-tree}
\calN^{\otimes t}=\sum_{\zeta}\bigl(\bfL_{C_{\chi,\zeta}}\otimes\bfL_{E_\zeta}\bigr)\bigl(\bfR_{C_{\chi,\zeta}}\otimes\bfR_{E_\zeta}\bigr).
\end{equation}
This is~\cite[equation~(5.1)]{Ye26np}. It is an identity because $\sum_\zeta\bfL_{C_{\chi,\zeta}}\bfR_{C_{\chi,\zeta}}=\calN$ and every $E_\zeta$ computes the same matrix $\calN^{\otimes(t-1)}$. It uses the distributive law for integer matrices and nothing else, so it is as valid for the signed matrix $H_m$ as for a $0$--$1$ matrix. The right-hand side is again a circuit of depth two, whose middle gates are the pairs of a middle gate of $C$ and a middle gate of the corresponding $E_\zeta$.

The geometric mean in~\eqref{eq:d2-volume} comes from this recursion. Give the two sides the weights $1$ and $\lambda>0$, and suppose that the color $\zeta$ has the degrees $(a_\zeta,b_\zeta)$ and its continuation the degrees $(L_\zeta,R_\zeta)$. Kronecker products multiply degrees and sums add them, so the weighted sum of the two degrees of~\eqref{eq:d2-tree} is at most
\[
\sum_\zeta\bigl(a_\zeta L_\zeta+\lambda\,b_\zeta R_\zeta\bigr)=\sum_\zeta a_\zeta\Bigl(L_\zeta+\lambda\,\frac{b_\zeta}{a_\zeta}\,R_\zeta\Bigr).
\]
Each continuation therefore faces the same problem with the weight $\lambda b_\zeta/a_\zeta$ in the place of $\lambda$, and the best trees are governed by the recursion
\begin{equation}\label{eq:d2-recursion}
F_0(\lambda)\coloneqq1+\lambda,\qquad F_t(\lambda)\coloneqq\min_{C\in\calI}\ \sum_{\zeta}a_{C,\zeta}\,F_{t-1}\Bigl(\lambda\,\frac{b_{C,\zeta}}{a_{C,\zeta}}\Bigr),
\end{equation}
where $(a_{C,\zeta},b_{C,\zeta})$ are the degrees of the colors in use of $C$. Apply the update to the function $\lambda^{1-\tau}$: together with the outer factor it produces $a\,(\lambda b/a)^{1-\tau}=a^{\tau}b^{1-\tau}\lambda^{1-\tau}$, and the sum over the colors is $\Upsilon_{C}(\tau)\,\lambda^{1-\tau}$. Thus the function $\Upsilon(\tau)^t\lambda^{1-\tau}$, with $\Upsilon(\tau)\coloneqq\min_{C\in\calI}\Upsilon_C(\tau)$, passes through the recursion unchanged, and it is a lower bound for $F_t(\lambda)$ at every tilt. The rebalancing lemma says that nothing else matters.

\begin{lemma}[rebalancing; {\cite[Theorem~B.2]{AL25}}, {\cite[Corollary~3.5]{LY26}}, {\cite[Lemma~5.1]{Ye26np}}]\label{lem:d2-trees}
Let $\calN\ne0$ be an integer matrix, and let $\calI$ be a finite collection of colored circuits for $\calN$ with integer coefficients. Suppose that $\calI$ contains a circuit with a single color and right degree $1$, and a circuit with a single color and left degree $1$. Put $\Upsilon(\tau)\coloneqq\min_{C\in\calI}\Upsilon_C(\tau)$. Then for every $t\ge0$ and every $\lambda>0$ there is a circuit $E_{t,\lambda}$ for $\calN^{\otimes t}$ with integer coefficients such that
\[
\degL(E_{t,\lambda})+\lambda\,\degR(E_{t,\lambda})\le2^{o(t)}\max_{\tau\in[0,1]}\Upsilon(\tau)^{t}\lambda^{1-\tau},
\]
where the $o(t)$ term depends on $\calI$ but not on $\lambda$.
\end{lemma}

\begin{proof}[Proof of Lemma~\ref{lem:d2-trees}]
This is~\cite[Corollary~3.5]{LY26}, and~\cite[Lemma~A.3]{Ye26np} for the model $\EXACTZ$. In~\cite{LY26} the targets are $0$--$1$ matrices, but the proof uses the target only through~\eqref{eq:d2-tree}. We indicate the two steps, in order to locate the hypotheses. First, by induction on $t$ there are circuits $E_{t,\lambda}$ for $\calN^{\otimes t}$ with $\degL(E_{t,\lambda})+\lambda\degR(E_{t,\lambda})\le F_t(\lambda)$: for $t=0$ take the $1\times1$ identity matrix twice, and for $t\ge1$ let $C$ attain the minimum in~\eqref{eq:d2-recursion}, delete its middle gates of colors not in use, which does not change the computed matrix or increase either degree, and form~\eqref{eq:d2-tree} with $E_\zeta\coloneqq E_{t-1,\lambda b_{C,\zeta}/a_{C,\zeta}}$. Second, $F_t(\lambda)\le2^{o(t)}\max_\tau\Upsilon(\tau)^t\lambda^{1-\tau}$ by item~2 of~\cite[Lemma~5.1]{Ye26np}. That item requires an endpoint condition: some list of the collection attains $\min_C\Upsilon_C(0)$ and has $a\ge b$ in all of its pairs, and some list attains $\min_C\Upsilon_C(1)$ and has $a\le b$ in all of its pairs. The two special circuits provide lists $[(a,1)]$ and $[(1,b)]$, which have these properties, because $\Upsilon_C(0)$ and $\Upsilon_C(1)$ are sums of positive integers and hence at least $1$. The estimate itself is the theorem of Alman and Li~\cite[Theorem~B.2]{AL25}, which builds on~\cite{JS13,AGP23}. It is proved there for the sizes of computation trees, in the presence of the two trivial decompositions, and~\cite[Lemma~3.4]{LY26} observes that the proof applies to arbitrary lists of pairs among which there are lists $[(a,1)]$ and $[(1,b)]$.
\end{proof}

The lemma explains the order of the quantifiers in what follows. At every node of the tree the circuit is chosen in the knowledge of the current weight $\lambda$, so the minimum over the collection is taken inside the recursion, separately for every tilt. Only then comes the maximum over the tilt, the price of the worst imbalance that the recursion can run into.

\paragraph{All tilts.}
For the Walsh--Hadamard matrix, four circuits suffice.

\begin{lemma}[max--min bound]\label{lem:d2-maxmin}
Let $m\ge1$, let $(C_*,\chi)$ be a colored circuit for $H_m$, and let $g\ge\frac38$ be such that $\frac1m\log\Upsilon_{C_*}(\tau)\le g$ for $\tau=\frac38$ and for $\tau=\frac12$. Let $\calI$ consist of $C_*$, of its transpose $C_*^{\tp}$, and of the trivial circuits $(H_m,I)$ and $(I,H_m)$ with a single color each. Then
\begin{equation}\label{eq:d2-maxmin}
\max_{\tau\in[0,1]}\ \min_{C\in\calI}\ \frac1m\log\Upsilon_C(\tau)\le g.
\end{equation}
\end{lemma}

\begin{proof}[Proof of Lemma~\ref{lem:d2-maxmin}]
All four circuits compute $H_m$, because $H_m$ is symmetric. The trivial circuit $(H_m,I)$ has the degrees $(2^m,1)$ and the volume $2^{m\tau}$, and $(I,H_m)$ has the degrees $(1,2^m)$ and the volume $2^{m(1-\tau)}$. For $\tau\le\frac38$ the first has exponent at most $\frac38\le g$, and for $\tau\ge\frac58$ the second has. By item~3 of Lemma~\ref{lem:d2-volume}, $\log\Upsilon_{C_*}$ is convex, so on $[\frac38,\frac12]$ it is at most the larger of its values at the two ends, which is at most $gm$. By item~2 of Lemma~\ref{lem:d2-volume}, $\Upsilon_{C_*^{\tp}}(\tau)=\Upsilon_{C_*}(1-\tau)$, which gives the same bound on $[\frac12,\frac58]$.
\end{proof}

\begin{theorem}[depth two]\label{thm:d2-main}
Let $\gamma=0.37785766503544635443\ldots$ be the number defined in~\eqref{eq:d2-gamma} by the staircase~\eqref{eq:d2-staircase} and the parameters~\eqref{eq:d2-params}. Then
\[
\Gd(H_1;\EXACTZ)\le\gamma\qquad\text{and}\qquad\Gs(H_1;\EXACTZ)\le1+\gamma=1.37785766503544635443\ldots.
\]
That is, for every $\varepsilon>0$ and every $n\ge1$ there is a factorization $H_n=\bfL\bfR$ into integer matrices in which every row of $\bfL$ and every column of $\bfR$ has $O_\varepsilon(N^{\gamma+\varepsilon})$ nonzero entries, where $N=2^n$.
\end{theorem}

\begin{proof}[Proof of Theorem~\ref{thm:d2-main}]
Let $0<\varepsilon\le1$, and let $p,q,\varrho,\eta$, and $\calS$ be as in~\eqref{eq:d2-params} and~\eqref{eq:d2-staircase}, so that $R=R(\frac25,\frac15)$.

\emph{One block.} Let $n_0$ be a multiple of $5$ and put $m\coloneqq\lfloor Rn_0-4\log(n_0+1)-c_0\rfloor$. We choose $n_0$ so large that $m\ge1$ and $n_0/m\le(1+\varepsilon)/R$, and that the circuit $(C_{n_0},\chi_{n_0})$ of Proposition~\ref{prop:d2-path-cost} for $H_{n_0,p,q}$ satisfies $\frac1{n_0}\log\Upsilon_{C_{n_0}}(\tau)\le F_\tau+\varepsilon$ for $\tau=\frac38$ and $\tau=\frac12$. By Corollary~\ref{cor:d2-blocks}, it restricts to a colored circuit $(C_*,\chi)$ for $H_m$ with integer coefficients and with
\[
\frac1m\log\Upsilon_{C_*}(\tau)\le\frac{n_0}{m}\,(F_\tau+\varepsilon)\le\frac{(1+\varepsilon)(F_\tau+\varepsilon)}{R}\le\frac{F_\tau}{R}+5\varepsilon\qquad\text{for }\tau\in\bigl\{\tfrac38,\tfrac12\bigr\}.
\]
Here we used that $0<F_\tau<1$ and $R>\frac35$ at both tilts, by Lemma~\ref{lem:d2-numbers}. By~\eqref{eq:d2-chain}, the right-hand side is at most $g\coloneqq\gamma+5\varepsilon$ at both tilts, and $g\ge\frac38$.

\emph{All tilts.} By Lemma~\ref{lem:d2-maxmin}, the collection $\calI=\{C_*,C_*^{\tp},(H_m,I),(I,H_m)\}$ satisfies~\eqref{eq:d2-maxmin} with this $g$.

\emph{Powers of the block.} The collection $\calI$ satisfies the hypotheses of Lemma~\ref{lem:d2-trees} with $\calN=H_m$. With $\lambda=1$ the lemma gives, for every $t\ge0$, a circuit $E_t$ for $H_m^{\otimes t}=H_{mt}$ with integer coefficients and with
\[
\Dg(E_t)\le\degL(E_t)+\degR(E_t)\le2^{o(t)}\Bigl(\max_{\tau\in[0,1]}\min_{C\in\calI}\Upsilon_C(\tau)\Bigr)^{t}\le2^{(\gamma+5\varepsilon)mt+o(t)}.
\]

\emph{All lengths.} Write an arbitrary $n$ as $n=mt+j$ with $0\le j<m$. The Kronecker product of $E_t$ with the trivial circuit $(H_j,I)$ is a circuit for $H_n$ with integer coefficients and with maximum degree at most $2^{j}\,\Dg(E_t)\le2^{m+(\gamma+5\varepsilon)mt+o(t)}$. Since $m$ is fixed, this is $2^{(\gamma+5\varepsilon)n+o(n)}$. Hence $\Gd(H_1;\EXACTZ)\le\gamma+5\varepsilon$, and as $\varepsilon$ was arbitrary, $\Gd(H_1;\EXACTZ)\le\gamma$. The bound on $\Gs$ follows from~\eqref{eq:d2-size-degree}, and the last statement of the theorem is the definition of $\Gd$.
\end{proof}

The proof takes two limits in a fixed order. First the block length is fixed and the number $t$ of blocks tends to infinity, which removes the error of the rebalancing lemma. Then the block length tends to infinity, which removes the errors of Proposition~\ref{prop:d2-path-cost} and of the extraction.

\begin{proof}[Proof of Theorem~\ref{thm:main-depth2}]
By~\eqref{eq:d2-gamma} and Table~\ref{tab:d2-enclosures}, $\gamma<0.3779$. Apply Theorem~\ref{thm:d2-main} with $\varepsilon=0.3779-\gamma$ to obtain the stated integer factorizations. Equation~\eqref{eq:d2-size-degree} gives $\Sd{2}(H_n)=O(N^{1.3779})$. Change of ring preserves this upper bound.
\end{proof}

\begin{remark}[what is bounded, and what exists]\label{rem:d2-endpoints}
Theorems~\ref{thm:main-depth2} and~\ref{thm:d2-main} bound the degrees of the endpoints: the number of nonzero entries in every row of $\bfL$ and in every column of $\bfR$. No additional restriction is imposed on the numbers of nonzero entries in a column of $\bfL$ or in a row of $\bfR$. The coefficients are integers with $O(\log N)$ bits: the left factor of the nested-cover circuit is a $0$--$1$ matrix, the entries of its right factor are at most $4^{qn_0}$ in absolute value by item~(b) of Lemma~\ref{lem:d2-scaling}, orbit repair and restriction create no new coefficients, and a coefficient of a computation tree for $H_{mt}$ is a product of $t$ coefficients of the four base circuits.

The finite base circuit can be found by exhaustive search. For the one block length that the proof fixes, the base circuit exists by three probabilistic arguments: random families of roots and cores, random permutations in the orbit repair, and a random pair of orthogonal subspaces in Lemma~\ref{lem:d2-extract}. It is a finite object, and from it the circuits for all $n$ are built by the deterministic recursion~\eqref{eq:d2-tree}.
\end{remark}
% ---- end sec/06-depth2 ----

\appendix
% ---- begin app/A-sqrt ----
\section{Depth and Size near the Square Root}\label{sec:sqrt}

Theorem~\ref{thm:main-wh} prices a circuit for $H_n$ per layer and per coordinate. Since $\Ed{d}-1\ge1/(2d^2)$, it says that
\begin{equation}\label{eq:sqrt-perlayer}
2^{\,n/(2d^2)}\ \le\ \frac{\Sd{d}(H_n)}{dN}\ \le\ d^{O(1)}\,2^{\,O(n/d^2)},\qquad N=2^n,
\end{equation}
over the integers and over every field of characteristic other than~$2$. The exponent $n/d^2$ stops paying at depth about $\sqrt n$. Beyond that depth only the factor $d^{O(1)}$ is left to gain, and this section looks at that end of the tradeoff.

The left inequality of~\eqref{eq:sqrt-perlayer} already fixes two exponents. Both remarks are part of the size--depth corollary of Obuchi~\cite[Section~4]{Obu26}; see also~\cite{Met26}. First, a circuit of depth $d$ and size at most $Nn^{c}$ satisfies $2^{n/(2d^2)}\le n^{c}$, so $d\ge\sqrt{n/(2c\log n)}$ when $n\ge2$. Second, put $y\coloneqq(n\ln2)/d^2$. Then, at every depth $d\ge1$,
\[
\Bigl(\frac{\Sd{d}(H_n)}{N}\Bigr)^{2}\ \ge\ d^{2}\,2^{\,n/d^{2}}=(n\ln2)\,\frac{e^{y}}{y}\ \ge\ e\,n\ln2,
\qquad\text{so}\qquad\Sd{d}(H_n)\ge N\sqrt{e\,n\ln2}.
\]
In words, size $N\,n^{O(1)}$ forces depth $\Omega(\sqrt{n/\log 2n})$, and every depth needs size $\Omega(N\sqrt n)$. We show that the two exponents $1/2$ are attained by one and the same circuit, up to an arbitrarily small loss.

\begin{theorem}[the square-root regime]\label{thm:sqrt-main}
\begin{enumerate}
 \item[\textup{(1)}] For every $\varepsilon>0$ there is a constant $C_\varepsilon$ such that, for every $n\ge1$, each of the matrices $Z^{\otimes n}$ and $H_n$ has a layered linear circuit with integer coefficients of depth at most $C_\varepsilon n^{1/2+\varepsilon}$ and of size at most $C_\varepsilon N n^{1/2+\varepsilon}$, where $N=2^n$.
 \item[\textup{(2)}] For every $\varepsilon>0$ and every $q\ge2$ there is a constant $C_{q,\varepsilon}$ such that, for every field $\bbF$, every $n\ge1$, and all square matrices $A_1,\ldots,A_n$ over $\bbF$ of orders at most $q$, the matrix $A_1\otimes\cdots\otimes A_n$ has a circuit over $\bbF$ of depth at most $C_{q,\varepsilon}n^{1/2+\varepsilon}$ and of size at most $C_{q,\varepsilon}Nn^{1/2+\varepsilon}$, where $N$ is the order of the product.
\end{enumerate}
\end{theorem}

By Lemma~\ref{lem:prelim-ops}(f), the circuits of part~(1) work over every commutative ring with unit. Once the depth exceeds $n^{1/2+\varepsilon}$, they leave nothing to gain: the size is $dN$ up to lower-order terms, and this is what every circuit for an invertible matrix must spend.

\begin{corollary}\label{cor:sqrt-linear}
Fix $\varepsilon>0$. There are constants $c_\varepsilon$ and $n_\varepsilon$ such that, over the integers and over every field of characteristic other than~$2$, for all $n\ge n_\varepsilon$ and all $d\ge n^{1/2+\varepsilon}$,
\[
dN\ \le\ \Sd{d}(H_n)\ \le\ \bigl(1+c_\varepsilon n^{-\varepsilon/2}\bigr)\,dN,\qquad N=2^n.
\]
In particular $\Sd{d}(H_n)=(1+o(1))\,dN$ as $n\to\infty$, uniformly in $d\ge n^{1/2+\varepsilon}$. The same two inequalities hold over every field for $\Sd{d}(A_1\otimes\cdots\otimes A_n)$, where $A_1,\ldots,A_n$ are invertible matrices of orders between $2$ and $q$ and $N$ is the order of their product; the constants then depend on $q$ as well.
\end{corollary}

\begin{proof}[Proof of Corollary~\ref{cor:sqrt-linear}]
Over a field of characteristic other than~$2$ the matrix $H_n$ is invertible, because $H_n^2=NI$. By Lemma~\ref{lem:prelim-ops}(g), every layer of a circuit for $H_n$ has at least $N$ nonzero entries, so $\Sd{d}(H_n)\ge dN$. An integer circuit is a circuit over $\bbQ$, so the same bound holds over the integers.

For the upper bound let $C\coloneqq C_{\varepsilon/2}$ be the constant of Theorem~\ref{thm:sqrt-main}(1), and let $n$ be so large that $n^{\varepsilon/2}\ge C$. The theorem gives an integer circuit for $H_n$ of some depth $d_0\le Cn^{1/2+\varepsilon/2}\le n^{1/2+\varepsilon}\le d$ and of size at most $CNn^{1/2+\varepsilon/2}\le Cn^{-\varepsilon/2}\,dN$. Padding with $d-d_0$ identity layers (Lemma~\ref{lem:prelim-ops}(a)) gives $\Sd{d}(H_n)\le Cn^{-\varepsilon/2}\,dN+dN$ over the integers, hence over every field by Lemma~\ref{lem:prelim-ops}(f). For invertible factors of bounded order the argument is the same, with Theorem~\ref{thm:sqrt-main}(2) and the rank $N$ of the product.
\end{proof}

\paragraph{What is known, and what is new.}
A layered circuit with $S$ wires is in particular a circuit with at most $S$ binary linear gates, since a gate of fan-in $s$ can be replaced by at most $s$ binary linear gates. For this weaker measure the size bounds of Theorem~\ref{thm:sqrt-main} are, in essence, known over fields. For every prime $\ell$, circuits with $O_{\ell,\varepsilon}(\ell^{k}(1+k)^{1/2+\varepsilon})$ binary gates for the Fourier transform of the group $\bbF_\ell^{k}$ are constructed in~\cite[Theorem~5.1]{OpenAI26fourier}; for $\ell=2$ this transform is $H_k$. The same bound is derived from them for $Z^{\otimes n}$ over every field in~\cite[Lemma~6.1]{OpenAI26fourier}, and for Kronecker products of $n$ matrices of a fixed order over a field by Tomar~\cite[Corollary~5.11]{Tom26}. None of these constructions controls the depth. One reason lies in the model: with gates of fan-in two, an output that depends on all $N$ inputs has depth at least $\log N$. The more serious reason lies in the construction. Its recursion saves work by \emph{predicting} a long transform from short ones, and it repairs the errors of the prediction by a forward transform of almost full length, followed by an inverse transform, on a small fraction of the data. These two transforms cost little work. But they have to be performed one after the other, and each of them contains repairs of its own.

Our contribution is a way of scheduling the same construction. We keep every repairing transform as one recursive call. We bound the number of times such calls may be nested. When the bound is reached, we switch to the circuit of Theorem~\ref{thm:main-general}, at a depth of about the square root of the number of digits that are left. This circuit is wasteful in size but shallow, and nested repairs are rare enough to pay for it. Section~\ref{sec:sqrt-level} isolates what we use from~\cite{OpenAI26fourier}, in the form of a factorization with two kinds of recursive calls and an explicit count of each. Section~\ref{sec:sqrt-nest} bounds the nesting and proves both bounds for Fourier transforms over a cyclotomic ring. Section~\ref{sec:sqrt-primes} passes from Fourier transforms to $Z^{\otimes n}$, uses two primes to get rid of the denominators, and proves part~(1) of the theorem. Section~\ref{sec:sqrt-field} proves part~(2).

\subsection{Separating the two kinds of calls}\label{sec:sqrt-level}

Fix a prime $\ell$, let $\zeta$ be a primitive $\ell$-th root of unity, and put
\[
R_\ell\coloneqq\bbZ[1/\ell,\zeta],\qquad D_\ell\coloneqq\bigl(\zeta^{xy}\bigr)_{x,y\in\bbF_\ell}.
\]
The matrix $D_\ell^{\otimes k}$ has order $\ell^{k}$, and its rows and columns are indexed by strings of $k$ \emph{digits} in $\bbF_\ell$. It is the Fourier transform of the group $\bbF_\ell^{k}$. In this subsection and the next one we prove both bounds of Theorem~\ref{thm:sqrt-main} for these matrices.

\begin{proposition}\label{prop:sqrt-fourier}
For every prime $\ell$ and every $\varepsilon>0$ there is a constant $C_{\ell,\varepsilon}$ such that, for every $k\ge1$, the matrix $D_\ell^{\otimes k}$ has a circuit over $R_\ell$ of depth at most $C_{\ell,\varepsilon}k^{1/2+\varepsilon}$ and of size at most $C_{\ell,\varepsilon}\ell^{k}k^{1/2+\varepsilon}$.
\end{proposition}

The construction of~\cite[Sections~4 and~5]{OpenAI26fourier} is a recursion on the number of digits. We first describe one level of it in our own words, using the terms of that paper once, and then state exactly which of its features we use.

\paragraph{One level of the construction.}
Fix $1/2<\theta<1$ and a large integer $m\equiv1\pmod\ell$. The construction has a number $A$ of \emph{axes}, of order $m$, and it works for every $f\ge1$. A \emph{row} is a vector indexed by $\bbF_\ell^{Af}$, whose $Af$ digits are divided into $A$ axes of $f$ digits each. One level applies $S\coloneqq D_\ell^{\otimes Af}$ to each of the rows of a \emph{batch}, and it does so mostly by transforms $D_\ell^{\otimes f}$ along single axes. Going through the axes one by one takes $A$ such transforms per row. The level takes fewer than $A^{\theta}$ per row on average, and the exponent $\theta$ of the final bound is born here.

The saving rests on prediction and repair~\cite[Section~4]{OpenAI26fourier}. Up to a permutation and scalings, $S$ is a product $F=Q_1\cdots Q_m$ of $m$ commuting operators, the \emph{queries}. Each query is itself a Fourier transform, but only along a few of the axes, and all queries become diagonal after conjugation by $S$, that is, in the basis of \emph{frequencies}~\cite[Section~5.1]{OpenAI26fourier}. At one frequency the eigenvalue of $F$ is the product of the $m$ eigenvalues of the queries. A polynomial of degree $O_\ell(\sqrt{m\log m})$ in the queries cannot compute this product. But on a batch of independent rows, modified by all possible shifts, it does compute it at each frequency on all rows except a fraction less than $m^{-3}$. The polynomial is evaluated by $O_\ell(\sqrt{m\log m})$ \emph{pencil stages}; a stage replaces every row of the batch by a fixed linear combination of the rows and of their images under single queries. The rows on which the prediction fails change with the frequency, so the errors cannot be corrected in ordinary coordinates. Instead, a few linear combinations of the rows and of their predictions, the \emph{check rows}, are converted to the basis of frequencies by $S$. There a fixed \emph{spectral table} computes corrections from them, at each frequency separately, and the result is converted back by $S^{-1}$ and distributed over the batch. So $S$ and $S^{-1}$ are applied after all, but only to a fraction at most $m^{-3}$ of the rows.

A pencil stage still asks for all $m$ queries on every row. The second half of the construction~\cite[Sections~5.2 and~5.3]{OpenAI26fourier} executes a stage with few transforms per row. It runs the same program at many \emph{labels} in parallel, with a different choice of coordinates at each label, and it routes every query through \emph{rectangles} of labels: the rows of the source labels of a rectangle are added up in common coordinates, transformed, and sent to its destination labels. The rectangles carry weights for which all transfers between distinct labels cancel. On most rectangles, the \emph{free} ones, the transforms can be taken at the sources and at the destinations once for all $m$ queries; the remaining \emph{charged} rectangles are few. All these transforms are composed of \emph{calls}, and a call applies $D_\ell^{\otimes f}$ along one axis of one row, for all values of the other digits of that row.

For our purposes the operations of one level fall into three classes. An \emph{ordinary call} is a call as just described; up to a permutation of the coordinates it is a direct sum of $\ell^{(A-1)f}$ copies of $D_\ell^{\otimes f}$. A \emph{full-row call} applies $S=D_\ell^{\otimes Af}$ to one row; these are the conversions of the check rows. Everything else is a permutation of coordinates, a scaling, or a map that combines a bounded number of rows coordinate by coordinate. We call a product of such maps a \emph{pass}. In~\cite[Section~5.4]{OpenAI26fourier} only the total work is counted, and for that purpose a full-row conversion is carried out as $A$ calls, one along each axis. We do not do this, and we record separately how much there is of each kind of call and how many of the calls must follow one another.

\begin{proposition}[one level, after~\cite{OpenAI26fourier}]\label{prop:sqrt-level}
Let $\ell$ be a prime and let $1/2<\theta<1$. There is $m_0=m_0(\ell,\theta)\ge4$ such that for every integer $m\ge m_0$ with $m\equiv1\pmod\ell$ there are positive integers $A$, $r_0$ and $w$ with the following property. Let $k\ge A+r_0$ and $f\coloneqq\lfloor(k-r_0)/A\rfloor$, so that
\begin{equation}\label{eq:sqrt-f}
1\le f\le k/A\qquad\text{and}\qquad Af<k .
\end{equation}
Then there is a factorization over $R_\ell$
\begin{equation}\label{eq:sqrt-level}
D_\ell^{\otimes k}=\Pi_p\,\Sigma_p\,\Pi_{p-1}\,\Sigma_{p-1}\cdots\Pi_1\,\Sigma_1\,\Pi_0
\end{equation}
with the following properties.
\begin{enumerate}
 \item[\textup{(a)}] Every \emph{pass} $\Pi_i$ is a matrix with at most $w\ell^{k}$ nonzero entries.
 \item[\textup{(b)}] Every \emph{group} $\Sigma_i$ has the form $I_{u_i}\oplus\bigl(I_{n_i}\otimes D_\ell^{\otimes g_i}\bigr)$ with $u_i\le w\ell^{k}$ and $g_i\in\{f,Af\}$.
 \item[\textup{(c)}] At most $A^{\theta}/4$ groups have $g_i=f$, and $\sum_{i:\,g_i=f}n_i\,\ell^{f}\le\frac14A^{\theta}\,\ell^{k}$.
 \item[\textup{(d)}] At most two groups have $g_i=Af$, and $\sum_{i:\,g_i=Af}n_i\,\ell^{Af}\le4m^{-3}\,\ell^{k}$.
\end{enumerate}
\end{proposition}

A group is a set of calls of one kind that are executed at the same time, on disjoint sets of coordinates; the other $u_i$ coordinates wait. Properties (c) and (d) are the two counts on which the rest of the proof depends:
\begin{center}
\begin{tabular}{@{}lccc@{}}
\toprule
calls & digits per subproblem & groups in series & total order of the subproblems \\
\midrule
ordinary & $f$ & at most $A^{\theta}/4$ & at most $\frac14A^{\theta}\,\ell^{k}$ \\[2pt]
full-row & $Af$ & at most $2$ & at most $4m^{-3}\,\ell^{k}$ \\
\bottomrule
\end{tabular}
\end{center}
The last column counts a coordinate once for every call that it enters, so the first of its two entries exceeds $\ell^{k}$. The second entry is small. This is the fraction of the data on which the prediction has to be repaired, and it will pay for the fallback circuit.

\begin{proof}[Proof of Proposition~\ref{prop:sqrt-level}]
We go through the construction of~\cite[Sections~4 and~5]{OpenAI26fourier} and sort its operations into the three classes. The facts about the construction are quoted with their places in that paper. The arrangement of the calls into groups, and the decision to keep the conversions whole, are ours. Some letters differ: our $\delta$, $r_0$, $\beta$ are called $D$, $r$, $W$ in~\cite[Section~5.4]{OpenAI26fourier}, and the normalized size $U$ of Section~\ref{sec:sqrt-nest} corresponds to $T$ there.

\emph{Parameters.} Put $\eta\coloneqq(\theta-1/2)/2$. For given $\ell$, $\eta$ and $m$, the parameters of the routing are chosen in~\cite[Section~5.4]{OpenAI26fourier}: the set of labels has a certain size $\lambda$, and the auxiliary space of~\cite[Section~5.2]{OpenAI26fourier} has a dimension $\delta$ with $\delta=O_{\ell,\theta}(m^{\eta})$. The number of axes is $A\coloneqq2(m+\delta-1)$~\cite[Section~5.1]{OpenAI26fourier}, so that $A\ge2m$. The row operator $F=Q_1\cdots Q_m$ of~\cite[Section~5.1]{OpenAI26fourier} equals $\ell^{-Af/2}D_\ell^{\otimes Af}$ up to diagonal matrices and a permutation, and all queries are diagonalized by $S=D_\ell^{\otimes Af}$.

\emph{The program on one batch.} By~\cite[Theorem~4.1]{OpenAI26fourier} there are a batch width $\beta_0$ and a finite free extension ring $R'$ of $R_\ell$, of some rank $e$, both depending only on $\ell$ and $m$, and a program over $R'$ that applies $F$ to $\beta_0$ independent rows. The program consists of pencil stages, of maps that combine rows coordinate by coordinate, and of one spectral table. By the proof of that theorem the number of stages is at most some $p_m=O_\ell(\sqrt{m\log(2m)})$. The table acts on $2s$ check rows, where $s\le\beta_0/(2m^{3})$. The order of the operations around the table is that of~\cite[Lemma~4.4 and Figure~4]{OpenAI26fourier}: the $2s$ check rows are formed from the batch coordinate by coordinate; all of them are converted by $S$; the table is applied at each frequency; the $2s$ rows that it returns are converted by $S^{-1}$; and the result is combined with the batch coordinate by coordinate. The program is run at each of the $\lambda$ labels~\cite[Section~5.2]{OpenAI26fourier}. Altogether it acts on $\beta_0\lambda$ rows over $R'$.

\emph{Full-row calls.} The conversions of the check rows are the only applications of $S$ and of $S^{-1}$ to a row. We keep each of them as one full-row call. The forward conversions at all labels form one group, and so do the inverse conversions, since $S^{-1}=\ell^{-Af}\,\Pi\,S$ for the permutation matrix $\Pi$ of $x\mapsto-x$. Each of the two groups consists of $2s\lambda\le m^{-3}\beta_0\lambda$ rows over $R'$.

\emph{Ordinary calls.} All other transforms occur inside the pencil stages. In one stage, and for each power $a\in\{1,\ldots,\ell-1\}$ of the queries, three kinds of transforms are taken~\cite[Section~5.3 and Figure~5]{OpenAI26fourier}. At each source row of a free rectangle a partial transform is taken, once for all queries. For each charged rectangle and each query, a common kernel is applied to the sum of the source rows. At each destination row of a free rectangle the contributions of the $m$ queries are added, and a second partial transform is taken. Between these transforms the rows are only permuted, scaled, and combined coordinate by coordinate. Each transform acts on a work row of its own; where one row enters several transforms, copies of it are made first. Each transform is a product of at most $2\delta$ calls and of permutations and scalings: this is the count in the first sentence of~\cite[Section~5.4]{OpenAI26fourier} for the two endpoints of a free rectangle, and in~\cite[Section~5.3]{OpenAI26fourier} for the common kernels. We schedule a stage in three phases: first all transforms at the sources, then all common kernels, then all transforms at the destinations. This respects the order in which the data are produced. Within a phase, the $i$-th calls of all transforms act on different work rows, so they form one group, for $i=1,\ldots,2\delta$. A stage therefore needs at most $6\delta$ groups, and the level needs at most $6\delta p_m$ groups of ordinary calls. As for their number, by~\cite[Equation~(5.2)]{OpenAI26fourier} and the choice of the parameters made after it, the number of calls of one stage, divided by the number $\beta_0\lambda$ of rows, is $O_{\ell,\theta}(m^{\eta})$.

\emph{The extension ring.} The program has coefficients in $R'$ and accepts rows with entries in $R'$, whereas $F$ and the calls have coefficients in $R_\ell$. Fix a basis of $R'$ over $R_\ell$ and write a row over $R'$ as $e$ rows over $R_\ell$. A call acts on each of the $e$ component rows separately. A scalar of $R'$ acts on the components by a fixed $e\times e$ matrix over $R_\ell$. Since $F$ is $R_\ell$-linear, the program applies $F$ to every component row: one row over $R'$ carries $e$ independent rows over $R_\ell$. This is the device of~\cite[Section~5.4]{OpenAI26fourier}. It multiplies the number of rows and the number of calls of either kind by $e$, and it does not change the number of groups, because the calls on the $e$ components of one row are simultaneous. From now on a batch consists of $\beta\coloneqq e\beta_0\lambda$ rows over $R_\ell$.

\emph{The choice of $m_0$.} Per batch, we have found at most $6\delta p_m$ groups of ordinary calls, at most $O_{\ell,\theta}(m^{\eta})\,p_m\,\beta$ ordinary calls, and two groups of full-row calls with at most $m^{-3}\beta$ calls each. Both $6\delta p_m$ and $O_{\ell,\theta}(m^{\eta})\,p_m$ are $O_{\ell,\theta}\bigl(m^{1/2+\eta}\sqrt{\log(2m)}\bigr)$, which is $o(m^{\theta})$ as $m\to\infty$, and $A^{\theta}\ge m^{\theta}$. So there is $m_0\ge4$ such that for $m\ge m_0$ a batch needs at most $A^{\theta}/8$ groups of ordinary calls and at most $(A^{\theta}/8)\beta$ ordinary calls.

\emph{Batches of rows.} Let $r_0$ be the least integer with $\ell^{r_0}\ge\beta$, let $k\ge A+r_0$, and let $f$ be as in the statement; then~\eqref{eq:sqrt-f} holds and $r_0\le k-Af<r_0+A$. Divide the $k$ digits into $Af$ \emph{active} and $k-Af$ \emph{inactive} digits. Then
\[
D_\ell^{\otimes k}=\bigl(D_\ell^{\otimes(k-Af)}\otimes I\bigr)\bigl(I\otimes D_\ell^{\otimes Af}\bigr).
\]
The right factor applies $D_\ell^{\otimes Af}$ to each of $\ell^{k-Af}$ rows, one for each value of the inactive digits. The $r_0$ reserved digits guarantee that there are at least $\beta$ rows. Distribute the rows over $\lceil\ell^{k-Af}/\beta\rceil\le2\ell^{k-Af}/\beta$ batches, fill the last batch with zero rows, and run the program on all batches at the same time, with the same schedule. The number of groups does not change. The ordinary calls are at most $(A^{\theta}/8)\beta\cdot2\ell^{k-Af}/\beta$ in number, and each of them consists of copies of $D_\ell^{\otimes f}$ of total order $\ell^{Af}$; this gives~(c). Each of the two groups of full-row calls contains at most $m^{-3}\beta\cdot2\ell^{k-Af}/\beta$ copies of $D_\ell^{\otimes Af}$; this gives~(d). The left factor is a matrix with $\ell^{k-Af}<\ell^{r_0+A}$ nonzero entries in every row.

\emph{Passes.} Outside the calls, a batch uses a number of work rows and a number of operations that depend only on $\ell$, $\theta$ and $m$~\cite[Section~5.4]{OpenAI26fourier}. Each of these operations permutes and scales the coordinates of rows, or combines a bounded number of rows coordinate by coordinate; for the spectral table the coordinates are the frequencies. The same holds for copying rows, for adding zero rows and for discarding rows. In the matrix of such an operation every row has a bounded number of nonzero entries, and a product of boundedly many such matrices has the same property. Let $\Pi_i$ be the product of all operations between two consecutive groups; $\Pi_0$ contains those before the first group, and $\Pi_p$ those after the last group together with the left factor above. All vectors that occur have at most $w_0\,\ell^{Af}\cdot2\ell^{k-Af}/\beta$ coordinates, where $w_0$ is the number of work rows of a batch. So~(a) holds for a suitable $w$, and so does the bound on $u_i$ in~(b). In a group, the calls act on disjoint sets of coordinates and all other coordinates are left unchanged. After a permutation of the coordinates, which we move into the neighboring passes, the group has the form required in~(b); for the inverse conversions the permutation $\Pi$ and the scaling by $\ell^{-Af}$ are moved into the next pass as well.
\end{proof}

\subsection{Bounding the nesting}\label{sec:sqrt-nest}

The factorization~\eqref{eq:sqrt-level} invites a recursion, and the question is what to do with the full-row calls. Suppose that each of them is carried out as $A$ ordinary calls along the $A$ axes, as in the count of the total work. These $A$ calls act on the same row, so they follow one another, and the depth $T(k)$ of the resulting circuit satisfies $T(k)\ge2A\,T(f)$ with $f\approx k/A$. This grows faster than $k$, which is the depth of the trivial circuit that transforms one digit per layer. So a full-row call should stay whole. But then it is a transform on $Af>k-A-r_0$ digits, almost as long as the one we started from, and it contains two full-row calls of its own. If this is repeated without limit, the depth doubles each time the number of digits drops by a constant, and it becomes exponential in $k$.

The way out is a \emph{budget}. A circuit with budget $r$ may contain full-row calls, and these get the budget $r-1$. A circuit with budget $0$ contains no calls at all: it is the circuit of Theorem~\ref{thm:main-general}. The budget counts nesting along a chain of ancestors in the tree of calls, not along a path of the circuit. A path may run through the forward conversion and then through the inverse conversion, which are siblings with the same budget; this is why the depth below contains the term $2\,T(Af,r-1)$. The ordinary calls keep the full budget $r$, since they shorten the transform by the factor $A$ and are harmless.

\paragraph{The circuits.}
Fix $\ell$ and $\theta$, an integer $m\ge m_0(\ell,\theta)$ with $m\equiv1\pmod\ell$, and the numbers $A$, $r_0$, $w$ of Proposition~\ref{prop:sqrt-level}. For $k\ge1$ and $r\ge0$ we define a circuit $\frC(k,r)$ for $D_\ell^{\otimes k}$ over $R_\ell$ by recursion on $k$.
\begin{enumerate}
 \item[\textup{(i)}] If $r=0$, then $\frC(k,0)$ is a circuit of depth $\lceil\sqrt k\,\rceil$ and of the size guaranteed by~\eqref{eq:main-upper} for the $k$-fold Kronecker power of $D_\ell$ over the ring $R_\ell$.
 \item[\textup{(ii)}] If $r\ge1$ and $k<A+r_0$, then $\frC(k,r)$ is the single layer $D_\ell^{\otimes k}$.
 \item[\textup{(iii)}] If $r\ge1$ and $k\ge A+r_0$, then $\frC(k,r)$ follows the factorization~\eqref{eq:sqrt-level}. Every pass is one layer. In a group with $g_i=f$, every copy of $D_\ell^{\otimes f}$ is computed by $\frC(f,r)$. In a group with $g_i=Af$, every copy of $D_\ell^{\otimes Af}$ is computed by $\frC(Af,r-1)$. The remaining $u_i$ coordinates of the group are carried by identity layers.
\end{enumerate}
By~\eqref{eq:sqrt-f} both $f$ and $Af$ are smaller than $k$, so the recursion is well founded. All calls of one group use the same circuit, so they have the same depth, and no padding is needed inside a group. Let $T(k,r)$ be the depth of $\frC(k,r)$, and let $U(k,r)$ be its size divided by $\ell^{k}$.

\begin{lemma}[the two recurrences]\label{lem:sqrt-rec}
Let $a\coloneqq A^{\theta}/4$, let $C$ be the absolute constant of Theorem~\ref{thm:main-general}, and put $B\coloneqq\max\{1,C/2\}$. Then
\[
T(k,0)=\lceil\sqrt k\,\rceil,\qquad U(k,0)\le(2\ell^{2})^{C}k^{B}\qquad\text{for all }k\ge1,
\]
and $T(k,r)=1$, $U(k,r)\le\ell^{A+r_0}$ for $r\ge1$ and $k<A+r_0$. For $r\ge1$ and $k\ge A+r_0$, with $f=\lfloor(k-r_0)/A\rfloor$,
\begin{align}
T(k,r)&\le a\,T(f,r)+2\,T(Af,r-1)+(a+3),\label{eq:sqrt-recT}\\
U(k,r)&\le a\,U(f,r)+4m^{-3}\,U(Af,r-1)+w\,(a+3)+w\,T(k,r).\label{eq:sqrt-recU}
\end{align}
\end{lemma}

\begin{proof}[Proof of Lemma~\ref{lem:sqrt-rec}]
For $r=0$ we apply~\eqref{eq:main-upper} with $n=k$ factors of order $q=\ell$ and with $d=\lceil\sqrt k\,\rceil$. Since $d\le2\sqrt k$ and $k/d^{2}\le1$, the size divided by $\ell^{k}$ is at most
\[
(d\ell)^{C}\,\bigl(\ell^{k}\bigr)^{C/d^{2}}\le\bigl(2\ell\sqrt k\,\bigr)^{C}\ell^{C}=(2\ell^{2})^{C}k^{C/2}.
\]
In case~(ii) the single layer has $\ell^{2k}$ entries. Now consider case~(iii). The factorization~\eqref{eq:sqrt-level} has $p+1$ passes, and $p\le a+2$ by~(c) and~(d) of Proposition~\ref{prop:sqrt-level}. The depth of $\frC(k,r)$ is $p+1$ plus the sum of the depths of the groups; a group has depth $T(f,r)$ or $T(Af,r-1)$, at most $a$ groups are of the first kind and at most two of the second. This is~\eqref{eq:sqrt-recT}.

The wires of $\frC(k,r)$ are of three kinds. The passes have at most $(p+1)\,w\ell^{k}\le(a+3)\,w\ell^{k}$ wires by~(a). The identity layers of a group of depth $t$ have $u_it\le w\ell^{k}t$ wires by~(b), and the depths of the groups add up to less than $T(k,r)$; so waiting costs at most $w\ell^{k}\,T(k,r)$ wires. Finally, a group with $g_i=f$ contains $n_i$ copies of $\frC(f,r)$, with $n_i\,\ell^{f}\,U(f,r)$ wires, and by~(c) these groups have at most $a\,\ell^{k}\,U(f,r)$ wires together. In the same way the groups with $g_i=Af$ have at most $4m^{-3}\ell^{k}\,U(Af,r-1)$ wires by~(d). Dividing by $\ell^{k}$ gives~\eqref{eq:sqrt-recU}. The wires on which a call waits inside itself are counted in the size of that call.
\end{proof}

The term $w\,T(k,r)$ is the price of waiting. While a group is executed, the level keeps a bounded number of rows per batch in store, of total dimension at most $w\ell^{k}$, and each layer of waiting costs one wire per stored coordinate.

\begin{lemma}[solution]\label{lem:sqrt-solution}
Let $a$ and $B$ be as in Lemma~\ref{lem:sqrt-rec}, and put
\[
C_1\coloneqq2(a+3),\qquad C_2\coloneqq\max\bigl\{(2\ell^{2})^{C},\ \ell^{A+r_0},\ 2w(a+3+C_1)\bigr\}.
\]
Then, for all $k\ge1$ and $r\ge0$,
\begin{equation}\label{eq:sqrt-solution}
T(k,r)\le C_1\,8^{r}k^{\theta}\qquad\text{and}\qquad U(k,r)\le C_2\bigl(8^{r}k^{\theta}+m^{-r}k^{B}\bigr).
\end{equation}
\end{lemma}

The two terms of the second bound have separate origins. The term $8^{r}k^{\theta}$ is the work of the construction, and the factor $8^{r}$ is what the serial repairs cost. The term $m^{-r}k^{B}$ is the fallback circuit, which costs $k^{B}$ per coordinate instead of $k^{\theta}$ but is reached only through $r$ nested repairs, each of which passes on a fraction at most $4m^{-3}$ of the data.

\begin{proof}[Proof of Lemma~\ref{lem:sqrt-solution}]
We use induction on $k$. If $r=0$, then $T(k,0)\le2\sqrt k\le C_1k^{\theta}$ and $U(k,0)\le C_2k^{B}$ by Lemma~\ref{lem:sqrt-rec}. If $r\ge1$ and $k<A+r_0$, then $T(k,r)=1\le C_1$ and $U(k,r)\le C_2$. Let now $r\ge1$ and $k\ge A+r_0$, and assume~\eqref{eq:sqrt-solution} for all smaller values of $k$ and all budgets. We bound the three terms of~\eqref{eq:sqrt-recT}. Since $f\le k/A$,
\[
a\,T(f,r)\le\frac{A^{\theta}}4\,C_1\,8^{r}\Bigl(\frac kA\Bigr)^{\theta}=\frac14\,C_1\,8^{r}k^{\theta}.
\]
Since $Af<k$, we have $2\,T(Af,r-1)\le2\,C_1\,8^{r-1}k^{\theta}=\frac14C_1\,8^{r}k^{\theta}$. Finally $a+3=\frac12C_1\le\frac12C_1\,8^{r}k^{\theta}$. The sum is at most $C_1\,8^{r}k^{\theta}$.

For~\eqref{eq:sqrt-recU} we treat the two monomials $8^{r}k^{\theta}$ and $m^{-r}k^{B}$ separately. By $f\le k/A$ and $B\ge1>\theta$,
\[
a\,U(f,r)\le\frac{A^{\theta}}4\,C_2\Bigl(8^{r}\frac{k^{\theta}}{A^{\theta}}+m^{-r}\frac{k^{B}}{A^{B}}\Bigr)\le\frac14\,C_2\bigl(8^{r}k^{\theta}+m^{-r}k^{B}\bigr).
\]
By $Af<k$,
\[
4m^{-3}\,U(Af,r-1)\le4m^{-3}C_2\bigl(8^{r-1}k^{\theta}+m^{-(r-1)}k^{B}\bigr)=C_2\Bigl(\frac{1}{2m^{3}}\,8^{r}k^{\theta}+\frac4{m^{2}}\,m^{-r}k^{B}\Bigr),
\]
and $1/(2m^{3})\le1/4$ and $4/m^{2}\le1/4$ because $m\ge4$. The last two terms of~\eqref{eq:sqrt-recU} are at most $w(a+3)+w\,C_1\,8^{r}k^{\theta}\le w(a+3+C_1)\,8^{r}k^{\theta}\le\frac12C_2\,8^{r}k^{\theta}$, by the bound on $T(k,r)$ just proved. Altogether the coefficient of $C_2\,8^{r}k^{\theta}$ is at most $\frac14+\frac14+\frac12$, and that of $C_2\,m^{-r}k^{B}$ is at most $\frac14+\frac14$.
\end{proof}

\begin{proof}[Proof of Proposition~\ref{prop:sqrt-fourier}]
We may assume $\varepsilon<1$. The order of the choices matters. The exponent $B$ of Lemma~\ref{lem:sqrt-rec} is absolute. Put $\theta\coloneqq1/2+\varepsilon/2$, and then choose an integer $m\equiv1\pmod\ell$ with
\[
m\ge m_0(\ell,\theta)\qquad\text{and}\qquad\log m\ge6B/\varepsilon .
\]
This fixes $A$, $r_0$, $w$, and with them $C_1$ and $C_2$; all of them depend only on $\ell$ and $\varepsilon$. For given $k$ take the budget $r\coloneqq\lceil B\log_mk\rceil$. Then $m^{-r}k^{B}\le1$, and
\[
8^{r}\le8\cdot8^{B\log_mk}=8\,k^{3B/\log m}\le8\,k^{\varepsilon/2}.
\]
By~\eqref{eq:sqrt-solution}, the circuit $\frC(k,r)$ has depth at most $8C_1k^{\theta+\varepsilon/2}=8C_1k^{1/2+\varepsilon}$, and its size is at most $\ell^{k}\,C_2(8k^{1/2+\varepsilon}+1)\le9C_2\,\ell^{k}k^{1/2+\varepsilon}$.
\end{proof}

The proof shows where the loss $\varepsilon$ goes. One half of it is the exponent $\theta$ of the construction of~\cite{OpenAI26fourier}. The other half is the factor $8^{r}$: a budget of $B\log_mk$ nested repairs suffices because each nesting divides the affected data by more than $m$, and it costs only $k^{3B/\log m}$ because $m$ is a large constant.

\subsection{Two primes give integer circuits}\label{sec:sqrt-primes}

Fourier transforms are not what Theorem~\ref{thm:sqrt-main} asks for, and the ring $R_\ell$ is not the ring of integers. The passage from $D_\ell^{\otimes k}$ to $Z^{\otimes n}$ uses an observation from the proof of~\cite[Lemma~6.1]{OpenAI26fourier}: if a matrix of fixed order is a product of permutation matrices, invertible diagonal matrices and matrices that act as $D_\ell$ on $\ell$ of the coordinates, then its Kronecker powers reduce to the matrices $D_\ell^{\otimes t}$. In that proof such a product is obtained for $Z^{\tp}\otimes Z^{\tp}$ from the fact that the three kinds of matrices generate the group $\mathrm{GL}_4$ over an algebraically closed field. The argument is not explicit, and its coefficients lie in extension fields that depend on the characteristic. Tomar~\cite[Theorem~5.9]{Tom26} has an explicit product for $Z$ in terms of $H_1$, over rings in which $30$ is a unit. For integer circuits we need more: two products whose coefficients have coprime denominators. We construct them over $R_5$ and $R_7$. The circuits that result have denominators that are powers of $5$ and of $7$, respectively, and B\'ezout's identity combines them.

\paragraph{One addition.}
Let $\ell\in\{5,7\}$. All matrices of this paragraph have order $16$ and entries in $R_\ell$; their rows and columns are indexed by the \emph{coordinates} $0,1,\ldots,15$, and $e_0,\ldots,e_{15}$ are the unit vectors. A \emph{local Fourier matrix} on an $\ell$-element set $\calB$ of coordinates is a matrix that, for some bijection $\phi\colon\bbF_\ell\to\calB$, has the entry $\zeta^{xy}$ at $(\phi(x),\phi(y))$ for all $x,y\in\bbF_\ell$, ones at the diagonal positions outside $\calB$, and zeros elsewhere. A \emph{letter} is a permutation matrix, an invertible diagonal matrix, or a local Fourier matrix. The inverse of a local Fourier matrix $F$ is a product of three letters: it is $\Delta\,\Pi\,F$, where $\Pi$ is the permutation matrix of $\phi(x)\mapsto\phi(-x)$ and $\Delta$ scales the coordinates in $\calB$ by $\ell^{-1}$.

We want to write the addition $I+e_je_0^{\tp}$ of coordinate $0$ to a coordinate $j$ as a product of letters. The idea is to conjugate a scaling of coordinate $0$ by a product $G$ of two local Fourier matrices with a diagonal matrix in between. This gives a rank-one perturbation $I+(\zeta-1)uv^{\tp}$ of the identity, where $u$ is the column of $G$ and $v^{\tp}$ is the row of $G^{-1}$ with index~$0$. Such a matrix leads to an addition from coordinate $0$ if $u_0=0$ while $v_0$ is a unit. If coordinate $0$ is the first coordinate of both Fourier blocks, then $u_0$ is the sum of the diagonal weights over the common coordinates of the two blocks, and $v_0$ is $\ell^{-2}$ times the sum of their reciprocals. Two common coordinates do not suffice: if two weights add up to zero, so do their reciprocals. Three do.

\begin{lemma}[one addition]\label{lem:sqrt-add}
Let $\ell\in\{5,7\}$. For all distinct coordinates $s,t\in\{0,\ldots,15\}$, the matrix $I+e_te_s^{\tp}$ is a product of at most $54$ letters over $R_\ell$, of which $16$ are local Fourier matrices.
\end{lemma}

\begin{proof}[Proof of Lemma~\ref{lem:sqrt-add}]
\emph{Units.} Since $\prod_{i=1}^{\ell-1}(X-\zeta^{i})=1+X+\cdots+X^{\ell-1}$, we have $\prod_{i=1}^{\ell-1}(1-\zeta^{i})=\ell$. Hence $1-\zeta^{i}$ is a unit of $R_\ell$ whenever $\ell\nmid i$, and so are $1+\zeta=(1-\zeta^{2})/(1-\zeta)$ and $1+\zeta+\zeta^{2}=(1-\zeta^{3})/(1-\zeta)$. Here we use $\ell>3$.

\emph{The matrix $G$.} Choose two $\ell$-element sets $\calB$ and $\calC$ of coordinates that have exactly three common coordinates, one of which is~$0$, and choose $j\in\calC\setminus\calB$. For example, $\calB=\{0,\ldots,\ell-1\}$, $\calC=\{0,1,2\}\cup\{\ell,\ldots,2\ell-4\}$ and $j=\ell$; the two sets occupy $2\ell-3\le11$ of the $16$ coordinates. Let $F_{\calB}$ be the local Fourier matrix of a bijection $\bbF_\ell\to\calB$ that maps $0$ to the coordinate~$0$, and define $F_{\calC}$ in the same way. Then the row and the column of $F_{\calB}$ with index~$0$ are equal to the indicator vector $\bfone_{\calB}$, and the row and the column of $F_{\calB}^{-1}$ with index~$0$ are equal to $\ell^{-1}\bfone_{\calB}$; the same holds for $\calC$. Let $\bfw$ be the vector with the entries
\[
1,\qquad\zeta,\qquad-1-\zeta
\]
at the three common coordinates, in any order, and with the entry $1$ at all other coordinates. Its entries are units. The three special entries add up to $0$, and their reciprocals add up to
\[
\kappa\coloneqq1+\zeta^{-1}-\frac1{1+\zeta}=\frac{1+\zeta+\zeta^{2}}{\zeta(1+\zeta)}=\frac{1-\zeta^{3}}{\zeta\,(1-\zeta^{2})},
\]
which is a unit. Put
\[
G\coloneqq F_{\calB}\,\diag(\bfw)\,F_{\calC},\qquad u\coloneqq Ge_0,\qquad v^{\tp}\coloneqq e_0^{\tp}G^{-1}.
\]
Now $F_{\calC}\,e_0=\bfone_{\calC}$, so $u=F_{\calB}\,\bfw'$, where $\bfw'$ agrees with $\bfw$ on $\calC$ and vanishes outside $\calC$. The coordinate $0$ of $u$ is $\bfone_{\calB}^{\tp}\bfw'$, the sum of the three special entries. The matrix $F_{\calB}$ does not touch the coordinate $j\notin\calB$, so $u_j$ is the entry of $\bfw$ at $j$, which is $1$. In the same way $v^{\tp}=\ell^{-1}\bfw''^{\tp}F_{\calB}^{-1}$, where $\bfw''$ carries the reciprocals of the entries of $\bfw$ on $\calC$ and vanishes outside $\calC$, and $v_0=\ell^{-2}\,\bfw''^{\tp}\bfone_{\calB}$. Thus
\begin{equation}\label{eq:sqrt-uv}
u_0=0,\qquad u_j=1,\qquad v_0=\frac{\kappa}{\ell^{2}}\in R_\ell^{\times}.
\end{equation}

\emph{A commutator that adds.} Let $\Lambda_i\coloneqq I+(\zeta-1)e_ie_i^{\tp}$ be the matrix that scales the coordinate $i$ by $\zeta$. Put
\[
M\coloneqq G\Lambda_0G^{-1}=I+(\zeta-1)\,uv^{\tp},\qquad\text{so that}\qquad M^{-1}=G\Lambda_0^{-1}G^{-1}=I+(\zeta^{-1}-1)\,uv^{\tp}.
\]
Since $u_0=0$, we have $e_0^{\tp}M=e_0^{\tp}=e_0^{\tp}M^{-1}$, and $Me_0=e_0+(\zeta-1)v_0\,u$. Therefore
\[
M\Lambda_0M^{-1}=I+(\zeta-1)\,(Me_0)\,(e_0^{\tp}M^{-1})=\Lambda_0+(\zeta-1)^{2}v_0\,ue_0^{\tp}.
\]
Multiplying by $\Lambda_0^{-1}$ from the right and using $e_0^{\tp}\Lambda_0^{-1}=\zeta^{-1}e_0^{\tp}$, we get
\begin{equation}\label{eq:sqrt-P}
P\coloneqq M\Lambda_0M^{-1}\Lambda_0^{-1}=I+c\,ue_0^{\tp},\qquad c\coloneqq(\zeta-1)(1-\zeta^{-1})\,v_0 .
\end{equation}
The matrix $P$ adds multiples of the coordinate $0$ to all coordinates in the support of $u$, and $P^{-1}=I-c\,ue_0^{\tp}$ because $e_0^{\tp}u=0$.

\emph{Isolating one coordinate.} We have $\Lambda_jP\Lambda_j^{-1}=I+c\,(\Lambda_ju)\,e_0^{\tp}$, since $j\ne0$, and $\Lambda_ju=u+(\zeta-1)u_j\,e_j=u+(\zeta-1)\,e_j$. Using $e_0^{\tp}u=0$ once more,
\begin{equation}\label{eq:sqrt-comm}
\Lambda_jP\Lambda_j^{-1}P^{-1}=\bigl(I+c\,ue_0^{\tp}+c(\zeta-1)\,e_je_0^{\tp}\bigr)\bigl(I-c\,ue_0^{\tp}\bigr)=I+c(\zeta-1)\,e_je_0^{\tp}.
\end{equation}
The coefficient $\gamma\coloneqq c(\zeta-1)=(\zeta-1)^{3}\zeta^{-1}v_0$ is a unit by~\eqref{eq:sqrt-uv}. If $\Delta$ scales the coordinate $j$ by $\gamma^{-1}$, then $\Delta\,(I+\gamma\,e_je_0^{\tp})\,\Delta^{-1}=I+e_je_0^{\tp}$.

\emph{Counting.} The matrix $G$ is a product of $3$ letters and $G^{-1}$ of $7$, so $M$ and $M^{-1}$ are products of $11$ letters, $P$ and $P^{-1}$ of $24$, the commutator~\eqref{eq:sqrt-comm} of $50$, and $I+e_je_0^{\tp}$ of $52$; among them are $16$ local Fourier matrices. Finally $I+e_te_s^{\tp}=\Pi\,(I+e_je_0^{\tp})\,\Pi^{-1}$ for a permutation matrix $\Pi$ with $\Pi e_0=e_s$ and $\Pi e_j=e_t$.
\end{proof}

\paragraph{Kronecker products of words.}
The next two lemmas turn a product of letters into a circuit for its Kronecker powers. They are stated for mixed products, because Section~\ref{sec:sqrt-field} needs them in that form. Let $Y$ be a square matrix of order $b$ over $\RR$. We say that a square matrix $X$ of order $c$ \emph{acts as $Y$ on a block} if there is an injective map $\phi\colon[b]\to[c]$ such that $X$ has the entry $Y[x,y]$ at $(\phi(x),\phi(y))$ for all $x,y\in[b]$, ones at the diagonal positions outside the image of $\phi$, and zeros elsewhere. A local Fourier matrix acts as $D_\ell$ on a block.

\begin{lemma}[blocks]\label{lem:sqrt-blocks}
Let $Y$ be a square matrix of order $b$ over $\RR$. For $i\in[n]$, let $X_i$ be a square matrix of order $c_i$ over $\RR$ that is the identity or acts as $Y$ on a block. Then, after one permutation applied to its rows and to its columns, $X_1\otimes\cdots\otimes X_n$ is a direct sum of matrices $Y^{\otimes t}$ with $0\le t\le n$, where $Y^{\otimes0}=(1)$. The orders of the summands add up to $c_1\cdots c_n$.
\end{lemma}

\begin{proof}[Proof of Lemma~\ref{lem:sqrt-blocks}]
Let $I_0$ be the set of all $i$ for which $X_i$ acts as $Y$ on a block, with the map $\phi_i$ and the image $\calB_i$. For an index $x=(x_1,\ldots,x_n)$ of the product, let $\sigma(x)\coloneqq\{i\in I_0:x_i\in\calB_i\}$. The entry of $X_1\otimes\cdots\otimes X_n$ at $(x,y)$ is $\prod_iX_i[x_i,y_i]$. If it is nonzero then, for every $i$, either $i\in I_0$ and $x_i,y_i\in\calB_i$, or $x_i=y_i$. Hence $\sigma(x)=\sigma(y)$, and $x_i=y_i$ for all $i\notin\sigma(x)$. So the matrix is block diagonal with respect to the partition of the indices into classes on which $\sigma(x)$ and the digits $x_i$ with $i\notin\sigma(x)$ are constant. On the class with $\sigma(x)=\sigma$ the indices are parametrized by $[b]^{\sigma}$ through the maps $\phi_i$, the entry at $(x,y)$ is $\prod_{i\in\sigma}Y[\phi_i^{-1}(x_i),\phi_i^{-1}(y_i)]$, and the block is $Y^{\otimes\abs{\sigma}}$. The classes partition the index set.
\end{proof}

\begin{lemma}[blocks in parallel]\label{lem:sqrt-parallel}
Let $X$ be a square matrix of order $N$ over $\RR$ that is, after permutations of its rows and of its columns, a direct sum of square matrices $X_1,\ldots,X_p$ of orders $N_1,\ldots,N_p$. Let $\tau\ge1$ be an integer and $\mu\ge0$ a real number, and suppose that every $X_i$ has a circuit of depth at most $\tau$ and of size at most $\mu N_i$. Then $X$ has a circuit of depth exactly $\tau$ and of size at most $(\mu+\tau)N$.
\end{lemma}

\begin{proof}[Proof of Lemma~\ref{lem:sqrt-parallel}]
Pad the circuit of $X_i$ to depth $\tau$ with identity layers; by Lemma~\ref{lem:prelim-ops}(a) its size is then at most $(\mu+\tau)N_i$. Take the direct sum of these circuits (Lemma~\ref{lem:prelim-ops}(e)) and move the two permutations into the last and the first layer (Lemma~\ref{lem:prelim-ops}(c)).
\end{proof}

\begin{proof}[Proof of Theorem~\ref{thm:sqrt-main}\textup{(1)}]
Fix $\varepsilon>0$. All constants below depend only on $\varepsilon$.

\emph{Step 1: $Z^{\otimes4h}$ over $R_\ell$.} Let $\ell\in\{5,7\}$. Index the $16$ coordinates by the subsets of $\{1,2,3,4\}$. The matrix $I\otimes\cdots\otimes Z\otimes\cdots\otimes I$ with $Z$ in position $i$ adds the coordinate $J$ to the coordinate $J\cup\{i\}$ for each of the eight sets $J\not\ni i$, so
\[
Z^{\otimes4}=\prod_{i=1}^{4}\ \prod_{J\not\ni i}\bigl(I+e_{J\cup\{i\}}\,e_J^{\tp}\bigr)
\]
is a product of $32$ additions. By Lemma~\ref{lem:sqrt-add}, $Z^{\otimes4}=X_s\cdots X_1$ for letters $X_1,\ldots,X_s$ over $R_\ell$, with $s\le32\cdot54$. For $h\ge1$,
\[
Z^{\otimes4h}=\bigl(Z^{\otimes4}\bigr)^{\otimes h}=X_s^{\otimes h}\cdots X_1^{\otimes h}.
\]
If $X_i$ is a permutation matrix or a diagonal matrix, so is $X_i^{\otimes h}$, and it is one layer with $16^{h}$ wires. If $X_i$ is a local Fourier matrix, then by Lemma~\ref{lem:sqrt-blocks} the matrix $X_i^{\otimes h}$ is a direct sum of matrices $D_\ell^{\otimes t}$ with $0\le t\le h$, after a permutation. Let $c\coloneqq\max\{1,C_{5,\varepsilon},C_{7,\varepsilon}\}$ with the constants of Proposition~\ref{prop:sqrt-fourier}. Each summand of order $\ell^{t}$ has a circuit of depth at most $ch^{1/2+\varepsilon}$ and of size at most $c\,\ell^{t}h^{1/2+\varepsilon}$; for $t=0$ this is trivial. By Lemma~\ref{lem:sqrt-parallel}, $X_i^{\otimes h}$ has a circuit of depth $\lceil ch^{1/2+\varepsilon}\rceil$ and of size at most $(2ch^{1/2+\varepsilon}+1)\,16^{h}$. Concatenating the $s$ circuits, we obtain a circuit for $Z^{\otimes4h}$ over $R_\ell$ of depth at most $c'h^{1/2+\varepsilon}$ and of size at most $c'\,16^{h}h^{1/2+\varepsilon}$, where $c'\coloneqq32\cdot54\cdot(2c+1)$.

\emph{Step 2: from $R_\ell$ to $\bbZ[1/\ell]$.} The minimal polynomial of $\zeta$ is monic of degree $\ell-1$, so $1,\zeta,\ldots,\zeta^{\ell-2}$ is a basis of $R_\ell$ as a module over $\bbZ[1/\ell]$. Let $\rho(a)$ be the matrix of the multiplication by $a\in R_\ell$ in this basis. Then $\rho$ is a ring homomorphism from $R_\ell$ to the ring of matrices of order $\ell-1$ over $\bbZ[1/\ell]$, and $\rho(a)=aI$ for $a\in\bbZ[1/\ell]$. Apply $\rho$ to every entry of every layer $L_i$ of a circuit $M=L_d\cdots L_1$ over $R_\ell$. The resulting block matrices $\rho(L_i)$ have at most $(\ell-1)^{2}\nnz(L_i)$ nonzero entries, and $\rho(L_d)\cdots\rho(L_1)=\rho(M)$. If $M$ has entries in $\bbZ[1/\ell]$, then $\rho(M)=M\otimes I_{\ell-1}$. Feed the inputs into the first basis coordinate and read the outputs from the first basis coordinate, that is, delete all other columns of $\rho(L_1)$ and all other rows of $\rho(L_d)$. This is a circuit for $M$ over $\bbZ[1/\ell]$ of the same depth and of at most $(\ell-1)^{2}\le36$ times the size.

\emph{Step 3: clearing denominators.} A layer over $\bbZ[1/\ell]$ has finitely many entries, so it becomes an integer matrix after multiplication by a power of $\ell$, and its number of nonzero entries does not change. Doing this for every layer of the circuits of Step~2, and padding the shallower of the two circuits by identity layers, we obtain integer circuits of a common depth $\tau\ge2$,
\[
5^{a}\,Z^{\otimes4h}=L_\tau\cdots L_1\qquad\text{and}\qquad7^{b}\,Z^{\otimes4h}=L'_\tau\cdots L'_1,
\]
for some $a,b\ge0$, with $\tau\le c'h^{1/2+\varepsilon}+1$ and with sizes at most $(36c'+c')\,16^{h}h^{1/2+\varepsilon}+16^{h}$.

\emph{Step 4: B\'ezout.} Choose integers $x,y$ with $x\,5^{a}+y\,7^{b}=1$. Then
\[
Z^{\otimes4h}=\begin{pmatrix}x\,L_\tau&y\,L'_\tau\end{pmatrix}\begin{pmatrix}L_{\tau-1}&\\&L'_{\tau-1}\end{pmatrix}\cdots\begin{pmatrix}L_{2}&\\&L'_{2}\end{pmatrix}\begin{pmatrix}L_1\\L'_1\end{pmatrix}
\]
is an integer circuit of depth $\tau$ whose size is the sum of the two sizes.

\emph{Step 5: all $n$, and $H_n$.} Write $n=4h+n'$ with $0\le n'\le3$. Then $Z^{\otimes n}=(Z^{\otimes4h}\otimes I)(I\otimes Z^{\otimes n'})$. The first factor is a direct sum of $2^{n'}$ copies of $Z^{\otimes4h}$, and the second is one layer with $3^{n'}\,2^{4h}\le4N$ wires; for $h=0$ only the second factor is present. This gives an integer circuit for $Z^{\otimes n}$ of depth at most $c''n^{1/2+\varepsilon}$ and of size at most $c''Nn^{1/2+\varepsilon}$. Finally $H_1=Z\,\diag(1,-2)\,Z^{\tp}$, hence
\[
H_n=Z^{\otimes n}\,\diag(1,-2)^{\otimes n}\,\bigl(Z^{\otimes n}\bigr)^{\tp}.
\]
The transposed circuit computes the transposed matrix (Lemma~\ref{lem:prelim-ops}(b)), and the diagonal matrix is absorbed into an adjacent layer (Lemma~\ref{lem:prelim-ops}(c)). So $H_n$ has an integer circuit of twice the depth and twice the size.
\end{proof}

\subsection{Bounded order over any field}\label{sec:sqrt-field}

Over a field, elimination writes every square matrix as a product of permutation matrices, diagonal matrices and additions of one coordinate to another, and the number of factors depends only on the order. If the $n$ factors of a Kronecker product are written in this way and their steps are aligned, then all additions of one step can be performed together, and Lemma~\ref{lem:sqrt-blocks} reduces such a step to the matrices $Z^{\otimes t}$. This synchronization of words along the axes of a Kronecker product is used in~\cite[Section~6.1]{OpenAI26fourier} and, for the number of binary gates of products of matrices of a fixed order, in the proof of~\cite[Corollary~5.11]{Tom26}. We repeat it for layered circuits, where the depth of a step has to be controlled as well.

\begin{proof}[Proof of Theorem~\ref{thm:sqrt-main}\textup{(2)}]
A factor of order $1$ is a scalar. We multiply it into one of the other factors, which lowers the number of factors; if there is no other factor, the product has order $1$ and there is nothing to prove. So we may assume that the orders $q_1,\ldots,q_n$ of the factors lie between $2$ and $q$.

\emph{Elimination.} Let $A$ be a square matrix of order $q'\le q$ over $\bbF$. By row and column elimination there are matrices $E_1,\ldots,E_{g}$ and $E'_1,\ldots,E'_{g'}$, each a transposition matrix or a matrix $I+c\,e_ae_b^{\tp}$ with $a\ne b$ and $c\in\bbF$, such that $E_{g}\cdots E_1\,A\,E'_1\cdots E'_{g'}$ is diagonal, and $g,g'\le q^{2}$. The diagonal matrix may be singular. The inverses of the matrices $E_i$, $E'_i$ are of the same two types, and $I+c\,e_ae_b^{\tp}=\Delta\,(I+e_ae_b^{\tp})\,\Delta^{-1}$ if $c\ne0$ and $\Delta$ scales the coordinate $a$ by $c$. Therefore $A$ is a product of at most $6q^{2}+1$ matrices, each of which is either a \emph{monomial} matrix, that is, a permutation matrix or a diagonal matrix, or an \emph{addition} $I+e_ae_b^{\tp}$ with $a\ne b$. Inserting identity matrices, we write every matrix of order at most $q$ as
\[
A=X_{2g_0+1}\,X_{2g_0}\cdots X_2\,X_1,\qquad g_0\coloneqq6q^{2}+1,
\]
where $X_j$ is monomial for odd $j$, and an addition or the identity for even $j$.

\emph{Alignment.} Write $A_i=X_{i,2g_0+1}\cdots X_{i,1}$ in this way for $i\in[n]$. By the mixed-product rule,
\[
A_1\otimes\cdots\otimes A_n=\Xi_{2g_0+1}\,\Xi_{2g_0}\cdots\Xi_1,\qquad\Xi_j\coloneqq X_{1,j}\otimes\cdots\otimes X_{n,j}.
\]
For odd $j$ the matrix $\Xi_j$ is a Kronecker product of monomial matrices. It has at most one nonzero entry in each row and is one layer with at most $N$ wires. For even $j$, every $X_{i,j}$ is the identity or acts as $Z$ on a block: the addition $I+e_ae_b^{\tp}$ acts as $Z$ on the coordinates $b$ and $a$, in this order. By Lemma~\ref{lem:sqrt-blocks}, $\Xi_j$ is then a direct sum of matrices $Z^{\otimes t}$ with $0\le t\le n$, after a permutation, and the orders of the summands add up to $N$.

\emph{Circuits.} Let $C_\varepsilon\ge1$ be the constant of part~(1). The integer circuit for $Z^{\otimes t}$ has depth at most $C_\varepsilon n^{1/2+\varepsilon}$ and size at most $C_\varepsilon2^{t}n^{1/2+\varepsilon}$ for $1\le t\le n$, and it is a circuit over $\bbF$ by Lemma~\ref{lem:prelim-ops}(f). By Lemma~\ref{lem:sqrt-parallel}, each $\Xi_j$ with even $j$ has a circuit over $\bbF$ of depth $\lceil C_\varepsilon n^{1/2+\varepsilon}\rceil$ and of size at most $(2C_\varepsilon n^{1/2+\varepsilon}+1)N$. Concatenating the $2g_0+1$ factors gives a circuit for $A_1\otimes\cdots\otimes A_n$ of depth at most $g_0\lceil C_\varepsilon n^{1/2+\varepsilon}\rceil+g_0+1$ and of size at most $g_0(2C_\varepsilon n^{1/2+\varepsilon}+1)N+(g_0+1)N$. Both are of the required form, with a constant that depends only on $q$ and $\varepsilon$.
\end{proof}

The small loss in this appendix concerns integer coefficients and the extension to arbitrary fields. For rational coefficients the unrestricted binary-gate problem was resolved by Alman~\cite{Alman26optimal}, and Theorem~\ref{thm:v2-walsh} gives a simultaneous bound for layers and wires. The inverse powers and the factorials in Sections~\ref{sec:v2-batch}--\ref{sec:v2-one} use division. The integer construction here does not require those operations.
% ---- end app/A-sqrt ----
% ---- begin app/B-large ----
\section{A Fixed Number of Factors of Growing Order}\label{sec:large}

In this appendix the field and the positive integers $n$ and $d$ are fixed, and the order $q$ of the factors tends to infinity. The factor $q^{C}$ of~\eqref{eq:main-upper}, which is harmless for a fixed order, now adds $C/n$ to the exponent of $N=q^n$ (Remark~\ref{rem:prefactor-uniform}). We reduce this part to $O(1/n^2)$, and we show that in characteristic zero this is the right order for matrices in general position.

\begin{theorem}[few factors of large order]\label{thm:large-main}
There are absolute constants $C$ and $c>0$ with the following properties. Fix a field $\bbF$ and integers $n,d\ge1$.
\begin{enumerate}
 \item For all $q\times q$ matrices $A_1,\ldots,A_n$ over $\bbF$,
 \[
 \Sd{d}(A_1\otimes\cdots\otimes A_n)\le q^{\,n+C\max\{n/d^2,\,1/n\}+o(1)}\qquad(q\to\infty),
 \]
 where the term $o(1)$ depends on $n$, $d$ and $\bbF$, but not on the matrices.
 \item Suppose that $\bbF$ has characteristic zero. If the $q^2$ entries of a $q\times q$ matrix $A$ are algebraically independent over $\bbF$, then every circuit for $A^{\otimes n}$ of depth $d$, with coefficients in any field that contains $\bbF$ and the entries of $A$, has size at least
 \[
 c\,q^{\,n+c\max\{n/d^2,\,1/n\}}.
 \]
 The same bound on $\Sd{d}(A^{\otimes n})$ holds for all $A$ in a nonempty Zariski-open subset of $\bbF^{q\times q}$, which depends on $q$, $n$ and $d$.
\end{enumerate}
\end{theorem}

In terms of $N=q^n$, the excess of the exponent over $1$ has two scales, $d^{-2}$ and $n^{-2}$. The first comes from the restriction on the depth. The second is present even when the depth is unrestricted: applying one matrix of order $q$ to $q^{n-1}$ columns is a rectangular matrix multiplication, and it does not have linear cost.

The lower bound is proved in Section~\ref{sec:large-lower}. The rest of the appendix proves the upper bound. Its plan is as follows. In the lower bound, an operation appears that applies one and the same matrix to many independent inputs. In the upper bound we carry out such operations in batches. If the matrix to be applied is a linear combination of the matrices of a short list, the index of the list is a \emph{short leg} of a tensor with three legs, whose other two legs grow with the number of independent inputs while the short one does not; Section~\ref{sec:large-geometry} bounds the asymptotic rank of such tensors, and Section~\ref{sec:large-batch} turns the bound into circuits of a prescribed depth. In Appendix~\ref{sec:register}, a swap with the work register was paid for by expanding over all values of the register; now the register has about $q$ values, and this expansion would lose exactly the factor $q$ that we want to save. Section~\ref{sec:large-swap} therefore keeps the action on the work register as a matrix and splits the action on the other bits into short lists. Section~\ref{sec:large-width} combines everything with the bookkeeping of saved width from Appendix~\ref{sec:register}.

\subsection{Differentiating along every wire}\label{sec:large-lower}

Applying a matrix of order $q$ to many columns at once can be done by rectangular matrix multiplication; for batches $I_m\otimes A$ of one linear transformation see~\cite[Lemma~2.15]{KV19}, and~\cite[Lemmas~8.2 and~8.3]{Alm21} use rectangular multiplication explicitly to compute Kronecker products. For the lower bound we go in the opposite direction: inside a circuit for the powers of one matrix we find a rectangular matrix multiplication. A derivative turns any one of the $n$ factors into a free variable, and the other factors can be canceled.

For positive integers $s$ and $Y$, let $\Rk(s,s,Y)$ be the rank, over the field under consideration, of the bilinear map that multiplies an $s\times s$ matrix by an $s\times Y$ matrix, that is, the least number of products of two linear forms that compute it.

\begin{fact}[{\cite[Corollary~2 and Section~4.1]{VW26}}]\label{fact:large-vw}
Over every field, for all integers $s\ge2$ and $Y\ge s$,
\[
\Rk(s,s,Y)\ge sY\cdot2^{(\log s)^2/(4\log Y)}.
\]
\end{fact}

Indeed, with $k\coloneqq\log_sY\ge1$ the bilinear map has the format $(s,s,s^{k})$, which is a permutation of the format $(s,s^k,s)$. By~\cite[Corollary~2]{VW26}, the exponent of the formats $(m,m^k,m)$ is $1+k+1/(4k)$, and by~\cite[Section~4.1]{VW26} the corresponding lower bound $s^{1+k+1/(4k)}$ on the rank holds at every fixed format over every field. Finally $s^{1/(4k)}=2^{(\log s)^2/(4\log Y)}$.

\begin{proposition}\label{prop:large-derivative}
Let $\bbF$ be a field of characteristic zero, let $n\ge2$ and $q\ge2$, and let $A$ be a $q\times q$ matrix whose entries are algebraically independent over $\bbF$. Let $A^{\otimes n}=L_d\cdots L_1$ be a circuit with coefficients in a field $\bbK\supseteq\bbF(A)$. Then, with $s\coloneqq\lfloor q/2\rfloor$,
\[
\sum_{i=1}^{d}\nnz(L_i)\ \ge\ \Rk\bigl(s,s,q^{n-1}\bigr)\ \ge\ \frac{q^{\,n+1/(4(n-1))}}{3\sqrt3},
\]
where the rank is taken over $\bbK$.
\end{proposition}

\begin{proof}[Proof of Proposition~\ref{prop:large-derivative}]
\emph{Derivations.} We may replace $\bbK$ by the field generated over $\bbF$ by the entries $a_{i,j}$ of $A$ and by the finitely many coefficients of the circuit. Extend the set of the $a_{i,j}$ to a transcendence basis $\calB$ of $\bbK$ over $\bbF$. Then $\bbK$ is a finite extension of $\bbF(\calB)$, and it is separable because the characteristic is zero. The partial derivative with respect to $a_{i,j}$ is a derivation of $\bbF(\calB)$ that vanishes on $\bbF$ and on the other elements of $\calB$, and it extends to a derivation $\partial_{i,j}$ of $\bbK$~\cite[Theorem~1.5]{Con}. For a matrix $B\in\bbK^{q\times q}$ put
\[
D_B\coloneqq\sum_{i,j}(BA)_{i,j}\,\partial_{i,j}.
\]
This is a derivation of $\bbK$, it depends $\bbK$-linearly on $B$, and it maps $A$, entry by entry, to $BA$.

\emph{Differentiating the target.} Apply $D_B$ to every entry of $A^{\otimes n}$. By the product rule,
\[
D_B\bigl(A^{\otimes n}\bigr)=\sum_{i=1}^{n}A^{\otimes(i-1)}\otimes BA\otimes A^{\otimes(n-i)}=T(B)\,A^{\otimes n},\qquad T(B)\coloneqq\sum_{i=1}^{n}I^{\otimes(i-1)}\otimes B\otimes I^{\otimes(n-i)}.
\]

\emph{Differentiating the circuit.} Apply $D_B$ to every entry of the product $L_d\cdots L_1$. By the product rule again, the result is the sum over $t$ of the products in which $L_t$ is replaced by its entrywise derivative. A zero entry has derivative zero, so only the wires contribute: if the wire $e$ of layer $t$ joins the column $x$ to the row $y$ and has the coefficient $\gamma_e$, its contribution is $D_B(\gamma_e)\cdot u_e\,v_e'^{\tp}$, where $u_e\coloneqq L_d\cdots L_{t+1}e_y$ is a column vector and $v_e'^{\tp}\coloneqq e_x^{\tp}L_{t-1}\cdots L_1$ a row vector. The matrix $A$ is invertible, since its determinant is a nonzero polynomial in algebraically independent elements. Multiplying by $(A^{-1})^{\otimes n}$ from the right, and writing $v_e^{\tp}\coloneqq v_e'^{\tp}(A^{-1})^{\otimes n}$ and $l_e(B)\coloneqq D_B(\gamma_e)$, we obtain
\[
T(B)=\sum_{e}l_e(B)\,u_ev_e^{\tp}\qquad\text{for all }B\in\bbK^{q\times q},
\]
where $e$ ranges over the wires of the circuit, the vectors $u_e,v_e$ do not depend on $B$, and each $l_e$ is a linear form in the entries of $B$. Hence the bilinear map $(B,x)\mapsto T(B)\,x$ is a sum of as many products of two linear forms, times fixed vectors, as the circuit has wires: its rank is at most the size of the circuit.

\emph{A rectangular multiplication inside.} Choose two disjoint sets $I,J$ of $s$ indices of the first coordinate. Restrict $x$ to the vectors supported on $J\times[q]^{n-1}$, and project the result to the coordinates in $I\times[q]^{n-1}$. All terms of $T(B)$ with $i\ge2$ act as the identity on the first coordinate, map the support $J$ into itself, and vanish after the projection. The term $i=1$ is $B\otimes I^{\otimes(n-1)}$, and what remains is the map that sends the matrix $B[I,J]$, which is an arbitrary $s\times s$ matrix, and the $s\times q^{n-1}$ matrix $(x_{j,y})$ to their product. A restriction does not increase the rank. This proves the first inequality.

\emph{The arithmetic.} Put $Y\coloneqq q^{n-1}$. If $s\ge2$, Fact~\ref{fact:large-vw} gives $\Rk(s,s,Y)\ge sY\,2^{(\log s)^2/(4\log Y)}$; if $s=1$ the same bound reads $\Rk(1,1,Y)\ge Y$, which holds because the map $(\beta,x)\mapsto\beta x$ has $Y$ linearly independent coordinates. We have $s\ge q/3$, so $sY\ge q^n/3$, and
\[
(\log q)^2-(\log s)^2=(\log q-\log s)(\log q+\log s)\le2\log3\cdot\log q.
\]
Therefore
\[
\frac{(\log s)^2}{4\log Y}\ge\frac{(\log q)^2-2\log3\,\log q}{4(n-1)\log q}=\frac{\log q}{4(n-1)}-\frac{\log3}{2(n-1)}\ge\frac{\log q}{4(n-1)}-\frac{\log3}{2},
\]
and $\Rk(s,s,Y)\ge\frac13q^{n}\cdot q^{1/(4(n-1))}/\sqrt3$.
\end{proof}

\begin{proof}[Proof of Theorem~\ref{thm:large-main}\textup{(2)}]
Let $A$ have algebraically independent entries, and let $S$ be the size of a circuit of depth $d$ for $A^{\otimes n}$. By Theorem~\ref{thm:lower-generic} and~\eqref{eq:prelim-Ed}, $S\ge d\,q^{n\Ed{d}}\ge q^{\,n+n/(2d^2)}$. For $n\ge2$, Proposition~\ref{prop:large-derivative} gives $S\ge q^{\,n+1/(4n)}/(3\sqrt3)$. For $n=1$ the circuit computes the $q^2$ algebraically independent entries of $A$ as polynomials in its coefficients, so it has at least $q^2$ coefficients, by comparison of transcendence degrees. In all cases $S\ge c\,q^{\,n+c\max\{n/d^2,1/n\}}$ with $c\coloneqq1/(3\sqrt3)$.

Now let $\bbF$ be any field of characteristic zero, fix $q,n,d$, and let $S_0$ be the largest integer below the bound just proved. We claim that the set $\calE$ of all $M\in\bbF^{q\times q}$ with $\Sd{d}(M^{\otimes n})\le S_0$ is not Zariski dense; the complement of its closure is then the open set of the theorem. A circuit of size at most $S_0$ uses at most $S_0$ nodes in each layer, after the nodes without wires have been deleted. So there are finitely many possibilities for the positions of its wires, which we call \emph{shapes}. For a shape $\varsigma$, let $\calV_\varsigma$ be the set of all pairs of a matrix $M$ and an assignment of coefficients to the wires of $\varsigma$ that give a circuit for $M^{\otimes n}$; it is an affine variety, and $\calE$ is the union of the projections of the varieties $\calV_\varsigma$ to $\bbF^{q\times q}$. If $\calE$ were dense, the projection of one irreducible component $\calW$ of some $\calV_\varsigma$ would be dense. Then the coordinate functions of $M$ are algebraically independent over $\bbF$ in the function field $\bbF(\calW)$, and the coordinate functions of the coefficients form a circuit of shape $\varsigma$, of size at most $S_0$, for the $n$-th power of this matrix of independent entries. This contradicts the first part of the proof, applied with the field of coefficients $\bbF(\calW)$.
\end{proof}

In the proof for algebraically independent entries, the depth entered only through Theorem~\ref{thm:lower-generic}. The bound of Proposition~\ref{prop:large-derivative} holds for circuits of every depth, and also for circuits that are not layered, since the product rule applies to every wire of an arbitrary linear circuit in the same way.

\subsection{Matrices from a short list}\label{sec:large-geometry}

Regard a list $P_1,\ldots,P_K$ of matrices as the bilinear map $(c,x)\mapsto\sum_sc_sP_sx$. If the same combination $\sum_sc_sP_s$ is applied to many independent inputs, the dimensions of the input and of the output grow with the number of inputs, but the dimension of the coefficient vector $c$ does not. We need to know that such a map is almost as cheap as its long legs allow.

For a tensor $T$ with three legs over a field, let $\Rk(T)$ be its rank, the least number of simple tensors with sum $T$, and let $\aRk(T)\coloneqq\lim_{j\to\infty}\Rk(T^{\otimes j})^{1/j}$ be its asymptotic rank, where legs of the same kind are grouped in the tensor power.

\begin{lemma}[one short leg]\label{lem:large-geometry}
Let $T\ne0$ be a tensor with three legs whose dimensions are at most $M$, $M$ and $K$, where $M\ge2$. Then
\[
\log\aRk(T)\le\log M+\frac{(\log K)^2}{2\log M}.
\]
\end{lemma}

To see that this has the right order, take one matrix of order $q$ and $q^{t}$ columns of input. The three legs have the dimensions $M=q^{t+1}$, $M=q^{t+1}$ and $K=q^2$, and the lemma bounds the asymptotic rank by $q^{\,t+1+2/(t+1)}$: each datum pays only a factor $q^{O(1/t)}$ above linear. The rest of the appendix makes this precise for circuits, and shows that the whole product can be computed in $O(\sqrt{nt})$ layers when $t$ of the $n$ axes are set aside to supply the inputs. Thus $t$ is limited by the number $n$ of axes and by the depth, through $t\lesssim d^2/n$, and these are the two scales of Theorem~\ref{thm:large-main}.

The proof uses the geometry of the asymptotic spectrum, in the form of~\cite{AMV26}; we only need its analytic lemmas, and we recall the setting in a few lines. A \emph{spectral point} $\phi$ on three positions is a function on the tensors with three legs that is additive under direct sums, multiplicative under tensor products, monotone under linear maps applied to the legs, and normalized on simple tensors. By Strassen's duality~\cite{Str88}, \cite[Theorem~2.3]{AMV26}, $\aRk(T)=\max_\phi\phi(T)$, and by~\cite[Lemma~2.7]{AMV26} the asymptotic rank does not change when the field is extended to its algebraic closure. Fix a spectral point and put $H\coloneqq\log\phi$. A bit that is shared by two positions $a,b$, that is, the tensor $\sum_{i=0}^{1}e_i\otimes e_i$ on these two legs, has a value $d(a,b)\coloneqq H(\cdot)\in[0,1]$, and $d$ is a pseudometric on the positions; a bit shared by all three positions has the value $1$~\cite[Lemma~2.4]{AMV26}. By~\cite[Theorem~3.3]{AMV26}, which rests on~\cite{OpenAI26euclid}, the three positions lie in a complete geodesic space $\frX$ of nonpositive curvature, a $\mathrm{CAT}(0)$ space, with the distance $d$, in which tensors can be placed at arbitrary positions and their values are jointly convex along geodesics. Moreover, a tensor with legs of dimensions $q_i$ at positions $x_i$ has value at most $\sum_id(P,x_i)\log q_i$ for every position $P$~\cite[Lemma~3.1]{AMV26}: one places the tensor at $P$ and transports its legs.

\begin{proof}[Proof of Lemma~\ref{lem:large-geometry}]
By the remarks above, it suffices to prove the bound of the lemma for $H(T)$ in place of $\log\aRk(T)$, for every spectral point. Let $X,Y$ be the positions of the two legs of dimension at most $M$ and $Z$ the position of the third leg. Put $d_0\coloneqq d(X,Y)=1-\eta$, let $P$ be the point of the geodesic $[X,Y]$ nearest to $Z$~\cite[Lemma~3.4]{AMV26}, and let $h\coloneqq d(P,Z)$. If $Z$ is close to $[X,Y]$, we place the tensor on this segment and transport the two long legs along it; leaving the segment is paid for only by the short leg. By the transport bound,
\begin{equation}\label{eq:large-transport}
H(T)\le\bigl(d(P,X)+d(P,Y)\bigr)\log M+h\log K=d_0\log M+h\log K.
\end{equation}
For the error to be quadratic in $\log K$ we need a bound on the squared distance: we claim
\begin{equation}\label{eq:large-height}
h^2\le2\eta.
\end{equation}
Then $H(T)\le(1-h^2/2)\log M+h\log K$, and the maximum of the right-hand side over $h$, attained at $h=\log K/\log M$, is the bound of the lemma.

It remains to prove~\eqref{eq:large-height}. If $h=0$ there is nothing to prove, and if $d_0=0$ then $\eta=1$ and $h\le d(X,Z)\le1$. Let $d_0,h>0$. Consider the directions at $P$ of the geodesics to $X$ and to $Y$, as far as these points differ from $P$, and let $\theta$ be the smaller of the angles that they make with the direction of the geodesic to $Z$. Since $P$ is the nearest point, $\theta\ge\pi/2$~\cite[Lemma~3.4]{AMV26}. We bound the two components $h\abs{\cos\theta}$ and $h\sin\theta$ separately.

\emph{Along the segment.} In a $\mathrm{CAT}(0)$ space, the angle at $P$ of the Euclidean comparison triangle of $P,X,Z$ is at least the angle between the geodesics, hence at least $\theta$. By the law of cosines,
\[
d(X,Z)^2\ge d(X,P)^2+h^2+2\,d(X,P)\,h\abs{\cos\theta}\ge\bigl(d(X,P)+h\abs{\cos\theta}\bigr)^2 ,
\]
and if $X=P$ the same conclusion $d(X,Z)\ge d(X,P)+h\abs{\cos\theta}$ is trivial. The same holds for $Y$, so $d(X,Z)+d(Y,Z)\ge d_0+2h\abs{\cos\theta}$. On the other hand, the distances of a spectral point on three positions satisfy $4\sum_{i<j}d_{ij}a_ia_j\le(a_1+a_2+a_3)^2$ for all $a_i\ge0$~\cite[Theorem~7.1]{AMV26}. With the weights $1,1,2v$ at $X,Y,Z$ this reads $d_0+2v\bigl(d(X,Z)+d(Y,Z)\bigr)\le(1+v)^2$, and $v=\sqrt\eta$, or $v\downarrow0$ if $\eta=0$, gives
\[
d(X,Z)+d(Y,Z)\le1+\sqrt\eta ,
\]
which is~\cite[(9)]{Liu26}. Hence $h\abs{\cos\theta}\le\frac12(\eta+\sqrt\eta)\le\sqrt\eta$.

\emph{Across the segment.} Pass to the tangent cone of $\frX$ at $P$, which carries values of its own that are homogeneous and jointly convex, and are the limits of the values at points that move away from $P$ along geodesics with constant speeds~\cite[Lemma~5.2]{AMV26}. The points $X,Y,Z$ become the vectors of lengths $d(P,X)$, $d(P,Y)$ and $h$ in the directions of their geodesics. Since a tensor all of whose legs sit at $P$ has value $0$, joint convexity shows that the bit shared by the three vectors has value at most $1$ in the cone. Let $\mathsf b$ be the direction, toward $X$ or toward $Y$, that makes the angle $\theta$ with the direction toward $Z$. By~\cite[Lemma~7.3]{AMV26}, there is a map from the cone to the product of the real line and a second cone, which does not increase any value, and which sends a vector of length $r$ at the angle $\alpha$ from $\mathsf b$ to a point with the coordinate $r\cos\alpha$ along the line and at the distance $r\sin\alpha$ from the line. The directions toward $X$ and $Y$ are $\mathsf b$ and, if both points differ from $P$, its opposite. So $X$ and $Y$ are sent to two points of the line at the distance $d_0$, and $Z$ to a point at the distance $h\sin\theta$ from the line. If this distance is positive, the line and the ray of the second cone through the image of $Z$ span a Euclidean half-plane that contains the three image points. In a Euclidean half-plane that is embedded isometrically, a bit shared by three points has a value of at least half the perimeter of their triangle~\cite[Lemma~7.2]{AMV26}. The two sides of the triangle that meet at the image of $Z$ have lengths whose sum is at least $\sqrt{d_0^2+4h^2\sin^2\theta}$, as one sees by reflecting one endpoint. Altogether
\[
2\ge d_0+\sqrt{d_0^2+4h^2\sin^2\theta},
\]
and with $d_0=1-\eta$ this gives $4h^2\sin^2\theta\le(1+\eta)^2-(1-\eta)^2=4\eta$. Adding the two components, $h^2\le\eta+\eta$.
\end{proof}

\subsection{From asymptotic rank to circuits of a prescribed depth}\label{sec:large-batch}

From now on we work with blocks of bits. Throughout the rest of the appendix, $b\ge2$ is an integer that will be fixed in terms of $n$, the integer $k\ge1$ tends to infinity, and
\[
\widehat q\coloneqq2^{bk}.
\]
A term $o(1)$ in an exponent of $\widehat q$ stands for a quantity that tends to $0$ as $k\to\infty$ while all other parameters named in the statement are fixed. A \emph{list} is a finite sequence $(P_1,\ldots,P_K)$ of square matrices of a common order; $K$ is its length.

\begin{lemma}[batching]\label{lem:large-batch}
For every $C_0\ge2$ there is a constant $C_0'$ with the following property. Fix integers $b\ge2$ and $p\ge1$ and a finite set $\calL$ of lists over a field $\bbF$, each of length at least $2^{2b}$. Let $\lambda_1,\ldots,\lambda_k\in\calL$, let $K_\ell$ and $M_\ell$ be the length of $\lambda_\ell=(P_{\ell,1},\ldots,P_{\ell,K_\ell})$ and the order of its matrices, and suppose that
\[
M\coloneqq\prod_{\ell=1}^{k}M_\ell\le\widehat q^{\,C_0p}\qquad\text{and}\qquad\sum_{\ell=1}^{k}\log K_\ell\le C_0\,kb.
\]
Then for every array $(c_{s})$ of coefficients in $\bbF$, indexed by $s=(s_1,\ldots,s_k)$ with $s_\ell\in[K_\ell]$, the matrix
\[
I_{\widehat q^{\,p}}\otimes\sum_{s}c_s\bigotimes_{\ell=1}^{k}P_{\ell,s_\ell}
\]
has a circuit over $\bbF$ of depth at most $2p$ and of size at most $M\,\widehat q^{\,p+C_0'/p+o(1)}$, where the term $o(1)$ depends only on $b$, $p$, $C_0$ and $\calL$.
\end{lemma}

\begin{proof}[Proof of Lemma~\ref{lem:large-batch}]
\emph{Sharing the copies among the blocks.} Put $f_\ell\coloneqq\log K_\ell\ge2b$ and $B_\ell\coloneqq2^{\lceil pf_\ell/(2C_0)\rceil}$. The exponents add up to at most $pkb/2+k\le pkb$, so $\prod_\ell B_\ell$ divides $\widehat q^{\,p}$, and the matrix of the lemma is $I_{\widehat q^{p}/\prod_\ell B_\ell}\otimes G$, where
\[
G\coloneqq\sum_sc_s\bigotimes_{\ell=1}^{k}\bigl(P_{\ell,s_\ell}\otimes I_{B_\ell}\bigr).
\]
Thus the block $\ell$ receives $B_\ell$ of the copies, a number that is adapted to the length of its list.

\emph{Local tensors.} Let $T_\ell\coloneqq\sum_{s=1}^{K_\ell}e_s\otimes(P_{\ell,s}\otimes I_{B_\ell})$, a tensor with one leg of dimension $K_\ell$ and two legs of dimension $M_\ell B_\ell$, the rows and the columns of the matrices. If some $T_\ell$ is zero, then $G=0$. Otherwise Lemma~\ref{lem:large-geometry} gives
\begin{equation}\label{eq:large-local}
\log\aRk(T_\ell)\le\log(M_\ell B_\ell)+\frac{f_\ell^2}{2\log B_\ell}\le\log(M_\ell B_\ell)+\frac{C_0f_\ell}{p}.
\end{equation}
The tensor $T_\ell$ depends only on the list $\lambda_\ell$, so at most $\abs\calL$ different tensors occur. Let $\epsilon>0$. For each of them fix an integer $j$ and a decomposition of $T^{\otimes j}$ into at most $2^{j(\log\aRk(T)+\epsilon)}$ simple tensors over $\bbF$. Divide the blocks with the same tensor into groups of $j$ blocks, with fewer than $j$ blocks left over, and decompose the leftover blocks trivially, with rank at most $K_\ell M_\ell^2B_\ell^2$ each. The leftover blocks are bounded in number, so the tensor product of all these decompositions is a decomposition of $\bigotimes_\ell T_\ell$ into
\begin{equation}\label{eq:large-rank}
R\le M\prod_\ell B_\ell\cdot2^{\,C_0\sum_\ell f_\ell/p+\epsilon k+O(1)}\le M\prod_\ell B_\ell\cdot\widehat q^{\,C_0^2/p+\epsilon/b+o(1)}
\end{equation}
simple tensors $\alpha_\rho\otimes\beta_\rho\otimes\gamma_\rho$, where $\alpha_\rho$ lives on the product of the short legs.

\emph{Three factors.} Contracting the short legs with the array $c$ gives
\[
G=\sum_{\rho=1}^{R}\ang{c,\alpha_\rho}\,\beta_\rho\gamma_\rho^{\tp}=E\cdot\diag\bigl(\ang{c,\alpha_\rho}\bigr)_{\rho}\cdot D,
\]
where the columns of $E$ are the vectors $\beta_\rho$ and the rows of $D$ are the vectors $\gamma_\rho^{\tp}$. All coefficients $c_s$ have gone into the diagonal matrix; the \emph{decoder} $E$ and the \emph{encoder} $D$ do not depend on them. Both are Kronecker products of at most $k$ rectangular matrices, one for every group and every leftover block, and only a bounded number of different matrices occur. Pad each of them with zeros to a square matrix, whose order is the larger of its two dimensions. For a group, the larger dimension is at most $2^{j(\log(M_\ell B_\ell)+C_0f_\ell/p+\epsilon)}$, the bound on the number of simple tensors, which is at least the dimension $(M_\ell B_\ell)^j$ of the long legs. Hence the padded Kronecker products have an order $N_E$ that satisfies the bound~\eqref{eq:large-rank}, and in particular $N_E\le\widehat q^{\,O(C_0^2p)}$, while the orders of their factors are bounded. By~\eqref{eq:main-upper} with depth $p$, the padded matrices have circuits of depth $p$ and size
\[
O(1)\cdot N_E^{\,1+O(1/p^2)}\le M\prod_\ell B_\ell\cdot\widehat q^{\,O(C_0^2/p)+\epsilon/b+o(1)}.
\]
The diagonal matrix is absorbed into a neighboring layer. This gives a circuit of depth $2p$ for $G$, and its direct sum over the $\widehat q^{\,p}/\prod_\ell B_\ell$ remaining copies has size at most $M\,\widehat q^{\,p+O(C_0^2/p)+\epsilon/b+o(1)}$. Since $\epsilon$ is arbitrary, the lemma follows.
\end{proof}

\subsection{Splitting a swap into terms that can be batched}\label{sec:large-swap}

We return to the swap of Appendix~\ref{sec:register}. There, a swap was allowed to cost a factor $2^{b}$ for all values of the work register together. Now a register has $bk$ bits and is divided into $k$ \emph{blocks} of $b$ bits, the work register has $\widehat q$ values, and we must not expand over them. We keep the action on the work register as a matrix, and we split the action on the other bits into short lists, to which Lemma~\ref{lem:large-batch} applies.

In this subsection we consider one block: a set $\calX$ of $b$ \emph{external} bits, with labels $x\in\{0,1\}^{\calX}$, and the $b$ bits of the corresponding block of the work register, with labels $w\in\{0,1\}^{b}$. The \emph{block swap} $\Sw$ exchanges $x$ and $w$. All matrices have entries in a fixed finite extension $\bbF'$ of $\bbF$, specified below. A \emph{work operator} is a matrix that acts on the work label only. A \emph{controlled involution layer} is an operator of the form
\[
\bbJ=\sum_{w}E_{w,w}\otimes\bigotimes_{i\in\calX}J_{w,i},\qquad J_{w,i}^2=I,
\]
where $E_{w,w}$ is the projection onto the work label $w$ and each $J_{w,i}$ is a matrix of order two that acts on the external bit $i$. Such a layer does not change the work label, and the work label prescribes an involution for every external bit. This is the kind of operation that the graph $\Gfull^{\oplus}$ of Construction~\ref{con:walsh-full} performs, with the identity and the flip as the only involutions.

\paragraph{All controls point outward.}
The three additions~\eqref{eq:register-swap} of a swap can be taken in the order in which first $x$, then $w$, then $x$ again is changed. The first and the last step are controlled involution layers. The middle step, in which $x$ controls $w$, is not. If the gate on a work bit were diagonalizable, we could pass to its eigenbasis, where the work bit controls the external bit instead. The flip is not diagonalizable in characteristic~$2$, but it is a product of two matrices that are.

\begin{lemma}\label{lem:large-outward}
Let $\tau\in\bbF'$ satisfy $\tau(\tau-1)(1+4\tau)\ne0$, and suppose that $\bbF'$ contains the roots of $\lambda^2+\lambda/\tau-1/\tau$ and square roots of $\tau$ and of these two roots. Then the block swap is a product of four controlled involution layers, of work operators, and of two flips of all bits of $\calX$, in a fixed order.
\end{lemma}

\begin{proof}[Proof of Lemma~\ref{lem:large-outward}]
Let $F=\left(\begin{smallmatrix}0&1\\1&0\end{smallmatrix}\right)$ be the flip. Then
\[
F=F_1F_2,\qquad F_1\coloneqq\begin{pmatrix}1&1\\0&\tau\end{pmatrix},\qquad F_2\coloneqq\begin{pmatrix}-1/\tau&1\\1/\tau&0\end{pmatrix}.
\]
The matrix $F_1$ has the eigenvalues $1$ and $\tau$, and $F_2$ has the characteristic polynomial $\lambda^2+\lambda/\tau-1/\tau$, with the nonzero constant term $-1/\tau$. If the characteristic is not $2$, its roots are distinct because its discriminant $(1+4\tau)/\tau^2$ is not zero; in characteristic $2$ they are distinct because its derivative is the nonzero constant $1/\tau$. So both matrices have two distinct nonzero eigenvalues. Write $F_a=S_a\diag(\lambda_{a,0},\lambda_{a,1})S_a^{-1}$ and choose $\mu_{a,v}$ with $\mu_{a,v}^2=\lambda_{a,v}$. For one external bit and one work bit, the step in which the external bit controls a flip of the work bit is $E_{0,0}\otimes I+E_{1,1}\otimes F$, with the external bit written first, and it equals the product over $a=1,2$ of
\[
E_{0,0}\otimes I+E_{1,1}\otimes F_a=(I\otimes S_a)\Bigl(\sum_{v\in\{0,1\}}\diag(1,\lambda_{a,v})\otimes E_{v,v}\Bigr)(I\otimes S_a^{-1}).
\]
In the middle, the work bit, in the eigenbasis of $F_a$, controls the matrix $\diag(1,\lambda)$ on the external bit, and
\[
\diag(1,\lambda)=\mu\begin{pmatrix}0&\mu^{-1}\\\mu&0\end{pmatrix}F\qquad\text{for }\mu^2=\lambda,
\]
a scalar times a product of two involutions, the second of which does not depend on $\lambda$. Taking the Kronecker product over the $b$ pairs of bits, the middle step of the swap becomes the product over $a=1,2$ of: the work operator $S_a^{\otimes b}$; the diagonal work operator with the entries $\prod_i\mu_{a,w_i}$; the controlled involution layer with $J_{w,i}=\left(\begin{smallmatrix}0&\mu_{a,w_i}^{-1}\\\mu_{a,w_i}&0\end{smallmatrix}\right)$; the flip of all bits of $\calX$; and the work operator $(S_a^{-1})^{\otimes b}$.
\end{proof}

We fix $\tau$ and $\bbF'$ once and for all; $\bbF'$ is a finite extension of $\bbF$ whose degree is bounded by an absolute constant.

\paragraph{The outer graph: finding the bits that move.}
Let $p\ge1$ be an integer such that $8p^2$ divides $b$, and put
\[
r\coloneqq4p^2,\qquad m\coloneqq\frac{b}{2r}.
\]
Consider one controlled involution layer $\bbJ$. We treat the two halves of $\calX$ in turn, each borrowing the other. One half is divided into $m$ groups of $r$ bits. We use the three passes of Construction~\ref{con:walsh-graph}, with $m$ control bits $\ctl$ and $m-1$ spare bits $\calS'$ for the inner graph $\Gam(\ctl;\calS')$, all taken from the other half, which has $b/2\ge2m-1$ bits, and with a single \emph{call vertex} in place of the detour of a group, as in Section~\ref{sec:prefactor}: passing the call vertex of the group $\calG_j$ applies $\bigotimes_{i\in\calG_j}J_{w,i}$ to the bits of the group. For every work label these operators are commuting involutions, so by Lemmas~\ref{lem:walsh-pass} and~\ref{lem:walsh-whitehead} the three passes apply $\bbJ$ to this half. By Lemma~\ref{lem:large-outward}, the series of the eight graphs for the two halves of the four layers, with the work operators and the flips in between, computes the block swap. We call it the \emph{outer graph}. It is a path-sum graph whose vertices are pairs of a position and a label $x\in\{0,1\}^{\calX}$ and whose weights are operators on the work label (Definition~\ref{def:path-sum}). Heights and marks are those of Definition~\ref{def:walsh-heights}, with $k=m$ in each of the eight parts, and with the input vertices as marks of height~$1$.

The proof of Lemma~\ref{lem:walsh-heights} applies to the outer graph, since the number of passes is an absolute constant, and it gives, with an absolute constant $C_1$ and for every $e\ge1$: a path on which all heights are at most $e$ contains at most $C_1\sqrt{me}$ vertices of the inner graphs and call vertices; the largest height on a path from an input to an output is attained at a mark; and there are at most $C_1\,2^{b-e}$ marks of height at least $e$. Put
\[
K\coloneqq\sqrt{me}=\frac{\sqrt{be}}{2\sqrt2\,p}.
\]
A path with largest height $e$ thus makes $O(K)$ steps in the control structure and calls $O(K)$ groups, which contain $O(rK)=O(p\sqrt{be})$ bits. The group size $r=4p^2$ is chosen so that describing the calls takes $O(\sqrt{be}/p)$ bits while the called groups contain $O(p\sqrt{be})$ bits.

The \emph{control record} of a path of the outer graph is the sequence of the transitions, $0\to0$, $1\to1$ or $0\to1$, of the bits at the gates of the inner graphs that the path passes. The program of Construction~\ref{con:walsh-graph} and the transitions recorded so far determine the next gate, so the record determines the positions of the path, the groups that are called in each pass, and the values before and after of the bits whose gates are passed. Groups that are not called and bits that are not visited are not recorded, and neither are the flips of the control bits at the end of a pass, which are the same for all paths. A record of a path with heights at most $e$ has length at most $C_1K$.

\paragraph{The inner graphs: describing what happens on the bits that move.}
Fix a control record. Within one pass, the called groups are disjoint, the work label does not change, and the heights depend on the control bits only. So the calls of one pass commute with everything else in the pass, and they combine into one operation at its end: the layer $\bbJ$ restricted to the set $\calA$ of the bits of the called groups, $\abs\calA=O(rK)$. When a path is cut inside a pass, as it will be below, we combine the calls before the cut and the calls after the cut separately, so that neither side has to know the calls of the other. For each such operation we use the graph $\Gfull^{\oplus}_{\abs\calA}$ of Construction~\ref{con:walsh-full} on the bits $\calA$, whose two halves borrow each other, with the following weights: at the outermost gate of a bit $i$, all four transitions $v\to v'$ are present, and the transition has the weight $\sum_wJ_{w,i}[v',v]\,E_{w,w}$, a diagonal work operator. As in Construction~\ref{con:walsh-full}, this graph applies $\bbJ$ to the bits of $\calA$. We call these graphs, of which a path meets a bounded number, the \emph{inner graphs} of the swap; they have heights and marks of their own, and Lemma~\ref{lem:walsh-heights} applies to them with $a=\abs\calA$. The \emph{fine record} of a path through an inner graph is the sequence of the transitions of the bits at all gates that it passes.

\begin{lemma}[a swap in batchable terms]\label{lem:large-swap}
There are absolute constants $C_2$ and $C_3$ such that the following holds whenever $8p^2$ divides $b$ and $\log b\le\sqrt b/p$. The block swap is a sum of at most $b^{C_2}$ \emph{terms} $U_\vartheta V_\vartheta$. Each term has a \emph{height} $z=z_\vartheta\in[b]$ and a finite set $\calC_\vartheta$ of \emph{cut labels} with
\begin{equation}\label{eq:large-cutwidth}
\abs{\calC_\vartheta}\le C_2\,2^{\,b-z/2},
\end{equation}
such that $V_\vartheta$ maps the pairs of a work label and a label of $\calX$ to the pairs of a work label and a cut label, and $U_\vartheta$ maps them back. Moreover, each of $V_\vartheta$, $U_\vartheta$ and $U_\vartheta V_\vartheta$ is a sum of at most $2^{C_2\sqrt{bz}/p}$ operators, indexed by \emph{coarse records}, with the following properties. A coarse record determines a set of at most $C_2\,p\sqrt{bz}$ \emph{active} bits of $\calX$. On the other bits of $\calX$, the operator leaves each bit unchanged or flips it, in a way that depends only on the record. After the corresponding fixed permutation of the output labels, the operator is block diagonal with respect to the values of these bits. For each value of these bits, its block has the form
\begin{equation}\label{eq:large-fine}
\sum_{s}D_s\otimes P_s,
\end{equation}
where $s$ ranges over at most $2^{C_2\sqrt{bz}}$ \emph{fine records}, each $D_s$ is an operator on the work label, and each $P_s$ is a $01$ matrix that acts on the labels of the active bits, or maps them to cut labels, and depends only on $s$, the coarse record, and the value of the other bits.
\end{lemma}

\begin{proof}[Proof of Lemma~\ref{lem:large-swap}]
\emph{The cut of the outer graph.} Expand every call of the outer graph into its inner graph. Cut every path from an input to an output at its first mark of the outer graph of largest height, as in Section~\ref{sec:register-cut}. Sorting the paths by this height $e$ and by the position of the cut, of which there are $b^{O(1)}$, writes the block swap as a sum of products $UV$, where $V$ collects the parts of the paths before the cut and $U$ the parts after it, exactly as in Lemma~\ref{lem:register-cut}(1). For a fixed $e$ and a fixed position there are at most $C_1\,2^{b-e}$ marks. Let $H\coloneqq\lceil C_3K\rceil$. For $h\ge H$, let $U_h$ and $V_h$ be the parts of $U$ and $V$ that come from the paths on which all heights \emph{of the inner graphs} are at most $h$. For large $h$ these are $U$ and $V$, and
\begin{equation}\label{eq:large-telescope}
UV=U_HV_H+\sum_{h>H}\Bigl(U_h\,(V_h-V_{h-1})+(U_h-U_{h-1})\,V_{h-1}\Bigr).
\end{equation}
The threshold $H$ is of the order of $K$ for two reasons. If the inner graphs stay below it, the description of their paths is short enough. If they exceed it, the width that their height saves pays for the storage of the control record.

\emph{The main term.} For $U_HV_H$ we keep the cut and put $z\coloneqq e$. The cut labels are the marks, so~\eqref{eq:large-cutwidth} holds. A coarse record of $V_H$ is the control record of the part of the path before the cut; nothing has to be stored at the cut, since both sides are summed over their records separately. Its length is at most $C_1K$, which is $O(\sqrt{bz}/p)$. The active bits are the bits whose transitions the control record lists and the bits of the called groups; there are $O(K+rK)=O(p\sqrt{bz})$ of them. All other bits of $\calX$ are left unchanged or flipped by the flips of the construction. The heights of the outer graph depend on these bits as well, through the weights of the control labels; this is why, after that fixed output permutation, the blocks are indexed by their values. Fix the record and these values. The bounded number of inner graphs of the path act on at most $O(rK)$ bits each, and their heights are at most $H=O(K)$, so by Lemma~\ref{lem:walsh-heights}(1) the path passes $O(\sqrt{rK\cdot K})=O(pK)=O(\sqrt{be})$ of their vertices. A fine record lists the transitions at these vertices. The weight of a path is the product, in the order of the path, of the work operators of the construction and of the diagonal work operators of its transitions; this is $D_s$. All conditions on the path that involve the external bits, namely the recorded transitions and the restrictions on the heights of the outer and of the inner graphs, are conditions on the values of the active bits once the other bits are fixed; they define the $01$ matrix $P_s$. This gives~\eqref{eq:large-fine}. The same description holds for $U_H$, and for $U_HV_H$ with pairs of records.

\emph{The difference terms.} Consider $(U_h-U_{h-1})V_{h-1}$ with $h>H$, and put $z\coloneqq h$. The paths that contribute to $U_h-U_{h-1}$ reach the height $h$ in some inner graph. Cut each of them once more, at its first mark of an inner graph that has height $h$. Let $\omega$ be the control record of the part of the path between the two cuts; it determines, in particular, the set $\calA$ of the bits on which the inner graph of the new cut acts. Sorting by the position of the new cut and by $\omega$ writes $U_h-U_{h-1}=\sum_\omega L_\omega R_\omega$, and
\[
(U_h-U_{h-1})\,V_{h-1}=\sum_{\omega}L_\omega\,\bigl(R_\omega V_{h-1}\bigr).
\]
The old cut is summed over inside the brackets. The new cut labels consist of $\omega$ and of the label of the new mark; the record $\omega$ has to be kept, because the part of the path after the new cut must know the inner graph in which it continues. For a fixed $\omega$, the order of the operations and the bits of the inner graph are determined, and by Lemma~\ref{lem:walsh-heights}(3), applied to the inner graph with the remaining bits of $\calX$ as spectators, there are at most $4\cdot2^{b-h}$ labels of the mark. There are at most $3^{C_1K+1}$ records $\omega$, and $h>C_3K$; so~\eqref{eq:large-cutwidth} holds if $C_3\ge4C_1$ and $C_2\ge12$. The terms of this kind are indexed by $e$, by $h$, and by the positions of the two cuts, and there are $b^{O(1)}$ of them. Since the heights of the outer graph are at most $\max\{1,m/4\}$, we have $e\le\max\{1,K/2\}\le h$. The coarse records now consist of the control records on both sides, which include $\omega$; thus for a fixed coarse record the cut labels that occur are labels of $\calX$, as for the main term. Their length is $O(K)$, and with the lengths of their parts they take $2^{O(K+\log b)}=2^{O(\sqrt{bz}/p)}$ values, by the assumption on $\log b$; and the number of active bits is $O(p\sqrt{be})=O(p\sqrt{bz})$. An inner graph acts on at most $b$ bits and its heights are now at most $h$, so the fine records have length $O(\sqrt{bh})$. The description~\eqref{eq:large-fine} is obtained as for the main term, with the additional conditions that before the new cut the marks of the inner graphs have height less than $h$, and after it at most $h$. The terms $U_h(V_h-V_{h-1})$ are treated in the same way, with the new cut before the old one and with $\omega$ the control record of the part of the pass that precedes the inner graph of the new cut; a path that reaches the height $h$ on both sides of the old cut is counted there.
\end{proof}

\subsection{Using the width that has been saved}\label{sec:large-width}

We now prove the upper bound of Theorem~\ref{thm:large-main}. Let $n\ge4$ and let $b=b(n)$ be the least integer that is divisible by $8p^2$ for all $p\le n$ and satisfies $b\ge n^2$ and $\log b\le\sqrt b/n$. For a given $q$ put $k\coloneqq\lceil(\log q)/b\rceil$ and $\widehat q\coloneqq2^{bk}$, so that $q\le\widehat q<2^{b}q$, and pad every factor with zeros to the order $\widehat q$; this changes the size by a factor $q^{o(1)}$. The rows and columns of a factor are labeled by a register of $bk$ bits, which we call an \emph{axis}.

\begin{proposition}\label{prop:large-upper}
There is an absolute constant $C_4$ such that for all integers $n\ge4$ and $2\le t\le\lfloor n/2\rfloor$, and for all matrices $A_1,\ldots,A_n$ of order $\widehat q$ over $\bbF$, the matrix $A_1\otimes\cdots\otimes A_n$ has a circuit over $\bbF$ of depth at most $C_4\sqrt{nt}$ and size at most $\widehat q^{\,n+C_4/t+o(1)}$, where the term $o(1)$ depends only on $n$ and $\bbF$.
\end{proposition}

\begin{proof}[Proof of Proposition~\ref{prop:large-upper}]
We construct the circuit over $\bbF'$. Writing every signal in a basis of $\bbF'$ over $\bbF$, as in the last step of the proof of~\eqref{eq:main-upper} in Section~\ref{sec:prefactor}, then gives a circuit over $\bbF$ of the same depth whose size is larger by a bounded factor.

\emph{Halves, reserve, and work register.} Divide the $n$ axes into two halves of sizes $\lceil n/2\rceil$ and $\lfloor n/2\rfloor$, and treat the halves in turn. While a half is treated, $t$ axes of the other half form the \emph{reserve}: nothing is done to them, and they supply $\widehat q^{\,t}$ independent inputs. One axis of the current half is the work register. First we apply its own matrix $A_0$. With the list of all $2^{2b}$ matrix units of a block and the entries of $A_0$ as coefficients, Lemma~\ref{lem:large-batch} with $p=t$ gives depth $2t$ and size $\widehat q^{\,n+O(1/t)+o(1)}$ for this step. Let $A_1,\ldots,A_r$, $r<n/2$, be the matrices of the other axes of the current half. It remains to compute their Kronecker product, as the identity on the work register and on all other axes.

\emph{Terms.} As in Appendix~\ref{sec:register}, the $i$-th axis is swapped into the work register, its matrix is applied there, and it is swapped back. Each of the two swaps is the product of $k$ block swaps. Expand each of the $2k$ block swaps by Lemma~\ref{lem:large-swap}, with a parameter $p=p_i$ that is chosen below, and fix one term for each of them, with heights $z_{i,\ell,\sigma}$, where $\ell\in[k]$ is the block and $\sigma\in\{1,2\}$ the swap. Put
\[
a_i^2\coloneqq\frac1{kb}\sum_{\ell=1}^{k}\sum_{\sigma=1}^{2}z_{i,\ell,\sigma},\qquad S_j\coloneqq\sum_{i\le j}a_i^2 ,
\]
so that $0<a_i\le\sqrt2$. In the swap whose heights have the larger sum we keep all $k$ cuts; in the other swap we multiply the two factors of each term together. The chosen terms of the axis $i$ then form a product $\calU_i\calV_i$ with one cut between the two factors, and the matrix $A_i$ on the work register lies entirely on one side of it. The cut labels of the axis are the $k$-tuples of cut labels of the kept terms, and by~\eqref{eq:large-cutwidth} their number is at most
\begin{equation}\label{eq:large-axiswidth}
C_2^{k}\,2^{\,bk-kb\,a_i^2/4}=\widehat q^{\,1-a_i^2/4+O(1/b)}.
\end{equation}
The sum of $\calU_i\calV_i$ over all choices of terms for the axis $i$ is the identity on the work register times $A_i$. As in~\eqref{eq:register-nest}, the Kronecker product of $A_1,\ldots,A_r$ is therefore the sum of the products $\calU_1\cdots\calU_r\,\calV_r\cdots\calV_1$ over all sequences of choices; here the family of terms of the axis $i$ may depend on the choices for the axes before it, because the innermost sum can be carried out first. There are at most $b^{2C_2nk}=\widehat q^{\,O(n\log b/b)}$ sequences of choices. We construct a circuit for each of them and add the circuits by Lemma~\ref{lem:prelim-ops}(h). By the choice of $b$, the number of sequences is at most $\widehat q^{\,O(1/n)}$.

\emph{Stages.} Fix a sequence of choices. We describe the circuit for $\calV_r\cdots\calV_1$; the circuit for $\calU_1\cdots\calU_r$ is obtained in the same way from the transposes. After $\calV_1,\ldots,\calV_j$ the first $j$ axes are in their cuts, and by~\eqref{eq:large-axiswidth} the width is at most
\begin{equation}\label{eq:large-width}
\widehat q^{\,n-S_j/4+O(n/b)}.
\end{equation}
Let $\alpha>0$ be a small absolute constant. A stage that starts after the axis $j$ has the parameters
\[
u\coloneqq\frac1t+\alpha S_j,\qquad p\coloneqq\lceil1/u\rceil\le t,
\]
and the block swaps of its axes are expanded with this $p$. The stage ends at the first $l>j$ with $\sum_{j<i\le l}a_i\ge\max\{1,u\}$, and at $l=r$ if there is none. Thus the sum of the $a_i$ of a stage is less than $\max\{1,u\}+\sqrt2$.

\emph{The cost of a stage.} We claim that the stage has a circuit of depth $O(1+1/u)$ and size
\begin{equation}\label{eq:large-stage}
\widehat q^{\,n-S_j/4+O(n/b)+O(u)+o(1)}.
\end{equation}
Suppose first that $u<1$. By the Cauchy--Schwarz inequality,
\begin{equation}\label{eq:large-cs}
\sum_{\ell,\sigma}\sqrt{b\,z_{i,\ell,\sigma}}\le\sqrt{2k}\,\Bigl(b\sum_{\ell,\sigma}z_{i,\ell,\sigma}\Bigr)^{1/2}=\sqrt2\,kb\,a_i .
\end{equation}
Hence, by Lemma~\ref{lem:large-swap}, the coarse records of all block swaps of the stage together take one of $2^{O(kb/p)}=\widehat q^{\,O(1/p)}$ values. Fix one. It determines $O(pkb)$ active bits, and the fine records of the stage have $O(kb)$ bits in total. Fix also the values of all other bits of the axes of the stage. The old cut labels, the reserve and the remaining axes are not touched. After the fixed output permutations just described, all these choices index a direct sum, and each of its summands is, by~\eqref{eq:large-fine}, of the form
\[
\sum_{s_1,\ldots,s_k}D_{s_1,\ldots,s_k}\otimes\bigotimes_{\ell=1}^{k}P_{\ell,s_\ell},
\]
where $s_\ell$ collects the fine records of the stage that belong to the block $\ell$, the matrix $P_{\ell,s_\ell}$ acts on the active bits of the blocks $\ell$ of the axes of the stage, and $D_{s_1,\ldots,s_k}$ is an operator on the whole work register: it is the product, in order, of the operators $D_s$ of the terms and of the matrices $A_i$ of the stage, which mix all blocks. Expand $D_{s_1,\ldots,s_k}$ in the matrix units of the work register. A matrix unit is a Kronecker product of matrix units of the $k$ blocks, so this adds $2b$ bits to the index $s_\ell$ of each block and a matrix unit of order $2^b$ to $P_{\ell,s_\ell}$, and the coefficients become scalars. We are now in the situation of Lemma~\ref{lem:large-batch}: the lists have lengths at least $2^{2b}$, the sum of the logarithms of their lengths is $O(kb)$, the product of the orders is $\widehat q\cdot2^{O(pkb)}=\widehat q^{\,O(p)}$, and the lists are taken from a finite set that depends only on $n$, because they are determined by combinatorial data on at most $n$ blocks of $b$ bits, while all coefficients that depend on the given matrices have been moved into the array of scalars. Since $p\le t$, the reserve supplies the $\widehat q^{\,p}$ copies that the lemma needs, and the remaining $\widehat q^{\,t-p}$ copies are treated in parallel. The lemma gives depth $2p$ and, per coordinate of the summand, a cost of $\widehat q^{\,O(1/p)+o(1)}$. The summands have a total dimension of at most~\eqref{eq:large-width}, because every axis of the stage enters with all its labels. At the new cuts, the cut labels that occur for a fixed coarse record are labels of the bits of their block, so each $P_{\ell,s_\ell}$ remains a square $01$ matrix on the strings of the active bits, with zero rows for the strings that are not cut labels. At the end of the stage, the outputs of the circuits of the different coarse records are added at equal cut labels, so the coarse record is not carried into the next stage. Since $1/p\le u$, this proves~\eqref{eq:large-stage}.

If $u\ge1$, then $p=1$, and we take the whole stage as one layer. By Lemma~\ref{lem:large-swap} and~\eqref{eq:large-cs}, from a given input only $\widehat q^{\,O(u)}$ values of the coarse records and of the active bits can be reached, and the work register contributes another factor $\widehat q\le\widehat q^{\,u}$. This gives~\eqref{eq:large-stage} again.

\emph{Size.} By the definition of $u$, the exponent of~\eqref{eq:large-stage} is $n-S_j/4+O(\alpha S_j)+O(1/t)+O(n/b)+o(1)$, which is at most $n+O(1/t)+o(1)$ if $\alpha$ is small enough, because $n/b\le1/n$. There are at most $n$ stages and $\widehat q^{\,O(1/n)}$ sequences of choices, and $1/n\le1/t$.

\emph{Depth.} Consider a stage with $m'$ axes and with the parameter $u$, and let $v\coloneqq u+\alpha\sum_ia_i^2$ be the parameter of the next stage. The last stage may be incomplete; it has depth $O(1+1/u)=O(t)$. If $v>2u$, then $\alpha\sum_ia_i^2>u$, and since $\sum_ia_i^2\le\sqrt2\sum_ia_i\le\sqrt2(\max\{1,u\}+\sqrt2)$, this forces $u<1$ when $\alpha$ is small. The depths $O(1/u)$ of these stages are dominated by a geometric series, because $u$ at least doubles from each of them to the next stage, and their sum is $O(t)$. For the other complete stages, $\sum_ia_i\ge\max\{1,u\}$ gives a depth $\Delta=O(\sum_ia_i/u)$, and by the Cauchy--Schwarz inequality and $v\le2u$,
\[
\frac{\Delta^2}{m'}=O\Bigl(\frac{\sum_ia_i^2}{u^2}\Bigr)=O\Bigl(\frac{v-u}{uv}\Bigr)=O\Bigl(\frac1u-\frac1v\Bigr).
\]
The right-hand sides telescope to $O(t)$ over all stages. A second application of the Cauchy--Schwarz inequality, with $\sum m'\le n$, bounds the sum of the depths $\Delta$ by $O(\sqrt{nt})$. The two halves, the two directions, and the first step change this by a bounded factor and by $O(t)=O(\sqrt{nt})$.
\end{proof}

\begin{proof}[Proof of Theorem~\ref{thm:large-main}\textup{(1)}]
Let $c_0>0$ be a small absolute constant and put $t\coloneqq\lfloor c_0\min\{n,d^2/n\}\rfloor$. If $t\ge2$, then $n\ge4$, and Proposition~\ref{prop:large-upper} gives a circuit of depth at most $C_4\sqrt{nt}\le d$ and of size $\widehat q^{\,n+C_4/t+o(1)}=q^{\,n+O(\max\{n/d^2,1/n\})+o(1)}$, since $\widehat q<2^{b(n)}q$; we pad it with identity layers. If $t<2$, then $\max\{n/d^2,1/n\}$ is bounded from below by an absolute constant, and the bound~\eqref{eq:main-upper}, which is $q^{\,n+Cn/d^2+C+o(1)}$, is of the required form.
\end{proof}
% ---- end app/B-large ----
% ---- begin app/C-numerics ----
\section{Numerical Recomputation for Section~\ref{sec:depth2}}\label{app:numerics}

This appendix verifies Lemma~\ref{lem:d2-numbers} and the decimal expansions quoted in Section~\ref{sec:depth2}. No optimization is part of the proof of Theorem~\ref{thm:d2-main}. The parameters~\eqref{eq:d2-params} and the staircase~\eqref{eq:d2-staircase} are given, and the verification evaluates the forty terms of~\eqref{eq:d2-path-cost} at the two tilts $\tau=\frac38$ and $\tau=\frac12$.

\paragraph{The program.}
The following Python program uses the interval context \texttt{iv} of the library mpmath with $80$ significant digits. Every intermediate quantity is an interval with outward rounding. The rational parameters are entered as quotients of integers, so the intervals for $p$, $q$, $\eta$, $u_i$, $v_i$, and for the exponents $1/\tau$ and $1/(1-\tau)$ contain the exact values; the term with $u_{20}=0$ is the power of an exact zero. The list \texttt{v} holds $v_0,\ldots,v_{20}$ and the list \texttt{u} holds $u_0,\ldots,u_{20}$ of~\eqref{eq:d2-staircase}, and the loop adds the terms $i=0,\ldots,19$ of the two sums of~\eqref{eq:d2-path-cost}. The line before the last one outputs the size exponent $1+\dtgI$ of the monomial dictionary (Proposition~\ref{prop:d2-iizumi}), and the last line the size exponent $1+\gamma$ of Theorem~\ref{thm:d2-main}.

\begin{lstlisting}
from mpmath import iv
iv.dps = 80
one = iv.mpf(1)
def lg(x):
    return iv.ln(x) / iv.ln(2)
def h(x):
    return -x*lg(x) - (1-x)*lg(1-x)

p, q, rho, eta = 2*one/5, one/5, 2*one, one/11
R = h(p) + h(q) - 1
v = [(20-i)*one/20 for i in range(21)]     # v[0..20]; v[20] = 0
u = [one] + [x/5 for x in v[1:]]           # u[0] = 1, u[i] = v[i]/5

def evaluate(t):
    c = 0
    for i in range(20):
        c += (u[i]-u[i+1]) * (1+eta)**(1-t) * (rho+v[i]**(1/t))**t
        c += (v[i]-v[i+1]) * (eta+u[i+1]**(1/(1-t)))**(1-t)
    F = lg(c) - t*((1-p)*lg(rho)+h(p)) - (1-t)*(q*lg(eta)+h(q))
    print("C =", c)
    print("F/R =", F/R)
    return F/R

print("R =", R)
a, g = evaluate(3*one/8), evaluate(one/2)
assert 3*one/8 < a < g < 378*one/1000
print("1+gamma_I =", 1 + 1/(2*lg(1+iv.sqrt(2))))
print("1+gamma =", 1 + g)
\end{lstlisting}

\paragraph{The output.}
We ran the program with Python~3.10.12 and mpmath~1.3.0. It terminates without an error and prints seven intervals, each of width less than $2\cdot10^{-79}$. Table~\ref{tab:d2-enclosures} lists, for each of them, the first sixty decimals. These decimals are common to both endpoints of the interval, hence they are decimals of the exact value. All decimal expansions in Section~\ref{sec:depth2} that end with dots are truncations of these enclosures; none of them is rounded up.

\begin{table}[!ht]
\centering
\renewcommand{\arraystretch}{1.2}
\small
\begin{tabular}{@{}ll@{}}
\toprule
Quantity & First sixty decimals of the enclosure \\
\midrule
$R=R(\frac25,\frac15)$ & $0.6928786893\,4203098686\,8395492610\,0904464737\,7414143367\,2587836061\ldots$ \\
$\dtC_{3/8}(\calS)$ & $1.8256585231\,2236772786\,2347644206\,9469585074\,6093799967\,6822375256\ldots$ \\
$F_{3/8}/R$ & $0.3760172862\,5355550528\,8432661532\,8946669274\,4639297908\,9060067274\ldots$ \\
$\dtC_{1/2}(\calS)$ & $2.0882663107\,7813708501\,4654665606\,4522447062\,3203834663\,2761864690\ldots$ \\
$F_{1/2}/R=\gamma$ & $0.3778576650\,3544635443\,7148065271\,6099082494\,3065646406\,9522257426\ldots$ \\
$1+\dtgI$ & $1.3932198506\,7869744234\,2164725672\,6026230848\,2697309130\,7773176161\ldots$ \\
$1+\gamma$ & $1.3778576650\,3544635443\,7148065271\,6099082494\,3065646406\,9522257426\ldots$ \\
\bottomrule
\end{tabular}
\caption{The enclosures computed by the program. The digits are truncated, not rounded.}\label{tab:d2-enclosures}
\end{table}

\paragraph{What is certified.}
In the interval context, a comparison of two intervals holds only if it holds for every pair of points of the two intervals; if the intervals overlap, the comparison is undetermined and the assertion fails. The \texttt{assert} statement of the program therefore certifies the strict inequalities
\[
\frac38<\frac{F_{3/8}}{R}<\gamma<0.378
\]
of~\eqref{eq:d2-chain}. By Table~\ref{tab:d2-enclosures}, the three differences are larger than $1.01\cdot10^{-3}$, $1.84\cdot10^{-3}$, and $1.42\cdot10^{-4}$. These margins exceed the rounding errors of ordinary double precision by many orders of magnitude; the interval computation is needed only for the digits. The certificate rests on the correctness of the interval arithmetic of mpmath for the four operations, the logarithm, the square root, and real powers.

\paragraph{An independent evaluation.}
We evaluated the same formulas without intervals in two other ways: with the ordinary context of mpmath at $150$ digits, and with the module \texttt{decimal} of the Python standard library at $130$ digits, in which powers are computed as $\exp(e\ln x)$ by the module's own logarithm and exponential. The two evaluations agree with each other to $120$ digits, and all seven values lie in the intervals of the program. The closed form~\eqref{eq:d2-gamma} and the explicit expression for $\dtC_{1/2}(\calS)$ displayed after it were checked in the same way.

\paragraph{The remaining decimals.}
The number $1.47592$ is $1+\frac12(1-0.04816)$ exactly. The values $\frac16\log(64(1+\sqrt{28}))=1.4422341037\ldots$, $(1+\sqrt2)/2=1.2071067811\ldots$, $\sqrt6/11=0.2226808\ldots$, and $2/\sqrt{77}=0.2279211\ldots$ were computed with mpmath at $150$ digits and are truncated. The numbers of Remark~\ref{rem:d2-diagnostics} are evaluations in double precision, with a numerical quadrature for the limit $k\to\infty$; these values are included for comparison.
% ---- end app/C-numerics ----

% ---- begin sec/02-walsh ----
\clearpage
\section{Every Batch of Work Raises a Control Bit}\label{sec:walsh}

The first version of this paper is cited in~\cite{Alman26optimal} with its original numbering. The following correspondences make it possible to use the two papers side by side. In particular, the graph used in Section~\ref{sec:v2-height} precedes the argument for the rational upper bound, and the proof here is independent of that argument.
\begin{center}
\begin{tabular}{@{}lll@{}}
\toprule
Object & First version~\cite{Ye26v1} & This version\\
\midrule
Recursive control graph & Construction~15.7 & Construction~\ref{con:walsh-graph}\\
Height estimates & Lemma~15.11 & Lemma~\ref{lem:walsh-heights}\\
Nesting identity & Equation~(16.2) & Equation~\eqref{eq:register-nest}\\
Integer circuits near the square root & Theorem~A.1 & Theorem~\ref{thm:sqrt-main}\\
\bottomrule
\end{tabular}
\end{center}

This appendix proves the upper bound of Theorem~\ref{thm:main-wh}. By~\eqref{eq:prelim-HQ},
\[
H_n=\Qm^{\otimes n}\,\diag(1,-2)^{\otimes n}\,\bigl(\Qm^{\otimes n}\bigr)^{\tp},
\]
so by Lemma~\ref{lem:prelim-ops} it suffices to compute $\Qm^{\otimes n}$, and the whole section is devoted to the following statement.

\begin{proposition}\label{prop:walsh-main}
There is an absolute constant $C$ such that, for all integers $a,b\ge1$, the matrix $\Qm^{\otimes a}$ has a linear circuit with integer coefficients of depth at most $C\bigl(1+\sqrt{a/b}\bigr)$ and size at most $a^{C}\,2^{a+Cb}$.
\end{proposition}

With $b$ of order $a/d^2$ the depth is $d$ and the size is $2^{a+O(a/d^2)}$ up to a polynomial factor. The proof uses nothing but binary strings, products of matrices, and the tail of the binomial distribution. We first explain where the exponent $1/d^2$ comes from, since the explanation dictates the construction.

\paragraph{Bits and labels.}
Most index sets in this section and in the next one are sets of binary strings. For a finite set $\calB$ of \emph{bit names}, a \emph{label} is an element $x\in\{0,1\}^{\calB}$; its \emph{weight} $\wt(x)$ is its number of ones, and for $\calB'\subseteq\calB$ we write $x_{\calB'}$ for its restriction. We identify $\RR^{\{0,1\}^{\calB}}$ with $\bigotimes_{t\in\calB}\RR^2$. A matrix that is defined on the labels of some of the bits acts on all labels as the identity on the other bits; for instance, for a set $\calT$ of bit names, $\Qm^{\otimes\calT}$ denotes the matrix that applies $\Qm$ to every bit of $\calT$ and leaves the other bits alone. We say that a bit \emph{rises} along an edge of a graph if its value is $0$ at the tail and $1$ at the head of the edge.

The only probabilistic input is Hoeffding's inequality~\cite[Theorem~1]{Hoe63} for the binomial distribution: the number of $x\in\{0,1\}^k$ with $\abs{\wt(x)-k/2}\ge t$ is at most
\begin{equation}\label{eq:prelim-hoeffding}
2^{k+1}e^{-2t^2/k}.
\end{equation}

\subsection{Where the square comes from}\label{sec:walsh-square}

Imagine a computation that proceeds along paths, and suppose that every step of a path raises the weight of some $k$-bit string by one, so that the weight $s$ of the string counts the steps. Fix $b\ge1$. The central band $\abs{s-k/2}\le\sqrt{kb}$ contains $O(\sqrt{kb})$ weights. If one layer of a circuit performs $b$ consecutive steps, a path crosses the band in $O(1+\sqrt{k/b})$ layers. Performing $b$ steps in one layer means that a wire of the circuit is a path of $b$ steps. If every step has two continuations, there are $2^{b}$ such paths from each starting point, and this factor $2^{b}$ is the price we are prepared to pay.

Outside the central band, the strings that can occur form only a fraction $2^{-\Omega(b)}$ of all strings. A starting point that is this rare can afford more: from it, a layer may perform $O(b)$ further steps, at the price of $2^{O(b)}$ wires per starting point, and the total is still $2^{k+O(b)}$. The same trade continues outward. When the distance to the center doubles, the width of the band doubles, but the negative logarithm of the tail probability is multiplied by four. Hence the number of steps that one layer can afford grows faster than the number of steps that remain, each band needs fewer layers than the previous one, and the numbers of layers form a geometric series. The total depth is $O(1+\sqrt{k/b})$, and $b\approx k/d^2$ gives depth $d$. The square in $1/d^2$ is the square in the exponent of the Gaussian tail.

The obvious computation of $\Qm^{\otimes n}$, one bit after the other, does not have the property that we assumed. Every bit may keep its value when its gate is applied, so a path can pass through all $n$ gates without changing the weight of anything; work is done, but nothing records it. We therefore rearrange the computation so that the decision \emph{whether a batch of gates is applied} is itself the rising edge of a bit.

\subsection{Three passes restore a control bit that already carries data}\label{sec:walsh-whitehead}

Let $V$ be an invertible matrix; think of it as the action of a batch of gates on some data. Adjoin one bit, the \emph{control bit}, and write the operators on the enlarged space as $2\times2$ block matrices with respect to the value of the control bit, so that the block in row $c'$ and column $c$ maps the data that enters with control value $c$ to the data that leaves with control value $c'$. Put
\begin{equation}\label{eq:walsh-NFM}
\Nop(V)\coloneqq\begin{pmatrix}-I&0\\-V&I\end{pmatrix},\qquad
\Flip\coloneqq\begin{pmatrix}0&I\\I&0\end{pmatrix},\qquad
\Mop(V)\coloneqq\Flip\,\Nop(V)=\begin{pmatrix}-V&I\\-I&0\end{pmatrix}.
\end{equation}
The operator $\Nop(V)$ is the gate $\Qm$ of~\eqref{eq:prelim-ZQ} on the control bit, except that the data is transformed on one of the three transitions:
\begin{center}
\renewcommand{\arraystretch}{1.15}
\begin{tabular}{@{}ccc@{}}
\toprule
transition of the control bit & coefficient in $\Qm$ & block in $\Nop(V)$ \\
\midrule
$0\to0$ & $-1$ & $-I$ \\
$1\to1$ & $\phantom{-}1$ & $\phantom{-}I$ \\
$0\to1$ & $-1$ & $-V$ \\
\bottomrule
\end{tabular}
\end{center}
Only the rising edge $0\to1$ calls $V$. The operator $\Flip$ flips the control bit.

\begin{lemma}[Whitehead's identity]\label{lem:walsh-whitehead}
For every invertible matrix $V$ over $\RR$,
\[
\Mop(V)\,\Mop(V^{-1})\,\Mop(V)=\begin{pmatrix}V&0\\0&V^{-1}\end{pmatrix}.
\]
In particular, if $V^2=I$, then $\Mop(V)^3=I_2\otimes V$.
\end{lemma}

\begin{proof}[Proof of Lemma~\ref{lem:walsh-whitehead}]
We have
\begin{align*}
\Mop(V)\Mop(V^{-1})&=\begin{pmatrix}-V&I\\-I&0\end{pmatrix}\begin{pmatrix}-V^{-1}&I\\-I&0\end{pmatrix}=\begin{pmatrix}0&-V\\V^{-1}&-I\end{pmatrix},\\
\Mop(V)\Mop(V^{-1})\Mop(V)&=\begin{pmatrix}0&-V\\V^{-1}&-I\end{pmatrix}\begin{pmatrix}-V&I\\-I&0\end{pmatrix}=\begin{pmatrix}V&0\\0&V^{-1}\end{pmatrix}.\qedhere
\end{align*}
\end{proof}

This is the identity by which Whitehead's lemma writes $\diag(V,V^{-1})$ as a product of elementary matrices~\cite[Chapter~I, Exercise~1.11]{Wei13}. We read it as a statement about memory. If $V$ is an involution, three identical passes, each a gate on the control bit followed by a flip, apply $V$ to \emph{both} halves of the data and return the control bit to its value. The control bit need not be a fresh bit in a known state. It may be any bit of the input, carrying data of its own, and it is given back unchanged. The same identity serves the same purpose in~\cite[Section~6.3]{OpenAI26fourier}, where registers that already hold data are used as workspace and restored, and borrowing such registers from neighboring data is the theme of~\cite[Section~6.4]{OpenAI26fourier}. Note that the bit is restored only by the linear map as a whole, after the contributions of all paths have been added; an individual path may well end with the control bit changed, and such paths cancel.

\paragraph{Many control bits at once.}
Now let $V_1,\ldots,V_k$ be invertible matrices that act on pairwise disjoint parts of the data, and let $\kappa_1,\ldots,\kappa_k$ be $k$ control bits, the bit $\kappa_j$ controlling $V_j$. Write $\Nop_j(V)$, $\Flip_j$ and $\Mop_j(V)$ for the operators~\eqref{eq:walsh-NFM} formed with respect to $\kappa_j$. Operators with different indices $j$ commute, so
\begin{equation}\label{eq:walsh-threepass}
\Bigl(\prod_{j=1}^{k}\Mop_j(V_j)\Bigr)\Bigl(\prod_{j=1}^{k}\Mop_j(V_j^{-1})\Bigr)\Bigl(\prod_{j=1}^{k}\Mop_j(V_j)\Bigr)=\prod_{j=1}^{k}\begin{pmatrix}V_j&0\\0&V_j^{-1}\end{pmatrix}_{\!\kappa_j},
\end{equation}
where the subscript indicates the control bit with respect to which the block matrix is written. In one pass, $\prod_j\Nop_j(V_j)$ is the matrix $\Qm^{\otimes k}$ on the control bits in which every rising edge of $\kappa_j$ additionally applies $V_j$. The observation that makes the method recursive is that it does not matter \emph{how} $\Qm^{\otimes k}$ is computed, as long as bits rise one at a time.

To say this precisely we fix a format. All our circuits are first drawn as weighted directed acyclic graphs, in which an entry of the computed matrix is a sum over paths, and they are cut into layers only afterward, in Section~\ref{sec:walsh-schedule}. Where the cuts are made decides how much work a path does in one layer, and making this choice late is what the constructions rely on. In the next definition the weights may come from a ring that is not commutative; we need this once, in Section~\ref{sec:prefactor}, where the weights are themselves matrices.

\begin{definition}[path-sum graphs]\label{def:path-sum}
Let $\frA$ be a ring with unit. A \emph{path-sum graph} over $\frA$ is a finite directed acyclic graph $G$, possibly with parallel edges, together with a weight $w(e)\in\frA$ for every edge $e$, a set $\mathrm{In}(G)$ of \emph{inputs}, which is the set of all vertices without incoming edges, and a set $\mathrm{Out}(G)$ of \emph{outputs}. The weight of a path that traverses the edges $e_1,\ldots,e_r$ in this order is $w(e_r)\cdots w(e_1)$, and the weight of a path without edges is~$1$. The graph \emph{computes} the matrix $M_G\in\frA^{\mathrm{Out}(G)\times\mathrm{In}(G)}$ whose entry $M_G[o,i]$ is the sum of the weights of all paths from $i$ to $o$.
\end{definition}

\begin{definition}[bit graphs]\label{def:walsh-bitgraph}
Let $\calB$ be a finite set of bit names. A \emph{bit graph} on $\calB$ is a path-sum graph over $\bbZ$ whose vertices are pairs $(\pi,x)$ of a \emph{position} $\pi$ from a finite set $\Pos$ and a label $x\in\{0,1\}^{\calB}$, with two positions $\pin\ne\pout$ such that the inputs are the vertices $(\pin,x)$ and the outputs are the vertices $(\pout,x)$, for all labels $x$. It computes a matrix of order $2^{\abs{\calB}}$ indexed by labels. We use the following constructions.
\begin{itemize}
 \item \emph{Spectators.} A bit graph on $\calB$ is also a bit graph on every larger set $\calB\sqcup\calB'$: the vertices are the triples $(\pi,x,y)$ with $y\in\{0,1\}^{\calB'}$, and every edge is repeated for every $y$. If the graph computes $M$ on $\calB$, it computes $M\otimes I$ on $\calB\sqcup\calB'$.
 \item \emph{Series.} If $\Gam_1$ and $\Gam_2$ are bit graphs on $\calB$ with disjoint sets of positions, identifying the output position of $\Gam_1$ with the input position of $\Gam_2$ gives a bit graph that computes $M_{\Gam_2}M_{\Gam_1}$.
 \item \emph{Gates and flips.} The \emph{gate graph} of $\Qm$ on a bit $t$ has the two positions $\pin,\pout$. From $(\pin,x)$ with $x_t=0$ it has an edge of weight $-1$ to $(\pout,x)$ and an edge of weight $-1$ to $(\pout,x+e_t)$, where $e_t$ is the label with a single one at $t$; from $(\pin,x)$ with $x_t=1$ it has an edge of weight $1$ to $(\pout,x)$. It computes $\Qm$ on the bit $t$. The \emph{flip} of a set $\ctl\subseteq\calB$ has an edge of weight $1$ from $(\pin,x)$ to $(\pout,x')$, where $x'$ is $x$ with all bits of $\ctl$ complemented.
\end{itemize}
\end{definition}

\begin{definition}[insertion on rising edges]\label{def:walsh-insertion}
Let $\Gam$ be a bit graph on $\calB$, let $\ctl=\{\kappa_1,\ldots,\kappa_k\}\subseteq\calB$, and suppose that $\Gam$ has the following \emph{rise property} with respect to $\ctl$: along every edge, either no bit of $\ctl$ changes, or exactly one bit of $\ctl$ rises and no other bit of $\calB$ changes. Edges of the second kind are called \emph{rising edges}. Let $\Lambda_1,\ldots,\Lambda_k$ be bit graphs on pairwise disjoint sets $\calG_1,\ldots,\calG_k$ of bits that are disjoint from $\calB$, and put $\calG\coloneqq\bigsqcup_j\calG_j$. The bit graph $\Gam[\Lambda_1,\ldots,\Lambda_k]$ on $\calB\sqcup\calG$ is obtained from $\Gam$, with the bits of $\calG$ as spectators, as follows. Every rising edge, say of $\kappa_j$, from $(\pi,x,y)$ to $(\pi',x',y)$ and of weight $w$, is removed and replaced by a \emph{detour}: a copy of $\Lambda_j$ on fresh positions, which acts on $y_{\calG_j}$ and carries the labels $x'$ and $y_{\calG\setminus\calG_j}$ as spectators, together with an \emph{entry edge} of weight $w$ from $(\pi,x,y)$ to the input of the copy with label $(x',y)$, and an \emph{exit edge} of weight $1$ from every output of the copy, with label $(x',y')$, to $(\pi',x',y')$. The fresh positions depend only on $\pi$, $\pi'$, $j$, and the position in $\Lambda_j$.
\end{definition}

Thus a detour carries the control label that the rising edge was heading for. Since a rising edge changes no bit except $\kappa_j$, the label $x$ is determined by $x'$ and $j$, so $\Gam[\Lambda_1,\ldots,\Lambda_k]$ has at most one vertex for each position and label.

\begin{lemma}[one pass]\label{lem:walsh-pass}
In the situation of Definition~\ref{def:walsh-insertion}, suppose that $\Gam$ computes $\Qm^{\otimes\ctl}$, and let $V_j$ be the matrix computed by $\Lambda_j$. Then $\Gam[\Lambda_1,\ldots,\Lambda_k]$ computes $\prod_{j=1}^{k}\Nop_j(V_j)$.
\end{lemma}

\begin{proof}[Proof of Lemma~\ref{lem:walsh-pass}]
Contracting every detour to the rising edge that it replaced maps the paths of $\Gam[\Lambda_1,\ldots,\Lambda_k]$ from inputs to outputs onto the paths $\rho$ of $\Gam$ from inputs to outputs. Fix such a path $\rho$, from control label $c$ to control label $c'$. The paths above $\rho$ differ only inside the detours, and the sum of their weights, as a matrix on the labels of $\calG$, is $w(\rho)$ times the product of the matrices $V_j$ over the rising edges of $\rho$, in the order of traversal. By the rise property, no bit of $\ctl$ ever falls along $\rho$, so the rising edges of $\rho$ are in bijection with the set $J(c,c')\coloneqq\{j:c_j=0,\ c'_j=1\}$, and $c\le c'$ coordinatewise. The matrices $V_j$ act on disjoint sets of bits and commute. Hence the sum over all paths above $\rho$ is $w(\rho)\prod_{j\in J(c,c')}V_j$, which depends on $\rho$ only through $w(\rho)$, $c$, and $c'$. Summing $w(\rho)$ over all $\rho$ with prescribed endpoints gives the corresponding entry of $\Qm^{\otimes\ctl}$, which is $\prod_j\Qm[c'_j,c_j]$ on the labels of $\ctl$ and the identity on the other bits of $\calB$. Therefore the block of the computed matrix from $c$ to $c'$ is
\[
\prod_{j=1}^{k}\Qm[c'_j,c_j]\cdot\prod_{j\in J(c,c')}V_j ,
\]
and by the table above this is the block of $\prod_j\Nop_j(V_j)$ from $c$ to $c'$.
\end{proof}

\subsection{The control bits are computed by the same method}\label{sec:walsh-recursion}

We now build a graph for $\Qm^{\otimes m}$ in which the batches are small and the control bits are themselves computed recursively. The bits that are needed as control bits are borrowed: the graph is allowed to use some \emph{spare} bits, on which it must compute the identity.

\begin{construction}[the recursive graph]\label{con:walsh-graph}
Fix $g\coloneqq32$. Let $\calT$ be a set of $m\ge1$ \emph{target} bits and let $\calS$ be a set of at least $m-1$ \emph{spare} bits, disjoint from $\calT$. The bit graph $\Gam(\calT;\calS)$ on $\calT\sqcup\calS$ is defined by recursion on $m$.
\begin{enumerate}
 \item If $m<g$, it is the series of the gate graphs of $\Qm$ on the bits of $\calT$, in a fixed order.
 \item If $m\ge g$, put $k\coloneqq\lfloor m/g\rfloor$. Split $\calT$ into \emph{groups} $\calG_1,\ldots,\calG_k$ of sizes $\lfloor m/k\rfloor$ or $\lceil m/k\rceil$; these sizes are at most $2g$. Choose a set $\ctl\subseteq\calS$ of $k$ \emph{control bits} and a set $\calS'\subseteq\calS\setminus\ctl$ of $k-1$ bits; this is possible because $2k-1\le m-1$. Let $\Lambda_j$ be the series of the gate graphs of $\Qm$ on the bits of $\calG_j$. A \emph{pass} is the series of the following four graphs: a single edge of weight $1$ from a \emph{start vertex} $(\pi,x)$ to $(\pi',x)$, for every label $x$; the graph $\Gam(\ctl;\calS')[\Lambda_1,\ldots,\Lambda_k]$; a single edge of weight $1$ to an \emph{end vertex}, for every label; and the flip of $\ctl$. The graph $\Gam(\calT;\calS)$ is the series of three passes.
\end{enumerate}
We call $\Gam(\ctl;\calS')$ the \emph{inner graph} of each of the three passes.
\end{construction}

For the bound on the group sizes, note that $m/k<2g$: this is clear if $k=1$, since then $m<2g$, and if $k\ge2$ then $m/k<m/(m/g-1)\le2g$ because $m\ge2g$.

\begin{lemma}\label{lem:walsh-graph}
The graph $\Gam(\calT;\calS)$ of Construction~\ref{con:walsh-graph} is well defined and has the following properties.
\begin{enumerate}
 \item It computes $\Qm^{\otimes\calT}$, that is, $\Qm$ on every target bit and the identity on the spare bits.
 \item It has the rise property with respect to $\calT$.
 \item Every vertex has at most two incoming and at most two outgoing edges.
 \item Its number of positions is at most $(m+1)^{C}$ for an absolute constant $C$.
\end{enumerate}
\end{lemma}

\begin{proof}[Proof of Lemma~\ref{lem:walsh-graph}]
We use induction on $m$. For $m<g$ all claims are clear from the definition of the gate graphs. Let $m\ge g$. By induction, the inner graph $\Gam(\ctl;\calS')$ computes $\Qm^{\otimes\ctl}$ and has the rise property with respect to $\ctl$, so the insertion is defined, and by Lemma~\ref{lem:walsh-pass} a pass computes $\prod_j\Flip_j\cdot\prod_j\Nop_j(V_j)=\prod_j\Mop_j(V_j)$ with $V_j=\Qm^{\otimes\calG_j}$. Each $V_j$ is an involution. By~\eqref{eq:walsh-threepass} and Lemma~\ref{lem:walsh-whitehead}, three passes compute $\prod_j(I_2\otimes V_j)=\Qm^{\otimes\calT}$, and the identity on all spare bits, including the control bits. This is the first claim.

For the second claim we go through the edges. An edge of the inner graph that is not a rising edge changes only bits of $\ctl\sqcup\calS'\subseteq\calS$. An entry edge raises a bit of $\ctl$, an exit edge changes nothing, and the same holds for the edges at the start and end vertices. A flip changes only bits of $\ctl$. The remaining edges are edges of gate graphs of $\Qm$ on target bits inside the detours, and along such an edge the target bit of the gate rises or nothing changes. For the third claim, the gate graphs and the flip have the stated degrees; an insertion replaces a rising edge by an entry edge at its tail and an exit edge at its head, so it does not increase the degrees of the old vertices, and the inputs and outputs of a detour receive one new edge each. For the last claim, let $p(m)$ be the largest number of positions for $m$ target bits. A detour has at most $2g+1$ positions and is attached to a pair of positions of the inner graph that are joined by an edge, and each position has edges to at most two other positions; hence $p(m)\le3\bigl(p(k)+2(2g+1)p(k)+2\bigr)+1$ with $k\le m/g$, and $p(m)\le g+1$ for $m<g$. The recursion has depth at most $\log_gm$, which gives the claim.
\end{proof}

Finally we remove the spare bits, and we record a variant in which the gates are not fixed in advance. Both are obtained by treating the two halves of the bits in turn, each half borrowing the other.

\begin{construction}[the graphs $\Gfull_a$ and $\Gfull_a^{\oplus}$]\label{con:walsh-full}
Let $\calA$ be a set of $a\ge2$ bits, split into $\calA_1$ of size $\lceil a/2\rceil$ and $\calA_2$ of size $\lfloor a/2\rfloor$.
\begin{enumerate}
 \item The bit graph $\Gfull_a$ on $\calA$ is the series of a single edge of weight $1$ from each input vertex $(\pin,x)$ to $(\pi,x)$, of $\Gam(\calA_1;\calA_2)$, and of $\Gam(\calA_2;\calA_1)$. It computes $\Qm^{\otimes a}$. For $a=1$ we let $\Gfull_1$ be the same with the gate graph of $\Qm$ in place of the two recursive graphs.
 \item For a \emph{mask} $w\in\{0,1\}^{\calA}$, let $X_w$ be the permutation matrix of $x\mapsto x\oplus w$. The graph $\Gfull_a^{\oplus}$ is $\Gfull_a$ with the following change in the two outermost calls only: every gate graph of $\Qm$ on a target bit $t$, in the groups of these two calls or in their base case, is replaced by a graph with an edge from $(\pin,x)$ to $(\pout,x)$ and an edge from $(\pin,x)$ to $(\pout,x\oplus e_t)$, for every $x$. For a mask $w$, give the first kind of edge the weight $1-w_t$ and the second kind the weight $w_t$. With these weights, $\Gfull_a^{\oplus}$ computes $X_w$.
\end{enumerate}
\end{construction}

The sizes fit, since $\abs{\calA_2}\ge\abs{\calA_1}-1$ and $\abs{\calA_1}\ge\abs{\calA_2}-1$. For the second graph, the modified gate on $t$ computes the identity or the flip of $t$, according to $w_t$. These are involutions, and the proof of Lemma~\ref{lem:walsh-graph}(1) used nothing else about the gates of the groups: the inner graphs, which compute the control bits, are unchanged. Hence the first call computes $X_w$ restricted to the bits of $\calA_1$, the second call the same for $\calA_2$, and the series computes $X_w$. The point of $\Gfull_a^{\oplus}$ is that \emph{one} graph serves all $2^a$ masks, and only the weights of its edges depend on the mask. In both graphs every vertex has at most two incoming and at most two outgoing edges, and the number of positions is at most $(a+1)^{C}$. The graph $\Gfull_a$ suffices for the present section; $\Gfull_a^{\oplus}$ will be needed in Appendix~\ref{sec:register}.

\subsection{Heights and marks}\label{sec:walsh-heights}

In a pass with $k$ control bits, the weight of the control label plays the role of the counter of Section~\ref{sec:walsh-square}: it never decreases, and every detour increases it by one. We now say how rare a vertex is.

\begin{definition}[heights and marks]\label{def:walsh-heights}
For integers $k\ge1$ and $0\le s\le k$, put
\begin{equation}\label{eq:walsh-eta}
\eta_k(s)\coloneqq\max\Bigl\{1,\Bigl\lfloor\frac{(s-k/2)^2}{k}\Bigr\rfloor\Bigr\}.
\end{equation}
The \emph{height} $\hgt(v)\ge1$ of a vertex $v$ of $\Gam(\calT;\calS)$ is defined by recursion. If $m<g$, all heights are $1$. If $m\ge g$, consider one of the three passes, with control bits $\ctl$, $\abs\ctl=k$. A start vertex, an end vertex, and every vertex of a detour, with label $x$, has height $\eta_k(\wt(x_{\ctl}))$. A vertex of the inner graph that has height $h'$ there has height $\max\{1,h'-1\}$. The output vertices of $\Gam(\calT;\calS)$ have height $1$; when $\Gam(\calT;\calS)$ is followed by another graph in a series, the identified vertices take their heights from the graph that follows. The \emph{marks} of $\Gam(\calT;\calS)$ are the start and end vertices of its three passes that have height at least $2$, and the marks of its inner graphs whose height in $\Gam(\calT;\calS)$ is at least $2$.

The heights of the vertices of $\Gfull_a$ and of $\Gfull_a^{\oplus}$ are their heights in the two outermost calls, and the input vertices have height $1$. The marks are the marks of the two outermost calls and all input vertices.
\end{definition}

Recall that a detour carries the control label \emph{after} the rise; so the height of a detour is computed from the weight that the control label has once the detour has been taken. A height that comes from an inner graph is lowered by one for each level of the recursion that it passes. The reason is plain. Each level of the recursion multiplies the number of copies of an inner graph by three, and lowering the height by one makes the tail bound of the inner copies smaller by a constant factor, which pays for the copies. Marks are needed only in Appendix~\ref{sec:register}, where a computation is cut at a mark; cutting only at marks, and not at arbitrary high vertices, saves a polynomial factor there.

\begin{lemma}[paths are short where vertices are common]\label{lem:walsh-heights}
There is an absolute constant $C$ such that the following holds for $\Gfull_a$ and for $\Gfull_a^{\oplus}$, for every $a\ge1$ and every integer $h\ge1$.
\begin{enumerate}
 \item Every path contains at most $C\sqrt{ah}$ vertices of height at most $h$.
 \item The number of vertices of height at least $h$ is at most $(a+1)^{C}\,2^{a-h}$.
 \item On every path from an input to an output, the largest height is attained at a mark, and the number of marks of height at least $h$ is at most $4\cdot2^{a-h}$.
\end{enumerate}
\end{lemma}

\begin{proof}[Proof of Lemma~\ref{lem:walsh-heights}]
The two graphs have the same vertices, heights, and marks, and $\Gfull_a^{\oplus}$ has more edges, so we argue for $\Gfull_a^{\oplus}$; the modification of the outermost gates plays no role. The case $a=1$ is trivial.

\emph{Item 1.} Let $L_m(h)$ be the largest number of vertices of height at most $h$ on a path of a graph $\Gam(\calT;\calS)$ with $\abs\calT=m$, with the outermost gates possibly modified as in Construction~\ref{con:walsh-full}. We claim $L_m(h)\le c\sqrt{mh}$ for a constant $c$. If $m<g$, the graph has at most $g$ positions and a path visits each position at most once. Let $m\ge g$, and consider the part of a path inside one pass. It consists of a start and an end vertex, of vertices of the inner graph, and of detours; in addition, the path may contain one output vertex of the graph. A vertex of the inner graph has height at most $h$ only if its height in the inner graph is at most $h+1$, and contracting the detours gives a path of the inner graph; so there are at most $L_k(h+1)$ such vertices. Along the pass, the weight of the control label does not decrease, and it increases by one with every detour, so the detours of the path have pairwise different weights $s$. A detour of weight $s$ has height at most $h$ only if $(s-k/2)^2<k(h+1)$, which holds for at most $2\sqrt{k(h+1)}+1$ values of $s$, and a detour has at most $2g+1$ vertices. With $k\le m/g$ and $h+1\le2h$ we get
\[
L_m(h)\le3L_k(h+1)+3(2g+1)\bigl(2\sqrt{2mh/g}+1\bigr)+7\le3L_k(h+1)+c_0\sqrt{mh}
\]
for a constant $c_0$. By induction, $3L_k(h+1)\le3c\sqrt{2mh/g}=\frac34c\sqrt{mh}$, since $g=32$. Hence the claim holds with $c\coloneqq\max\{4c_0,g\}$. A path of $\Gfull_a^{\oplus}$ passes through one input vertex and two outermost calls with at most $\lceil a/2\rceil$ target bits each, which gives item~1.

\emph{Item 2.} Say that the two outermost calls have \emph{depth} $0$, and that the inner graphs of a call of depth $i$ are calls of depth $i+1$. By Definition~\ref{def:walsh-heights}, a vertex of height at least $2$ is a start vertex, an end vertex, or a vertex of a detour of some call, and if this call has depth $i$ and control bits $\ctl$, $\abs\ctl=k$, and the vertex has label $x$, then its height is $\max\{1,\eta_k(\wt(x_{\ctl}))-i\}$. Let $h\ge2$. If the height is at least $h$, then $(\wt(x_\ctl)-k/2)^2\ge k(h+i)$. For a fixed position, the set $\ctl$ and the depth $i$ are fixed, and by~\eqref{eq:prelim-hoeffding} the number of labels $x\in\{0,1\}^{\calA}$ with this property is at most
\begin{equation}\label{eq:walsh-tail}
2^{a-k}\cdot2^{k+1}e^{-2(h+i)}=2^{a+1}e^{-2(h+i)}\le2^{a-h}e^{-2i},
\end{equation}
because $2(2/e^2)^h<1$ for $h\ge2$. Since there is at most one vertex for each position and label, the number of vertices of height at least $h$ is at most $2^{a-h}$ times the number of positions, and for $h=1$ it is at most $2^a$ times the number of positions. The number of positions is polynomial in $a$ by Lemma~\ref{lem:walsh-graph}(4).

\emph{Item 3.} We first show, by induction on $m$, that on every path of $\Gam(\calT;\calS)$ from an input to an output, the largest height is $1$ or is attained at a mark. Let $m\ge g$ and consider the part of the path in one pass, with start vertex of control weight $s_0$ and end vertex of control weight $s_1$. The detours of this part have weights $s$ with $s_0<s\le s_1$, and $\eta_k(s)\le\max\{\eta_k(s_0),\eta_k(s_1)\}$ because $s\mapsto(s-k/2)^2$ is convex. So no detour is higher than both the start and the end vertex. Contracting the detours gives a path of the inner graph from an input to an output. If some vertex of the inner graph has height at least $2$ in $\Gam(\calT;\calS)$, then the largest height on this path of the inner graph is at least $3$, by induction it is attained at a mark of the inner graph, and this mark is a mark of $\Gam(\calT;\calS)$ and attains the largest height among the vertices of the inner graph. Hence the largest height on the pass is $1$, or it is attained at the start vertex, at the end vertex, or at an inherited mark, and in each case at a mark. In $\Gfull_a^{\oplus}$ the input vertices are marks of height $1$, so the largest height on a path from an input to an output is always attained at a mark.

For the count, let $h\ge2$. There are $2\cdot3^i$ calls of depth $i$, and each has six positions of start and end vertices. By~\eqref{eq:walsh-tail}, the number of marks of height at least $h$ is at most
\[
\sum_{i\ge0}2\cdot3^i\cdot6\cdot2^{a+1}e^{-2(h+i)}=\frac{24\,e^{-2h}}{1-3e^{-2}}\,2^{a}<41\,e^{-2h}\,2^a\le3.1\cdot2^{a-h},
\]
where the last step uses $(2/e^2)^h\le(2/e^2)^2$. For $h=1$ we add the $2^a$ input vertices to the marks of height at least $2$, which gives at most $2^a(1+41e^{-4})<4\cdot2^{a-1}$.
\end{proof}

\subsection{Different paths do different amounts of work in one layer}\label{sec:walsh-schedule}

It remains to cut the graph into layers. A depth-$d$ circuit is a path-sum graph whose vertices are arranged in $d+1$ layers. In the other direction, a path-sum graph becomes a layered circuit as soon as its vertices are assigned to levels. A vertex whose value is needed later must be carried along, and this is the only overhead.

\begin{lemma}[from levels to layers]\label{lem:prelim-layers}
Let $G$ be a path-sum graph over $\frA$ with vertex set $V$, and let $\lambda\colon V\to\{0,1,\ldots,D\}$, with $D\ge1$, be nondecreasing along every edge and such that $\lambda(v)=0$ exactly for the inputs. Put $B_0\coloneqq\mathrm{In}(G)$, and for $1\le t\le D$ let $B_t$ be the set of vertices $v$ with $\lambda(v)\le t$ such that $v$ is an output or $v$ has an edge to a vertex $x$ with $\lambda(x)>t$. A \emph{level-$t$ segment} from $u$ to $v$ is a path $(x_0,x_1,\ldots,x_r)$ with $r\ge1$, $x_0=u$, $x_r=v\in B_t$, and $\lambda(x_0)<t=\lambda(x_1)=\cdots=\lambda(x_r)$. Define $L_t\in\frA^{B_t\times B_{t-1}}$ by
\[
L_t[v,u]\coloneqq\bfone[u=v]+\sum_{\substack{\text{level-$t$ segments}\\\text{$\pi$ from $u$ to $v$}}}w(\pi).
\]
Then $M_G=L_D\cdots L_1$. In particular, if $\frA=\RR$ is commutative, then $M_G$ has a depth-$D$ circuit over $\RR$ whose size is at most $D\abs V$ plus the total number of segments of all levels.
\end{lemma}

\begin{proof}[Proof of Lemma~\ref{lem:prelim-layers}]
The definition of $L_t$ makes sense: if $u=v\in B_t$ and $\lambda(v)<t$, then $v\in B_{t-1}$, and the first vertex of a level-$t$ segment has an edge to a vertex of level $t$ and hence lies in $B_{t-1}$. Note that $B_D=\mathrm{Out}(G)$. For $0\le t\le D$, let $P_t\in\frA^{B_t\times\mathrm{In}(G)}$ be the matrix whose entry at $(v,i)$ is the sum of the weights of all paths from $i$ to $v$. Then $P_0$ is the identity matrix, because inputs have no incoming edges, and $P_D=M_G$. It remains to show $P_t=L_tP_{t-1}$. Let $v\in B_t$. If $\lambda(v)<t$, the row of $v$ in $L_t$ is a unit vector and there is nothing to prove. If $\lambda(v)=t$, consider a path from an input $i$ to $v$. Its levels are nondecreasing, start at $0<t$, and end at $t$. Hence the path has a last vertex $x_0$ of level less than $t$, and it is in a unique way the concatenation of a path from $i$ to $x_0$ and a level-$t$ segment from $x_0$ to $v$; conversely, every such concatenation is a path from $i$ to $v$. Since the weight of a concatenation is the product of the weight of the segment and the weight of the initial path, in this order, summing over all paths gives $P_t[v,i]=\sum_{u}L_t[v,u]P_{t-1}[u,i]$. For the last statement, $\nnz(L_t)$ is at most $\abs{B_t}\le\abs V$ plus the number of level-$t$ segments.
\end{proof}

The levels come from a schedule. Give every vertex a \emph{speed}, let it work for the reciprocal of its speed, and let it start as soon as all its predecessors have finished. The levels are the unit intervals of time. A segment that contains only slow vertices is short, and a segment may be long only if all its vertices are fast. If the fast vertices are rare, the long segments are affordable.

\begin{lemma}[schedules]\label{lem:prelim-schedule}
Let $G$ be a path-sum graph with vertex set $V$ in which every vertex has at most two incoming and at most two outgoing edges, and let $s\colon V\setminus\mathrm{In}(G)\to[1,\infty)$. Suppose that $\sum_x1/s(x)\le T$ along every path, where $x$ ranges over the vertices of the path that are not inputs. Then there is a function $\lambda\colon V\to\{0,1,\ldots,\lfloor T\rfloor+1\}$ as in Lemma~\ref{lem:prelim-layers} with the following two properties.
\begin{enumerate}
 \item If $(x_0,x_1,\ldots,x_r)$ is a segment and $s^*\coloneqq\max_{1\le j\le r}s(x_j)$, then $r\le\lceil s^*\rceil$.
 \item For every vertex $x$, the number of segments $(x_0,x_1,\ldots,x_r)$, of all levels, in which $x$ is the first of the vertices $x_1,\ldots,x_r$ of largest speed is at most $2^{2s(x)+3}$.
\end{enumerate}
\end{lemma}

\begin{proof}[Proof of Lemma~\ref{lem:prelim-schedule}]
For a vertex $x$ that is not an input, let $\sigma(x)$ be the maximum, over all paths from an input to $x$, of $\sum_y1/s(y)$, where $y$ ranges over the vertices of the path other than $x$ and the input. Then $0\le\sigma(x)\le T-1/s(x)<T$, and $\sigma(y)\ge\sigma(x)+1/s(x)$ for every edge from $x$ to $y$. Put $\lambda(x)\coloneqq1+\lfloor\sigma(x)\rfloor$, and $\lambda(x)\coloneqq0$ for inputs. This function is nondecreasing along edges and takes values in $\{0,\ldots,\lfloor T\rfloor+1\}$.

Let $(x_0,\ldots,x_r)$ be a level-$t$ segment. Then $\sigma(x_1)$ and $\sigma(x_r)$ lie in $[t-1,t)$, so
\[
\frac{r-1}{s^*}\le\sum_{j=1}^{r-1}\frac1{s(x_j)}\le\sigma(x_r)-\sigma(x_1)<1,
\]
which gives $r<1+s^*$ and hence $r\le\lceil s^*\rceil$. For the second property, put $m\coloneqq\lceil s(x)\rceil$. A segment in which $x=x_j$ is the first vertex of largest speed is determined by $r\le m$, by $j\le r$, by a path of $j$ edges that ends in $x$, and by a path of $r-j$ edges that starts in $x$. There are at most $2^j$ and $2^{r-j}$ such paths. Hence the number of these segments is at most $\sum_{r=1}^{m}r2^r\le m2^{m+1}\le2^{2m+1}\le2^{2s(x)+3}$.
\end{proof}

We can now carry out the plan of Section~\ref{sec:walsh-square}. A vertex of large height is rare by Lemma~\ref{lem:walsh-heights}(2), so it is allowed to be fast; a path stays among the common vertices only for a short time by Lemma~\ref{lem:walsh-heights}(1).

\begin{proof}[Proof of Proposition~\ref{prop:walsh-main}]
Consider the graph $\Gfull_a$ of Construction~\ref{con:walsh-full}, which computes $\Qm^{\otimes a}$, has weights $\pm1$, and satisfies the degree condition of Lemma~\ref{lem:prelim-schedule}. Give a vertex $v$ that is not an input the speed
\[
s(v)\coloneqq b+\tfrac14\hgt(v).
\]

\emph{Depth.} Fix a path. By Lemma~\ref{lem:walsh-heights}(1) it has at most $C\sqrt{ab}$ vertices of height at most $b$, each of which works for a time of at most $1/b$. For $j\ge0$, it has at most $C\sqrt{a\,2^{j+1}b}$ vertices $v$ with $2^jb<\hgt(v)\le2^{j+1}b$, each of which works for a time of at most $4/(2^jb)$. Hence the total time along the path is at most
\[
C\sqrt{\frac ab}+\sum_{j\ge0}\frac{4C\sqrt{a\,2^{j+1}b}}{2^jb}=C\sqrt{\frac ab}\Bigl(1+4\sqrt2\sum_{j\ge0}2^{-j/2}\Bigr)\le21\,C\sqrt{\frac ab}\eqqcolon T.
\]
By Lemmas~\ref{lem:prelim-schedule} and~\ref{lem:prelim-layers}, $\Qm^{\otimes a}$ has a circuit of depth $D\coloneqq\lfloor T\rfloor+1=O(1+\sqrt{a/b})$.

\emph{Size.} By the same two lemmas, the size of this circuit is at most $D\abs V$ plus the number of segments, and the number of segments is at most $\sum_v2^{2s(v)+3}$. Let $n_h$ be the number of vertices of height at least $h$; by Lemma~\ref{lem:walsh-heights}(2), $n_h\le(a+1)^{C}2^{a-h}$. Then
\[
\sum_v2^{2s(v)+3}=8\cdot4^{b}\sum_v2^{\hgt(v)/2}\le8\cdot4^{b}\sum_{h\ge1}n_h\,2^{h/2}\le8\cdot4^{b}\,(a+1)^{C}\,2^{a}\sum_{h\ge1}2^{-h/2}\le20\,(a+1)^{C}\,2^{a+2b}.
\]
Moreover $\abs V=n_1\le(a+1)^C2^a$ and $D\le T+1\le22\,C\sqrt a$. The coefficients of the circuit are sums of products of the weights $\pm1$ and hence integers.
\end{proof}

In the circuit just constructed, a wire of a layer is a segment of a path, and its length is governed by the fastest vertex on it: at most $b+1$ steps among vertices of height at most $4$, and about $b+h/4$ steps near a vertex of height $h$. This is the sense in which different paths do different amounts of work in the same layer.

\begin{proof}[Proof of the upper bound of Theorem~\ref{thm:main-wh}]
Let $C$ be the constant of Proposition~\ref{prop:walsh-main}; we may assume $C\ge1$. Put $d_0\coloneqq8C$. If $d<d_0$, the trivial circuit with one dense layer and $d-1$ identity layers has size at most $N^2+(d-1)N\le dN^2\le dN^{1+d_0^2/d^2}$. Let $d\ge d_0$, and apply Proposition~\ref{prop:walsh-main} with $a\coloneqq n$ and
\[
b\coloneqq\Bigl\lceil\frac{16C^2n}{d^2}\Bigr\rceil .
\]
The resulting circuit for $\Qm^{\otimes n}$ has depth at most $C(1+\sqrt{n/b})\le C+d/4\le3d/8$. By~\eqref{eq:prelim-HQ} and Lemma~\ref{lem:prelim-ops}(b),(c), the matrix $H_n=\Qm^{\otimes n}\diag(1,-2)^{\otimes n}(\Qm^{\otimes n})^{\tp}$ has an integer circuit of twice this depth and twice this size, and padding with identity layers gives depth exactly $d$ at an additional cost of at most $dN$. Since $n\le bd^2$ and $b\le1+16C^2n/d^2$, the size is at most
\[
2\,n^{C}2^{n+Cb}+dN\le2\,(bd^2)^{C}\,2^{Cb}N+dN\le d^{O(1)}\,2^{O(b)}N\le d^{O(1)}N^{1+O(1/d^2)}.
\]
The circuit has integer coefficients, so by Lemma~\ref{lem:prelim-ops}(f) the bound holds over every ring.
\end{proof}

Since $\Zm^{\otimes n}=\Qm^{\otimes n}\diag(-1,1)^{\otimes n}$, the same argument gives circuits of depth $d$ and size $d^{O(1)}N^{1+O(1/d^2)}$ for $\Zm^{\otimes n}$, and hence for the disjointness matrix. For general matrices in place of $\Qm$, the gates of a batch no longer form a graph of bounded degree: a batch is a dense matrix. The next section deals with this.
% ---- end sec/02-walsh ----
% ---- begin sec/03-register ----
\section{General Kronecker Products}\label{sec:register}

In Appendix~\ref{sec:walsh}, a rising edge of a control bit called a batch of gates of $\Qm$, and a path that took several detours in one layer multiplied the number of wires by two for every gate it passed. For a general Kronecker product, a rising edge has to call an arbitrary matrix of order up to $2^{b}$. Such a matrix sends each basis vector to up to $2^{b}$ others. If a layer contains $k$ calls and they are expanded one after the other, the number of wires may grow by a factor of $2^{bk}$, and the count of Section~\ref{sec:walsh-schedule} collapses. This section replaces the product $bk$ in the exponent by the sum $b+k$.

\begin{proposition}\label{prop:register-main}
There is an absolute constant $C$ with the following property. Let $b,k\ge1$ be integers and let $B_1,\ldots,B_k$ be square matrices over $\RR$ of orders at most $2^{b}$, and let $P$ be the product of their orders. Then $B_1\otimes\cdots\otimes B_k$ has a linear circuit over $\RR$ of depth at most $C\sqrt{\min\{k,b\}}$ and size at most $P\,2^{C(b+k)}$.
\end{proposition}

Applying one factor per layer gives depth $k$, and one dense layer has size $P^2$; the proposition gives depth $\sqrt k$ at the price of the factor $2^{O(b+k)}$. The idea is that all $k$ dense matrices are applied in one and the same register of $b$ bits, the \emph{work register}. A coordinate is swapped into the register, its matrix is applied there, and the coordinate is swapped back. A swap is a sequence of additions modulo two, that is, of masks, and for masks we have the graph $\Gfull_a^{\oplus}$ of Construction~\ref{con:walsh-full}, whose paths are short where its vertices are common. Cutting each of these computations at its highest mark, and starting the next computation \emph{inside the cut}, makes the savings of the different coordinates multiply, while the dense matrices only ever cost the one factor $2^{b}$ of the work register.

We prepare the setting. A factor of order one is a scalar and can be multiplied into another factor, so we assume that all orders are at least $2$, unless $P=1$, where there is nothing to prove. Let $a_i\ge1$ be the least integer with $2^{a_i}$ at least the order of $B_i$; then $a_i\le b$. We replace $B_i$ by $B_i\oplus0$ of order $m_i\coloneqq2^{a_i}$, which is less than twice the old order, and index its rows and columns by the label set $\calX_i\coloneqq\{0,1\}^{\calA_i}$ of a set $\calA_i$ of $a_i$ bits. A circuit for the padded product restricts to a circuit for the original one by deleting rows of the last layer and columns of the first. Let $\calW\coloneqq\{0,1\}^{\calB}$ be the label set of the work register, a set $\calB$ of $b$ further bits, and for every $i$ fix a set $\calB_i\subseteq\calB$ of $a_i$ bits and a bijection between $\calB_i$ and $\calA_i$, through which we add labels of $\calX_i$ to labels of $\calW$. We write $K\coloneqq b+k$.

\subsection{Cutting one computation}\label{sec:register-cut}

Fix $i$, and let $\widetilde B_i$ be the matrix $B_i$ acting on the bits $\calB_i$ of the work register. Swapping the contents of $\calA_i$ and $\calB_i$, applying $\widetilde B_i$, and swapping back computes $I_{\calW}\otimes B_i$ on $\calW\times\calX_i$. A swap of $x\in\calX_i$ with the part $y$ of the work label is the composition of three additions,
\begin{equation}\label{eq:register-swap}
(x,y)\longmapsto(x,y\oplus x)\longmapsto(y,y\oplus x)\longmapsto(y,x).
\end{equation}
Only the middle one changes the label of $\calX_i$, and it changes it by a mask: the current content of $\calB_i$. This is the only way in which the coordinate $\calX_i$ is ever touched.

\begin{definition}[the graph of one coordinate]\label{def:register-graph}
The path-sum graph $\Gfull^{(i)}$ over $\RR$ has vertices $(\pi,x,y)$ with $x\in\calX_i$, $y\in\calW$ and $\pi$ from a set of positions; its inputs and outputs are the vertices at the first and at the last position. It is the series of the following seven parts, where an \emph{addition into the work register} has an edge of weight $1$ from $(\pi,x,y)$ to $(\pi',x,y\oplus x)$, for all $x,y$, and where $\oplus x$ changes the bits of $\calB_i$.
\begin{enumerate}
 \item An addition into the work register.
 \item A copy of $\Gfull^{\oplus}_{a_i}$ on the bits $\calA_i$, with the bits of the work register as spectators; in the part with spectator label $y$, the edges carry the weights of the mask $y_{\calB_i}$.
 \item An addition into the work register.
 \item An edge of weight $\widetilde B_i[y',y]$ from $(\pi,x,y)$ to $(\pi',x,y')$, for all $x,y,y'$.
 \item[5--7.] The parts 1--3 once more, with a second copy of $\Gfull^{\oplus}_{a_i}$.
\end{enumerate}
The \emph{projection} of a vertex $(\pi,x,y)$ of one of the two copies is the vertex $(\pi,x)$ of $\Gfull^{\oplus}_{a_i}$. The height of such a vertex is the height of its projection, and it is a \emph{mark} if its projection is a mark. The vertices outside the two copies have no height.
\end{definition}

By~\eqref{eq:register-swap} and Construction~\ref{con:walsh-full}, parts 1--3 compute the swap, and $\Gfull^{(i)}$ computes $I_{\calW}\otimes B_i$. The middle part~4 may change the work label arbitrarily, and the graph $\Gfull^{(i)}$ has vertices of large degree. But the projection does not see this. The part of a path that lies in one of the two copies projects to a path of $\Gfull^{\oplus}_{a_i}$ from an input to an output, a graph with at most two edges into and out of every vertex, and the same graph for all work labels. All counting below is done in the projection; all path sums are computed in $\Gfull^{(i)}$.

Every path of $\Gfull^{(i)}$ from an input to an output passes through marks, for instance through the input vertices of the two copies, and by Lemma~\ref{lem:walsh-heights}(3), applied to each copy, the largest height on the path is attained at a mark. We cut the path at the \emph{first mark of largest height}. For $h\ge1$, let $\calC_{i,h}$ be the set of pairs $(\pi,x)$ that are projections of marks of height exactly $h$, in either copy, and let $\calC_i\coloneqq\bigsqcup_{h\ge1}\calC_{i,h}$; by the definition~\eqref{eq:walsh-eta} of the heights, $\calC_{i,h}=\varnothing$ for $h>b$. Define two matrices
\[
V_i\in\RR^{(\calW\times\calC_i)\times(\calW\times\calX_i)},\qquad U_i\in\RR^{(\calW\times\calX_i)\times(\calW\times\calC_i)}
\]
as follows. For a mark $(\pi,x,y)$ of height $h$, the entry of $V_i$ in row $(y,(\pi,x))$ and column $(y_0,x_0)$ is the sum of the weights of all paths from the input with label $(x_0,y_0)$ to $(\pi,x,y)$ on which all heights are at most $h$ and all marks before the last vertex have height less than $h$. The entry of $U_i$ in row $(y_1,x_1)$ and column $(y,(\pi,x))$ is the sum of the weights of all paths from $(\pi,x,y)$ to the output with label $(x_1,y_1)$ on which all heights are at most $h$.

\begin{lemma}[one cut]\label{lem:register-cut}
The matrices $U_i$ and $V_i$ have the following properties, with an absolute constant $C_1$.
\begin{enumerate}
 \item $U_iV_i=I_{\calW}\otimes B_i$.
 \item $\abs{\calC_{i,h}}\le8\,m_i\,2^{-h}$ for every $h\ge1$.
 \item For every $x_0\in\calX_i$ and $h\ge1$ there is a set $\calC_{i,h}^{\to}(x_0)\subseteq\calC_{i,h}$ of size at most $2^{C_1\sqrt{bh}}$ such that the entry of $V_i$ in row $(y,\mu)$ and column $(y_0,x_0)$ vanishes for all $y,y_0$ and $\mu\in\calC_{i,h}$ unless $\mu\in\calC_{i,h}^{\to}(x_0)$. For every $x_1\in\calX_i$ there is a set $\calC_{i,h}^{\leftarrow}(x_1)\subseteq\calC_{i,h}$ of the same size such that the entry of $U_i$ in row $(y_1,x_1)$ and column $(y,\mu)$ vanishes for all $y,y_1$ and $\mu\in\calC_{i,h}$ unless $\mu\in\calC_{i,h}^{\leftarrow}(x_1)$.
\end{enumerate}
\end{lemma}

\begin{proof}[Proof of Lemma~\ref{lem:register-cut}]
\emph{Item 1.} Let $\rho$ be a path of $\Gfull^{(i)}$ from an input to an output, let $h$ be the largest height on it, and let $v$ be its first mark of height $h$. Then $\rho$ is the concatenation of a path that is counted in the row of $v$ of $V_i$ and a path that is counted in the column of $v$ of $U_i$. Conversely, let a path to a mark $v$ of height $h$ that is counted in $V_i$ be followed by a path from $v$ that is counted in $U_i$. On the resulting path all heights are at most $h$, so $h$ is the largest height, and $v$ is the first mark of height $h$. Hence every path from an input to an output is counted exactly once in the product, and $U_iV_i$ is the matrix computed by $\Gfull^{(i)}$.

\emph{Item 2.} By Lemma~\ref{lem:walsh-heights}(3), each of the two copies has at most $4\cdot2^{a_i-h}$ marks of height at least $h$.

\emph{Item 3.} Consider a path that is counted in $V_i$, to a mark of height $h$. Its projection is a path in the series of the two copies of $\Gfull^{\oplus}_{a_i}$ that starts at the input vertex with label $x_0$, ends at the projection of the mark, and has all heights at most $h$; the edges of parts 1, 3 and 4 do not change the projection and are omitted. By Lemma~\ref{lem:walsh-heights}(1), such a path has at most $\ell\coloneqq2C\sqrt{a_ih}$ vertices. Since every vertex of $\Gfull^{\oplus}_{a_i}$ has at most two outgoing edges, at most $2^{\ell}$ vertices can be reached from a given input vertex by paths with at most $\ell$ vertices. Let $\calC_{i,h}^{\to}(x_0)$ be the set of marks of height $h$ among them, and recall $a_i\le b$. The statement for $U_i$ is proved in the same way, going backward from the output vertex with label $x_1$ along incoming edges.
\end{proof}

The lemma describes a trade. A path that reaches height $h$ passes, at its cut, through a set that is smaller than $\calX_i$ by a factor of $2^{h}/8$: such a path \emph{saves} $h$ bits of width, up to a constant. It pays with a moderate amount of branching, $2^{O(\sqrt{bh})}$, and this bound holds uniformly over all work labels, whatever the dense matrix in the middle does.

\subsection{Starting the next computation inside the cut}\label{sec:register-nest}

If the $k$ computations were carried out one after the other, each one swapping in, multiplying, and swapping out, the width would return to its original value after each of them, and nothing would be gained. Instead we insert the second computation after $V_1$, the third after $V_2$, and so on. Regard $U_i$ and $V_i$ as operators that act as the identity on all coordinates other than the work register and the $i$-th one. Then
\begin{equation}\label{eq:register-nest}
I_{\calW}\otimes B_1\otimes\cdots\otimes B_k=U_1U_2\cdots U_k\,V_k\cdots V_2V_1.
\end{equation}
Indeed, read the right-hand side from the inside. By Lemma~\ref{lem:register-cut}(1), $U_kV_k=I_{\calW}\otimes B_k$ acts on the $k$-th coordinate only, so it commutes with $U_{k-1}$, and $U_{k-1}(U_kV_k)V_{k-1}=(U_kV_k)(U_{k-1}V_{k-1})$; continue in this way. It matters here that the cut of the $k$-th coordinate is summed over all of $\calW\times\calC_k$ before the outer operators are applied: a single cut vertex contributes a term that changes the work register, and only the sum restores it.

After $V_1,\ldots,V_j$ have been applied, the $j$ first coordinates sit in their cuts. For a sequence $\bfh=(h_1,\ldots,h_j)$ of positive integers, the \emph{block}
\[
\calD(\bfh)\coloneqq\calW\times\calC_{1,h_1}\times\cdots\times\calC_{j,h_j}\times\calX_{j+1}\times\cdots\times\calX_k
\]
collects the states in which the cut of the $i$-th coordinate has height $h_i$, for $i\le j$. Write $S(\bfh)\coloneqq h_1+\cdots+h_j$ for the number of bits that the sequence has saved. By Lemma~\ref{lem:register-cut}(2) and $m_i\le2^{a_i}$, $\prod_im_i<2^kP$,
\begin{equation}\label{eq:register-width}
\abs{\calD(\bfh)}\le2^{b}\cdot8^{k}\cdot2^{k}P\cdot2^{-S(\bfh)}.
\end{equation}
The savings of the coordinates multiply, and the work register, which is the same for all of them, is counted once.

\subsection{What the saved width buys}\label{sec:register-layers}

We now cut the product $V_k\cdots V_1$ into layers; the product $U_1\cdots U_k$ is treated in the same way at the end. For sequences $\bfh=(h_1,\ldots,h_j)$ and $\bfh'=(h_1,\ldots,h_l)$ with $j<l$, where $\bfh'$ extends $\bfh$, let $V[\bfh\to\bfh']$ be the block of $V_l\cdots V_{j+1}$ that maps $\calD(\bfh)$ to $\calD(\bfh')$. By Lemma~\ref{lem:register-cut}(3), a basis vector of $\calD(\bfh)$ with labels $x_{j+1},\ldots,x_l$ on the coordinates $j+1,\ldots,l$ is mapped into the span of the basis vectors whose $i$-th cut lies in $\calC^{\to}_{i,h_i}(x_i)$ for $j<i\le l$; the work label is arbitrary, and nothing else changes. Hence
\begin{equation}\label{eq:register-fanout}
\nnz\bigl(V[\bfh\to\bfh']\bigr)\le\abs{\calD(\bfh)}\cdot2^{\,b+C_1\sum_{j<i\le l}\sqrt{bh_i}}.
\end{equation}
For the work register only the final $b$ bits are written down. All its intermediate values are summed into the coefficient of the wire, and this is why $2^b$ enters once and not once per call.

\paragraph{The stopping rule.}
Fix $\alpha\coloneqq1/(2+2C_1)$. A layer that starts at a sequence $\bfh$ of length $j<k$ extends it until the branching reaches what the width saved so far can pay: it ends at the first $l>j$ with
\begin{equation}\label{eq:register-stop}
\sum_{j<i\le l}\sqrt{bh_i}\ \ge\ K+\alpha S(\bfh),
\end{equation}
and at $l=k$ if there is no such $l$. An extension $\bfh'$ of $\bfh$ of this length $l$ is called a \emph{stage} from $\bfh$. Whether $\bfh'$ is a stage from $\bfh$ depends only on $\bfh'$. Consequently every sequence $(h_1,\ldots,h_k)$ is divided into consecutive stages in exactly one way, starting from the empty sequence. Let $\calH_t$ be the set of sequences that are reached from the empty sequence by exactly $t$ stages, and let $\calH^*$ be the set of all sequences of length $k$ with entries in $[b]$.

The circuit for $V_k\cdots V_1$ has the following layers $t=1,2,\ldots,r$. The index set after layer $t$ is the disjoint union of the blocks $\calD(\bfh')$ over all $\bfh'\in\calH_t$ and over all $\bfh'\in\calH^*$ that are reached by fewer than $t$ stages. Layer $t$ applies $V[\bfh\to\bfh']$ for every $\bfh\in\calH_{t-1}$ of length less than $k$ and every stage $\bfh'$ from $\bfh$, and it is the identity on the blocks of the sequences that are already complete. Since the stages of a sequence are unique, the product of the layers is the sum, over all $\bfh'\in\calH^*$, of the blocks of $V_k\cdots V_1$ from $\calD(\varnothing)$ to $\calD(\bfh')$, which is $V_k\cdots V_1$. The number $r$ of layers is the largest number of stages of a sequence in $\calH^*$.

\begin{lemma}[size]\label{lem:register-size}
The layers just described have at most $P\,2^{O(K)}$ nonzero entries in total.
\end{lemma}

\begin{proof}[Proof of Lemma~\ref{lem:register-size}]
Let $\bfh$ have length $j$ and let $\bfh'=(h_1,\ldots,h_l)$ be a stage from $\bfh$. The sum in~\eqref{eq:register-stop} is less than $K+\alpha S(\bfh)$ before its last term is added, and the last term is at most $b$, because $h_l\le b$. Since $h_i\le\sqrt{bh_i}$,
\[
\sum_{j<i\le l}h_i\le\sum_{j<i\le l}\sqrt{bh_i}<K+\alpha S(\bfh)+b\le2K+\alpha S(\bfh).
\]
The number of sequences of positive integers with sum at most $s$ is at most $2^{s}$. Hence there are at most $2^{2K+\alpha S(\bfh)}$ stages from $\bfh$, and by~\eqref{eq:register-fanout} and~\eqref{eq:register-width} the blocks $V[\bfh\to\bfh']$ of all of them have together at most
\[
2^{b}\,16^{k}\,P\,2^{-S(\bfh)}\cdot2^{2K+\alpha S(\bfh)}\cdot2^{\,b+C_1(2K+\alpha S(\bfh))}\le P\,2^{(8+2C_1)K}\,2^{-S(\bfh)/2}
\]
nonzero entries, by the choice of $\alpha$. Every sequence $\bfh$ is the starting point of stages in at most one layer. Summing over all sequences of all lengths $j\le k$, and using $\sum_{h\ge1}2^{-h/2}<3$,
\[
\sum_{j=0}^{k}\sum_{h_1,\ldots,h_j\ge1}2^{-(h_1+\cdots+h_j)/2}\le\sum_{j=0}^{k}3^{j}<3^{k+1}.
\]
The identity parts of a layer have at most $\sum_{\bfh\in\calH^*}\abs{\calD(\bfh)}\le2^{b}16^{k}P$ nonzero entries, by~\eqref{eq:register-width} and $\sum_{h\ge1}2^{-h}=1$, and there are $r\le k$ layers.
\end{proof}

\begin{lemma}[depth]\label{lem:register-depth}
Every sequence in $\calH^*$ has at most $1+\frac{3}{\alpha}\sqrt{2\min\{k,b\}}$ stages.
\end{lemma}

\begin{proof}[Proof of Lemma~\ref{lem:register-depth}]
Let $(h_1,\ldots,h_k)\in\calH^*$ and $S_i\coloneqq h_1+\cdots+h_i$. Consider a stage from the prefix of length $j$ to the prefix of length $l$ for which~\eqref{eq:register-stop} holds; all stages except possibly the last are of this kind. As in the previous proof, $S_l\le S_j+2K+\alpha S_j$, so $K+S_{i-1}\le3(K+S_j)$ for $j<i\le l$, and therefore
\[
\sum_{j<i\le l}\frac{\sqrt{bh_i}}{K+S_{i-1}}\ge\frac{K+\alpha S_j}{3(K+S_j)}\ge\frac\alpha3 .
\]
On the other hand, by the Cauchy--Schwarz inequality,
\[
\sum_{i=1}^{k}\frac{\sqrt{bh_i}}{K+S_{i-1}}\le\Bigl(kb\sum_{i=1}^{k}\frac{h_i}{(K+S_{i-1})^2}\Bigr)^{1/2}\le\sqrt{\frac{2kb}{K}} .
\]
For the last step, $h_i\le b\le K$ gives $K+S_i\le2(K+S_{i-1})$, so
\[
\frac{h_i}{(K+S_{i-1})^2}\le\frac{2h_i}{(K+S_{i-1})(K+S_i)}=2\Bigl(\frac1{K+S_{i-1}}-\frac1{K+S_i}\Bigr),
\]
and the sum telescopes to at most $2/K$. Finally $kb/K=kb/(b+k)\le\min\{k,b\}$.
\end{proof}

The two lemmas express the trade of Section~\ref{sec:walsh-square} once more, now with the saved width $S$ in the role of the rarity of a vertex. While nothing has been saved, a layer contains about $K/\sqrt b$ coordinates. Every bit that a cut saves lets the following layers branch more, so the layers become longer as the savings accumulate, and the Cauchy--Schwarz inequality shows that $O(\sqrt{kb/(b+k)})$ layers suffice whatever the heights are.

\begin{proof}[Proof of Proposition~\ref{prop:register-main}]
By Lemmas~\ref{lem:register-size} and~\ref{lem:register-depth}, the product $V_k\cdots V_1$ has a circuit of depth $r=O(\sqrt{\min\{k,b\}})$ and size $P\,2^{O(K)}$, from $\calD(\varnothing)=\calW\times\calX_1\times\cdots\times\calX_k$ to $\bigsqcup_{\bfh\in\calH^*}\calD(\bfh)$; if a sequence has fewer stages than $r$, its block waits in identity layers, which are counted in Lemma~\ref{lem:register-size}. The transposed matrices $U_i^{\tp}$ map $\calW\times\calX_i$ to $\calW\times\calC_i$ and satisfy the same bound as $V_i$ in Lemma~\ref{lem:register-cut}(3). Hence the same construction gives a circuit of the same depth and size for $U_k^{\tp}\cdots U_1^{\tp}$, and transposing it gives one for $U_1\cdots U_k$. By~\eqref{eq:register-nest}, the series of the two circuits computes $I_{\calW}\otimes B_1\otimes\cdots\otimes B_k$, with the padded factors. Restricting the inputs and the outputs to one fixed label of the work register, and to the original index sets of the factors, gives the circuit of the proposition.
\end{proof}

\paragraph{What the proposition gives at fixed depth, and what it leaves.}
Let $A_1,\ldots,A_n$ be square matrices of orders $q_1,\ldots,q_n\le q$ with $N=\prod_iq_i$, and let $d$ be large. Take $k\coloneqq\min\{n,\lfloor cd^2\rfloor\}$ for a small constant $c>0$, and distribute the factors into $k$ groups, always adding the next factor to the group whose orders have the smallest product so far. Then every group has order at most $qN^{1/k}$, so the proposition applies to the $k$ group matrices with $b=\lceil\log q+(\log N)/k\rceil$ and gives
\[
\Sd{d}(A_1\otimes\cdots\otimes A_n)\le N\,2^{O(b+k)}\le2^{O(d^2)}\,q^{O(1)}\,N^{1+O(1/d^2)}.
\]
The exponent of $N$ is already the right one. What is not yet right is the factor $2^{O(k)}=2^{O(d^2)}$, which comes from the fact that the proposition pays for all $k$ factors in every state. The next subsection reduces it to a polynomial in $d$.
% ---- end sec/03-register ----
% ---- begin sec/04-prefactor ----
\subsection{A Polynomial Prefactor}\label{sec:prefactor}

We now prove the upper bound~\eqref{eq:main-upper} of Theorem~\ref{thm:main-general}. Appendix~\ref{sec:walsh} and the preceding subsections supply two abilities. Appendix~\ref{sec:walsh} can find, among many control bits, the stretch of work that a path has to do in one layer, and it makes the long stretches rare. The preceding subsections can compute the Kronecker product of the matrices in one stretch quickly, at a cost that is exponential in the number of matrices of the stretch. Joined together, they pay only for the number of calls inside one stretch, which is about $b$, and not for the total number $k$ of factors. Two obstacles remain: the three passes of Section~\ref{sec:walsh-whitehead} leave some factors inverted, and they need invertible matrices to begin with. We remove them in this order.

\paragraph{Invertible factors and borrowed bits.}

In this subsection, $\RR$ may be any commutative ring with unit; it will later be a ring of truncated polynomials.

\begin{proposition}\label{prop:prefactor-invertible}
There is an absolute constant $C$ with the following property. Let $p,b\ge1$ be integers, and let $B_1,\ldots,B_p$ be invertible matrices over $\RR$ of orders at most $2^{b}$, with product of orders $P$. Then the matrix
\[
I_{2^{2p}}\otimes B_1\otimes\cdots\otimes B_p
\]
has a linear circuit over $\RR$ of depth at most $C\sqrt p$ and size at most $P\,2^{2p}\,p^{C}\,2^{Cb}$.
\end{proposition}

The factor $P\,2^{2p}$ is the order of the matrix, so the cost per coordinate of the data is $p^{O(1)}2^{O(b)}$: polynomial in the number of factors. The identity factor stands for $2p$ bits that the circuit borrows. In the application they will be part of the data on which other factors act, so they cost nothing.

\paragraph{Three passes with calls.}
Let $\ctl=\{\kappa_1,\ldots,\kappa_p\}$ be a set of $p$ control bits and $\calS'$ a set of $p-1$ further bits; one more bit is a spectator throughout. Let $\widehat B_j$ denote $B_j$ acting on the $j$-th coordinate of the data and as the identity on the others; these $p$ operators commute. We use the three passes of Construction~\ref{con:walsh-graph} with control bits $\ctl$ and inner graph $\Gam(\ctl;\calS')$, with one change: the detour of a rising edge of $\kappa_j$ is a single \emph{call vertex}, and passing through it multiplies the data by $\widehat B_j$ in the first and in the third pass, and by $\widehat B_j^{-1}$ in the second pass.

Formally, this is a path-sum graph $\Gfull^{\mathrm{call}}$ over the ring $\frA$ of $P\times P$ matrices over $\RR$, in the sense of Definition~\ref{def:path-sum}. Its vertices are pairs of a position and a label $x\in\{0,1\}^{\ctl\sqcup\calS'}$. The edges of the inner graphs, of the start and end vertices and of the flips carry their weights $\pm1$ times the identity matrix; a rising edge of $\kappa_j$ of weight $w$ is replaced by an edge of weight $wI$ into a call vertex and an edge of weight $\widehat B_j^{\pm1}$ out of it. The proof of Lemma~\ref{lem:walsh-pass} applies word for word, since it used only that the inserted operators commute, and so does~\eqref{eq:walsh-threepass}. Hence $\Gfull^{\mathrm{call}}$ computes
\begin{equation}\label{eq:prefactor-delta}
\Delta(B_1,\ldots,B_p)\coloneqq\prod_{j=1}^{p}\begin{pmatrix}\widehat B_j&0\\0&\widehat B_j^{-1}\end{pmatrix}_{\!\kappa_j}.
\end{equation}
This operator preserves the control label $c\in\{0,1\}^{\ctl}$, and on the data with control label $c$ it applies $B_j$ to the coordinates with $c_j=0$ and $B_j^{-1}$ to the coordinates with $c_j=1$.

Heights are defined as in Definition~\ref{def:walsh-heights}: a start vertex, an end vertex, or a call vertex with label $x$ has height $\eta_p(\wt(x_{\ctl}))$, where a call vertex carries the label after the rise, and a vertex of an inner graph has its height there lowered by one, but not below $1$. The proof of Lemma~\ref{lem:walsh-heights} gives, with an absolute constant $C_0$: every path of $\Gfull^{\mathrm{call}}$ has at most $C_0\sqrt{ph}$ vertices of height at most $h$, among them at most one call vertex for each weight of the control label in each pass; and the number of vertices of height at least $h$ is at most $(p+1)^{C_0}2^{2p-h}$.

\begin{lemma}\label{lem:prefactor-delta}
In the situation of Proposition~\ref{prop:prefactor-invertible}, the operator $\Delta(B_1,\ldots,B_p)$ on $\{0,1\}^{\ctl\sqcup\calS'}$ times the data has a circuit of depth $O(\sqrt p)$ and size $P\,2^{2p}\,p^{O(1)}\,2^{O(b)}$.
\end{lemma}

\begin{proof}[Proof of Lemma~\ref{lem:prefactor-delta}]
Let $C_3$ be the constant of Proposition~\ref{prop:register-main} and put $\delta\coloneqq1/(4+2C_3)$. Give every vertex $v$ of $\Gfull^{\mathrm{call}}$ that is not an input the speed $s(v)\coloneqq b+\delta\hgt(v)$. As in the proof of Proposition~\ref{prop:walsh-main}, the total time along a path is at most
\[
C_0\sqrt{\frac pb}+\sum_{j\ge0}\frac{C_0\sqrt{p\,2^{j+1}b}}{\delta\,2^{j}b}=O\Bigl(\sqrt{\frac pb}\Bigr).
\]
By Lemmas~\ref{lem:prelim-schedule} and~\ref{lem:prelim-layers}, we obtain a factorization $\Delta=L_D\cdots L_1$ with $D=O(1+\sqrt{p/b})$, in which $L_t$ is a matrix over $\frA$: its rows and columns are indexed by vertices of the graph, and the entry in row $v$ and column $u$ is the sum of the weights of the level-$t$ segments from $u$ to $v$, plus the identity matrix if $u=v$.

The weight of a segment $\pi$ is a product of signs and of the matrices $\widehat B_j^{\pm1}$ of its call vertices. Collect, for every coordinate $j$ that is called on $\pi$, the calls of this coordinate into one matrix of order at most $2^{b}$; calls of different coordinates commute. So the weight is, up to a sign, the Kronecker product of at most $\min\{p,r\}$ matrices of orders at most $2^{b}$, where $r$ is the number of vertices of the segment, and the identity on the remaining coordinates. By Lemma~\ref{lem:prelim-schedule}(1), $r\le\lceil s^*\rceil\le b+\delta h^*+1$, where $s^*$ and $h^*$ are the largest speed and the largest height on the segment. By Proposition~\ref{prop:register-main}, applied to the matrices of the called coordinates and tensored with the identity on the others, the weight of the segment has a circuit of depth at most $D'\coloneqq\lceil C_3\sqrt{\min\{p,b\}}\rceil$ and size at most $P\,2^{C_3(b+r)}$. We pad it to depth exactly $D'$, at a cost of at most $D'P$, and bound its size by
\begin{equation}\label{eq:prefactor-segment}
P\,2^{C_3(2b+\delta h^*+1)}+D'P\le P\,2^{C_3(2b+\delta h^*+2)}.
\end{equation} By Lemma~\ref{lem:prelim-ops}(h), the layer $L_t$, as a matrix over $\RR$, has a circuit of depth $D'$ whose size is at most the sum of the sizes of the circuits of its segments plus $D'P$ for each of its at most $\abs V$ identity entries, where $V$ is the vertex set. Altogether $\Delta$ has a circuit of depth
\[
D\cdot D'=O\Bigl(\bigl(1+\sqrt{p/b}\bigr)\sqrt{\min\{p,b\}}\Bigr)=O(\sqrt p).
\]
For the size, we sum~\eqref{eq:prefactor-segment} over all segments, grouped by the first vertex $x$ of largest speed. By Lemma~\ref{lem:prelim-schedule}(2), there are at most $2^{2s(x)+3}$ segments for each $x$. With $n_h\le(p+1)^{C_0}2^{2p-h}$ vertices of height at least $h$, the total is at most
\[
\sum_x2^{2b+2\delta\hgt(x)+3}\cdot P\,2^{C_3(2b+\delta\hgt(x)+2)}=P\,2^{O(b)}\sum_x2^{\hgt(x)/2}\le P\,2^{O(b)}\sum_{h\ge1}n_h2^{h/2}=P\,2^{2p}\,p^{O(1)}\,2^{O(b)},
\]
by the choice of $\delta$. The identity entries contribute at most $D\,D'\abs V\,P\le P\,2^{2p}p^{O(1)}$.
\end{proof}

\paragraph{At most half of the factors need a correction.}
It remains to turn the inverses in~\eqref{eq:prefactor-delta} into the matrices themselves. On the data with control label $c$, the operator $\Delta(B_1,\ldots,B_p)$ is wrong at the coordinates with $c_j=1$, and $\Delta(B_1^{-1},\ldots,B_p^{-1})$ is wrong at the coordinates with $c_j=0$. One of the two is wrong at no more than half of the coordinates.

\begin{proof}[Proof of Proposition~\ref{prop:prefactor-invertible}]
Let $\Pi_{\le}$ be the projection onto the control labels $c$ with $\wt(c)\le p/2$, and $\Pi_{>}\coloneqq I-\Pi_{\le}$. Both operators $\Delta$ preserve the control label, so
\[
\Delta'\coloneqq\Pi_{\le}\,\Delta(B_1,\ldots,B_p)\,\Pi_{\le}+\Pi_{>}\,\Delta(B_1^{-1},\ldots,B_p^{-1})\,\Pi_{>}
\]
applies, on the data with control label $c$, the matrix $B_j^{-1}$ to the coordinates in a set $J(c)$ of size at most $p/2$, and $B_j$ to the others: $J(c)=\{j:c_j=1\}$ if $\wt(c)\le p/2$, and $J(c)=\{j:c_j=0\}$ otherwise. The projections only delete inputs and outputs of the two circuits of Lemma~\ref{lem:prefactor-delta}; inside, both circuits pass through arbitrary control labels. By Lemma~\ref{lem:prelim-ops}(h), $\Delta'$ has a circuit of depth $O(\sqrt p)$ and size $P\,2^{2p}p^{O(1)}2^{O(b)}$.

To correct, it suffices to apply, for every control label $c$ separately, the matrix $B_j^2$ to the coordinates $j\in J(c)$. For a fixed $c$ this is the problem of the proposition with $p'\coloneqq\abs{J(c)}\le p/2$ invertible matrices of orders at most $2^{b}$, and the $p$ bits that are not control bits are enough to lend the $2p'$ bits that it needs. All other bits and all other coordinates are spectators, and the corrections for different $c$ act on different parts of the data, so their sizes add; padding them to a common depth costs at most this depth for every coordinate of the data. Let $F(p)$ be the least number such that the matrix of the proposition has a circuit of size $F(p)\,P\,2^{2p}$ for all admissible data with $p$ factors, and let $T(p)$ be the corresponding depth, where we pad all circuits for the same $p$ to a common depth. We have shown
\[
F(p)\le p^{O(1)}2^{O(b)}+\max_{p'\le p/2}\bigl(F(p')+T(p')\bigr),\qquad T(p)\le O(\sqrt p)+\max_{p'\le p/2}T(p'),
\]
with $F(0)=T(0)=0$. Hence $F(p)=p^{O(1)}2^{O(b)}\log(2p)$ and $T(p)=O\bigl(\sqrt p+\sqrt{p/2}+\sqrt{p/4}+\cdots\bigr)=O(\sqrt p)$.
\end{proof}

\paragraph{Borrowing the other half and removing invertibility.}

Two things are still missing: the borrowed bits must come from somewhere, and the factors of Theorem~\ref{thm:main-general} need not be invertible. For the first, we treat one half of the factors at a time and borrow from the other half, as in Construction~\ref{con:walsh-full}. For the second, we replace a matrix $D$ by $I+zD$, which is invertible over the truncated polynomials, and read off the answer from the top coefficient.

\begin{proof}[Proof of the upper bound~\eqref{eq:main-upper} of Theorem~\ref{thm:main-general}]
Let $C_2\ge1$ be a constant to be fixed at the end, and put
\[
u\coloneqq\max\Bigl\{4,\ \lceil\log q\rceil,\ \Bigl\lceil C_2\frac{\log N}{d^2}\Bigr\rceil\Bigr\}.
\]

\emph{Grouping.} Go through the factors $A_1,\ldots,A_n$ in order and close a group as soon as the product of the orders in it is at least $2^{u}$; if the last group does not reach $2^u$, merge it with the previous one. Since every order is at most $q\le2^{u}$, every group has order at least $2^{u}$ and less than $2^{3u}$. If there is only one group, then $N<2^{3u}$, and the circuit with one dense layer and $d-1$ identity layers has size at most $N^2+dN\le(d+1)\,N\,2^{3u}$. Otherwise let $D_1,\ldots,D_r$ be the Kronecker products of the factors of the groups; then $2\le r\le(\log N)/u$.

\emph{Invertible substitutes.} Let $\RR_z\coloneqq\RR[z]/(z^{r+1})$ and $B_i\coloneqq I+zD_i$. Over $\RR_z$ the matrix $B_i$ is invertible, with inverse $\sum_{j=0}^{r}(-z)^jD_i^j$, and
\begin{equation}\label{eq:prefactor-top}
\bigotimes_{i=1}^{r}D_i=\text{the coefficient of }z^{r}\text{ in }\bigotimes_{i=1}^{r}(I+zD_i).
\end{equation}

\emph{Two halves.} Split the groups into the first $\lceil r/2\rceil$ and the remaining $\lfloor r/2\rfloor$, and compute $\bigotimes_iB_i$ as the product of two matrices, each of which is the Kronecker product of the $B_i$ of one half and the identity on the other half. Consider a half with $p$ groups. The other half has at least $\max\{1,p-1\}$ groups, so its order $M$ satisfies $\log M\ge u\max\{1,p-1\}\ge4\max\{1,p-1\}\ge2p$. Embed its index set into a set of size $M'$, the least multiple of $2^{2p}$ that is at least $M$; then $M'\le2M$, and the larger set is the product of $\{0,1\}^{2p}$ and a set of size $M'/2^{2p}$. Apply Proposition~\ref{prop:prefactor-invertible} over $\RR_z$ to the $p$ matrices of the half, with $b\coloneqq3u$, borrowing these $2p$ bits, and with the remaining factor of size $M'/2^{2p}$ as a spectator. The result acts as the identity on the padded index set of the other half, so deleting the padding from the first and the last layer gives a circuit for the Kronecker product of the $B_i$ of this half with the identity $I_M$. Its depth is $O(\sqrt p)$ and its size is at most $2N\,p^{O(1)}2^{O(u)}$. This also explains why the factor $2^{2p}$ of Proposition~\ref{prop:prefactor-invertible} costs nothing: it is part of the data. Together, $\bigotimes_iB_i$ has a circuit over $\RR_z$ of depth $O(\sqrt r)$ and size $N\,r^{O(1)}2^{O(u)}$.

\emph{Back to $\RR$.} Write every signal of this circuit in the basis $1,z,\ldots,z^{r}$ of $\RR_z$ over $\RR$. A wire multiplies by a fixed element of $\RR_z$ and becomes at most $(r+1)^2$ wires over $\RR$. Feed the input into the coordinates of $z^0$ and read the output from the coordinates of $z^{r}$. By~\eqref{eq:prefactor-top}, this circuit over $\RR$ computes $\bigotimes_iD_i=A_1\otimes\cdots\otimes A_n$; its depth is unchanged and its size is $N\,r^{O(1)}2^{O(u)}$.

\emph{Parameters.} The depth is at most $C'\sqrt r\le C'\sqrt{(\log N)/u}\le C'd/\sqrt{C_2}$ for an absolute constant $C'$. Choose $C_2\coloneqq C'^2$; then the depth is at most $d$, and we pad with identity layers. Since $r\le d^2$ and $u\le6+\log q+C_2(\log N)/d^2$, in both cases the size is at most
\[
dN+N\,d^{O(1)}\,2^{O(u)}\le(dq)^{O(1)}N^{1+O(1/d^2)}.\qedhere
\]
\end{proof}

\begin{remark}[where the factor $q^{O(1)}$ comes from]\label{rem:prefactor-uniform}
The prefactor $(dq)^{C}$ of~\eqref{eq:main-upper} contains a power of $q$ because a call to a group matrix is expanded over all values of the work register, which costs a factor of the order of one group. For a fixed number $n$ of factors and $q\to\infty$ this is a loss of $C/n$ in the exponent of $N$. Appendix~\ref{sec:large} avoids the expansion and reduces the loss to $O(1/n^2)$.
\end{remark}
% ---- end sec/04-prefactor ----

\section*{Acknowledgments}
The author used OpenAI Codex extensively in the development, checking and exposition of the new proofs in Sections~\ref{sec:v2-batch} and~\ref{sec:v2-one}, and in preparing this revision.

\clearpage
\bibliographystyle{alphaurl}
\bibliography{Depth_Size_Tradeoffs_for_the_Walsh_Hadamard_Transform}
\end{document}